\documentclass[12pt]{article} % The default font size is 10pt. 
\usepackage[paper = letterpaper , margin=0.85in]{geometry}
\usepackage{setspace} % To set the line spacing. 
\usepackage{graphicx} % Required for inserting images
\usepackage{amsmath,amsfonts,amsthm}
\usepackage{amssymb} % To use \varnothing
\usepackage{yhmath} %  \wideparen{AB} to denote a curve AB. 
\usepackage{braket}
\usepackage{xcolor} % To set colours on text.
\usepackage{cancel} % To have slash on words.
\usepackage{soul} % To have slash on words.
\usepackage{comment} % To comment multiple lines.
\usepackage{verbatim} % To comment multiple lines. \begin{comment}
\usepackage{csquotes}  % Quotation environment. use \begin{displayquote}
\usepackage{tikz} % For plotting simple diagrams.
\usepackage{simpler-wick} % \wick{\c A \c B} to impose contractions. When there are multiple contractions, use \c1 to link \c1. 
\usepackage{wasysym} % To draw emojis.
\usepackage{bbold}  % To type identity matrix \mathbb{1}.
\usepackage{hyperref} % Necessary for citation. 
\usetikzlibrary{calc}
\usetikzlibrary{perspective}
\usetikzlibrary{decorations.pathmorphing}

\numberwithin{equation}{section} % Equations are numbered section-wise. 

\title{On the Min-Cut Map of Jackiw-Teitelboim Gravity}
\author{Manqian (Moonhim) Ou}
\date{}

\begin{document}

\maketitle

\begin{center}
    Chen-Ning Yang Institute for Advanced Study, \\ Tsinghua University, Beijing 100084, China
\end{center}

\vspace{1cm}

\begin{abstract}
\normalsize
    Two Hilbert spaces arise naturally in Jackiw-Teitelboim (JT) gravity, the Marolf-Maxfield Hilbert space defined by the gravitational path integral and the canonically quantised Hilbert space. Penington and Witten defined the min-cut map perturbatively from the former to the latter, proved that it is an isometry order by order (perturbatively), and conjectured that its non-perturbative extension is an isomorphism. This paper proposes perturbative (recursive) and non-perturbative algorithms to calculate the min-cut map for closed universe JT gravity. The latter is best formulated in the long-time limit of JT gravity. It gives a non-perturbative definition of the min-cut map, and evidence that the map is an isomorphism. Properties and applications of the min-cut map are then studied. Specifically, it can be used to study non-commutative algebras of observables and the factorization puzzle in quantum gravity. Extensions of the non-perturbative algorithm to open universe JT and to full JT (without taking the long-time limit) are also explored.
\end{abstract}

\setcounter{page}{0} % Sets the current page number.
\setcounter{tocdepth}{2} % Controls how many levels of headings appear in your Table of Contents.
\setcounter{footnote}{0} % Resets the footnote counter back to zero.
\thispagestyle{empty} % Removes the page number, header, and footer from this specific page only.
\newpage

\parskip 0.1in % Adds 0.1 inches of vertical space between paragraphs, making the text easier to read by separating blocks of text.

\tableofcontents

\newpage

\tikzset{
    solidline/.style={thick, black},
    dashedline/.style={thick, dashed, black}
}

\section{Introduction}

Quantum gravity in closed universes, manifolds without spatial boundaries, has attracted considerable attention recently. An incomplete list includes \cite{Marolf-Maxfield,dS_algebra,Hilbert_dS_JT,Maldacena_dS_phase,Observer_Berkeley,Closed_Univ_2d,Observer_Harlow-Usatyuk-Zhao,Zhao:It_from_Bit_2026}. This interest stems in part from work on de Sitter quantum gravity, and partly from the enigmatic nature of the topic itself. The holographic correspondence between quantum gravity in asymptotically Anti-de Sitter spacetimes and some conformal field theory (AdS/CFT) improves understanding physics in asymptotic AdS spacetimes. For other spacetimes with time-like asymptotic boundaries, though not AdS, gravitational path integral can still manage to answer some questions in the semi-classical approximation. However, how to apply gravitational path integral to extract physical results in a closed universe is still largely \textit{terra incognita}. 

One of the puzzles concerns the commutative operator algebra in a closed universe \footnote{Many papers have de Sitter spacetime as their working example since de Sitter spacetime is more closely related to \textit{the physical universe}. Some puzzles are limited to de Sitter spacetime, such as the sign of the partition function \cite{Maldacena_dS_phase}, while some are not. The mystery of the commutative algebra is common to all closed universes (where gravitational path integral makes sense).} \cite{Marolf-Maxfield,Observer_Berkeley,Closed_Univ_2d,Observer_Harlow-Usatyuk-Zhao}. This deviates from conventional quantum mechanics. In order to have a better understanding of the physics of closed universes, this work takes a closer look at different Hilbert spaces of closed universe Jackiw-Teitelboim (JT) gravity in AdS spacetime, and their connections \cite{Jackiw:lower_d_grav,Teitelboim:grav_in_2d,Conf_breaking_2d_AdS}.  Among them, two Hilbert spaces naturally arise in quantum gravity: the boundary Hilbert space constructed by gravitational path integral, and the bulk Hilbert space obtained by canonical quantisation \footnote{As a side remark, path integral and canonical quantisation of ordinary quantum mechanics are consistent. As for quantum gravity, gravitational path integral is a set of rules (differing from the rules of path integral for quantum mechanics), and there are no a priori reasons why it should be consistent with canonical quantisation.}.

Marolf and Maxfield defined the boundary Hilbert space by gravitational path integral \cite{Marolf-Maxfield}, which will be reviewed in Sec. \ref{sec:reviews} and will also be called the Marolf-Maxfield Hilbert space. It is well-defined if and only if the gravitational path integrals are reflection positive. A natural basis from its definition is the $\alpha$ basis. $\alpha$-states span the Hilbert space, and the $\alpha$'s are interpreted as the ``random variables" of the ``ensemble" of gravitational path integral (subtleties are discussed in \cite{Hilbert_>0_neq_stat}). The 1d Hilbert space of closed universes is identified with the subspace of fixed $\alpha$, which is 1d for closed universes  \footnote{Involvement of $\alpha$ parameters implies that the puzzle of dimension of closed universe Hilbert space is linked to factorization problem and interpretation of ensemble averages. Comments on the factorization puzzle will be given in Sec. \ref{subsec:Factorization}} \cite{Marolf-Maxfield}. 

Apart from gravitational path integral, canonical quantisation is another powerful tool, and it constructs a Hilbert space on its own (see Sec. \ref{sec:reviews}) \cite{Jafferis-Harlow_JT,Yang_JT_disk,Penington-Witten,Hilbert_dS_JT,Grav_Hil:inv&cov}. How does it fit naturally in the gravitational path integral of Marolf-Maxfield states?

Their connection is generically hard to determine because usually neither gravitational path integral nor canonical quantisation is tractable. However, for JT gravity, which is reviewed in Sec. \ref{sec:reviews}, both gravitational path integrals and canonical quantisation can be done \cite{JT_matrix_int,Jafferis-Harlow_JT,Yang_JT_disk,Penington-Witten}. Furthermore, Penington and Witten perturbatively defined a map, called the min-cut map, from the Marolf-Maxfield Hilbert space to the canonically quantised one \cite{Penington-Witten}.  They also proved that the map is perturbatively an isometry, and conjectured that its non-perturbative extension is an isomorphism \footnote{An isometric map preserves inner products. An isomorphism is a surjective isometry. For instance, the embedding of a 2d plane in a 3d Euclidean space is an isometry, but not an isomorphism.}. The min-cut map gives inner products of  \textit{images of } Marolf-Maxfield states under the map and canonically quantised states. The ``\textit{images of}" will be dropped for brevity. These inner products are calculated by gravitational path integrals with constraints, which are usually hard to solve. This paper proposes a perturbative algorithm and a non-perturbative algorithm to calculate these inner products. The perturbative algorithm takes the Weil-Petersson volumes as input \cite{Mirzakhani_recursion,Mirzakhani_intersection,JT_matrix_int}, is recursive, and is not enough to prove non-perturbatively that the min-cut map is an isomorphism. On the other hand, the non-perturbative algorithm, not assuming knowledge of the Weil-Petersson volumes, uses the Kontsevich matrix model \cite{Kontsevich_matrix}. The algorithm proposes a non-perturbative definition of min-cut, outputs closed-form expressions calculating the inner products, and shows evidence that the min-cut map is non-perturbatively an isomorphism. 

It is unknown what bulk prescription describes a bulk observer's experiences. Still, the min-cut map provides a perspective to study non-commutative algebras of JT gravity. The min-cut prescription is gauge-invariant, and so are the algebras defined on it. The algebras are also non-commutative, and quantitative studies show that generically they are not diagonal in the $\alpha$-basis. Apart from non-commutative algebras, the min-cut map can also be used to study other puzzles like the factorization puzzle. 

Here is a \textbf{roadmap} of the paper: \textbf{Sec. \ref{sec:reviews} } reviews the Marolf-Maxfield Hilbert space, the canonically quantised Hilbert space, the min-cut map, and the Kontsevich matrix model. \textbf{Sec. \ref{sec:recursion}  }explains the perturbative and recursive algorithm to calculate the inner products of Marolf-Maxfield states and canonically quantised states. It takes Weil-Petersson volumes as input. \textbf{Sec. \ref{sec:min-cut_Kont}}  explains the non-perturbative algorithm based on the Kontsevich matrix model. Knowledge of Weil-Petersson volumes is not needed. The algorithm gives a closed-form expression in the long-time (Airy) limit of JT gravity, which gives evidence that the min-cut map is non-perturbatively an isomorphism. This algorithm works with \textit{determinant} states in the Marolf-Maxfield Hilbert space. In \textbf{Sec. \ref{sec:super_Kont}}, the super(-symmetric) Kontsevich model is introduced to cope with the more convenient \textit{resolvent} states. \textbf{Sec. \ref{sec:non-comm-alg}} explores non-commutative algebras of closed universes from the perspective of canonically quantised states. \textbf{Sec. \ref{sec:discussions}}  wraps up the paper with prospective future directions, including a potential application to the factorization puzzle. \textbf{App. \ref{app:subtleties}} lists some useful formulae in matrix models. \textbf{App. \ref{app:contours}} details the argument for non-perturbative isomorphism in Sec. \ref{subsec:isomorphism_no_null}. \textbf{App. \ref{app:quantum_mech}}  is a seasoned review of quantum mechanics, highlighting aspects pertinent to this paper. \textbf{Sec. \ref{app:ribbon_Open_Univ}}  and \textbf{Sec. \ref{app:ribbon_Full_JT}}  discuss possible extensions of the ribbon graph construction of Sec. \ref{sec:min-cut_Kont} to open universes and to full JT gravity. 

\section{Review}
\label{sec:reviews}

This section reviews Hilbert spaces of JT gravity, the min-cut map, and the Kontsevich matrix model. 

\subsection{Hilbert Spaces Associated with JT Gravity}
\label{subsec:rev_Hilbert}

This subsection reviews the boundary Hilbert space \cite{Marolf-Maxfield,JT_matrix_int} and canonically quantised Hilbert space of closed JT gravity \cite{Jafferis-Harlow_JT,Yang_JT_disk,Penington-Witten,Hilbert_dS_JT}, from an abstract perspective. The formalism is firstly introduced for a general gravitational theory, and is then specialised to JT gravity. Gravitational path integral will be implicitly Euclidean unless stated otherwise.

\subsubsection{Marolf-Maxfield Hilbert Space}

To calculate observables in gravitational path integral, one fixes the relevant boundary conditions and then sums over all geometries satisfying \textit{the} boundary conditions (for both the geometries and the quantum fields). Boundary conditions for one boundary connected component will be abstractly denoted $J$. Boundary conditions are the only external input in such a calculation, and Marolf and Maxfield used boundary conditions to define states and a Hilbert space \cite{Marolf-Maxfield}. 

A Hilbert space is a complete vector space with an inner product. Firstly, one can abstractly construct a vector space of boundary conditions. The vector space is spanned by the following vectors: 
\begin{equation}
\Big\{\ket{\text{HH}},\{\ket{Z[J]}\},\{\ket{Z[J_1],Z[J_2]}\},...,\{\ket{Z[J_1],...,Z[J_n]}\},...\Big\} 
\end{equation}
For example, $\ket{Z[J_1],Z[J_2]}$ corresponds to the boundary condition that: the boundary has two connected components; one component has condition $J_1$ and the other has condition $J_2$. 

Note that the vector space is graded into sectors labelled by a non-negative integer $n$. The $n$-th sector is labelled by $n$ boundary conditions $(J_1,...,J_n)$. The order of the $n$ boundaries does not matter: states related by permutation should be identified (discussed below). In particular, the zeroth sector has a unique state $\ket{\text{HH}}$, called the Hartle-Hawking state. It means there are no boundaries at all.

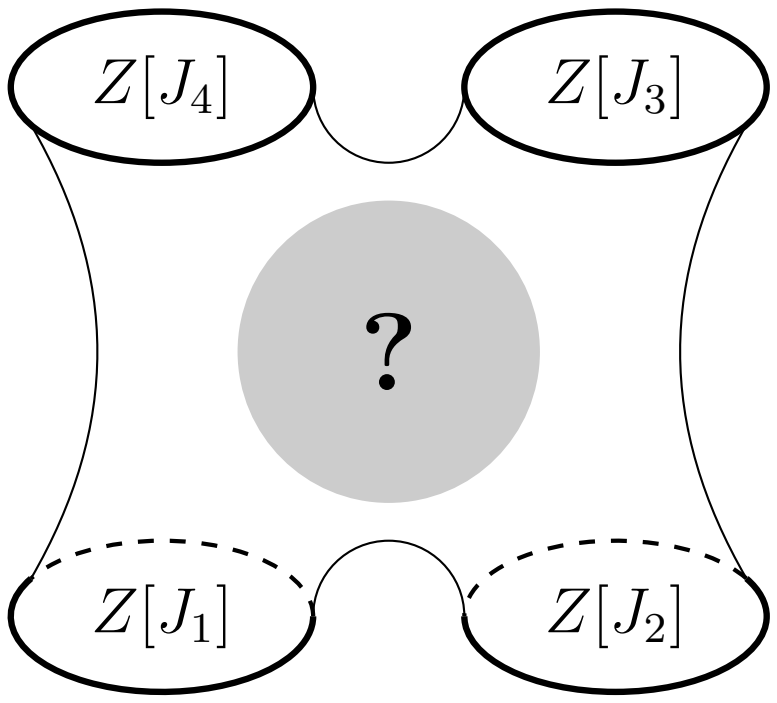
\begin{figure}[ht]
    \centering
    \begin{tikzpicture}
        % The two lower boundaries.
        \draw[very thick] ({-sqrt(3)/2 - 1.5}, 0.25) arc (150:360:1 and 0.5) ;
        \draw[dashed, thick] (-0.5,0) arc (0:150: 1 and 0.5) ;
        \draw[very thick] (0.5,0) arc (180:390: 1 and 0.5) ;
        \draw[dashed, thick] ({sqrt(3)/2 + 1.5},0.25) arc (30:180: 1 and 0.5) ;
        \draw (0.5,0) arc (0:180: 0.5) ; % Bridge the two lower boundaries.
        \node at (1.5,0) {$Z[J_2]$} ;
        \node at (-1.5,0) {$Z[J_1]$} ;
        
        % The upper two boundaries.
        \draw[very thick] (-1.5,3.5) ellipse (1 and 0.5) ;
        \draw[very thick] (1.5,3.5) ellipse (1 and 0.5) ;
        \draw (-0.5,3.5) arc (180:360:0.5);
        \node at (1.5,3.5) {$Z[J_3]$} ;
        \node at (-1.5,3.5) {$Z[J_4]$} ;

        % Linking the upper two boundaries to the lower two.
        %\draw ({-sqrt(3)/2 - 1.5}, 0.25) to[out = 60, in = -60] ({-sqrt(3)/2 - 1.5}, 3.25) ;
        \draw ($( {-sqrt(3)/2 - 1.5 }, 0.25)$) to[out = 60, in = -60] ($({-sqrt(3)/2 - 1.5 }, 3.25)$) ;
        \draw ($( {sqrt(3)/2 + 1.5 }, 0.25)$) to[out = 120, in = -120] ($({sqrt(3)/2 + 1.5 }, 3.25)$) ;

        % The question mark. 
        \fill[black!20] (0,1.75) circle (1);
        \node[font = \LARGE\bfseries] at (0,1.75) {?} ;
    \end{tikzpicture}
    \caption{These geometries can contribute to $\braket{Z[J_1]  \, Z[J_2] \, Z[J_3] \, Z[J_4]} = \braket{ Z[J_1^*] \, Z[J_2^*] | Z[J_3] \, Z[J_4] } $}. The question mark means all kinds of topologies should be included. In a complete calculation, disconnected geometries should be considered as well.
    \label{fig:MM_4bdries}
\end{figure}

Next, define an inner product. The inner product $\bra{Z[J_1],...,Z[J_n]} Z[\tilde{J}_1],...,Z[\tilde{J}_m] \rangle$ is calculated by a gravitational path integral with the following boundary conditions: there are $n+m$ asymptotic boundaries, with boundary conditions $J_1^{\star},...,J_n^{\star},\tilde{J}_1,...,\tilde{J}_m$. $J^{\star}$ is the boundary condition preparing a bra state. The $(J^{\star}_1,...,J^{\star}_n)$ boundaries are also called future boundaries and the $(\tilde{J}_1,...,\tilde{J}_m)$ ones past boundaries. $\bra{\text{HH}} \text{HH} \rangle $ is defined as $1$. This definition naturally generalises to other vectors through linearity. \textbf{Caveat: }this defines a sesquilinear form. It is unclear why it would be positive semi-definite for a general theory. The implications of positive semi-definiteness have motivated many recent studies \cite{Positivity_GPI_imag_distance,Maldacena_imag_distance}, with comments in Appendix \ref{app:quantum_mech}. Suppose that this sesquilinear form \textit{is} positive semi-definite, then a Hilbert space can be constructed by:
\begin{itemize}
    \item Keeping normalisable vectors only. There are two steps here.
    \begin{itemize}
        \item Drop vectors with infinite norms.
        \item Take the quotient by the subspace of null vectors. A null vector is a vector whose inner products with all other finite-norm vectors vanish. The quotient means if two vectors differ by a null vector, they should be identified \footnote{For example, the inner products of $\ket{Z(J_1) Z(J_2)} - \ket{Z(J_2)Z(J_1)}$ with all other vectors vanish because in gravitational path integral, the order of boundaries does not play a role. As a result, it is a null vector, and states related to each other by permutation should be identified. }. 
    \end{itemize}
    \item Add limits of vectors to complete the space.
\end{itemize}
After completion, it gives rise to the Marolf-Maxfield Hilbert space. This procedure is called the GNS construction. Fig. \ref{fig:MM_4bdries}  displays an illustrative example.

An operator, called Marolf-Maxfield operator, $\hat{Z}[J]$ can be defined by:
\begin{equation}
    \hat{Z}[J] \ket{Z[J_1]...Z[J_n]} = \ket{Z[J]\, Z[J_1] ... Z[J_n]}
\end{equation}
States created by acting $\hat{Z}$'s on $\ket{\text{HH}}$ are dense in the Hilbert space.

When $J = J^{\star}$, $\hat{Z}[J]$ is self-adjoint. Marolf-Maxfield operators commute with each other, 
\begin{equation}
    \Big[ \hat{Z}[J],\hat{Z}[J']\Big] = 0 \;,\;\; \forall J,J'
\end{equation}
because the inner product of   $\ket{Z[J]\, Z[J'] \, Z[J_1] ... Z[J_n]} - \ket{Z[J']Z[J]\, Z[J_1] ... Z[J_n]}$ with any other states is zero, in other words, it is a null state,
\begin{align}
    & \ket{Z[J]\, Z[J'] \, Z[J_1] ... Z[J_n]} - \ket{Z[J']Z[J]\, Z[J_1] ... Z[J_n]} = 0 \;,\; \forall n , \, \forall J_1,...,J_n \\
    & \Rightarrow \big( \hat{Z}[J] \, \hat{Z}[J'] - \hat{Z}[J'] \, \hat{Z}[J] \big) \, \ket{Z[J_1] ... Z[J_n]} = 0
\end{align}

Consider the set of all self-adjoint Marolf-Maxfield operators: they commute with each other, and furthermore if they strongly commute \footnote{This stronger condition is emphasised in \cite{Hilbert_>0_neq_stat}. In a finite-dimensional Hilbert space, self-adjoint commuting operators can be simultaneously diagonalised. Strong commutativity is needed for the generalisation to unbounded self-adjoint operators in an infinite-dimensional Hilbert space. $A$ and $B$ strongly commute if $\mathrm{e}^{\mathrm{i} s A} \mathrm{e}^{\mathrm{i} t B} = \mathrm{e}^{\mathrm{i} t B} \mathrm{e}^{\mathrm{i} s A} $ for all real numbers $s$ and $t$. }, they can be simultaneously diagonalised. The eigenvectors are called $\alpha$ states:
\begin{equation}
    \hat{Z}[J]\ket{\alpha} = Z_{\alpha}[J] \ket{\alpha}
\end{equation}
The Marolf-Maxfield Hilbert space is also called $\alpha$ space. 

$\alpha$ states are useful to study the factorization problem, and will be discussed in Sec. \ref{sec:discussions}. Note that if one uses all the $\hat{Z}[J]$'s to generate an operator algebra, it is a commutative algebra, and a single $\ket{\alpha}$ state is enough to give a faithful representation. This is related to issues of dimensions of the Hilbert space of a closed universe. Also note that although $\hat{Z}[J]$ is called an operator, it is not directly operated by an observer living in the spacetime. 

The procedure above is easier said than done. Gravitational path integral may not be well-defined in a generic theory.

Now, specialise to JT gravity. Necessary ingredients will be reviewed here, leaving details to  \cite{JT_matrix_int}. Readers familiar with JT can jump to Eq. (\ref{eq:disk_amplitude}). Gravitational path integral is well-defined in JT gravity: it sums over 2d hyperbolic surfaces satisfying the prescribed boundary conditions. The \textit{canonical} boundary condition is: the boundary, with the topology of a circle, is an asymptotic boundary with (renormalised) length $\beta$. In practice, for a given Riemann surface with $n$ asymptotic boundaries of renormalised length $\beta_1,...,\beta_n$, there is a unique geodesic homotopic to each asymptotic boundary \footnote{\textbf{Caveat: }when $n=1$ and the Riemann surface is genus zero, such a geodesic cannot be found. Such a geometry has a disk topology. Fortunately, it has been solved independently.}, with lengths $b_1,...,b_n$ respectively. The geodesic lengths $b$'s are moduli of the Riemann surface, and should be integrated over in the path integral. The geometry connecting the $b_i$ geodesic and the $\beta_i$ asymptotic boundary has the topology of a cylinder, and is called a trumpet (occasionally called half-trumpet). Removing these trumpets leaves a Riemann surface with the same topology as before, but with geodesic boundaries. 

Now the sum over hyperbolic surfaces satisfying canonical boundary conditions boils down to:
\begin{enumerate}
    \item One needs to sum over hyperbolic surfaces of all genera. The whole diagram can be connected, or disconnected. If it is disconnected, each connected component can have arbitrary genus. When their contributions are summed over, different diagrams are weighted by their Euler characteristic \footnote{Euler characteristic for a disconnected diagram equals sum over Euler characteristics for each connected component.}.
    \begin{equation}
        \sum_{\text{diagrams}} \mathrm{e}^{S_0 \chi} \times \text{(contributions with this topology)}
    \end{equation}
    $\chi$ is the Euler characteristic. $S_0$ is a parameter in JT gravity, usually taken to be large. 
    \item On each connected component, if it has the disk topology, use (\ref{eq:disk_amplitude}). Otherwise, without loss of generality, suppose it has $n$ asymptotic boundaries $\beta_1,...,\beta_n$. Cut off the trumpets first. Focus on the remaining Riemann surfaces with geodesic boundaries $b_1,...,b_n$. Recall that one needs to integrate over the $b$'s later.
    \begin{enumerate}
        \item Sum over all Riemann surfaces with these geodesic boundary conditions and genus $g$. It has been evaluated in the mathematical literature, and the answer is denoted $V_{g,n}(b_1,...,b_n)$. It is a polynomial. It is called the Weil-Petersson volume. 
        \item Now do the integration over $b$. The integration measure depends on the $\beta$'s (it comes from the contributions of the trumpet diagrams). For each $b_i$, the measure is:
    \begin{equation}
        b_i\,Z_{\text{tr}}(\beta_i;b_i) = \frac{b_i}{2\sqrt{\pi\beta_i}} e^{-\frac{b_i^2}{4\beta_i}}
        \label{eq:b_times_trumpet}
    \end{equation}
    Each $b_i$ is integrated from $0$ to $+\infty$.
    \end{enumerate}
    Therefore, contribution with a certain topology is (Fig. \ref{fig:handle-disk_open_univ}):
    \begin{equation}
        \int \prod_{i=1}^n \Bigg[ \mathrm{d}b_i \, b_i \, Z_{\text{tr}}(\beta_i,b_i) \Bigg]V_{g,n}(b_1,...,b_n) 
        \label{eq:glue_tr_to_V}
    \end{equation}
\end{enumerate}
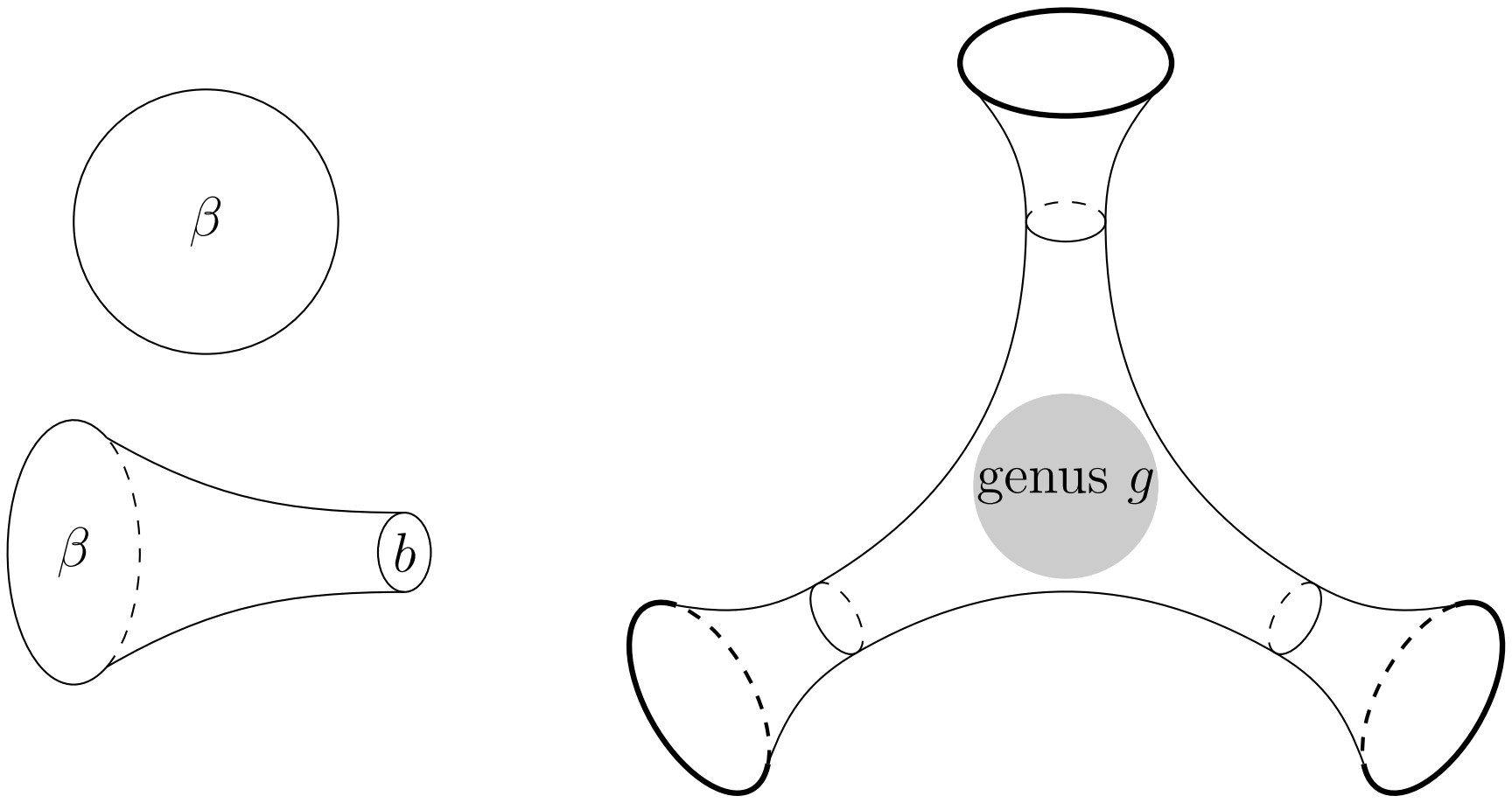
\begin{figure}
    \centering
    \begin{tikzpicture}
        % Define positions of the three boundaries. 
        \coordinate (bdry_1) at ($({sqrt(3)},-1)$) ;
        \coordinate (bdry_2) at (0,2) ;
        \coordinate (bdry_3) at ($({-sqrt(3)},-1)$) ;
        
        \begin{scope}[shift = {(-6.5,2)}]
            % Disk
            \draw (0,0) circle (1);
            \node at (0,0) {$\beta$} ;
            % Cylinder
            \begin{scope}[shift = {(-1,-2.5)}]
                 % The beta boundary.
                \draw (0.25,{sqrt(3)/2}) arc (60:300: 0.5 and 1) ;
                \draw[dashed] (0.25,{-sqrt(3)/2}) arc (-60:60: 0.5 and 1) ;
                \node at (0,0) {$\beta$} ;
                % The geodesic boundary. 
                \draw (2.5,0) ellipse (0.2 and 0.3) ;
                \node at (2.5,0) {$b$} ;
                % Curves linking them.
                \draw (0.25,{sqrt(3)/2}) to[out = -30, in = 180] (2.5,0.3) ;
                \draw (0.25,{-sqrt(3)/2}) to[out = 30, in = 180] (2.5,-0.3) ;
            \end{scope}
        \end{scope}
        
        \begin{scope}
            % Lower right trumpet/ 
           \begin{scope}[shift = {(bdry_1)},rotate=-120]
                \draw (0.3,0) arc (0 : 180 : 0.3 and 0.15) ;
                \draw[dashed] (-0.3,0) arc (180:360: 0.3 and 0.15) ;
                \draw[very thick] ($({2*sqrt(3)/5},1)$) arc (-30:210:0.8 and 0.4) ;
                \draw[thick,dashed] ($({-2*sqrt(3)/5},1)$) arc (210:330:0.8 and 0.4) ;
                \draw (0.3,0) to[out = 90 , in = -130] ($({2*sqrt(3)/5},1)$);
                \draw (-0.3,0) to[out = 90 , in = -50] ($({-2*sqrt(3)/5},1)$);
            \end{scope}
            % Top trumpet.
            \begin{scope}[shift = {(bdry_2)}]
                \draw[dashed] (0.3,0) arc (0 : 180 : 0.3 and 0.15) ;
                \draw (-0.3,0) arc (180:360: 0.3 and 0.15) ;
                \draw[very thick] (0,1.2) ellipse (0.8 and 0.4);
                \draw (0.3,0) to[out = 90 , in = -130] ($({2*sqrt(3)/5},1)$);
                \draw (-0.3,0) to[out = 90 , in = -50] ($({-2*sqrt(3)/5},1)$);
            \end{scope}
            % The lower left trumpet. 
            \begin{scope}[shift = {(bdry_3)}, rotate=120]
                \draw (0.3,0) arc (0 : 180 : 0.3 and 0.15) ;
                \draw[dashed] (-0.3,0) arc (180:360: 0.3 and 0.15) ;
                \draw[very thick] ($({2*sqrt(3)/5},1)$) arc (-30:210:0.8 and 0.4) ;
                \draw[thick,dashed] ($({-2*sqrt(3)/5},1)$) arc (210:330:0.8 and 0.4) ;
                \draw (0.3,0) to[out = 90 , in = -130] ($({2*sqrt(3)/5},1)$);
                \draw (-0.3,0) to[out = 90 , in = -50] ($({-2*sqrt(3)/5},1)$);
            \end{scope}
            % Link them together. 
            \draw ($({-sqrt(3) + 0.15},{-1-3*sqrt(3)/20})$) to[out= 30, in = 150] ($({sqrt(3) - 0.15},{-1-3*sqrt(3)/20})$) ;
            \draw ($({sqrt(3) + 0.15}, {-1 + 3*sqrt(3)/20})$) to[out = 150, in = -90] (0.3,2) ;
            \draw ($({-sqrt(3) - 0.15},{-1 + 3*sqrt(3)/20})$) to[out = 30, in = -90] (-0.3,2) ;
            % The grey blob.
            \fill[black!20] (0,0) circle (0.7);
            \node at (0,0) {genus $g$} ;
        \end{scope}
    \end{tikzpicture}
    \caption{\textbf{Left:} A disk and a cylinder. \textbf{Right: }A genus $g$  amplitude with $n$ boundaries ($n=3$ here) can be calculated by glueing trumpets to Weil-Petersson volume $V_{g,n}$ .}
    \label{fig:dish_cyl_genus-g}
\end{figure}

\textbf{Caveat: }the sum over topologies is not convergent. The perturbative expansion of JT gravity is equivalent to the perturbative expansion of a double-scaled matrix integral. One proposal is to use the double-scaled matrix integral to define JT gravity non-perturbatively. Non-perturbative definitions are not unique. This work will stick to the definition using the matrix integral. Just a reminder: JT gravity sums over hyperbolic surfaces, while a matrix integral integrates over an ensemble of Hermitian matrices $H$; in JT gravity hyperbolic surfaces with asymptotic boundaries are studied, and it corresponds to inserting multi-trace operators
\begin{equation}
    \text{Tr}\big( e^{-\beta_1 H} \big) ... \text{Tr}\big( e^{-\beta_n H} \big)
\end{equation}
in the matrix integral, where the $\beta$'s corresponds to renormalised lengths of the boundaries. 

The disk amplitude for renormalised length $\beta$:
\begin{equation}
    Z_{0,1}(\beta) = \frac{1}{\sqrt{2\pi} \, (2\beta)^{3/2}} \exp\Big\{ \frac{\pi^2}{\beta}\Big\}
    \label{eq:disk_amplitude}
\end{equation}

After this lightning review on JT gravity, one can apply the Marolf-Maxfield construction therein. The canonical boundary condition can be used to define states:
\begin{equation}
    \ket{Z(\beta_1)...Z(\beta_n)}
\end{equation}
The inner product is simply a sum over hyperbolic surfaces. Operator $\hat{Z}(\beta)$ is also well-defined. $\hat{Z}^{\dagger}(\beta) = \hat{Z}(\beta^*)$, where $\beta^*$ is the complex conjugate of $\beta$. The inner product  can be rewritten:
\begin{equation}
    \bra{Z(\beta_1),...,Z(\beta_n)} Z(\tilde{\beta}_1),...,Z(\tilde{\beta}_m) \rangle = \Big\langle \big( \hat{Z}(\beta_1)...\hat{Z}(\beta_n) \big)^{\dagger}\;  \hat{Z}(\tilde{\beta}_1) ... \hat{Z}(\tilde{\beta}_m)  \Big\rangle 
\end{equation}

Marolf-Maxfield operators $\hat{Z}(\beta)$ and $\alpha$ states can also be defined for JT gravity \footnote{The Marolf-Maxfield operator $\hat{Z}(\beta)$ is essentially the baby universe operator in \cite{Penington-Witten}, which shows that while the ``operator" is well-defined in pure JT gravity, it is not an operator when matter is coupled due to tachyon divergences. In a later section, \cite{Penington-Witten} admits that tachyon divergences are common headaches when matter is coupled to geometries with wormholes. Wormholes have played key r\^oles in resolving various puzzles (such as in \cite{JT_matrix_int,Saad_correlator,East_Coast_BH_info,West_Coast_BH_info}), and thus it is better to incorporate wormhole geometries with clever regularisation and renormalisation than to exclude them. With the proper regulator in mind, it is fair to rehabilitate $\hat{Z}(\beta)$'s status as an operator. The calculations of this paper are done in pure JT gravity. Qualitative discussions of JT gravity with matter in Sec. \ref{sec:non-comm-alg} and \ref{sec:discussions} assume proper regulators. }: 
\begin{equation}
    \hat{Z}(\beta)\ket{\alpha} = Z_{\alpha}(\beta)\ket{\alpha}
\end{equation}
In JT gravity, the spacetime is a hyperbolic surface. If one interprets the hyperbolic surface as the world-sheet in string theory, $\hat{Z}(\beta)$ is an operator accessible to ``observers" in the target space (called super-observers occasionally in \cite{Zhao:It_from_Bit_2026}).

Other boundary conditions can also be used to define Marolf-Maxfield states \footnote{A full study of boundary conditions requires treatment with the dilaton degree of freedom in JT gravity \cite{bdry_cond_JT}, which has been swept under the carpet so far.}. States with alternative boundary conditions are just linear combinations of the states above. One popular alternative boundary condition is: the boundary is a geodesic boundary with length $b$. Note that under this boundary condition, there is no disk amplitude (a geodesic cannot bound a hyperbolic disk). Apart from the disk, cutting off the trumpets converts the canonical boundary condition into a geodesic one.

For JT gravity, positive semi-definiteness of the inner product is proved by duality to a double-scaled random matrix model:
\begin{equation}
    \bra{Z(\beta_1),...,Z(\beta_n)} Z(\tilde{\beta}_1),...,Z(\tilde{\beta}_m) \rangle = \bigg\langle \Big( \text{Tr}(e^{-\beta_1 H}) ...  \text{Tr}(e^{-\beta_n H})  \Big)^* \; \text{Tr}(e^{-\tilde\beta_1 H}) ...  \text{Tr}(e^{-\tilde\beta_m H}) \bigg\rangle
\end{equation}
The right hand side is evaluated in the double scaled matrix model.  \cite{Hilbert_>0_neq_stat} requires strong commutativity of the Marolf-Maxfield operators for a statistical description. This random matrix model is rightly the statistical description for JT gravity and thus there is no need to verify strong commutativity. 

Studies of positivity for more general theories are under active research. More comments are available in the Appendix \ref{app:quantum_mech}.

\begin{figure}[!ht]
    \centering
    \includegraphics[width=0.4\linewidth]{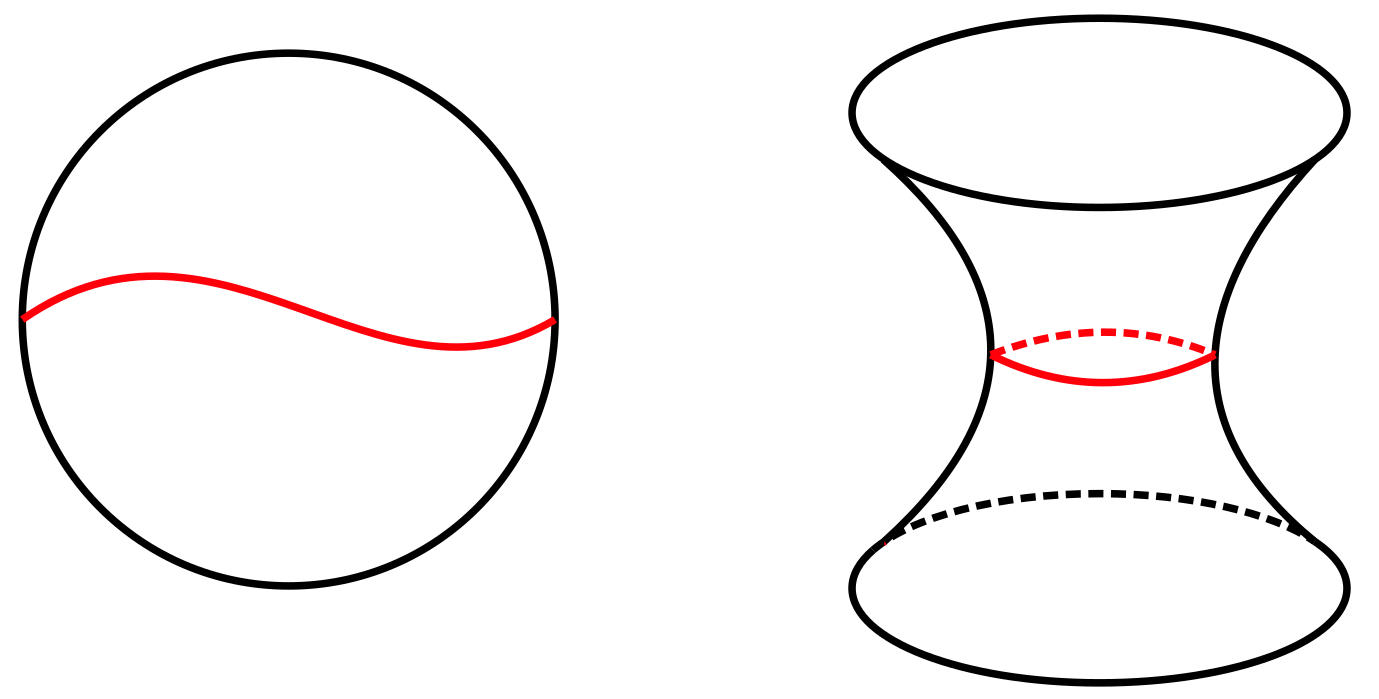}
    \caption{At leading topologies, inner products of open and closed JT gravity are calculated by disk and cylinder diagrams respectively. The two red slices are the $\ket{l}$ and $\ket{b}$ canonical states. Detailed studies are available in \cite{Jafferis-Harlow_JT,Yang_JT_disk,Hilbert_dS_JT}}
    \label{fig:leading_topologies_slices}
\end{figure}

\textbf{Comments on \cite{mod_inner_prod_bdry_Hil}:}
The`` bulk Hilbert space" of  \cite{mod_inner_prod_bdry_Hil}  can be embedded into the ``boundary Hilbert space" here. The logic there is, when restricting to cylinder geometry, the inner product between two states in the closed sector is:
\begin{equation}
    \bra{b_1} b_2 \rangle = \frac{1}{b_1} \delta(b_1 - b_2)
\end{equation}
The $\frac{1}{b_1}$ is just a convenient convention. This is the closed sector analogue of $\langle l_1 \ket{l_2} = \delta(l_1 - l_2) $ for the open sector (Fig. \ref{fig:leading_topologies_slices}).  

When geometries of higher genera are allowed, one considers all geometries with two geodesic boundaries of lengths $b_1$ and $b_2$. As a result, the inner product is modified.

Our claim is: $\text{span}\{\ket{b}\}$ equals the span of 
\begin{equation}
    \ket{Z(\beta)'} := \ket{Z(\beta)} - \text{Disk}(\beta) \ket{\text{HH}}
\end{equation}
$\text{Disk}(\beta)$ is the disk amplitude with renormalised length $\beta$. In gravitational path integral, geometries with a disk filling \textit{the} indicated boundary are not summed over. When considering $\bra{Z(\beta_1)'} Z(\beta_2)' \rangle $, the two-disk diagram is dropped. In each of the geometries summed over, there are two (unique, or bi-que) geodesics that are homotopic to the two asymptotic boundaries respectively. Those two geodesics are of lengths $b_1$ and $b_2$ respectively. As a result, 
\begin{equation}
    \bra{Z(\beta_1)'} Z(\beta_2)' \rangle = \int \mathrm{d}b_1 \,\mathrm{d}b_2 \; b_1 b_2 Z_{\text{tr}}(\beta_1,b_1) Z_{\text{tr}}(\beta_2,b_2) V(b_1,b_2)
\end{equation}
where $V(b_1,b_2)$ (non-perturbatively) sums over all geometries with two geodesic boundaries of lengths $b_1$ and $b_2$, or in other words, $V(b_1,b_2)$ is the modified inner product $\bra{b_1} b_2 \rangle $ of \cite{mod_inner_prod_bdry_Hil}. $Z_{\text{tr}}(\beta,b)$ is the trumpet amplitude \cite{JT_matrix_int}:
\begin{equation}
    Z_{\text{tr}}(\beta,b) = \frac{1}{2\sqrt{\pi \beta}} \, \mathrm{e}^{-\frac{1}{4} \frac{b^2}{\beta}}
\end{equation}
The preceding discussion shows that $\ket{Z(\beta)'} = \int db\, b Z_{\text{tr}}(\beta,b) \ket{b}$ and one can verify that this is a basis transformation. The Marolf-Maxfield operator marking a $b$ boundary will be denoted $\hat{Z}_G(b)$. 

A further comment is, at the leading topology (cylinder), $g=0$, and the volume is:
\begin{equation}
    V_{0,2} (b_1,b_2) = \frac{1}{b_1}\delta(b_1 - b_2)
\end{equation}
This will be important in Sec. \ref{subsec:min-cut_operator}.

In this work, their Hilbert space is considered as the boundary Hilbert space, identical to the Marolf-Maxfield Hilbert space. The name \textit{bulk Hilbert space} is reserved for the canonically quantised Hilbert space.

\subsubsection{Canonical Quantisation}
In the canonical quantisation scheme for quantum gravity, physical states satisfy the Wheeler-DeWitt (WdW) equation (essentially a gauge condition on physical states). WdW equation is generally difficult to solve, and mini-superspace approximation is used \cite{Penington-Witten}. For JT gravity, mini-superspace approximation is exact. Recently, Held and Maxfield revisited the canonical quantisation for dS and AdS JT gravity \cite{Hilbert_dS_JT}. The result for AdS closed universes is presented here.

The canonical Hilbert space is also graded:
\begin{itemize}
    \item Sectors are once again labelled by a non-negative integer $\mathcal{H} = \bigoplus_{n =0}^{+\infty} \mathcal{H}_n $.
    \item Different sectors are orthogonal \footnote{Reminder: different sectors of the boundary Hilbert space are not orthogonal.}.
    \item  The $n$-th sector is parametrised by $n$ positive real numbers $(b_1,...,b_n)$. Here these states are denoted $\ket{ b_1,...,b_n} \!\rangle$ (permutation invariant), and starting in the next subsection, the notation $\ket{\min(b_1,...,b_n)}$ will be adopted as well (\textbf{caveat} later). The order of the parameters does not matter either. The zeroth sector is denoted $\ket{\Omega}$, and is called the empty min-cut state.
    \item The inner product is: 
    \begin{equation}
        \braket{\!\bra{b_1,...,b_n} \tilde{b}_1,...,\tilde{b}_n \rangle \!} = \sum_{\sigma \in \mathfrak{S}_n}  \frac{1}{b_1...b_n}\delta(b_1 - \tilde{b}_{\sigma(1)}) ... \delta(b_n - \tilde{b}_{\sigma(n)})
    \end{equation}
    All permutations $\sigma$ are summed over. The proportionality is just a convention. $\bra{\Omega} \Omega \rangle$ is defined as one. The corresponding identity is:
    \begin{equation}
        \mathbb{I} = \sum_{n=0}^{+\infty} \frac{1}{n!} \Bigg(\prod_{i=1}^n\int_0^{+\infty} \mathrm{d}b_i \, b_i \Bigg) \ket{b_1,...,b_n} \!\rangle \langle \!\bra{b_1,...,b_n}
    \end{equation}
\end{itemize}

The full Hilbert space is thus:
\begin{equation}
    \mathcal{H} = \bigoplus_{n=0}^{+\infty} \text{Symm}^n\Big( L^2(\mathbb{R}_+) \Big)
\end{equation}
where $\text{Symm}^n$ is the symmetric tensor product of $n$ spaces. 

In this paper, this Hilbert space is also called \textit{the bulk Hilbert space}, and the basis will also be called the \textit{min-cut} basis, since it is related to the Marolf-Maxfield Hilbert space through the min-cut map. \textbf{Caveat: }in this map, canonically quantised states show up as minimal cuts in a Marolf-Maxfield calculation, and thus are denoted $\ket{\min(b_1,...,b_n)}$.

\textbf{Comment on open JT: }
Fig. \ref{fig:leading_topologies_slices} shows the canonical states, $\{\ket{l}\!\rangle\}$,  at the leading order \cite{Jafferis-Harlow_JT,Yang_JT_disk}. A generalisation including all topologies is $\{\ket{l} \!\rangle ,\ket{l,b_1} \! \rangle,\ket{l,b_1,b_2}\!\rangle,...\}$ . Correspondingly, at the leading order, the Marolf-Maxfield state for open JT is a half circle, denoted $\hat{\psi}(\frac{\beta}{2})\ket{\text{HH}}$. A generalisation is $\hat{\psi}(\frac{\beta}{2}) \hat{Z}(\beta_1)...\hat{Z}(\beta_n) \ket{\text{HH}}$ . The min-cut map in this next subsection can be defined for open JT as well. This work focuses primarily on closed JT, with sporadic comments on possible generalisations to open JT.

\subsection{Min-Cut Map}
\label{subsec:rev_min-cut}

Given a diagram in the calculation of inner product of boundary states, say a genus $1$ surface with $2$ boundaries, how to interpret it in terms of the bulk Hilbert space? What is the bulk state associated with a given surface? A physical question is how to incorporate the bulk states naturally in a gravitational path integral. 

Penington and Witten defined the min-cut map \cite{Penington-Witten}, which calculates inner products between bulk and boundary states and also identifies the bulk state associated with a given surface. 

\textbf{Caveat: } All infinite-dimensional separable Hilbert spaces are isomorphic to each other. A meaningful question regarding the bulk and boundary Hilbert spaces is whether the min-cut map is an isomorphism. 

\subsubsection{Inner Product}
The inner product $\langle\!\bra{ b_1 , ... , b_m } Z(\beta_1)...Z(\beta_n)\rangle $ is calculated by a path integral summing over surfaces with the following properties:
\begin{itemize}
    \item There are $m+n$ boundaries in total. $n$ of them are asymptotic boundaries with renormalised lengths $\beta_1,...,\beta_n$. The rest of them are geodesic boundaries with lengths $b_1,...,b_m$. A fact is, the $n$ asymptotic boundaries are homologous to the $m$ geodesic boundaries. The $n$ geodesics are thus a cycle that is homologous to the asymptotic boundaries. The total length of this cycle is $b_1 + ... + b_m$.
    \item Consider the set of all cycles that are homologous to the asymptotic boundaries. Within this set, the cycle of the geodesic boundaries $(b_1,...,b_m)$ has the minimal total length.
\end{itemize}

This is the \textit{perturbative} min-cut prescription. The minimal condition above explains ``min". Meaning of ``cut" will be explained in the next subsubsection. 

$\bra{ Z(\beta_1)...Z(\beta_n) } b_1 , ... , b_m\rangle \!\rangle$ is calculated by taking complex conjugate. For real $\beta$'s and $b$'s, the amplitude is real, and complex conjugate will be implicit henceforth. The ``minimal" condition in the constraints motivates the notations:
\begin{equation}
    \ket{\min(b_1,...,b_n)} := \ket{b_1,...,b_n}\!\rangle
\end{equation}

\subsubsection{Why the Min-Cut Map Is an Isometry}
Suppose that bulk states span the boundary Hilbert space (goal of this subsection), then any boundary state $\ket{Z(\beta_1) ... Z(\beta_{n_1})}$ can be expanded in the bulk basis:
\begin{equation}
    \ket{Z(\beta_1) ... Z(\beta_{n_1})} = \sum_{m=0}^{+\infty} \int \mathrm{d}b_1 ... \mathrm{d}b_m \; c_{n_1,m}(\beta_1,...,\beta_{n_1} ; b_1,...,b_m) \ket{b_1,...,b_m} \!\rangle
    \label{eq:bdry_expanded_by_bulk}
\end{equation}
The coefficient functions $c_{n_1,m}$, chosen as a function that is permutation invariant among the $\beta$'s and among the $b$'s respectively, can be easily calculated by taking the inner the product with $\langle\!\bra{\tilde{b}_1,...,\tilde{b}_m}$ on both sides. 
\begin{equation}
    c_{n_1,m}(\{\beta\},\{\tilde{b}\}) = \frac{ b_1...b_m }{m!} \langle \!\bra{ b_1 , ... , b_m } Z(\beta_1)...Z(\beta_{n_1})\rangle
\end{equation}
These coefficients can be calculated by gravitational path integrals. 

Similarly, the expansion can be done for bra states. 

Now, there are two methods to calculate $\bra{Z(\tilde \beta_1) ... Z(\tilde \beta_{n_2})} Z(\beta_1)...Z(\beta_{n_1})\rangle $ : 
\begin{enumerate}
    \item Directly by gravitational path integral. 
    \item Expand the bra and ket respectively by bulk states firstly as in (\ref{eq:bdry_expanded_by_bulk}), take inner products of bulk bra and ket states, and then do the $b$ integrals and sum over $m$. 
\end{enumerate}

Do the two results match? If yes, it means (\ref{eq:bdry_expanded_by_bulk}) defines an isometric map from the boundary Hilbert space to the bulk one. This map will be called the min-cut map. 

Both methods apply gravitational path integrals. By interpreting surfaces summed over in the first method as surfaces in the second method, one proves they have the same outcome. 

Now, consider all surfaces filling into $n_1 + n_2$ asymptotic boundaries. On any given surface, consider cycles that are homologous to the $n_1$ asymptotic past boundaries $(\beta_1,...,\beta_{n_1})$. Such cycles are also homologous to the $n_2$ asymptotic future boundaries $(\tilde{\beta}_1,...,\tilde{\beta}_{n_2})$, by definition. There are many such cycles. Consider \textit{the one}\footnote{On some surfaces, the choice is not unique. Such \textit{degenerate} surfaces only form a measure-zero subset of the moduli space and their effects will be overlooked.} with minimal total length \footnote{Cycles homologous to past boundaries can appear in many different homotopy classes. JT gravity sums over hyperbolic surfaces. Two geometric facts of hyperbolic surfaces can simplify the discussions. First, on a hyperbolic surface, there is a unique geodesic in each homotopy class. Second, in each homotopy class, the geodesic is the shortest curve. Owing to these two facts, one only needs to study ``geodesic cycles". On some surfaces, minimal cycles are not unique. Such surfaces only constitute a measure zero subset of all Riemann surfaces.}. Cutting along this minimal cycle disconnect the past boundaries from the future boundaries in the bulk \footnote{If past and future boundaries are not connected in the original surface, the minimal cut is ``nothing". This will be identified with $\ket{\Omega}$ in the bulk Hilbert space.}. Such a cycle is the \textit{min-cut}.

In the second method, after expanding into bulk states and taking inner products of bulk states, $\braket{Z(\tilde{\beta}_1)...Z(\tilde{\beta}_{n_2})|b_1,...,b_m} \!\rangle$ ends on $m$ geodesic boundaries, $\langle\!\braket{b_1,...,b_m | Z(\beta_1)... Z(\beta_{n_1})}$ ends on $m$ geodesics on same lengths. Integration of $b$'s glues the two surfaces together, along these $m$ geodesic boundaries. On the glued surface, by definition there are no cycles that:
\begin{enumerate}
    \item are homologous to the future boundaries,
    \item and are in the future of the $m$ geodesics,
    \item and has total lengths less than $b_1 + ... + b_m$ .
\end{enumerate}
In other words, the $m$ geodesics are future min-cuts. Likewise, they are also past min-cuts. The question now is whether these $m$ geodesics are also min-cuts on the glued surface. In other words, is there any cycle which is:
\begin{enumerate}
    \item partly in the future of the $m$ geodesics,
    \item and partly in the past of the $m$ geodesics,
    \item and shorter than $b_1 + ... + b_m$?
\end{enumerate}

If such cycles do not exist, the $m$ geodesics are also min-cut on the glued surface, and they can be identified with the min-cut of the first method, and as a result, the glued surface is identified with the surface considered in the first method. Calculations in both methods thus match. 

\cite{Penington-Witten} proved that the $m$ geodesics are indeed the min-cut. The min-cut map they proposed is thus an isometry. 

In Sec. \ref{subsec:isometry_by_Kont} , an alternative proof of isometry will be given. The original argument will be quickly reviewed here. 

\begin{figure}
    \centering
    \resizebox{0.3\linewidth}{!}{
        \begin{tikzpicture}[
    x=0.2mm, y=-0.2mm, line cap=round, line join=round,
    outline/.style={draw=black, line width=0.77mm},
    back rim/.style={outline, line cap=butt,
                    dash pattern=on 3.0mm off 1.0mm},
    blue curve/.style={draw=geodesicBlue, line width=0.76mm},
    red curve/.style={draw=geodesicRed, line width=0.76mm},
    hidden curve/.style={line cap=butt, dash pattern=on 1.38mm off 0.83mm},
    every node/.style={font=\sffamily\bfseries\fontsize{17.28pt}{19pt}\selectfont,
                       inner sep=0pt, outer sep=0pt}
  ]
  \definecolor{geodesicBlue}{HTML}{1712D8}
  \definecolor{geodesicRed}{HTML}{DD1108}
  \path[use as bounding box] (0,0) rectangle (570,745);

  % Markers and intersections. Coordinates use the top-left as origin.
  \foreach \name/\px/\py in {
    A/74/401, B/193/395, C/357/398, D/504/381, E/137/406,
    F/429/400, G/134/353, H/427/335, J/235/459,
    K/362/476, L/285/302, M/147/257,
    leftRim/14/284, rightRim/550/270,
    leftRed/10/381, rightRed/558/358, leftSlit/250/368, rightSlit/274/369}
    \coordinate (\name) at (\px,\py);

  % Boundary ellipses and side walls.
  \draw[outline] (272,119) ellipse [x radius=225,y radius=111];
  \draw[outline] (47,119)
    .. controls (28,172) and (19,228) .. (leftRim)
    .. controls (11.1,316.5) and (9.7,349) .. (leftRed)
    .. controls (10.9,477) and (29,566) .. (52,625);
  \draw[outline] (497,119)
    .. controls (522,167) and (542,223) .. (rightRim)
    .. controls (555,299.4) and (557.2,329) .. (rightRed)
    .. controls (560.7,455.9) and (535,552) .. (502,625);
  \draw[back rim] (52,625)
    .. controls (52,564) and (153,514) .. (277,514)
    .. controls (401,514) and (502,564) .. (502,625);
  \draw[outline] (52,625)
    .. controls (52,686.30) and (152.74,736) .. (277,736)
    .. controls (401.26,736) and (502,686.30) .. (502,625);

  % Two black arcs outlining the slit.
  \draw[outline] (271,311)
    .. controls (246,342) and (243,387) .. (272,443);
  \draw[outline] (261,326)
    .. controls (278,357) and (279,397) .. (265,428);

  % Hidden segments of the colored curves.
  \draw[red curve,hidden curve] (leftRed)
    .. controls (48,363) and (97,353) .. (G)
    .. controls (174,351) and (221,359) .. (leftSlit);
  \draw[red curve,hidden curve] (rightSlit)
    .. controls (318,347) and (374,335.5) .. (H)
    .. controls (477,334.5) and (531,344) .. (rightRed);
  \draw[blue curve,hidden curve] (leftRim)
    .. controls (50,272) and (98,262.5) .. (M)
    .. controls (253,245) and (440,247) .. (rightRim);

  % Solid red segments. C is marked by the blue dot only.
  \draw[red curve] (leftRed)
    .. controls (29.04,389.77) and (49.27,396.61) .. (70,401)
    .. controls (92.03,405.66) and (114.63,407.54) .. (E)
    .. controls (156.00,404.69) and (174.84,400.92) .. (B)
    .. controls (213.07,388.46) and (232.30,379.31) .. (leftSlit);
  \draw[red curve] (rightSlit)
    .. controls (287.02,375.19) and (300.36,381.03) .. (314,386)
    .. controls (328.01,391.11) and (342.35,395.30) .. (C)
    .. controls (380.64,402.36) and (405.10,402.87) .. (F)
    .. controls (454.67,396.92) and (479.70,389.96) .. (D)
    .. controls (522.43,374.20) and (540.45,366.26) .. (rightRed);

  % Outer blue arc through A, K and D.
  \draw[blue curve] (leftRim)
    .. controls (22.59,303.68) and (32.16,322.95) .. (42,342)
    .. controls (52.26,361.85) and (62.81,381.44) .. (A)
    .. controls (82.51,415.87) and (91.37,430.72) .. (103,443)
    .. controls (116.08,456.82) and (132.65,467.39) .. (150,476)
    .. controls (167.58,484.72) and (185.96,491.42) .. (205,495)
    .. controls (222.37,498.27) and (240.28,498.94) .. (258,498)
    .. controls (275.52,497.07) and (292.86,494.58) .. (310,491)
    .. controls (327.68,487.31) and (345.15,482.47) .. (K)
    .. controls (382.47,468.15) and (402.02,457.90) .. (421,447)
    .. controls (437.49,437.53) and (453.55,427.56) .. (469,416)
    .. controls (482.38,405.99) and (495.32,394.78) .. (D)
    .. controls (512.89,366.89) and (517.33,350.08) .. (523,334)
    .. controls (530.77,311.96) and (540.85,291.28) .. (rightRim);

  % Closed blue loop through B, C, J and L.
  \draw[blue curve] (256,294)
    .. controls (265.86,293.51) and (275.81,297.27) .. (L)
    .. controls (300.89,310.17) and (314.51,321.22) .. (326,334)
    .. controls (335.56,344.63) and (343.63,356.47) .. (350,370)
    .. controls (354.25,379.03) and (357.74,388.81) .. (C)
    .. controls (355.99,410.69) and (346.93,422.25) .. (338,433)
    .. controls (327.37,445.80) and (316.91,457.44) .. (303,465)
    .. controls (293.33,470.26) and (281.98,473.55) .. (271,473)
    .. controls (258.14,472.36) and (245.78,466.46) .. (J)
    .. controls (223.95,451.36) and (214.58,442.08) .. (207,431)
    .. controls (199.61,420.19) and (193.93,407.67) .. (B)
    .. controls (192.12,383.03) and (195.47,370.92) .. (199,359)
    .. controls (203.80,342.78) and (208.91,326.89) .. (220,314)
    .. controls (229.20,303.31) and (242.51,294.67) .. cycle;

  \foreach \name in {E,F,G,H}
    \fill[geodesicRed] (\name) circle[radius=0.98mm];
  \foreach \name in {A,B,C,D,J,K,L,M}
    \fill[geodesicBlue] (\name) circle[radius=0.98mm];

  \foreach \name/\px/\py in {
    A/66/429, B/182/383, C/331/409, D/519/404, E/141/427,
    F/422/384, G/127/335, H/430/315, J/215/465,
    K/376/491, L/295/283, M/136/239}
    \node at (\px,\py) {\name};
\end{tikzpicture}
    }
    \caption{An example of genus-1 surface (crudely depicted by the black solid and dashed curves) with two boundaries is shown here. The red cycle ($AEBGA \cup CFDHC$) is homologous to the past boundary. So is the blue cycle ($BJCLB \cup AKDMA$). Suppose the red cycle is the past and also future min-cut, while the blue cycle is the hypothetical cycle. Here, $I_p' = AKD \cup BJC$, $I_f' = AMD \cup BLC$,  $I_p = AEB \cup CFD$ and $I_f = AGB \cup CHD$. }
    \label{fig:g=1_n=2_geodesics}
\end{figure}
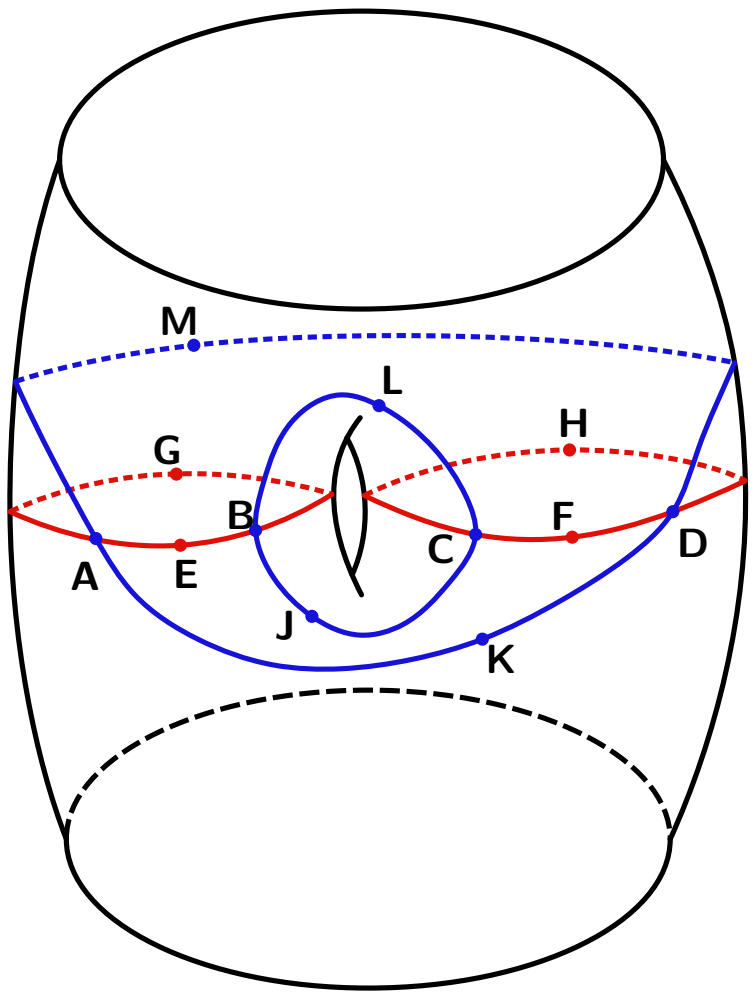

% Excessive use of subjunctive mood is avoided here.
It is a proof by contradiction. Suppose the $m$ geodesics are not a min-cut, and there is another cycle, which is the genuine min-cut. This cycle must intersect the original $m$ geodesics \footnote{This hypothetical cycle is partly in the past and partly in the future of the original $m$ geodesics. If they did not intersect, then the past and future part of the hypothetical cycle would be disconnected. The past part alone would have already been homologous to the past boundaries. The past part was even shorter than the whole hypothetical cycle, contradicting the assumption that the hypothetical cycle were the min-cut. }. Denote the past part of the hypothetical cycle $I_p'$ and the future part $I_f'$. Along the original $m$ geodesics, the part that is homologous to $I_p'$ is denoted $I_f$, and the part homologous to $I_f'$ denoted $I_p$. An example is shown in Fig. \ref{fig:g=1_n=2_geodesics}.

Because the hypothetical cycle is the min-cut, it has a smaller total length $l$:
\begin{equation}
    l(I_p') + l(I_f') < l(I_p) + l(I_f)
\end{equation}
On the other hand, the original $m$ geodesics $I_p \sqcup I_f$ are the past min-cut, so their total length cannot exceed that of $I_p' \sqcup I_f$:
\begin{equation}
    l(I_p) + l(I_f) < l(I_p') + l(I_p)
    \label{eq:past_min_inequality}
\end{equation}
It is also the future min-cut and as a result,
\begin{equation}
     l(I_p) + l(I_f) < l(I_f) + l(I_f')
     \label{eq:future_min_inequality}
\end{equation}
The three inequalities are inconsistent, and thus the hypothetical cycle does not exist. The upshot is, the original $m$ geodesics, being past and future min-cuts, and also the min-cut of the glued surface. 

After such a lengthy discussion, the \textit{perturbative} min-cut map is proved to be \textit{perturbatively} isometric.

\textbf{Comments:}
\begin{enumerate}
    \item The min-cut definition in \cite{Penington-Witten} is perturbative because it is explicitly defined on hyperbolic surfaces showing up in topological expansion. Sec. \ref{sec:min-cut_Kont} proposes a non-perturbative definition using the Kontsevich matrix model, and shows evidence that such a definition is an isometry if JT gravity itself is defined non-perturbatively by the Kontsevich matrix model in the long-time limit. The Kontsevich matrix model is reviewed in Sec. \ref{subsec:rev_Kont}.
    \item The proof mostly relies on properties of hyperbolic surfaces and is independent of details of JT amplitudes. It should apply to a larger family of theories. For example, the Airy model, which is the long time limit of JT gravity \footnote{Meaning of long time:  JT gravity involves Weil-Petersson volumes $V_{g,n}$, which are simply polynomials. The long time limit keeps the highest order terms of the $V_{g,n}$'s. The Airy model is still a theory on hyperbolic surfaces. It uses different volumes, called Kontsevich volumes. This will be the topic of the next subsection.}. 
    \item The canonically quantised Hilbert space is positive definite, the min-cut map is isometric, as a result, the Marolf-Maxfield Hilbert space is positive semi-definite \cite{Penington-Witten}. This argument does not rely on the matrix dual. 
    \item The last step of the proof shows that any cut which minimises length on both sides is a global min-cut. The argument does not require the minimised quantity to be length. The same argument is \textit{expected} to work for other \textit{local} quantities as \textit{well}, provided a minimum exists. Below, the argument is shown to be \textit{unwell} for a \textit{apparently local} quantity.
\end{enumerate}

\subsubsection{Possible Alternative Minimised Functions}
This subsubsection is not needed for the main story in this work and can be skipped. Following the last comment above, an alternative scheme is to minimise the integral
\begin{equation}
    f_{\lambda} := \oint_{\text{cut}} \mathrm{d}s \big( 1 - \lambda k(x) \big)
\end{equation}
along non-contractible cycles. The need for non-contractibility is explained later. For simplicity, consider a fixed $\lambda \in (0,1)$. $\mathrm{d}s$ is an infinitesimal proper length. $k(x)$ is the (outward) extrinsic curvature along the curve. Now, the cutting scheme is:
\begin{quotation}
    When asymptotic boundaries are divided into two groups (group 1 and group 2, or past and future boundaries), consider cuts homologous to the first group (and thus also homologous to the second). Orientation of the extrinsic curvature is defined such that the normal vectors point from past boundaries to future boundaries. Among all these cuts, choose the one which minimises $f_{\lambda}$. The cut is called the minimising cut. $f_{\lambda}$ is the minimised function. 
\end{quotation}
To get some intuition, consider a double trumpet, $\mathrm{d}s^2 = \mathrm{d}\rho^2 + \big(\frac{b}{2\pi}\big)^2 \cosh^2(\rho) \,\mathrm{d}\theta^2 $. $\rho \to \pm \infty$ are the two asymptotic boundaries. In this simple example, the minimising cut has one connected component only. The Euler-Lagrange equation shows that the minimising cut has a constant extrinsic curvature $\lambda$. . On a double trumpet, the cycle at fixed $\rho$ has a constant extrinsic curvature $\tanh(\rho)$. As a result, on the minimising cycle:
\begin{align}
    \lambda & = \tanh(\rho_m) \\
    f_{\lambda} & = b \cosh(\rho_m) - \lambda \, b \cosh(\rho_m) \, \tanh(\rho_m) = b \sqrt{1-\lambda^2}
\end{align}
$f_{\lambda}$ is proportional to the length of the geodesic cycle when $\lambda$ is fixed. The length of the geodesic homotopic to a slice with length $\frac{b}{\sqrt{1 - \lambda^2}}$ and extrinsic curvature $\lambda$ is always $b$. 

\textbf{Comment: } The extrinsic curvature in $f_{\lambda}$ is defined by picking normal vectors pointing towards the future. For the geometry in the past of the minimising cut, this past-to-future extrinsic curvature is also the extrinsic curvature of the minimising cut by choosing normal vectors pointing outwards. Meanwhile, for the geometry in the future of the minimising cut, it is the extrinsic curvature of the minimising cut by choosing normal vectors pointing inwards. Denote a canonically quantised state of multiple connected components with lengths $l_1,...,l_n$ and a constant \textit{outward extrinsic curvature} $\lambda$ as $\ket{\min(l_1,...,l_n;\lambda)}$. A double-trumpet diagram with a geodesic of length $b$ in the calculation of $\braket{Z(\beta_1) Z(\beta_2)}$ is the $\mathcal{O}(\mathrm{e}^{0S_0})$ of:
\begin{equation}
    \Braket{Z(\beta_1) | \min\Big(\frac{b}{\sqrt{1-\lambda^2}} ; -\lambda \Big)} \Braket{\min\Big(\frac{b}{\sqrt{1-\lambda^2}} ; \lambda \Big) | Z(\beta_2) }
\end{equation}

\textbf{Requirement of non-contractibility:} Consider the disk metric $ds^2 = \mathrm{d}\rho^2 + \sinh^2(\rho) \, \mathrm{d}\theta^2 $. A cycle with a constant $\rho_1$ is contractible and has (outward-pointing) extrinsic curvature $\coth(\rho_1)$, with $f_{\lambda} = b\sinh(\rho_1) - \lambda \cosh(\rho_1)$. It goes to $-\lambda$ in the $\rho_1 \to 0^+$ limit. So in the $\lambda>0$ case considered here, $f_{\lambda}$ can be lowered by adding such infinitesimal contractible cycles. Non-contractibility of the cuts is a necessary condition for the existence and uniqueness of a minimising cut. This requirement is non-local.

\begin{figure}
    \centering
    \begin{tikzpicture}
        \begin{scope}
            % Fill the future.
            \fill[blue!50, fill opacity = 1] (0,1.7) -- (10,1.7) -- (10,3.3) -- (0,3.3) -- cycle ; 
            \fill[red!40, fill opacity = 0.6] (0,0) -- (0.8,0) -- (5.8,5) -- (4.2,5) -- (0,0.8) -- cycle ;
            \fill[red!40, fill opacity = 0.6] (4.2,0) -- (9.2,5) -- (10,5) -- (10,4.2) -- (5.8,0) -- cycle ;
            \fill[red!40, fill opacity = 0.6] (9.2,0) -- (10,0) -- (10,0.8) -- cycle ;
            \fill[red!40, fill opacity = 0.6] (0,4.2) -- (0,5) -- (0.8,5) -- cycle;
            \fill[black] (2.5,2.5) circle (0.3) ;
            \fill[black] (3.5,0.85) circle (0.4) ;
            \draw[very thick] (0,0) -- (10,0) -- (10,5) -- (0,5) -- (0,0) ; % The rectangle
            % Cut 1. Blue. 
            \draw[blue, very thick] (0,1.7) -- (10,1.7) ;
            \draw[blue, very thick] (0,3.3) -- (10,3.3) ;
            % Cut 2. Red
            \draw[red, very thick] (0,0.8) -- (4.2,5) ;
            \draw[red, very thick] (0.8,0) -- (5.8,5) ;
            \draw[red, very thick] (4.2,0) -- (9.2,5) ;
            \draw[red, very thick] (5.8,0) -- (10,4.2) ;
            \draw[red, very thick] (0,4.2) -- (0.8,5) ;
            \draw[red, very thick] (9.2,0) -- (10,0.8) ;
        \end{scope}
    \end{tikzpicture}
    \caption{A genus-1 surface with two boundaries can be (topologically) obtained by removing two holes from a torus. A torus can be obtained by identifying opposite edges of a rectangle. Opposite edges of the rectangle in this figure are implicitly identified. The two black blobs are removed, thereby creating two boundaries on the genus-1 surface. For definiteness, the northwestern blob is considered the future boundary while the southeastern one is considered the past boundary. The two horizontal blue curves form one cut of the surface. They cut the surface into two three-hole spheres. Their future is shaded in blue. Similarly, the two red curves (the number \textit{is rightly} two after identification) also form a cut, whose future is shaded in red. The two future regions of the two cuts have overlaps, which have two connected components and are shaded in soft violet. The right connected component, whose boundary is in $I_f \, \cup I_f'$, is contractible. }
    \label{fig:counter_contractible_past}
\end{figure}
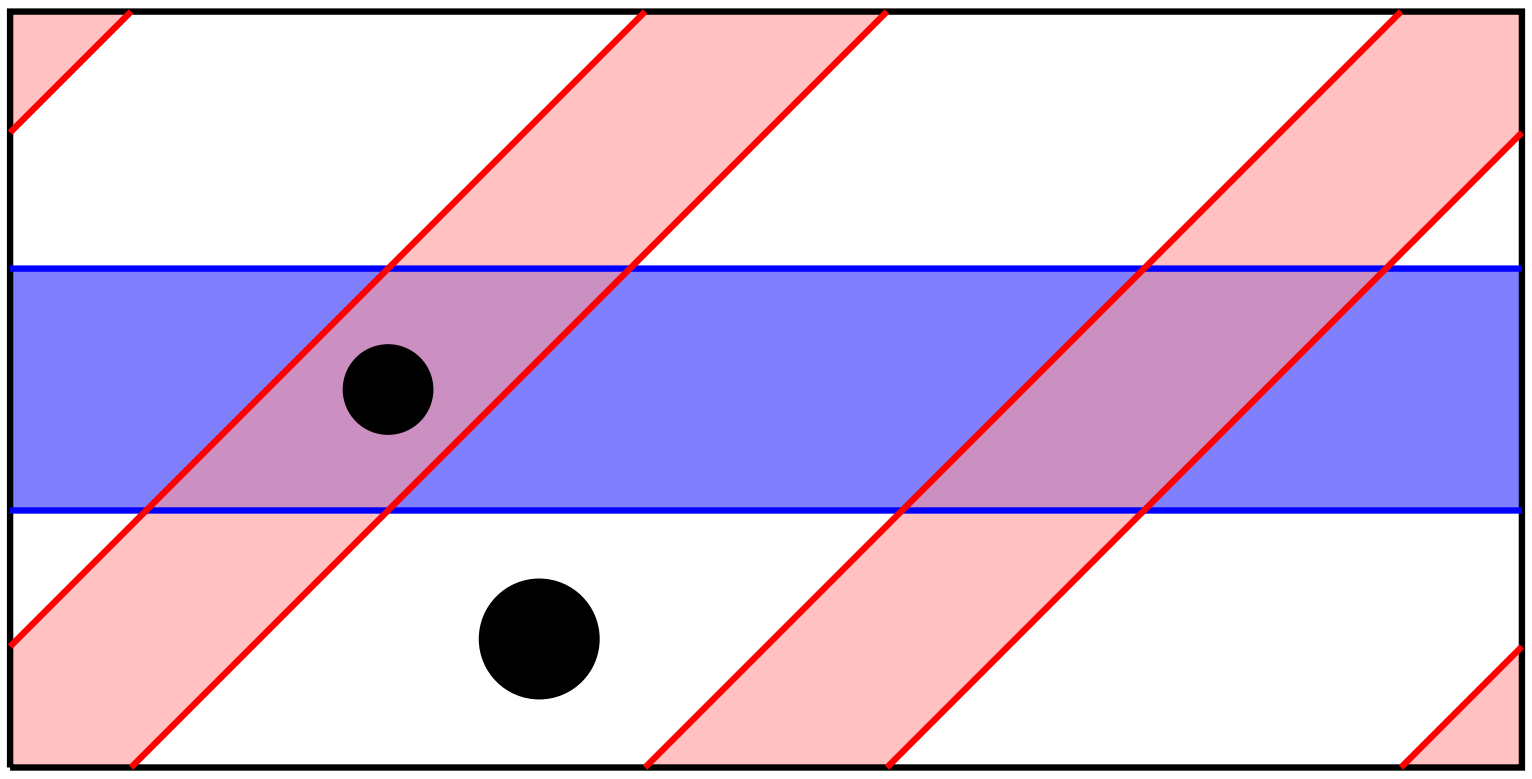

Na\"ively, one would expect inequalities for $f_{\lambda}$ analogous to Eq. (\ref{eq:past_min_inequality}) and Eq. (\ref{eq:future_min_inequality}). However, that $I_p \, \cup  I_f $ and $I_p' \, \cup I'_f$ are non-contractible does not imply non-contractibility of $I_p \, \cup  I'_f $ and $I_p \, \cup I'_f$. An counter-example \footnote{Thanks to ChatGPT for the counter example.} is shown in Fig. (\ref{fig:counter_contractible_past}). 

A direct generalisation fails because adding infinitesimal disks lowers $f_{\lambda}$, and thus the non-contractible condition should be imposed manually. As a remedy, consider a different minimised function \footnote{Thanks to Zhenbin Yang for suggesting this function. }:
\begin{equation}
    \tilde{f}_{\lambda} = \oint_{\text{cut}} \mathrm{d} s \, \big( 1- \lambda k(x) \big) + \lambda \chi
\end{equation}
$\lambda \in (0,1)$, and $\chi$ is the Euler characteristic of the geometry in the past of the minimising cut. The apparent favour for ``past" is not substantial, and will be explained later. Note that locally, the Euler-Lagrange equation for $\tilde{f}_{\lambda}$ is the same as that for $f_{\lambda}$. In other words, a local solution still has a constant extrinsic curvature $\lambda$. $\tilde{f}_{\lambda}$ can be rewritten using the Gauss-Bonnet formula,
\begin{equation}
    \tilde{f}_{\lambda} = \oint_{\text{cut}} \mathrm{d} s - \lambda \, A + \lambda \, \oint_{\text{MM}} \mathrm{d}s \, k(x)
\end{equation}
$A$ is the area of the geometry in the past of the surface. The last term is a sum of integrals over Marolf-Maxfield boundaries, and it is constant for a given hyperbolic surface. This rewriting makes the expression look more \textit{local}, facilitates discussions for the disk and for the minimised function defined by minimising future areas.

Firstly, $\tilde{f}_{\lambda}$ cannot be lowered by adding disks because disk contributions are positive. The isoperimetric inequality in hyperbolic geometry bounds the area of a disk with perimeter $l$ above by $(\sqrt{4\pi^2 + l^2 } - 2\pi)$, and thus
\begin{equation}
    \tilde{f}_{\lambda}(\text{disk}) \geq l - \lambda \big(\sqrt{4\pi^2 + l^2 } - 2\pi \big) \geq 0
\end{equation}

Next, recall the discussions above that a cut with a constant outward extrinsic curvature $\lambda$ from the past perspective has a constant outward extrinsic curvature $(-\lambda)$ from the future perspective. The minimising cut for $\tilde{f}_{\lambda}$ on a hyperbolic surface minimises:
\begin{equation}
    \tilde{f}_{\lambda} = \text{(total length)} - \lambda \times \text{(area in the past)} + \text{const.}
\end{equation}
It will be called the past minimising cut. Does it also minimise \footnote{The discussion below is not needed for the original min-cut \cite{Penington-Witten} because the definition for a min-cut there is symmetric under interchange of past and future.}
\begin{equation}
    \tilde{g}_{\lambda} = \text{(total length)} + \lambda \times \text{(area in the future)} + \text{const.   ?}
\end{equation}
The answer is positive. Suppose that on a given hyperbolic surface (whose area is $A$), the minimising cut for $\tilde{f}_{\lambda}$ has a total length $l$, and the area in the past is $A_p$ . Now an arbitrary alternative cut with a total length $l'$ and area in the past $A'_p$ satisfies the constraint
\begin{equation}
    l-\lambda A_p \leq l' - \lambda A_p'
\end{equation}
On this hyperbolic surface, areas in the future are given by:
\begin{equation}
    A_f = A - A_p \,,\; A_f' = A - A_p'
\end{equation}
As a result, 
\begin{equation}
    l + \lambda A_f \leq l' + \lambda A_f'
\end{equation}
In other words, the cut minimising $\tilde{f}_{\lambda}$ also minimises $\tilde{g}_{\lambda}$. 

Finally, when two hyperbolic surfaces are glued together along a cut which \footnote{On either the past or future geometry below, the extrinsic curvature in $\tilde{f}$ is defined with an outward normal vector. }:
\begin{itemize}
    \item is the minimising cut for $\tilde{f}_{\lambda}$ on the first surface (called the past geometry),
    \item and is the minimising cut for $\tilde{f}_{-\lambda}$ on the second surface (called the future geometry),
\end{itemize}
is the cut a global minimising cut for $\tilde{f}_{\lambda}$ (and thus also for $\tilde{g}_{\lambda}$) on the resulting surface?

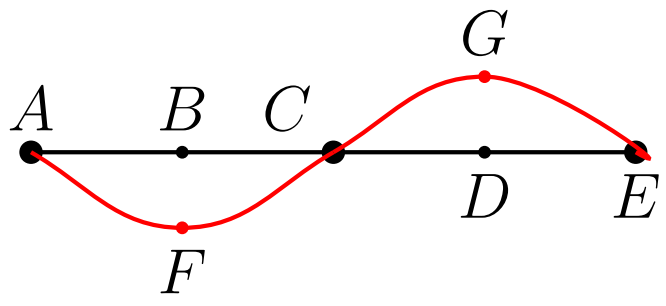
\begin{figure}[ht]
    \centering
    \begin{tikzpicture}
        \filldraw (0,0) circle (2pt) ; 
        \filldraw (2,0) circle (2pt) ; 
        \filldraw (4,0) circle (2pt) ; 
        \filldraw (1,0) circle (1pt) ;
        \filldraw (3,0) circle (1pt) ;
        \draw[thick] (0,0) -- (4,0) ;
        \filldraw[red] (1,-0.5) circle (1pt) ;
        \filldraw[red] (3,0.5) circle (1pt) ;
        \draw[red,thick] (0,0) to[out = -30, in = -180] (1, -0.5) ;
        \draw[red,thick] (1,-0.5) to[out = 0, in = -150] (2,0) ;
        \draw[red,thick] (2,0) to[out= 30, in = -180] (3,0.5) ;
        \draw[red,thick] (3,0.5) to[out = 0, in = -30] (4,0) ;
        \node[above] at (0,0) {$A$} ;
        \node[above] at (1,0) {$B$} ;
        \node[above left] at (2,0) {$C$} ;
        \node[below] at (3,0) {$D$} ;
        \node[below] at (4,0) {$E$} ;
        \node[below] at (1,-0.5) {$F$} ;
        \node[above] at (3,0.5) {$G$} ;
    \end{tikzpicture}
    \caption{This figure is the abstract version of Fig. \ref{fig:g=1_n=2_geodesics}. $ABCDE$ is simultaneously the past and future minimising cut. $AFCGE$ is a different cut, partly in the past and partly in the future of $ABCDE$. Argument against $AFCGE$ being the global minimising cut runs parallel to that of \cite{Penington-Witten}. }
    \label{fig:two_competing_cuts}
\end{figure}

Once again, the answer is positive, with the arguments from \cite{Penington-Witten}. See also discussions around Eq. (\ref{eq:past_min_inequality}) . However, note that
\begin{align}
    \tilde{f}_{\lambda}(I_p' \cup I_p) & \neq \tilde{f}_{\lambda}(I_p') + \tilde{f}_{\lambda}(I_p)
\end{align}
because the left hand side is generically not smooth, and has two smooth segments, while the right-hand side is the sum of the integrals on the two smooth segments. There is generically a non-zero contribution from the non-smooth junction. Similarly,
\begin{equation}
    \tilde{f}_{\lambda}(I_f \cup I_f') \neq \tilde{f}_{\lambda}(I_f) + \tilde{f}_{\lambda}(I_f')
\end{equation}
Still, 
\begin{equation}
    \tilde{f}_{\lambda}(I_p' \cup I_p) + \tilde{f}_{\lambda}(I_f \cup I_f') = \tilde{f}_{\lambda}(I_p') + \tilde{f}_{\lambda}(I_p) + \tilde{f}_{\lambda}(I_f) + \tilde{f}_{\lambda}(I_f')
\end{equation}
Fig. \ref{fig:two_competing_cuts} is a cartoony explanation. The black curve $ABCDE$ is the unprimed curve, while the red $AFCGE$ curve is primed. $I_p'\cup I_p$ , \textit{ie} $AFCDE$, picks up a contribution from angle at $C$, which is $\frac{\pi}{6}$ here. On the other hand, $I_f\cup I_f'$ , \textit{ie} $ABCGE$, picks up a contribution from angle at $C$, which is $(-\frac{\pi}{6})$ here. The two non-smooth contributions offset each other. 

The inequalities are
\begin{align}
    \tilde{f}_{\lambda}(I_p' \cup I_p) & \leq \tilde{f}_{\lambda}(I_p) + \tilde{f}_{\lambda}(I_f) \\
    \tilde{f}_{\lambda}(I_f' \cup I_f) & \leq \tilde{f}_{\lambda}(I_p) + \tilde{f}_{\lambda}(I_f) \\
    \Rightarrow \; \tilde{f}_{\lambda}(I_p' \cup I_p) + \tilde{f}_{\lambda}(I_f' \cup I_f) & \leq 2 \tilde{f}_{\lambda}(I_p) + 2 \tilde{f}_{\lambda}(I_f) \\
    \Rightarrow \; \tilde{f}_{\lambda}(I_p') + \tilde{f}_{\lambda}(I_f') & \leq \tilde{f}_{\lambda}(I_p) + \tilde{f}_{\lambda}(I_f)
\end{align}
\textbf{Conclusion: }the cut is a global minimising cut for $\tilde{f}_{\lambda}$.

\subsubsection{Min-Cut for Other Theories}
The min-cut map is defined for JT gravity. Later it will be studied for the long-time limit (\textit{ie} Airy limit) of JT gravity as well. This subsubsection briefly discusses possible min-cut maps for higher-dimensional asymptotically AdS theories and 2d dS gravity.

For a generalisation to higher dimensions, assume that the  \textit{Euclidean} gravitational path integral is well-defined \footnote{This is a bold assumption in general for Einstein gravity, where the conformal mode spoils the conventional Euclidean path integral.} and consider spacetimes with asymptotically AdS boundaries. Likewise, the asymptotic boundaries are divided into two groups: past and future. The min-cut now minimises the codimension-one volumes of cuts. On a generic asymptotically AdS spacetime, the min-cut exists and is unique.

As for dS gravity, even under the assumption of a well-defined Euclidean path integral, the minimising scheme is still unsatisfactory. For example, in 2d dS JT gravity, one saddle for the inner product of two Hartle-Hawking states is a sphere. Straight-forward generalisations of various minimising cuts do not work for the sphere. Firstly, consider a simple closed curve on the sphere. The curve divides the sphere into two parts. There is no \textit{a priori} prescription for distinguishing which of them is past and which is future. Suppose that they can be distinguished, there are other pathologies: 
\begin{itemize}
    \item To minimise the length, the curve will shrink to a point.
    \item To maximise the length, a curve can always be made longer by adding high-frequency wiggles.
    \item Adding a term for the area does not help. For example, consider $ l + \lambda A$, where $\lambda \in \mathbb{R}$. $A$ is the area in the past. This scheme explicitly requires a distinction between past and future. If $\lambda >0$, the past region shrinks to a point. If $\lambda < 0$, the future region shrinks to a point. 
\end{itemize}

\subsection{Kontsevich Matrix Model}
\label{subsec:rev_Kont}

Kontsevich proposed the Kontsevich matrix model to study topological gravity \cite{Kontsevich_matrix}. \cite{JT_matrix_int} proposes the Kontsevich model as a non-perturbative definition of JT gravity in the long-time limit. This subsection, following \cite{plateau}, briefly overviews the main results needed in Sec. \ref{sec:min-cut_Kont}. Physics-oriented discussions can also be found in \cite{JT_matrix_int,Paradigm_Open_Closed,Maldacena_minimal_str,Gopakumar_rev_Kont,Okuyama:FZZT_brane}. This subsection is not needed for Sec. \ref{sec:recursion}, but is needed for Sec. \ref{sec:min-cut_Kont} and Sec. \ref{sec:super_Kont}. On the other hand, the latter two sections do not rely on Sec. \ref{sec:recursion} .

\subsubsection{Long-Time Limit}
This subsubsection introduces the long-time limit of JT gravity. Consider Riemann surfaces $\mathcal{M}$ with geodesic boundaries. Gauss-Bonnet theorem is
\begin{equation}
    \int R + 2 \oint k = 4\pi \chi
\end{equation}
For geodesic boundaries, $k=0$. JT gravity involves only hyperbolic surfaces, with $R=-2$, as a result of which the left hand side is proportional to the area. As a result, the areas of surfaces of a given genus are fixed, regardless of the boundary lengths. Surfaces with very long boundaries are like patterns of thin strips. These thin-strip patterns will be identified with the ribbon graphs reviewed below \cite{Kont_combinatorial_Teich,Do:asymp_WP_form}.

Why is the long-time physics interesting? In JT gravity, a lot of questions get sharp in the long-time limit, for example, behaviours of the spectral form factor \cite{Semiclassical_Ramp}, behaviours of two-point functions \cite{Saad_correlator}, and Hawking's black hole information problem \cite{West_Coast_BH_info,East_Coast_BH_info}. Wormhole contributions are topologically suppressed (at least so for JT gravity). At late time, for instance for the spectral form factor, contributions from leading topology decay to zero and contributions from wormholes, though suppressed topologically, persist and eventually dominate. Studying long time limit suffices to study sharp questions like plateau of the spectral form factor \cite{plateau} and typical firewall paradox \cite{Firewall_Wormhole}.

So, what is precisely meant by long-time limit? Back to the discussions of surfaces with geodesic boundaries, the associated volumes of moduli spaces $V_{g,n}(b_1,...,b_n)$, also known as Weil-Petersson volumes, are polynomials and can be calculated by a recursion relation \cite{Mirzakhani_recursion,Mirzakhani_intersection}. Each polynomial has total degree $6g-6+2n$. The long time limit keeps only monomials with the highest degree \cite{Do:asymp_WP_form}, 
\begin{equation}
    \text{long time limit:} \qquad  V^{\infty}_{g,n}(b_1,...,b_n) := \lim_{\Lambda\to + \infty} \Lambda^{6-6g-2n} V_{g,n}(\Lambda b_1,...,\Lambda b_n)
\end{equation}

\subsubsection{Kontsevich Volumes}

These homogeneous long-time volumes are described by the Airy model, also known as the $(2,1)$ minimal string \cite{JT_matrix_int}. The Airy gravity is also dual \footnote{The dictionary is the same as JT gravity to the double scaled matrix model. This double scaled model is NOT Kontsevich matrix model.} to a double-scaled matrix model, the potential of which is quadratic ($V(H) \propto H^2$) . Consider multi-determinant correlators:
\begin{equation}
    \braket{\det(E_1 - H) ... \det(E_Q - H)}
\end{equation}
The bracket means matrix integral of $H$. The $E$'s are complex numbers. 

After appropriate double scaling (\cite{Maldacena_minimal_str} and Sec. 5 of \cite{JT_matrix_int}), the correlator is calculated by the following matrix integral:
\begin{equation}
    \propto \int \mathrm{d} M \,\exp\bigg\{ \mathrm{e}^{S_0} \, \text{Tr}\Big( \frac{\mathrm{i}}{3} M^3 - \mathrm{i}\mathcal{E} M \Big)  \bigg\}
\end{equation}
Several comments follow immediately:
\begin{itemize}
    \item $H$ is an $L\times L$ Hermitian matrix, while $M$ is $Q \times Q$. The two matrix integrals are fundamentally different. 
    \item Discussions of the integration contours can be found in Appendix \ref{app:contours}.
    \item $\mathcal{E} = \text{diag}(E_1,...,E_Q)$.
    \item This integral generalises the Airy function. It is the Kontsevich matrix model.
\end{itemize}

More discussions on the ``duality" of the two matrix integrals can be found in \cite{Gopakumar_OCO}.

Suppose that all the $E$'s are negative (or have negative real parts), $\mathcal{E} = - Z^2$, with 
\begin{equation}
    Z = \text{diag}(\sqrt{-E_1},...,\sqrt{-E_Q})
\end{equation} 
Change the integration variables by $M = \mathrm{i} Z + \tilde{M}$. In terms of $\tilde{M}$, the matrix integral is \footnote{A term proportional to $\text{Tr}(Z^3)$ in the exponential is omitted. It corresponds to disk diagrams in JT gravity. The measure for $\tilde{M}$ is not normalised with respect to the Gaussian weight $\text{Tr}(Z\tilde{M}^2)$. There will be a normalisation factor when doing perturbation theory (using ribbon graphs). That factor accounts for cylinder diagrams in JT gravity. These subtleties are not essential in most of the paper (except for a few comments in Sec. \ref{sec:super_Kont}). See also \cite{JT_matrix_int}. }:
\begin{equation}
    \sim \int \mathrm{d}\tilde{M} \exp\bigg\{ \mathrm{e}^{S_0}\, \text{Tr}\Big( \frac{\mathrm{i}}{3} \tilde{M}^3 - Z \tilde{M}^2 \Big) \bigg\}
\end{equation}
The ribbon graphs (Feynman diagrams) in terms of  $\tilde{M}$ consist of three-point vertices \footnote{The $\frac{1}{3}$ factor takes into account the cyclic permutation symmetry. In field theory, the symmetry factor is $\frac{1}{3!}$ since full permutation, rather than merely cyclic permutation, is involved. } weighted by $\mathrm{e}^{S_0}$ and propagators (after proper normalisation):
\begin{equation}
    \wick{ \c A \c B } = \mathrm{e}^{-S_0} \, \frac{\delta_{il} \delta_{jk}}{z_i + z_j} \; 
\end{equation}
The ribbon graphs are also weighted by their Euler characteristics $\mathrm{e}^{S_0 \chi}$.

Ribbon graphs of the $Q \times Q$ model can have any number of boundaries, and those boundaries can have at most $Q$ different flavours ($i=1,...,Q$). For any given flavour ($i$ fixed), there are graphs with any number of boundaries with that flavour $i$. This can be understood as follows:
\begin{enumerate}
    \item $\det(E_i -H) = \mathrm{e}^{\text{Tr}\ln(E_i - H)} = \sum_{n=0}^{+\infty} \frac{1}{n!}\big( \text{Tr}\ln(E_i - H) \big)^n $.
    \item   In the double scaled matrix model, each trace corresponds to a boundary on the geometric side. 
    \item As a result, a determinant sums over surfaces with any possible number of boundaries labelled by $E_i$. Each boundary is sometimes interpreted as a boundary with fixed energy $E_i$ and without a fixed point \cite{JT_matrix_int}.
    \item  $Q$ determinants can at most have boundaries with $Q$ different flavours. 
\end{enumerate}

Consider ribbon graphs with $n$ boundaries ($n \leq Q$) of distinct flavours, say $z_1,...,z_n$. Such graphs are classified by their topologies (connectedness of the graph and the genus of each connected component). A connected component with Euler characteristic $\chi$ is weighted by $\mathrm{e}^{S_0 \chi}$. The sum over connected graphs with genus $g$ gives:
\begin{equation}
    \mathrm{e}^{S_0 (2-2g-n)} \,\tilde{V}^{\text{Airy}}_{g,n}(z_1,...,z_n)
\end{equation}
One can easily prove that the sum is finite, and thus $V^{\text{Airy}}_{g,n}$ is a rational function. Actually, its inverse Laplace transformation from $(z_1,...,z_n)$ to $(b_1,...,b_n)$ equals $V^{\infty}_{g,n}$.
\begin{equation}
    \mathrm{e}^{S_0 \chi} V^{\text{Airy}}_{g,n}(b_1,...,b_n) \equiv 2^{\chi} \, \mathrm{e}^{S_0 \, \chi}\,  V^{\infty}_{g,n}(b_1,...,b_n)
\end{equation}
In a JT calculation, $V_{g,n}^{\infty}(b_1,...,b_n)$ are weighted by $\mathrm{e}^{S_{\text{JT}}\,\chi}$. After choosing $S_0 = S_{\text{JT}} - \ln 2$, JT amplitudes in the long time-limit are calculated by the Kontsevich model. $V_{g,n}$'s are called Weil-Petersson volumes, while their long-time limits $V^{\text{Airy}}_{g,n}$ are called Airy volumes or Kontsevich volumes. The ribbon graphs correspond to the ``thin-strip" surfaces of JT gravity in the long-time limit. 

\textbf{Caveat: } The discussion here does not apply to $(g=0,n=1)$ or $(g=0,n=2)$.

\subsubsection{Another Perspective on Kontsevich Volumes}

This subsubsection reviews an alternative perspective on the ribbon graphs \cite{Gopakumar_rev_Kont,plateau,Counting_Surfaces}. Kontsevich volumes can be calculated using a different set of rules:
\begin{enumerate}
    \item Consider all connected ribbon graphs with genus $g$ and $n$ boundaries. 
    \item On a given graph, there are $6g-6+3n$ propagators. Denote their lengths as $l_a$'s.
    \item  Each boundary is formed by several propagators (while one propagator shows up in two boundaries). The length of boundary $i$ is $b_i = \sum_{a\in i} l_a$. $a\in i$ means propagator $a$ forms a part of boundary $i$.
    \item Do the integral:
        \begin{equation}
            \int \prod_a \mathrm{d}l_a \, \prod_i \delta \Big(b_i - \sum_{b\in i} l_b \Big)
            \label{eq:length_rep}
        \end{equation}
    \item Sum over these integrals for all graphs in step one, weighted by the symmetry factor. 
\end{enumerate}

\begin{figure}[!ht]
    \centering
    \begin{tikzpicture}[
    % Set a horizontal distance between the diagrams
    every node/.style={inner sep=0pt, outer sep=0pt},
    diagram/.style={shift={(#1, 0)}}
]
        \draw ($(0,0)$) -- ($(4,0)$) -- ($(4,2)$) -- ($(0,2)$) -- ($(0,0)$) ;
        \draw ($(0.2,0.2)$) -- ($(1.9,0.2)$) -- ($(1.9,1.8)$) -- ($(0.2,1.8)$) -- ($(0.2,0.2)$) ;
        \draw ($(2.1,0.2)$) -- ($(3.8,0.2)$) -- ($(3.8,1.8)$) -- ($(2.1,1.8)$) -- ($(2.1,0.2)$) ;
    \end{tikzpicture}

    \caption{In this diagram, there are three propagators: left ($l_1$), middle ($l_2$), and right ($l_3$). And there are also three boundaries: left $(b_3)$, right ($b_1$), and the outer $(b_2)$. $b_i = l_1 + l_2 + l_3 - l_i$.}
    \label{fig:prop_forms_bdry}
\end{figure}
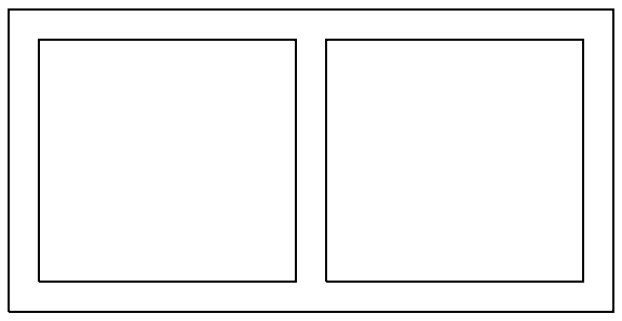

\textbf{Claim: } $V_{g,n}^{\text{Airy}}(b_1,...,b_n)$ is recovered.

One needs to prove that the Laplace transformation $(b_1,...,b_n) \mapsto (z_1,...,z_n)$ to the sum above recovers the Feynman rules of the Kontsevich model. After Laplace transformation on a given graph,
\begin{equation}
    \int \prod_a \mathrm{d}l_a \, \prod_i \mathrm{e}^{-z_i \sum_{b\in i} l_b}
\end{equation}
Each propagator $l_a$ forms parts of two boundaries, denoted $b_{(a1)}$ and $b_{(a2)}$ here. $l_a$ being integrated out, the contribution of the propagator becomes:
\begin{equation}
    \int \mathrm{d}l_a \exp\big\{ -l_a (z_{(a1)} + z_{(a2)}) \big\} = \frac{1}{z_{(a1)} + z_{a2}}
\end{equation}
This is essentially the propagator of the Kontsevich model. The Kronecker delta's there are implicit here, and the $e^{-S_0}$ factor can be taken into account by hand when one is ready to sum over $V_{g,n}^{\text{Airy}}$.

\subsubsection{Connection to the Double Scaled Matrix Model}

In the matrix model dual to JT gravity, $\text{Tr}(e^{-\beta H})$ in the double-scaled model is dual to an asymptotic boundary with renormalised length $\beta$. What about $\text{Tr}\ln(E-H)$? What is its geometric dual?
\begin{equation}
    \text{Tr}\ln(E-H) = - \int_{0^+}^{+\infty} \frac{\mathrm{d}\beta}{\beta} \mathrm{e}^{\beta E} \; \text{Tr}(e^{-\beta H}) + (\text{regulator})
    \label{eq:partition_to_trln}
\end{equation}
Since $\det(E-H) = \mathrm{e}^{\text{Tr}\ln(E-H)}$, the regulator will merely show up as an overall factor. Suppose $E$ is negative, $E = -z^2$. It will be shown in what sense this operator corresponds to a geodesic boundary, in the energy basis (the energy is $z$ though). 

In a JT gravity calculation, as long as the $\text{Tr}(\mathrm{d}^{-\beta H})$ boundary is not bounding a disk, there is a geodesic homotopic to this asymptotic boundary. The cylinder amplitude from an asymptotic boundary ($\beta$) to a geodesic one  in the length basis is:
\begin{equation}
    Z_{\text{tr}}(\beta;b) = \frac{1}{2\sqrt{\pi \beta}} \mathrm{e}^{-\frac{b^2}{4\beta}}
\end{equation}
Note that,
\begin{equation}
    -\int_0^{+\infty} \frac{\mathrm{d}\beta}{2\beta\sqrt{\pi\beta}} \mathrm{e}^{-\frac{b^2}{4\beta} - \beta z^2} = - \frac{1}{b} \mathrm{e}^{-b z} 
\end{equation}
It is convergent, and no regulator is needed. The regulator in (\ref{eq:partition_to_trln}) takes care of the disk contribution. 

Combined with (\ref{eq:glue_tr_to_V}) in JT gravity, this integral suggests that the connected correlators satisfy (note the $(-1)^n$ factor):
\begin{equation}
    \braket{\text{Tr}\ln(-z_1^2 - H) ... \text{Tr}(-z_n^2 - H)}_{\text{c}} = (-1)^n \bigg( \prod_{i=1}^{n}\int_{0}^{+\infty} \mathrm{d}b_i \;\mathrm{e}^{-b_i z_i} \bigg) V_{g,n}(b_1,...,b_n)
\end{equation}
As a result, connected correlators of $\text{Tr}\ln(E-H)$ are the Laplace transformations of Weil-Petersson volumes. Determinants are the exponentials of $\text{Tr}\ln(E-H)$. In the long-time limit \footnote{This is where the long-time limit steps in, and Weil-Petersson volumes are replaced by Kontsevich volumes.}, a correlator of $Q$ determinants equals the partition function of a $Q\times Q$ Kontsevich matrix model. The exponentiation does not spoil the analysis: one determinant $\det(E_i - H)$ can involve any number of $\text{Tr}\ln(E_i-H)$ boundaries. Accordingly, a ribbon graph in the Kontsevich model can have multiple boundaries with the same energy $E$. When one would like to calculate Kontsevich volumes using Feynman rules, one can only include graphs with $n$ boundaries, with energy $E_1,...,E_n$ each, manually. A more systematic way to fix number of boundaries resorts to super Kontsevich matrix model. 

The connection between the Kontsevich matrix integral and Riemann surfaces is a richer topic than this brief account suggests. For reviews, see \cite{Gopakumar_rev_Kont,Counting_Surfaces}.

\section{Recursion Relations for Restricted Volumes}
\label{sec:recursion}
Inner products of Marolf-Maxfield states can be perturbatively calculated by recursion relations  \cite{JT_matrix_int}. Inner products of canonically quantised states and Marolf-Maxfield states can also be organised into perturbative series (topological expansions), and this section presents a recursive algorithm to calculate them at all \textit{perturbative} orders, and arguments that the min-cut is perturbatively an isomorphism \cite{Penington-Witten}. The following sections are devoted to a non-perturbative study. 

This algorithm uses Weil-Petersson volumes, and can be straight-forwardly generalised to other theories (including open universe JT) with a min-cut prescription when the corresponding volumes are known. In the generalised algorithm, the Weil-Petersson volumes are replaced by volumes of the corresponding alternative theories \footnote{For example, the min-cut proposal works in the Airy limit of JT gravity as well, and the Weil-Petersson volumes are replaced by their truncations to the leading polynomial orders.}.

\subsection{The Algorithm and Perturbative Isomorphism}
\label{subsec:recursion_algorithm}
This subsection highlights the main idea of the recursive algorithm, and explains why the perturbative min-cut map is a perturbative isomorphism. To unclutter notations, in this section $\ket{b_1,...,b_n}$ (including the $n=0$ sector $\ket{\text{HH}}$) denotes states in the Marolf-Maxfield basis with $n$ geodesics of the indicated length. These are also states in the ``bulk Hilbert space" in \cite{mod_inner_prod_bdry_Hil}. Inner products of these states with themselves can be perturbatively expanded in terms of Weil-Petersson volumes. For instance, 
\begin{multline}
    \braket{b_1,b_2|b_3} = \mathrm{e}^{-S_0} \big( V_{0,3}(b_1,b_2,b_3) + V_{1,1}(b_1) V_{0,2}(b_2,b_3) \\ + V_{1,1}(b_2) V_{0,2}(b_1,b_3)
    + V_{1,1}(b_3) V_{0,2}(b_1,b_2) \big) + \mathcal{O}(\mathrm{e}^{-3S_0})
\end{multline}

$\ket{\min(b_1,...,b_n)}$ denotes states in the canonical basis. The $n=0$ canonically quantised state $\ket{\Omega}$ is also the Hartle-Hawking state $\ket{\text{HH}}$ in the Marolf-Maxfield Hilbert space, and its inner products with other Marolf-Maxfield states are inner products within the Marolf-Maxfield Hilbert space itself, and can be expressed in terms of Weil-Petersson volumes as well. Therefore, this section will focus on $n\geq 1$ in $\ket{\min(b_1,...,b_n)}$.

The idea is to crank out recursion relations from the isometry identity below:
\begin{equation}
    \braket{b_1,...,b_{n_1}|b_1',...,b'_{n_2}} = \sum_{\min} \braket{b_1,...,b_{n_1}|\min} \braket{\min|b_1',...,b'_{n_2}}
\end{equation}
The right-hand side sums over the number of min-cut components and integrates over the lengths of the cuts. The numbers of components ranges from $0$ to $+\infty$. At each perturbative order in $e^{-S_0}$, the right hand side is truncated to a finite sum over numbers of min-cuts. The left hand side is given by some known expressions of Mirzakhani recursion relations (both connected and disconnected diagrams should be included). Here is an abstract explanation\footnote{Thanks to Zhenbin Yang for suggesting the following linear-algebra illustration and to ChatGPT for simplifications.} for why a recursion algorithm is feasible. 

There are two sets of vectors, $\{\ket{u_i}\}$ and $\{\ket{v_{\alpha}}\}$, with the following assumptions:
\begin{enumerate}
    \item All inner products $\braket{u_i|u_j}$ and $\braket{v_{\alpha}|v_{\beta}}$ are known, and $\{ \ket{v_{\alpha}}\}$ is an orthonormal and complete basis. $G_{ij}(\lambda) = \braket{u_i | u_j}$ admits an asymptotic expansion in $\lambda$, and is known to all perturbative orders.
    \item     The subscripts $i$ and $\alpha$ live in the same parameter space. Furthermore, this parameter space is almost ordered. ``Almost" means up to measure-zero subsets. 
    \item $C_{i\alpha}$ is the asymptotic expansion of $\braket{u_i|v_{\alpha}}$. The treatment here implicitly assumes that the two sets live in the same Hilbert space, and thus $C$ is perturbatively an isometry, \textit{i.e.} $CC^{\dagger}$ matches the asymptotic expansion of $G$, denoted $CC^{\dagger} \simeq G$. 
    \item $C^{(0)}_{i\alpha}$'s are $\delta_{i\alpha}$. $C$ is a real lower-triangular matrix (one needs the ``order" in the last item to define a lower-triangular matrix in a general sense), as a result of which, $C^{(a)}$'s are also real and lower-triangular.
\end{enumerate}

The goal is to solve $C_{i\alpha}$, order by order in $\lambda$ (\textbf{caveat:} the series are not necessarily convergent). In other words, solving $C^{(0)}_{i\alpha}, C^{(1)}_{i\alpha}...$
\begin{equation}
    C_{i\alpha} = C^{(0)}_{i\alpha} + \lambda \, C^{(1)}_{i\alpha} + ...
\end{equation}

The algorithm relies on $CC^{\dagger} \simeq G$ :
\begin{align}
    G & = \mathbb{1} + \lambda G^{(1)} + ... \\
    C & = \mathbb{1} + \lambda C^{(1)} + ... \;,\;\; C^{\dagger} = C^T \\
    \Rightarrow \qquad G^{(1)} & = C^{(1)} + \big( C^{(1)} \big)^T \\
    G^{(a)} & = C^{(a)} + \big( C^{(a)} \big)^T + (\text{expressions of } C^{(b)} \text{with } b<a)
\end{align}
The real lower-triangular matrices $C^{(a)}$ are thus solved order by order. There is a perturbative inverse to $C$:
\begin{equation}
    \sum_{n=0}^{+\infty} (-1)^n \, \big( C - \mathbb{1} \big)^n
\end{equation}
This formal sum may not converge. As a perturbative inverse, the product of its truncation to \textit{any finite order} of $\lambda$ and truncation of $C$ to the \textit{same order} equals $\mathbb{1}$ up to the \textit{same order} of $\lambda$. A perturbative isometry with a perturbative inverse is a perturbative isomorphism.

The min-cut discussion fits rightly into this linear algebra story:
\begin{enumerate}
    \item $\{\ket{u_i}\}$ are the Marolf-Maxfield states, whose inner products are defined by gravitational path integrals and have topological expansions. $\{\ket{v_{\alpha}}\}$ are the canonically quantised states (with proper normalisation). $\lambda$ is $\mathrm{e}^{-2S_\text{JT}}$.
    \item The parameter space for both sets is $\big\{\varnothing,b,\{b_1,b_2\}_{\text{symm}},...\big\}$. $\varnothing$ is the Hartle-Hawking state on the $\{\ket{u_i}\}$ side and the ``empty min-cut" state on the $\{\ket{v_{\alpha}}\}$ side. ``symm" means symmetrisation. Parameters are ordered by total length. One subtlety arises when two different parameters may have the same length. For instance, when $b=b_1 + b_2$, one cannot order $(b)$ against $(b_1,b_2)$. Such degenerate case is a set of measure zero in the parameter space \footnote{The dimension of the whole parameter space is infinite, yet for a fixed element $\braket{u_i|u_j}$ at a finite perturbative order, the right-hand-side of  the isometry identity is a finite sum, and thus a finite dimensional parameter space is enough. Intuition from Lebesgue measure still applies. }, and is not expected to make a difference here \footnote{This argument should be taken with a pinch of salt. ``Degenerate" Riemann surfaces can make a difference in some modified versions of Liouville string. It is too rash to overlook so-called `` degenerate measure-zero" configurations in general. The concrete examples later in this section will make it clear that the degeneracies do not enter the studies explicitly. }. 
    \item The perturbative min-cut map calculates $C$ perturbatively.
    \item The leading order $C^{(0)}$ is calculated by cylinder diagrams, and thus is an identity (after proper normalisation). Lower-triangularity is a necessary condition for ``min"-cut: a min-cut cannot be longer than the ``Marolf-Maxfield" cut.
\end{enumerate}

As a result, amplitudes between Marolf-Maxfield states and canonically quantised states can be calculated perturbatively, and the min-cut map is \textbf{perturbatively an isomorphism}. Some examples explaining perturbative isomorphism are discussed in App. \ref{app:pert_isomorphism}. Evidence for non-perturbative isomorphism will be given in Sec. \ref{subsec:isomorphism_no_null} and App. \ref{app:contours}.

\subsubsection{Restricted Volumes}
The inner product of Marolf-Maxfield states $\braket{\tilde{b}_1,...|b_1,...}$ perturbatively involves Riemann surfaces of various topologies (connected or disconnected, various genera). It breaks down into a sum of (products of) Weil-Petersson volumes $V_{g,n}$.  Likewise, a generic inner product $\braket{\min(\tilde{b}_1,...) | b_1,...}$ also decomposes into contributions from surfaces of various topologies. It is more convenient to define restricted volumes.
\begin{quotation}
    $\braket{\min(\tilde{b}_1,...,\tilde{b}_{n_1}) | b_1,...,b_{n_2}}_g$ is a restricted volume, calculated on a genus $g$ \textbf{connected} hyperbolic surface with $n_1$ min-cut boundaries and $n_2$ geodesic Marolf-Maxfield boundaries. Integrate over all hyperbolic surfaces where the min-cut boundaries are indeed min-cuts, with the Weil-Petersson measure. Weil-Petersson volumes $V_{g,n}(b_1,...,b_n)$ will also be denoted $\braket{b_1,...,b_i|b_{i+1},...,b_n}_g$.
\end{quotation}
Isometry expresses Weil-Petersson volumes in terms of restricted volumes. The rest of this section studies some examples of restricted volumes \footnote{At least for these examples, the recursive calculations are significantly simpler than the Kontsevich model. This is partly because restricted volumes are more native to a recursive and perturbative study, while the Kontsevich model focusses on the whole inner product, but also partly because the travail is transferred to the recursive calculations of Weil-Petersson volumes. } in closed universe JT gravity, and then elucidates the algorithm and procedure for recursion in general.

\subsection{Examples: Genus Zero}
This subsection studies some genus-$0$ restricted volumes. Three examples (the starters) can be directly calculated. Then a closer look at surfaces with four boundaries helps explain the algorithm for all genus-$0$ restricted volumes.

\subsubsection{Starters}
This subsubsection calculates three examples directly using definition of min-cut. 
\begin{itemize}
    \item $\braket{b_1|\min(b_2)}_0$, $\braket{b_1|\min(b_2)}$ at leading order ($\mathcal{O}(1)$), is given by the cylinder diagram and equals $\frac{1}{b_1}\delta(b_1 - b_2)$.
    \item $\braket{\min(b_1,b_2)|b_3}_0$, $\braket{\min(b_1,b_2)|b_3}$ at leading order ($\mathcal{O}(\mathrm{e}^{-S_\text{JT}})$), is given by the three-hole sphere and equals $\theta(b_3 - b_1 - b_2)$.
    \item     $\braket{b_1,b_2|\min(b_3)}_0$, $\braket{b_1,b_2|\min(b_3)}$ at the leading order ($\mathcal{O}(\mathrm{e}^{-S_{\text{JT}}})$), it is given by the three-hole sphere and equals $\theta(b_1 + b_2 - b_3)$. 
\end{itemize}

The second and third terms combined lead to the three-hole sphere amplitude (leading order of $\braket{b_1,b_2|b_3}$):
\begin{equation}
    \braket{b_1,b_2|b_3} = \mathrm{e}^{-S_{\text{JT}}} + \mathcal{O}(\mathrm{e}^{-3S_{\text{JT}}})
\end{equation}
These starters will be cross-checked in Sec. \ref{sec:super_Kont}. The recursion relations proposed in this section express all restricted volumes in terms of these three starters and Weil-Petersson volumes. 

\subsubsection{Four Boundaries}
This subsubsection calculates restricted volumes with four boundaries in total, either min-cut ones or Marolf-Maxfield ones. The four-hole sphere amplitude $V_{0,4}(b_0,b_1,b_2,b_3)$ is used to calculate $\braket{\min(b_1,b_2,b_3)|b_0}_0$, $\braket{\min(b_0,b_3)|b_1,b_2}_0$, and $\braket{\min(b_0)|b_1,b_2,b_3}_0$. 

\begin{itemize}
    \item \(\braket{\min(b_1,b_2,b_3)|b_0}_0\)
\end{itemize}

$\braket{\min(b_1,b_2,b_3)|b_0}_0$, $\braket{\min(b_1,b_2,b_3)|b_0}$ at order $\mathcal{O}(e^{-2S_{\text{JT}}})$, is calculated by considering
\begin{equation}
    V_{0,4}(b_1,b_2,b_3,b_0) \subset \braket{b_1,b_2,b_3|b_0}
\end{equation}
Calculation by its definition involves efforts of solving constraints (Fig. \ref{fig:3min_1MM_nece_cond}). The recursive approach turns out to be much more efficient. 

Consider a min-cut separating boundary $b_4$ on the four-hole spheres. On a certain four-hole sphere, a min-cut may have one, two, or three connected components at this order. The necessary condition for $(b_1,b_2,b_3)$ to be the min-cut is  $b_0 > b_1 + b_2 + b_3$. Otherwise, $b_0$ is shorter than the ``min"-cut. This is one aspect of the lower-triangle property. As a result,
\begin{align}
    & \braket{b_1,b_2,b_3|b_0} \supset \mathrm{e}^{-2S_0}\, V_{0,4}(b_1,b_2,b_3,b_0) \\
    & \theta(b_0 - b_1 - b_2 - b_3) V_{0,4}(b_1,b_2,b_3,b_0) = (\text{two circles}) + (\text{three circles}) \\
    & \braket{\min(b_1,b_2,b_3)|b_0}_0 = \theta(b_0 - b_1 - b_2 - b_3) V_{0,4}(b_1,b_2,b_3,b_0) - (\text{two circles})
\end{align}
Each connected component of a min-cut is a circle, and in the formulae above, ($n$ circles) means contributions from surfaces whose min-cut has $n$ connected components. The theta function will be omitted occasionally.

For a given state $\ket{\min(\tilde{b}_1,\tilde{b}_2)}$, \textbf{at this order},
\begin{enumerate}
    \item $\braket{\min(\tilde{b}_1,\tilde{b}_2 | b_0)}$ is given by the three-hole sphere $\theta(b_0 - b_1 - b_2)$ starter. 
    \item $\braket{b_1,b_2,b_3|\min(\tilde{b}_1,\tilde{b}_2)}$ consists of six diagrams related to each other by permutation. In one diagram, the $\tilde{b}_1$ cut is connected to $b_1$ and $b_2$ boundaries through a three-hole sphere, which is given by a known result, while the $\tilde{b}_2$ cut is connected to the $b_3$ boundaries through a cylinder, which is also known. The sum of them is:
\begin{align}
    & \theta(b_1 + b_2 - \tilde{b}_1) \delta(b_3 - \tilde{b}_2) + \theta(b_2 + b_3 - \tilde{b}_1) \delta(b_3 - \tilde{b}_2) + \theta(b_3 + b_1 - \tilde{b}_1) \delta(b_3 - \tilde{b}_2) \\
    + & \theta(b_1 + b_2 - \tilde{b}_2) \delta(b_3 - \tilde{b}_1) + \theta(b_2 + b_3 - \tilde{b}_2) \delta(b_3 - \tilde{b}_1) + \theta(b_3 + b_1 - \tilde{b}_2) \delta(b_3 - \tilde{b}_1)
\end{align}
The first three and last three terms are related by $\tilde{b}_1 \longleftrightarrow \tilde{b}_2$. This reflects the permutation invariance of min-cut boundaries. 
\end{enumerate}
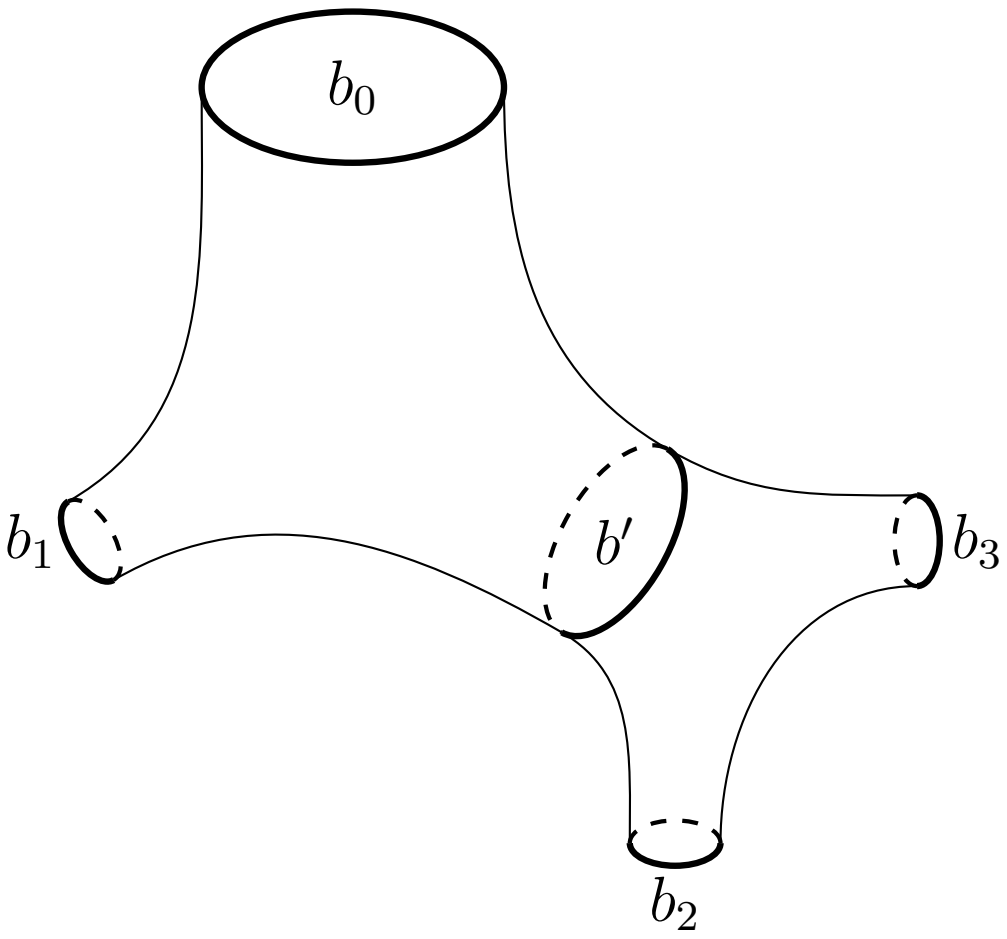
\begin{figure}
    \centering
    \begin{tikzpicture}
        % Draw the boundaries.
        \draw[very thick] (0,2) ellipse (1 and 0.5) ; % The long boundary. 
        \node at (0,2) {$b_0$};
        
        \draw[thick, dashed,rotate around = {-60 : ({-sqrt(3)},-1)}] ({-sqrt(3) + 0.3},-1) arc (0 : 180 : 0.3 and 0.15) ;
        \draw[very thick, rotate around = {-60 : ({-sqrt(3)},-1)}]  ({-sqrt(3) - 0.3},-1) arc (180 : 360 : 0.3 and 0.15) ;
        \node at ({-sqrt(3)-0.4},-1) {$b_1$};
        
        \draw[thick, dashed,rotate around = {60 : ({sqrt(3)},-1)}] ({sqrt(3) + 0.7},-1) arc (0 : 180 : 0.7 and 0.35) ;
        \draw[very thick, rotate around = {60 : ({sqrt(3)},-1)}]  ({sqrt(3) - 0.7},-1) arc (180 : 360 : 0.7 and 0.35) ;
        \node at ({sqrt(3)},-1) {$b'$} ;
        
        \draw[thick, dashed] ({sqrt(3) + 0.7},-3) arc (0 : 180 : 0.3 and 0.15) ;
        \draw[very thick]  ({sqrt(3) + 0.1},-3) arc (180 : 360 : 0.3 and 0.15) ;
        \node at ({sqrt(3)+0.4},-3.4) {$b_2$}; % Centre ( sqrt(3) + 0.4 , 3 ) .

        \draw[thick, dashed,rotate around = {90 : ({sqrt(3) + 2},-1)}] ({sqrt(3) + 2.3},-1) arc (0 : 180 : 0.3 and 0.15) ;
        \draw[very thick, rotate around = {90 : ({sqrt(3) + 2},-1)}]  ({sqrt(3) + 1.7},-1) arc (180 : 360 : 0.3 and 0.15) ;
        \node at ({sqrt(3) + 2.4},-1) {$b_3$};
        
        % Draw the linking lines. 
        \draw (-1,2) to[out = -90 , in = 30] ($({-sqrt(3) - 0.15} , {-1 + 0.15*sqrt(3)})$) ;
        \draw ($({-sqrt(3) + 0.15} , {-1 - 0.15*sqrt(3)})$) to[out = 30 , in = 150] ($({sqrt(3) - 0.35} , {-1 - 0.35*sqrt(3)})$) ;
        \draw ($({sqrt(3) - 0.35} , {-1 - 0.35*sqrt(3)})$) to[out = -30, in = 90] ($({sqrt(3) + 0.1},-3)$) ;
        \draw ($({sqrt(3) + 0.7},-3)$) to[out = 90, in = 180] ($({sqrt(3) + 2},-1.3)$) ;
        \draw ($({sqrt(3) + 2},-0.7)$) to[out = 180, in = -30] ($({sqrt(3) + 0.35} , {-1 + 0.35*sqrt(3)})$) ;
        \draw ($({sqrt(3) + 0.35} , {-1 + 0.35*sqrt(3)})$) to[out = 150, in = -90] (1,2) ;
    \end{tikzpicture}
    \caption{Necessary conditions for this four-hole sphere to contribute $\braket{\min(b_1,b_2,b_3)|b_0}$ are $b_0 > b_1 + b_2 + b_3$ and $b'_{23} > b_2 + b_3$. Similar conditions can be imposed for $b'_{12} > b_1 + b_2 $ and $b'_{13} > b_1 + b_3$. It is hard to solve such constraints in the moduli space of the four-hole sphere, the simplest non-trivial geometry. For higher-genus surfaces, there are more constraints, and it is much harder to solve the constraints in the moduli spaces, which are themselves solutions of constraints on Teichm\"uller space. }
    \label{fig:3min_1MM_nece_cond}
\end{figure}

The two-cut part is then:
\begin{equation}
    \text{Two circles: } \; \frac{(b_1 + b_2)^2 + (b_2 + b_3)^2 + (b_3 + b_1)^2}{2}
\end{equation}
Subtracting it from $V_{0,4}$ outputs $\braket{\min(b_1,b_2,b_3)|b_0}_0$:
\begin{equation}
    \braket{\min(b_1,b_2,b_3)|b_0}_0 = \theta(b_0 - b_1 - b_2 - b_3)\bigg\{ 2\pi^2 + \frac{1}{2} \Big[ b_0^2 - (b_1 + b_2 + b_3)^2 \Big] \bigg\}
\end{equation}
As the first non-trivial example, it will be cross-checked by the matrix model approach in Sec. \ref{subsec:min-cut_operator}.

\begin{itemize}
    \item \(\braket{\min(b_0)|b_1,b_2,b_3}_0\)
\end{itemize}

On the other hand, when $b_0<b_1 + b_2 + b_3$, the surfaces are candidates for $\braket{\min(b_0)|b_1,b_2,b_3}_0$. Now, the cut can have either one or two connected components. The discussion here follows the logic above, but involves more cumbersome details. For simplicity, consider two special scenarios only.

Scenario 1: $b_{1,2,3} > b_0$. Then the min-cut cannot have two connected components (otherwise, one component would already be longer than $b_0$). The whole $V_{0,4}$ is $\braket{\min(b_0)|b_1,b_2,b_3}_0$ in this scenario. 

Scenario 2: $b_{1,2,3}<b_0$. The six diagrams with two min-cuts survive. This time, their amplitude is:
\begin{equation}
    \frac{1}{2} \Big[ (b_0 - b_1)^2 + (b_0 - b_2)^2 + (b_0 - b_3)^2 \Big]
    \label{eq:2min_in_4-hole_1short_6diagrams}
\end{equation}
And thus, $\theta(b_{1,2,3}<b_0) \braket{\min(b_0)|b_1,b_2,b_3}_0$ equals:
\begin{equation}
    \theta(b_{1,2,3}<b_0) \theta(b_1 + b_2 + b_3 - b_0) \Big[ 2\pi^2 + b_0 (b_1 + b_2 + b_3 - b_0) \Big]
\end{equation}

There are two other scenarios, where the six diagrams \textit{partly survive} and only one or two terms in (\ref{eq:2min_in_4-hole_1short_6diagrams}) are kept, and one has to solve the constraints for integration ranges. This is much easier than solving integration ranges to calculate Weil-Petersson volumes. Here, one does not worry about mapping class group issues. 

\textbf{Comment: } 
Neglect the $\theta$ functions. When $b_0 = b_1 + b_2 + b_3 \pm 0^+$, both $\braket{\min(b_1,b_2,b_3)|b_0}$ and $\braket{\min(b_0)|b_1,b_2,b_3}$ are $2\pi^2$. Geometrically, the two inner products take into account the same hyperbolic surfaces. Such a smooth transition is expected for other inner products as well. Amplitudes at the critical value are non-zero for JT gravity, but are zero in the Airy limit. 

\begin{itemize}
    \item \(\braket{\min(b_0,b_3) | b_1,b_2}_0\)
\end{itemize}

The four-hole sphere amplitude $V_{0,4}(b_0,b_1,b_2,b_3) = \braket{b_0,b_3|b_1,_2}_0$ calculates $\braket{\min(b_0,b_3)|b_1,b_2}_0$  as well. For this computation, min-cuts are homologous to $b_1 \cup b_2$ boundaries. For four-hole spheres with the constraint $b_1 + b_2 > b_0 + b_3$, the min-cuts may have one or two connected components. With the implicit $\theta(b_1 + b_2 - b_0 - b_3)$ understood, 
\begin{align}
    \braket{b_1,b_2| b_0,b_3}_0 & = V_{0,4}(b_ 1,b_2,b_3,b_0) \\
    V_{0,4}(b_ 1,b_2,b_3,b_0) & = (\text{one circle}) + (\text{two circles}) \\
    (\text{one circle})& = \int_0^{+\infty} d\tilde{b} \; \tilde{b} \; \braket{b_1,b_2|\min(\tilde{b})}_0 \braket{\min(\tilde{b})|b_0,b_3}_0  = \frac{(b_0 + b_3)^2}{2} \\
    \braket{b_1,b_2|\min(b_0,b_3)}_0 & = (\text{two circles}) = V_{0,4}(b_1,b_2,b_3,b_0) - (\text{one circle}) \\
    & = 2 \pi^2 + \frac{1}{2} \Big[ b_1^2 + b_2^2 - 2 b_0 b_3 \Big]
\end{align}

The analysis in this subsubsection can be generalised to multi-hole spheres, which compute $\braket{\min(\tilde{b}_1,...,\tilde{b}_{n_1})| b_1,...,b_{b_2}}_0$ for all $(n_1,n_2)$. With these amplitudes in the arsenal, higher-genus amplitudes can then be recursively calculated.

\subsection{Examples: Higher Genera}
Last subsection focusses on genus-$0$ geometries. This subsection studies three examples involving high-genus surfaces, and summarises the idea for more general restricted volumes.  

\subsubsection{Two Boundaries, Genus One}
A genus-$1$ surface with two boundaries calculates $V_{1,2}(b_1,b_2) = \braket{b_1|b_2}_1$.  $b_1 > b_2$ is assumed without loss of generality, and the theta function will be omitted. 

The min-cut can possibly have one or two connected components. When it has two components $(\tilde{b}_1,\tilde{b}_2)$, both $\braket{b_1|\min(\tilde{b}_1,\tilde{b}_2)}_0$ and $\braket{\min(\tilde{b}_1,\tilde{b}_2)|b_2}_0$ are given by the three-hole sphere starters. As a result,
\begin{align}
    \braket{b_1|b_2}_1 = &  V_{1,2}(b_1,b_2) = \frac{1}{192} (4\pi^2 + b_1^2 + b_2^2)(12\pi^2 + b_1^2 + b_2^2) \\
     \braket{b_1|b_2}_1 = & \int_0^{+\infty} d\tilde{b} \, \tilde{b} \braket{b_1|\min(\tilde{b})}_1 \braket{\min(\tilde{b})|b_2}_0 +  \\ 
     & \int_0^{+\infty} d\tilde{b}_1 \int_0^{+\infty} d\tilde{b}_2 \frac{\tilde{b}_1 \tilde{b}_2}{2}  \braket{b_1|\min(\tilde{b}_1,\tilde{b}_2)}_0 \braket{\min(\tilde{b}_1,\tilde{b}_2)|b_2}_0
\end{align}
At genus-$1$, when the cut has only one component $\tilde{b}$, it has to be $b_2$, and the handle falls between $b_1$ and the min-cut. As a result:
\begin{equation}
    \braket{b_1|\min(b_2)}_1 = \theta(b_1 - b_2) \Big( V_{1,2}(b_1,b_2) - \frac{1}{48}b_2^4 \Big)
\end{equation}

\subsubsection{Three Boundaries, Genus One}
$\braket{\min(b_1,b_2)|b_3}_1$ is calculated by studying $\braket{b_1,b_2|b_3}_1$ ($b_1 + b_2 < b_3$). 

The min-cut for $\braket{b_1,b_2|b_3}_1$ ($b_1 + b_2 < b_3$) has the following possibilities. The symmetry factors and integrations are not shown explicitly.
\begin{enumerate}
    \item  $\Big[\braket{b_1 | \min(\tilde{b}_1)}_0 \braket{b_2|\min(\tilde{b}_2)}_0 + \braket{b_1 | \min(\tilde{b}_2)}_0 \braket{b_2|\min(\tilde{b}_1)}_0 \Big] \braket{\min(\tilde{b}_1,\tilde{b}_2)|b_3}_1$. The min-cut has two components. This case contains the intended inner product. 
    \item $\Big[\braket{b_1 | \min(\tilde{b}_1)}_1 \braket{b_2|\min(\tilde{b}_2)}_0 + \braket{b_1 | \min(\tilde{b}_2)}_0 \braket{b_2|\min(\tilde{b}_1)}_1 \Big] \braket{\min(\tilde{b}_1,\tilde{b}_2)|b_3}_0$. The min-cut has two components. The expression is known.
    \item $\braket{b_1,b_2|\min(\tilde{b})}_0 \braket{\min(\tilde{b})|b_3}_1$. The min-cut has one component. It is known.
    \item $\braket{b_1,b_2 | \min(\tilde{b}_1,\tilde{b}_2)}_0 \braket{\min(\tilde{b}_1,\tilde{b}_2)|b_3}_0 $ . The min-cut has two components. It is known.
    \item $\braket{b_1|\min(\tilde{b}_1,\tilde{b}_2)}_0 \braket{b_2|\min(\tilde{b}_3)}_0 \braket{\min(\tilde{b}_1,\tilde{b}_2,\tilde{b}_3)|b_3}$. The min-cut has three components. It is known. 
    \item $\braket{b_2|\min(\tilde{b}_1,\tilde{b}_2)}_0 \braket{b_1|\min(\tilde{b}_3)}_0 \braket{\min(\tilde{b}_1,\tilde{b}_2,\tilde{b}_3)|b_3}$. The min-cut has three components. It is known. 
\end{enumerate}

As a result, $\braket{\min(\tilde{b}_1,\tilde{b}_2)|b_3}_1$ can be calculated from the known restricted volumes. The super Kontsevich model insertion for this calculation is a complicated sum.

\subsubsection{Two Boundaries, Genus Two}
$\braket{b_1|\min(b_2)}_2 \;(b_1>b_2)$ is calculated by genus-two surfaces with two geodesic boundaries. In the isometry identity for $\braket{b_1|b_2}_2$, the min-cut may have one, two, or three components. 

The three-component case glues two four-hole spheres along the three circles $(\tilde{b}_1,\tilde{b}_2,\tilde{b}_3)$. This part is known from last subsection.
\begin{equation}
    \text{Three circles: } \braket{b_1|\min(\tilde{b}_1,\tilde{b}_2,\tilde{b}_3)}_0 \, \braket{\min(\tilde{b}_1,\tilde{b}_2,\tilde{b}_3) | b_2}_0
\end{equation}

When there are two components $(\tilde{b}_1,\tilde{b}_2)$, after cutting, there is a three-hole sphere and a genus-$1$ surface with three boundaries. This part is known from last subsubsection.
\begin{equation}
    \text{Two circles: } \braket{b_1|\min(\tilde{b}_1,\tilde{b}_2)}_0 \braket{\min(\tilde{b}_1,\tilde{b}_2) | b_2}_1 + \braket{b_1|\min(\tilde{b}_1,\tilde{b}_2)}_1 \braket{\min(\tilde{b}_1,\tilde{b}_2) | b_2}_0
\end{equation}

Finally, there are two possibilities when the min-cut has one component $b$: either $b_2$ is \textit{the min-cut}, which is the target here, or both $\braket{b_1|\min(\tilde{b})}$ and $\braket{\min(\tilde{b}) | b_2}$ are given by genus-$1$ surfaces. The second possibility is calculated earlier in this subsection. 
\begin{equation}
    \text{One circle: } \braket{b_1|\min(b)}_2 \braket{\min(b)|b_2}_0 + \braket{b_1 | \min(b)}_1 \braket{\min(b) | b_2}_1
\end{equation}

In principle,  $\braket{b_1 | \min(b_2)}_2$ can be calculated with knowledge of genus-$1$ restricted volumes. 

\subsubsection{Summary of the Algorithm}
All these archetypal examples fit into a more general framework:
\begin{itemize}
    \item At a certain given genus, restricted volumes are calculated recursively from those with fewer boundaries to those with more boundaries. 
    \item The recursion also goes from lower genera to higher genera.
\end{itemize}

\textbf{Comment: }
The story is far from complete. A carefree formula is not available here. Careful analyses for not missing any contributions can be heavy, but still easier than solving constraints of the integration ranges in moduli spaces. It is tempting to pursue a matrix black box, which would be both procedural and non-perturbative.

\textbf{Generalisation: }
The main focus of this paper is closed universe JT. The min-cut proposal applies to open universe JT as well. One more starter is needed: the cylinder-topology amplitude for an open universe of renormalised length $l_1$  emitting a baby universe of length $b$ and then evolving into an open universe of renormalised length $l_2$  \cite{Saad_correlator,Firewall_Wormhole},
\begin{align}
    \braket{l_2;b|l_1}_0 & = \int_0^{+\infty} dE \, \frac{\cos(b\sqrt{E})}{2\pi \sqrt{E}} \, \psi_E^*(l_2) \, \psi_E(l_1) \\
    & = 2\, K_0(2\sqrt{\mathrm{e}^{-l_1} + \mathrm{e}^{-l_2} + 2 \, \mathrm{e}^{-(l_1 + l_2)/2} \cosh\frac{b}{2} })
\end{align}
where $\psi_E(l) := 2^{3/2} K_{2\mathrm{i}\sqrt{E}} (2 \mathrm{e}^{-l/2}) $ is the disk wave function \cite{Jafferis-Harlow_JT,Yang_JT_disk}. 
\section{Min-Cut Map in the Kontsevich Model}
\label{sec:min-cut_Kont}

In Sec. \ref{sec:reviews}, the inner products between bulk (canonically quantised) and boundary (Marolf-Maxfield) states are defined by constrained gravitational path integrals, which are hard to handle. Sec. \ref{sec:recursion} proposes a recursion algorithm to calculate the inner products perturbatively. Though convenient, it falls short of a formal and non-perturbative expression. In this section, these inner products in the Airy limit are expressed as matrix integrals, which can be evaluated perturbatively as well as numerically. The motivation comes from a study of the ribbon graphs of the Kontsevich matrix integral. Closed-form expressions of the inner products provide evidence that the min-cut map is non-perturbatively an isomorphism. Other immediate properties of the min-cut map will also be discussed. 

\textbf{Comments: }
\begin{itemize}
    \item The recursion algorithm in Sec. \ref{sec:recursion}  applies to not only the Airy limit of JT gravity, but also full JT gravity and a whole family of models where the min-cut proposal holds. By contrast, the non-perturbative approach in this section is more limited in its scope: it is applicable in the Airy limit. Possible extensions are discussed in App. \ref{app:ribbon_Open_Univ} and App. \ref{app:ribbon_Full_JT}.
    \item Recursion relations are common in matrix models. The recursion algorithm in Sec. \ref{sec:recursion}  can also be understood as the recursion relations of the matrix model formulation in this section. Universality of the recursion relations hints at a matrix model description (and its ribbon graphs) for the full JT calculations as well (see App. \ref{app:ribbon_Full_JT}). 
    \item The Marolf-Maxfield space can be generated by different sets of states. Sec. \ref{sec:recursion}  focusses on geodesic-boundary states $\ket{b_1,...,b_n}$. This section deals with determinant states \[\ket{\det(E_1 - H)...\det(E_Q - H)}\] Sec. \ref{sec:super_Kont} will study the more convenient resolvent states.
\end{itemize}

\subsection{Diagrammatic Studies}
\label{subsec:diagrammatic}
This subsection motivates the idea by studying of the ribbon graphs of the Kontsevich model. Divide all the flavours into two groups. The two groups will be diagrammatically denoted by solid lines and dashed lines. Recall that hyperbolic surfaces in the Airy limit are pictorially ribbon graphs (see Sec. \ref{subsec:rev_Kont} and \cite{plateau}). 

A generic ribbon graph involves three types of propagators:
\begin{itemize}
    \item Both lines are solid (labels on both sides come from the first group).
    \item Both lines are dashed.
    \item One solid line and one dashed line.
\end{itemize}

% Plot three digrams. One Propagator. Two possibilities for the vertices.
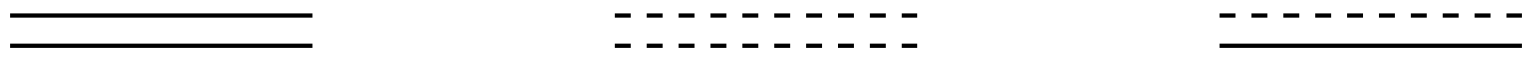
\begin{figure}[!ht]
    \centering
    \begin{tikzpicture}[
    % Set a horizontal distance between the diagrams
    every node/.style={inner sep=0pt, outer sep=0pt},
    diagram/.style={shift={(#1, 0)}}
]

    % --- Diagram 1 ---
    \begin{scope}[diagram={1}]
        % Define coordinates
        \coordinate (D1_start) at (0, 0);
        \coordinate (D1_end) at (2, 0);

        % Draw lines
        \draw[solidline] (D1_start) -- (D1_end);
        \draw[solidline] ($(D1_start)+(0, 0.2)$) -- ($(D1_end)+(0, 0.2)$);
    \end{scope}

    % --- Diagram 2 ---
    \begin{scope}[diagram={5}]
       % Define coordinates
        \coordinate (D1_start) at (0, 0);
        \coordinate (D1_end) at (2, 0);

        % Draw lines
        \draw[dashedline] (D1_start) -- (D1_end);
        \draw[dashedline] ($(D1_start)+(0, 0.2)$) -- ($(D1_end)+(0, 0.2)$);
    \end{scope}

    % --- Diagram 3 ---
   \begin{scope}[diagram={9}]
        % Define coordinates
        \coordinate (D1_start) at (0, 0);
        \coordinate (D1_end) at (2, 0);

        % Draw lines
        \draw[solidline] (D1_start) -- (D1_end);
        \draw[dashedline] ($(D1_start)+(0, 0.2)$) -- ($(D1_end)+(0, 0.2)$);
    \end{scope}

\end{tikzpicture}

    \caption{Three possible types of propagators. The propagators are supposed to have arrows on them since an Hermitian matrix is studied here. The arrows are not shown here and one should keep in mind that only oriented graphs are counted. Emphasis will be placed on the third type. The region bordered by the dashed and solid lines will be called \textit{the channel}.}
    \label{fig:possible_propagators}
\end{figure}

The most interesting is the third. If the two groups of boundaries are disconnected in the bulk, the third type will be absent. In graphs in which the two groups of boundaries are connected, the third type of propagator must be present. On such a ribbon graph, follow the ``channel" formed by propagators of the third type (Fig. \ref{fig:possible_propagators}).

\begin{figure}[!ht]
    \centering
    \begin{tikzpicture}[
    % Set a horizontal distance between the diagrams
    every node/.style={inner sep=0pt, outer sep=0pt},
    diagram/.style={shift={(#1, 0)}}
]

    % --- Diagram 1 ---
    \begin{scope}[diagram={1}]
        % Define coordinates
        \coordinate (D1_start) at (0, 0);
        \coordinate (D1_end) at (2, 0);

        % Draw lines
        \draw[solidline] (D1_start) -- (D1_end);
        \draw[dashedline] ($(D1_start)+(0, 0.2)$) -- ($(D1_end)+(0, 0.2)$);
    \end{scope}

    % --- Diagram 2 ---
    \begin{scope}[diagram={5}]
        % Define coordinates
        \coordinate (D2_start) at (0, 0);
        \coordinate (D2_split) at (1.5, 0);
        \coordinate (D2_end1) at ($(D2_split) + (0.8, -0.8)$); % Lower right.
        \coordinate (D2_end2) at ($(D2_split) + (0.8, 0.8)$); % Upper left. 

        % Draw lines
        \draw[solidline] (D2_start) -- (D2_split) -- (D2_end1);
        \draw[dashedline] ($(D2_start)+(0, 0.2)$) -- ($(D2_split)+(0, 0.2)$) -- (D2_end2);
        \draw[dashedline] ($(D2_split) + (0.18,0.1)$) -- ($(D2_end1) + (0.18,0.1)$);
        \draw[dashedline]  ($(D2_split) + (0.18,0.1)$) -- ($(D2_end2) + (0.18,-0.1)$);
    \end{scope}

    % --- Diagram 3 ---
   \begin{scope}[diagram={9}]
        % Define coordinates
        \coordinate (D3_start) at (0, 0);
        \coordinate (D3_split) at (1.5, 0);
        \coordinate (D3_end1) at ($(D3_split) + (0.8, -0.8)$);
        \coordinate (D3_end2) at ($(D3_split) + (0.8, 0.8)$);

        % Draw lines
        \draw[solidline] (D3_start) -- (D3_split) -- (D3_end1);
        \draw[dashedline] ($(D3_start)+(0, 0.2)$) -- ($(D3_split)+(0, 0.2)$) -- (D3_end2);
        \draw[solidline] ($(D3_split) + (0.18,0.1)$) -- ($(D3_end1) + (0.18,0.1)$);
        \draw[solidline]  ($(D3_split) + (0.18,0.1)$) -- ($(D3_end2) + (0.18,-0.1)$);
    \end{scope}

\end{tikzpicture}

    \caption{Left: A propagator. The two sides are from different groups of boundaries. The middle and right diagrams display possible fates of the channel, either going downwards or upwards, respectively.}
    \label{fig:solid_dashed_propagator_vertices}
\end{figure}
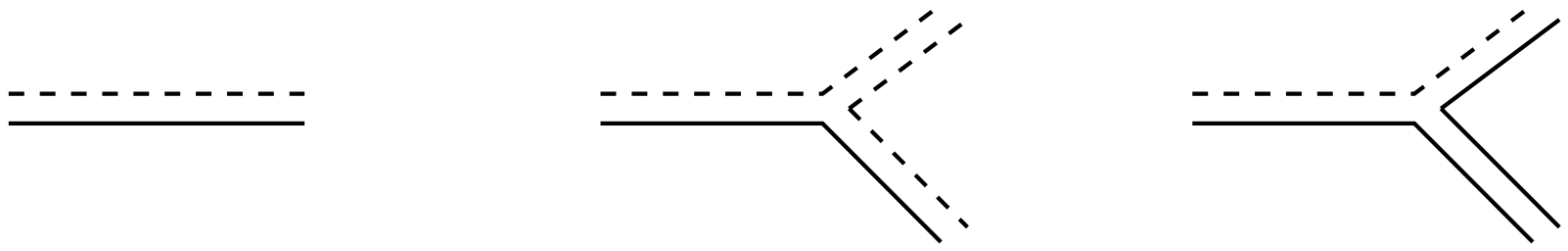

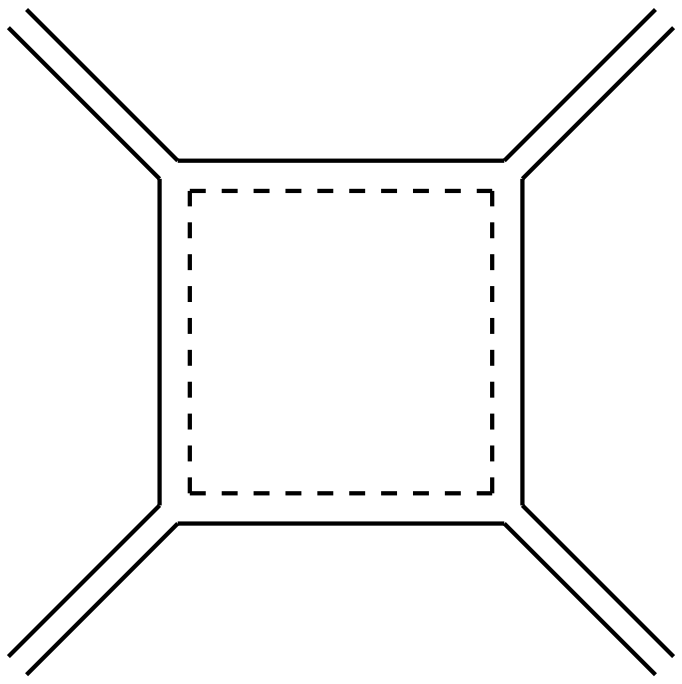
\begin{figure}[!ht]
    \centering
    \begin{tikzpicture}
         \coordinate (left_down) at (0, 0);
        \coordinate (left_up) at (0, 2);
        \coordinate (right_down) at (2, 0);
        \coordinate (right_up) at (2, 2);

        % Draw the inner dashed loop.
        \draw[dashedline] (left_down) -- (left_up);
        \draw[dashedline] (right_down) -- (right_up);
        \draw[dashedline] (left_down) -- (right_down);
        \draw[dashedline] (left_up) -- (right_up);

        % The tilted solid-solid propagator at the left-down corner.
        \draw[solidline] ($(left_down) + (-0.2,-0.08)$) -- ($(left_down) + (-1.2,-1.08)$);
        \draw[solidline] ($(left_down) + (-0.08,-0.2)$) -- ($(left_down) + (-1.08,-1.2)$);

        \draw[solidline] ($(left_down) + (-0.08,-0.2)$) -- ($(right_down) + (0.08,-0.2)$);

         % The tilted solid-solid propagator at the right-down corner.
         \draw[solidline] ($(right_down) + (0.08,-0.2)$) -- ($(right_down) + (1.08,-1.2)$);
        \draw[solidline] ($(right_down) + (0.2,-0.08)$) -- ($(right_down) + (1.2,-1.08)$);

       \draw[solidline] ($(right_down) + (0.2,-0.08)$) -- ($(right_up) + (0.2,0.08)$);

        % The tilted solid-solid propagator at the right-up corner.
        \draw[solidline] ($(right_up) + (0.2,0.08)$) -- ($(right_up) + (1.2, 1.08)$);
        \draw[solidline] ($(right_up) + (0.08,0.2)$) -- ($(right_up) + (1.08, 1.2)$);

        \draw[solidline] ($(right_up) + (0.08,0.2)$) -- ($(left_up) + (-0.08 , 0.2)$);

        % The tilted solid-solid propagator at the left-up corner.
        \draw[solidline] ($(left_up) + (-0.08 , 0.2)$) -- ($(left_up) + (-1.08 , 1.2)$);
        \draw[solidline] ($(left_up) + (-0.2,0.08 )$) -- ($(left_up) + (-1.2 , 1.08)$);

        \draw[solidline] ($(left_up) + (-0.2,0.08 )$) -- ($(left_down) + (-0.2,-0.08)$);
    \end{tikzpicture}
    
    \caption{An example of a channel forming a loop.}
    \label{fig:channel_loop}
\end{figure}

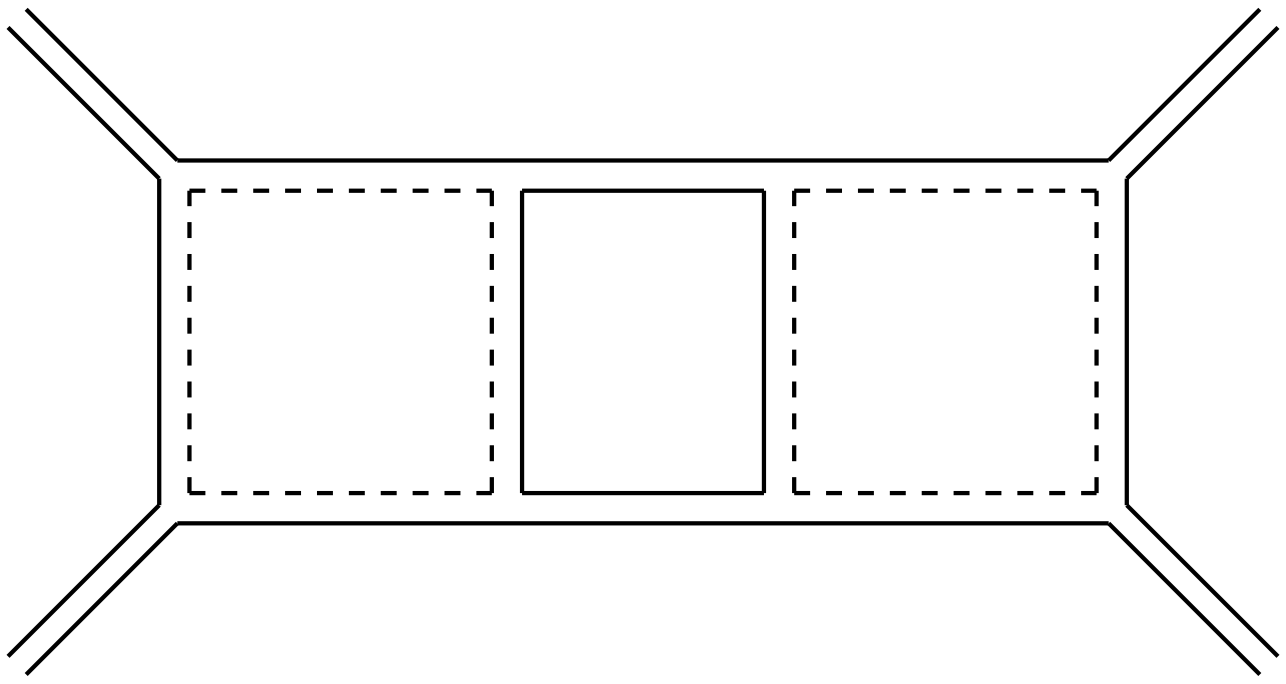
\begin{figure}[!ht]
    \centering
    \begin{tikzpicture}
         \coordinate (left_down) at (0, 0);
        \coordinate (left_up) at (0, 2);
        \coordinate (right_down) at (2, 0);
        \coordinate (right_up) at (2, 2);

        % Draw the  dashed loop on the left..
        \draw[dashedline] (left_down) -- (left_up);
        \draw[dashedline] (right_down) -- (right_up);
        \draw[dashedline] (left_down) -- (right_down);
        \draw[dashedline] (left_up) -- (right_up);

        % Draw the dashed loop on the right..
        \draw[dashedline] ($(left_down) + (4,0)$) -- ($(left_up)+(4,0)$);
        \draw[dashedline] ($(right_down) + (4,0)$) -- ($(right_up) + (4,0)$);
        \draw[dashedline] ($(left_down) + (4,0)$) -- ($(right_down) + (4,0)$);
        \draw[dashedline] ($(left_up) + (4,0)$) -- ($(right_up) + (4,0)$);

        % Draw the solid loop in the middle.
        \draw[solidline] ($(right_down) + (0.2,0)$) -- ($(right_down) + (1.8,0)$);
        \draw[solidline] ($(right_down) + (0.2,0)$) -- ($(right_up) + (0.2,0)$);
        \draw[solidline] ($(right_up) + (0.2,0)$) -- ($(right_up) + (1.8,0)$);
        \draw[solidline] ($(right_down) + (1.8,0)$) -- ($(right_up) + (1.8,0)$);

        % The tilted solid-solid propagator at the left-down corner.
        \draw[solidline] ($(left_down) + (-0.2,-0.08)$) -- ($(left_down) + (-1.2,-1.08)$);
        \draw[solidline] ($(left_down) + (-0.08,-0.2)$) -- ($(left_down) + (-1.08,-1.2)$);

        \draw[solidline] ($(left_up) + (-0.2,0.08 )$) -- ($(left_down) + (-0.2,-0.08)$);

        % The tilted solid-solid propagator at the left-up corner.
        \draw[solidline] ($(left_up) + (-0.08 , 0.2)$) -- ($(left_up) + (-1.08 , 1.2)$);
        \draw[solidline] ($(left_up) + (-0.2,0.08 )$) -- ($(left_up) + (-1.2 , 1.08)$);

        % The two long horizontal solid lines,

        \draw[solidline] ($(left_up) + (-0.08 , 0.2)$) -- ($(right_up) + (4.08,0.2)$);
        \draw[solidline] ($(left_down) + (-0.08,-0.2)$) -- ($(right_down) + (4.08,-0.2)$);
        
         % The tilted solid-solid propagator at the right-down corner.
         \draw[solidline] ($(right_down) + (4.08,-0.2)$) -- ($(right_down) + (5.08,-1.2)$);
        \draw[solidline] ($(right_down) + (4.2,-0.08)$) -- ($(right_down) + (5.2,-1.08)$);

       \draw[solidline] ($(right_down) + (4.2,-0.08)$) -- ($(right_up) + (4.2,0.08)$);

        % The tilted solid-solid propagator at the right-up corner.
        \draw[solidline] ($(right_up) + (4.2,0.08)$) -- ($(right_up) + (5.2, 1.08)$);
        \draw[solidline] ($(right_up) + (4.08,0.2)$) -- ($(right_up) + (5.08, 1.2)$);
        
    \end{tikzpicture}
    
    \caption{There are two channel loops. They are connected by solid-solid propagators.}
    \label{fig:two_channel_loops}
\end{figure}

Starting from a specific propagator of the third type on some ribbon graph, the channel may:
\begin{enumerate}
    \item Glue back to itself. So the solid-dashed propagator forms a loop.
    \item Meet some vertices. There are two possibilities. See Fig. \ref{fig:solid_dashed_propagator_vertices}.
    \begin{itemize}
        \item For the case in the middle diagram, the solid-dashed channel turns downwards.
        \item For the case in the right diagram, the solid-dashed channel turns upwards.
        \item In either case, the channel does not split into two channels, does not terminate, and it must go on. On a given diagram, the channel cannot be infinitely long. As a result, it should eventually go back to its starting point and form a loop (see Fig. \ref{fig:channel_loop} and Fig. \ref{fig:two_channel_loops}).
    \end{itemize}
\end{enumerate}

% Plot three digrams. One Propagator. Two possibilities for the vertices.

By comparison, diagrams that \textbf{do not exist} are shown \textit{critically} in Fig. \ref{fig:prohibited_cases_channels}:

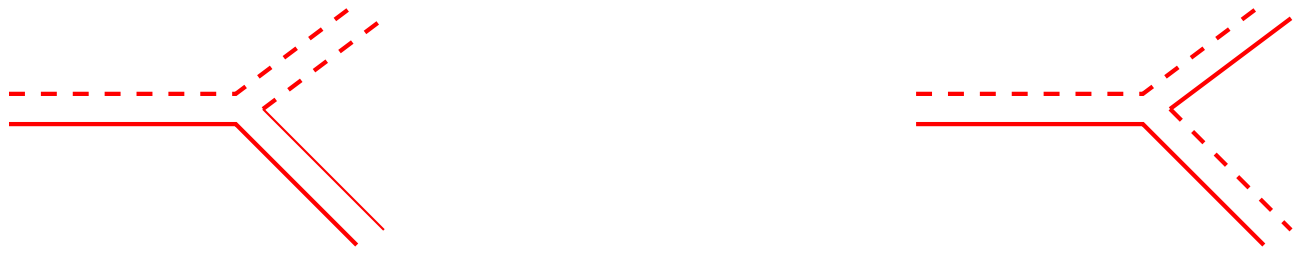
\begin{figure}[!ht]
    \centering
    \begin{tikzpicture}[
    % Set a horizontal distance between the diagrams
    every node/.style={inner sep=0pt, outer sep=0pt},
    diagram/.style={shift={(#1, 0)}}
]

    % --- Diagram 1 ---
    \begin{scope}[diagram={1}]
        % Define coordinates
        \coordinate (D2_start) at (0, 0);
        \coordinate (D2_split) at (1.5, 0);
        \coordinate (D2_end1) at ($(D2_split) + (0.8, -0.8)$); % Lower right.
        \coordinate (D2_end2) at ($(D2_split) + (0.8, 0.8)$);

        % Draw lines
        \draw[solidline][red] (D2_start) -- (D2_split) -- (D2_end1);
        \draw[dashedline][red] ($(D2_start)+(0, 0.2)$) -- ($(D2_split)+(0, 0.2)$) -- (D2_end2);
        \draw[solid][red] ($(D2_split) + (0.18,0.1)$) -- ($(D2_end1) + (0.18,0.1)$);
        \draw[dashedline][red]  ($(D2_split) + (0.18,0.1)$) -- ($(D2_end2) + (0.18,-0.1)$);
    \end{scope}

    % --- Diagram 2 ---
   \begin{scope}[diagram={7}]
        % Define coordinates
        \coordinate (D3_start) at (0, 0);
        \coordinate (D3_split) at (1.5, 0);
        \coordinate (D3_end1) at ($(D3_split) + (0.8, -0.8)$);
        \coordinate (D3_end2) at ($(D3_split) + (0.8, 0.8)$);

        % Draw lines
        \draw[solidline][red] (D3_start) -- (D3_split) -- (D3_end1);
        \draw[dashedline][red] ($(D3_start)+(0, 0.2)$) -- ($(D3_split)+(0, 0.2)$) -- (D3_end2);
        \draw[dashedline][red] ($(D3_split) + (0.18,0.1)$) -- ($(D3_end1) + (0.18,0.1)$);
        \draw[solidline][red]  ($(D3_split) + (0.18,0.1)$) -- ($(D3_end2) + (0.18,-0.1)$);
    \end{scope}

\end{tikzpicture}

    \caption{Diagrams shown here are \textcolor{red}{\textbf{prohibited}}. Had they existed, the channel would have been possibly terminated (as shown on the left), or been split (as shown on the right).}
    \label{fig:prohibited_cases_channels}
\end{figure}

There may be multiple such solid-dashed loops: they are connected to each other through solid-solid propagators or dashed-dashed propagators. See Fig. \ref{fig:two_channel_loops}.

\textbf{Cutting} along the solid-dashed channels separates the solid boundaries and the dashed boundaries. On a given diagram, the minimal length of a cut separating the two groups is the total length of solid-dashed propagators (recall that there is a \textit{length representation} for the propagators). A cut is some trajectories on the ribbon graph that are homologous to solid lines ( and are homologous to dashed line as well).
\begin{itemize}
    \item Total length of solid lines: (total length of solid-dashed lines)  $+ \;2\times$(total length of solid-solid lines). 
    \item Total length of dashed lines: (total length of solid-dashed lines)  $+ \;2\times$(total length of dashed-dashed lines). 

\end{itemize}

% Now, many diagrams with fixed numbers of boundaries in both groups can be drawn. 

If the dashed lines are the minimal cut on a graph, the graph should NOT include dashed-dashed propagators. As a result, to calculate inner products between min-cut states (dashed) and Marolf-Maxfield states (solid), one sums over graphs with dashed and solid lines, where dashed-dashed propagators are absent. Lengths of dashed lines are fixed by the min-cut state, while the lengths of solid lines are fixed by the Marolf-Maxfield state. This property will be engineered in the next subsection. 

\textbf{Comment: }The ribbon graphs contributing to inner products of canonically quantised states and Marolf-Maxfield states in the Airy limit are discussed here. Similar discussions are carried out for open universe JT gravity and the full JT gravity (beyond the Airy limit), respectively in App. \ref{app:ribbon_Open_Univ} and App. \ref{app:ribbon_Full_JT}. 

Now consider two groups of boundaries (neither of which needs to form a min-cut), $Z_1$ and $Z_2$, represented by solid and dotted lines. All ribbon diagrams satisfying the boundaries should be studied and they collectively compute the inner product $\braket{Z_1 | Z_2}$. Generic graphs involve all three types of propagators, and the solid-dotted channels still serve as the minimal cut separating both groups of boundaries (the global min-cuts discussed in Sec. \ref{subsec:rev_Kont}). Cut through solid-dotted channels on each diagram, and denote the cut by dashed lines. It functions as inserting an identity:
\begin{equation}
    \mathbb{I} = \sum_{\text{all min-cuts}} \ket{\text{min-cuts}} \bra{\text{min-cuts}}
    \label{eq:identity_min-cuts}
\end{equation}
to $ \bra{Z_1} \mathbb{I} \ket{Z_2} $. A graph is now cut into two parts: the solid-dashed part contributes to some $\braket{Z_1 | \text{min}}$, while the dashed-dotted part contributes to $\braket{\text{min}| Z_2}$.

This identity will be proved in Sec. \ref{subsec:isometry_by_Kont} . It means that the map from determinants to min-cuts is isometric. An example is also discussed on page 16 of  \cite{plateau}.

\subsection{Proposal: Operator for Min-Cut}
\label{subsec:min-cut_operator}

% The Feynman rules comes from correlators of determinants. 
Sec. \ref{subsec:diagrammatic}  specifies the subsets of ribbon graphs calculating inner products between determinants and min-cut states. This subsection introduces the min-cut operators, whose expectation values in the Kontsevich model equal the corresponding sums over the subsets of ribbon graphs. 

\subsubsection{One Connected Component}
For simplicity, suppose that now there is only one connected component in the min-cut state, \textit{ie} some linear combination of $\ket{\text{min}(b)}$. The ``energy" representation is more convenient here and thus, suppose the $\sqrt{-E}$ of the min-cut boundary is $w$. Its inner products with determinants $\ket{\det(E_1 - H) ... \det(E_Q - H)}$ are studied here. The min-cut boundary is denoted by \textit{one} dashed loop. In matrix models \footnote{The following statement works for double scaled matrix models, and also for Kontsevich ones.}, loops are created by single-trace operators. In a certain diagram, the min-cut boundary is a polygon: monogon, digon, triangle, quadrilateral, or else. An example of it forming a quadrilateral is shown in Fig. \ref{fig:channel_loop}. External legs of Fig. \ref{fig:channel_loop}  should be contracted with each other or with three-point vertices of the Kontsevich model. If the min-cut is an $n$-gon, the single trace operator should be:
\begin{equation}
    \text{Tr}\bigg( \Big( \frac{1}{w+Z} \tilde{M} \Big)^n \bigg)
\end{equation}
where $Z = \text{diag}(E_1,...,E_Q)$ and $\tilde{M}$ is the matrix in Sec. \ref{subsec:rev_Kont}. Inserting this operator into the Kontsevich matrix integral essentially captures all graphs with an $n$-gon min-cut. 

\begin{figure}
    \centering
    \begin{tikzpicture}
        \draw[dashed] (0,0) circle (1.5);
        \draw[solid] (0,0) circle (1.7);
    \end{tikzpicture}
    \caption{The cylinder.}
    \label{fig:cylinder_Kont_graph}
\end{figure}
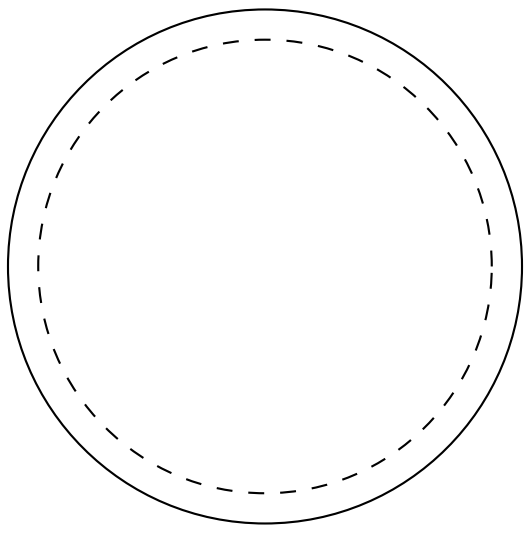

A min-cut can be a polygon of any $n$, and thus $n$ should be summed over, with proper weights:
\begin{equation}
    -\sum_{n=1}^{+\infty} \frac{1}{n} \text{Tr}\bigg( \Big( \frac{\mathrm{i}}{w+Z} \tilde{M} \Big)^n \bigg) = \text{Tr} \bigg( \ln\Big( 1- \frac{\mathrm{i}}{w+Z} \tilde{M} \Big) \bigg)
\end{equation}
The overall sign and the factors of $\mathrm{i}$'s take into account the minus sign between a $\text{Tr}\ln$ boundary and a disk boundary \footnote{Consider a ribbon graph with an $n$-gon min-cut and there are $m$ three-point vertices. The phase is $(-1) \,\mathrm{i}^{m+n}$. $n+3m$ should be an even number such that all the legs can be contracted with each other, and the number of propagators is $n_E = \frac{n+3m}{2}$. If there are $n_b$ $\text{Tr}\ln$ boundaries, then the total number of boundaries is $n_b + 1$. The Euler characteristic is $\chi = 2 -2g - n_b -1$. On the other hand, $\mathrm{e}^{\chi S_0} = \mathrm{e}^{m S_0} \mathrm{e}^{-n_E S_0}$. As a result, one can show that the phase is $(-1) \,\mathrm{i}^{m+n} = (-1)^{n_b} $. }. $\frac{1}{n}$ is the cyclic permutation symmetry factor for a vertex of ribbon graphs. The summation starts from $n=1$. One simple diagram has not been taken into account yet: the cylinder \footnote{As in Mirzakhani recursion relations, the disk and cylinder topologies deserve case-by-case studies.} (Fig. \ref{fig:cylinder_Kont_graph}).

 Its contribution can be added manually. A na\"ive guess is (up to an unknown combinatorial factor):
 \begin{equation}
     \text{Tr} \bigg( \ln\Big( 1- \frac{\mathrm{i}}{w+Z}\tilde{M} \Big) \bigg) + (\#) \text{Tr} \Big( \frac{1}{w+Z} \Big)
 \end{equation}
This is NOT the correct answer. 

$w$ is the canonical conjugate of the length of the min-cut, $b$. One can get the min-cut operator for length $b$ by applying the inverse Laplace transform to the operator above. 
\begin{align}
    \text{Tr} \bigg( \ln\Big( 1- \frac{\mathrm{i}}{w+Z} \tilde{M} \Big) \bigg) \quad  & \rightsquigarrow \quad \text{Tr}\Big( \frac{\mathrm{e}^{-bZ}}{b} \Big) - \text{Tr}\Big( \frac{\mathrm{e}^{-bZ + \mathrm{i} b \tilde{M}}}{b} \Big) \\
    \text{Tr} \Big( \frac{1}{w+Z} \Big) \quad & \rightsquigarrow \quad  \text{Tr}\big( \mathrm{e}^{-bZ} \big)
\end{align}
Were the proposal above correct, it should have been able to recover the cylinder contribution to $\braket{\min(b)|b'}$:
\begin{equation}
    \braket{\min(b)|b'}_0 = \frac{1}{b} \delta(b-b') \quad \overset{\mathcal{L}}{\rightsquigarrow}  \quad \frac{\mathrm{e}^{-bz}}{b}
\end{equation}
This $b$ dependence cannot be recovered from $\text{Tr} \big( \frac{1}{w+Z} \big)$. It can be recovered from $\text{Tr}\big( \ln(w+Z) \big)$. 
\begin{equation}
    w \mapsto b : \;\; \ln(w+z) \quad \overset{\mathcal{L}^{-1}}{\rightsquigarrow}  \quad - \frac{\mathrm{e}^{-bz}}{b}
\end{equation}
\textbf{Comments: }
\begin{itemize}
    \item A regulator is understood: for example, the Laplace transform of the right-hand-side requires a regulator for $b\to 0^+$.
    \item The extra minus sign is actually necessary. Here, there is one min-cut boundary and one $\text{Tr}\ln$ boundary. As reviewed in (\ref{subsec:rev_Kont}), a $\text{Tr}\ln$ boundary is related to a geodesic Marolf-Maxfield boundary by a minus sign.
    \item App. \ref{app:ribbon_Open_Univ} revisits $\text{Tr} \big( \frac{1}{w+Z} \big)$.
\end{itemize}

As a result, the min-cut operator is:
\begin{align}
    & \text{Tr} \bigg( \ln\Big( 1- \frac{\mathrm{i}}{w+Z} \tilde{M} \Big) \bigg) + \text{Tr}\big( \ln(w+Z) \big) \\
    = & \text{Tr} \big( \ln(w+Z - \mathrm{i} \tilde{M} ) \big)
\end{align}

After taking the inverse Laplace transform, it is:
\begin{equation}
    - \text{Tr}\Big( \frac{\mathrm{e}^{-bZ + \mathrm{i} b \tilde{M}}}{b} \Big)
\end{equation}
Recall that in Sec. \ref{subsec:rev_Kont}, $M = \mathrm{i} Z + \tilde{M}$, and in terms of $M$, the operator is:
\begin{equation}
    -\text{Tr}\Big( \frac{\mathrm{e}^{\mathrm{i} b M}}{b} \Big)
\end{equation}

Insertion of this operator in the Kontsevich matrix model calculates:
\begin{equation}
    \braket{\text{min}(b)|\det(E_1 - H)...\det(E_Q - H)}
\end{equation}

\subsubsection{Multiple Connected Components}
A bulk state with multiple connected components, say $\ket{\min(b_1,...,b_n)}$  is naturally a multi-trace operator:
\begin{equation}
    (-1)^n \,\text{Tr}\Big( \frac{\mathrm{e}^{\mathrm{i} b_1 M}}{b_1} \Big) ... \text{Tr}\Big( \frac{\mathrm{e}^{\mathrm{i} b_n M}}{b_n} \Big)
\end{equation}
It generates graphs like Fig. \ref{fig:two_channel_loops}. Insertion of this operator calculates:
\begin{equation}
    \braket{\min(b_1,...,b_n)|\det(E_1 - H)...\det(E_Q - H)}
\end{equation}

As in Sec. \ref{subsec:rev_min-cut}, one can further study linear combinations of bulk states and the corresponding multi-trace operator:
\begin{align}
    \text{State: } & \sum_{n=0}^{+\infty} \int db_1 ... db_n \,c_n(b_1,...,b_n) \ket{\min(b_1,...,b_n)}  \\
    \text{Operator: } & \sum_{n=0}^{+\infty} (-1)^n\int db_1 ... db_n \, c_n(b_1,...,b_n) \,\text{Tr}\Big( \frac{\mathrm{e}^{\mathrm{i} b_1 M}}{b_1} \Big) ...\, \text{Tr}\Big( \frac{\mathrm{e}^{\mathrm{i}b_n M}}{b_n} \Big)
    \label{eq:mat_op_generic_state}
\end{align}
\textbf{Caveats:}
\begin{itemize}
    \item The state is normalisable when $\sum_n \int d\vec{v} \, \frac{n!}{b_1...b_n} |c_n(\vec{b})|^2 < +\infty$. The operator above is not convergent for generic coefficients $c_n(\vec{b})$. With this constraint and a proper regulator \footnote{The regulator is also needed in Sec. \ref{subsec:isometry_by_Kont}. The supersymmetric Kontsevich model in Sec. \ref{sec:super_Kont} does not rely on this regulator.} at $b\sim 0$, the operator can be safely inserted into the Kontsevich model.  
    \item The expectation value of the multi-trace operator in Eq. (\ref{eq:mat_op_generic_state}) in the Kontsevich model can be calculated perturbatively. The perturbation series matches the perturbative min-cut map. The expectation value of Eq. (\ref{eq:mat_op_generic_state}) can be non-perturbatively evaluated as well, and Eq. (\ref{eq:mat_op_generic_state}) is taken as the non-perturbative definition of a min-cut. \cite{Penington-Witten}  shows that the min-cut map it defines perturbatively is perturbatively an isometry. Sec. \ref{subsec:isometry_by_Kont} will show that the non-perturbative definition proposed here is an isometry non-perturbatively.
\end{itemize}

\textbf{Quick Checks of Eq. (\ref{eq:mat_op_generic_state}): }
The rest of this subsubsection calculates some inner products of Marolf-Maxfield states and canonically quantised states perturbatively by the Kontsevich matrix model, and shows that the results here are consistent with recursion relations in Sec. \ref{sec:recursion}. 

\begin{figure}
    \centering
    \begin{tikzpicture}
        \begin{scope}
            \draw (1,1.3) -- (1,0.2) -- (1.6,0.2) -- (1.6,1.3) -- (0.2,1.3) -- (0.2,1) -- (0.8,1) -- (0.8,1.3) ;
            \draw (1,1.5) -- (1,2) -- (-0.8,2) -- (-0.8,0) -- (1.8,0) -- (1.8,1.5) -- (0,1.5) -- (0,0.2) -- (-0.6,0.2) -- (-0.6,1.8) -- (0.8,1.8) -- (0.8,1.5) ;
            \draw[dashed] (0.2,0.2) -- (0.8,0.2) -- (0.8,0.8) -- (0.2,0.8) -- (0.2,0.2) ;
        \end{scope}
        \begin{scope}[shift = {(2.8,0)}]
            \draw[dashed] (0.2,0.2) -- (0.8,0.2) -- (0.8,0.8) -- (0.2,0.8) -- (0.2,0.2) ;
            \draw (1.6,0.8) -- (1,0.8) -- (1,0.2) -- (1.6, 0.2) -- (1.6,1.6) -- (0.2,1.6) -- (0.2, 1) -- (1.6, 1);
            \draw (1.8, 0.8) -- (2.6,0.8) -- (2.6,1.8) -- (0, 1.8) -- (0,0) -- (1.8, 0) -- (1.8, 1.6) -- (2.4, 1.6) -- (2.4 , 1) -- (1.8, 1) ; 
        \end{scope}
        \begin{scope}[shift = {(6.2,0)}]
            \draw[dashed] (0.2,0.2) -- (0.8,0.2) -- (0.8,0.8) -- (0.2,0.8) -- (0.2,0.2) ;
            \draw (1.6,1.6) -- (1.6,0.2) -- (1, 0.2) -- (1,1) -- (0.2, 1) -- (0.2, 1.6) -- (2.4,1.6) -- (2.4, 0.2) -- (1.8, 0.2) -- (1.8,1.6) ;
            \draw (1.6,1.8) -- (1.6,2.4) -- (0.2, 2.4) -- (0.2, 1.8) -- (2.6, 1.8) -- (2.6, 0) -- (0,0) -- (0, 2.6) -- (1.8, 2.6) -- (1.8,1.8) ; 
        \end{scope}
        \begin{scope}[shift = {(9.6,0)}]
            \draw[dashed] (0.2,0.2) -- (0.8,0.2) -- (0.8,0.8) -- (0.2,0.8) -- (0.2,0.2) ;
            \draw (2.4, 1) -- (1.8,1) -- (1.8, 1.6) -- (2.4, 1.6) --(2.4, 0.2) -- (1.8, 0.2) -- (1.8, 0.8) -- (2.4, 0.8) ;
            \draw (2.6, 1) -- (3.2,1) -- (3.2, 1.6) -- (2.6,1.6) -- (2.6,0) -- (1.6,0) -- (1.6,1.6) -- (0.2, 1.6) -- (0.2,1) -- (1,1) -- (1,0) -- (0,0) -- (0,1.8) -- (3.4,1.8) -- (3.4,0.8) -- (2.6,0.8);
        \end{scope}
    \end{tikzpicture}
    \caption{The four graphs in \cite{plateau} are shown schematically. The min-cut boundaries have four, three, two, and one vertices (vertex), respectively (although they are all plotted as squares here). }
    \label{fig:1min_1resol_genus-1}
\end{figure}
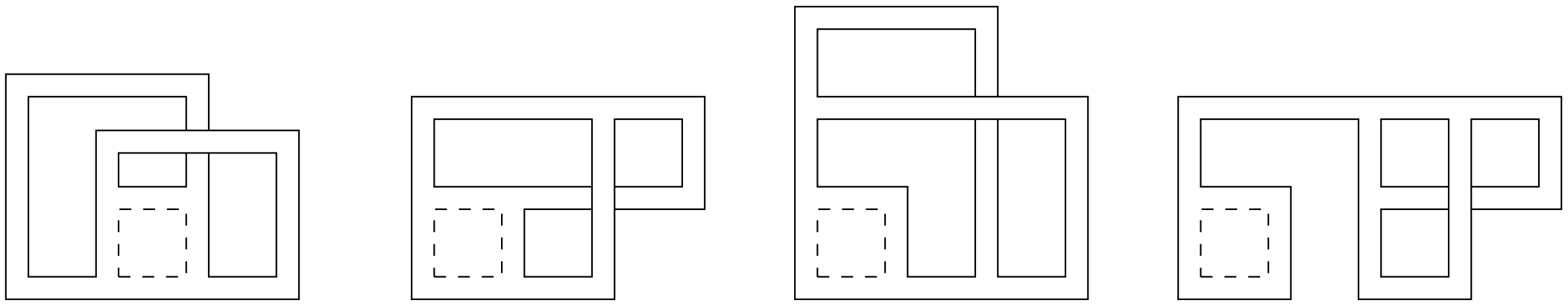

The first example calculates the leading two orders of $\braket{\min(b_1,b_2)|\det(E-H)}$ ($E = -z^2$)  by the Kontsevich matrix model. After proper normalisation (with respect to the Gaussian propagator):
\begin{itemize}
    \item The leading order is $\frac{e^{-(b_1 + b_2) z}}{b_1 b_2}$, which matches the expectation of
    \begin{align}
        \braket{\min(b_1,b_2)|\det(E-H)} & \supset \bra{\min(b_1,b_2)} \frac{1}{2} \ket{\text{Tr}\ln(E - H) \text{Tr}\ln(E-H)} \\ 
        & \supset \int_0^{+\infty} db_1' \int_0^{+\infty} db_2' \; \frac{(-1)^2}{2} \mathrm{e}^{-(b_1 '+ b_2')z} \braket{\min(b_1,b_2)|b_1',b_2'}
    \end{align}
    $\braket{\min(b_1,b_2)|b_1',b_2'} \supset \delta(b_1 - b_1') \delta(b_2 - b_2') + \delta(b_1 - b_2') \delta(b_2 - b_1')$ is the cylinder contributions.  
    \item Subleading order: $\mathrm{e}^{-S_0} \frac{-1}{2z} \mathrm{e}^{-(b_1 + b_2)z}$. It matches:
    \begin{align}
        \braket{\min(b_1,b_2) | \det(E - H)} & \supset \braket{\min(b_1,b_2)| \text{Tr}\ln(E-H)} \\
        & \supset (-1) \int_0^{+\infty} db\; \mathrm{e}^{-b z} \braket{\min(b_1,b_2)|b}
    \end{align}
    In the second example, the leading order of the Mirzakhani volume $\braket{\min(b_1,b_2)|b}$ is $\mathrm{e}^{-S_{\text{JT}}}\theta(b-b_1-b_2)$. Recall that $S_{\text{JT}} = S_0  + \ln 2$, and the matrix integral result matches the JT expectation again. 
    \item The $\braket{\min(b_1,b_2,b_3)|b_0}$ in Sec. \ref{sec:recursion} can be calculated by studying graphs in Fig. \ref{fig:ribbon_3min_1resol}. Two types of graphs contribute. In units of $\mathrm{e}^{-2S_{\text{JT}}}$, 
\begin{align}
    \text{The first type: } & \quad \frac{1}{2 z^3 (w+z_1)(w+z_2)(w+z_3)} \\
    \text{The second type: } & \quad \frac{1}{(w_1 + z)(w_2 + z)(w_3 + z) z^2} \bigg[ \frac{1}{w_1 + z} + \frac{1}{w_2 + z} + \frac{1}{w_3 + z} \bigg]
\end{align}
 
Combine them and take the inverse Laplace transform from $(w_1,w_2,w_3,z)$ to $(b_1,b_2,b_3,b_0)$,
\begin{equation}
    \frac{\theta(b_0 - b_1 - b_2 - b_3)}{2} \Big[ b_0^2 - (b_1 + b_2 + b_3)^2 \Big] \; \theta(b_1) \, \theta(b_2) \, \theta(b_3)
\end{equation}
It matches the recursion method in the long-time limit. 

\begin{figure}
    \centering
    \begin{tikzpicture}[every node/.style={inner sep=0pt, outer sep=0pt},
    diagram/.style={shift={(#1, 0)}}]
        \begin{scope}[diagram = {1}]
            \draw ($(0,0)$) -- ($(6,0)$) -- ($(6,2)$) -- ($(4,2)$) -- ($(4,0.2)$) -- ($(3.1,0.2)$) -- ($(3.1,2.5)$) -- ($(4,2.5)$) -- ($(4,4.5)$) -- ($(2,4.5)$) -- ($(2,2.5)$) -- ($(2.9,2.5)$) -- ($(2.9,0.2)$) -- ($(2,0.2)$) -- ($(2,2)$) -- ($(0,2)$) -- ($(0,0)$) ; % The outer solid boundary.
            \draw[dashed] ($(0.2,0.2)$) -- ($(1.8,0.2)$) -- ($(1.8,1.8)$) -- ($(0.2,1.8)$) -- ($(0.2,0.2)$) ; % The left one.
            \draw[dashed] ($(4.2,0.2)$) -- ($(5.8,0.2)$) -- ($(5.8,1.8)$) -- ($(4.2,1.8)$) -- ($(4.2,0.2)$) ; % The right one. 
            \draw[dashed] ($(2.2,2.7)$) -- ($(3.8,2.7)$) -- ($(3.8,4.3)$) -- ($(2.2,4.3)$) -- ($(2.2,2.7)$) ;
        \end{scope}

        \begin{scope}[diagram = {9}]
            \draw ($(0,0)$) -- ($(5,0)$) -- ($(5,2)$) -- ($(3,2)$) -- ($(3,0.2)$) -- ($(2,0.2)$) -- ($(2,2)$) -- ($(0.2,2)$) -- ($(0.2,3)$) -- ($(2,3)$) -- ($(2,5)$) -- ($(0,5)$) -- ($(0,0)$) ;
            \draw[dashed] ($(0.2,0.2)$) -- ($(1.8,0.2)$) -- ($(1.8,1.8)$) -- ($(0.2,1.8)$) -- ($(0.2,0.2)$) ; % Lower left. 
            \draw[dashed] ($(3.2,0.2)$) -- ($(4.8,0.2)$) -- ($(4.8,1.8)$) -- ($(3.2,1.8)$) -- ($(3.2,0.2)$) ; % Right.
            \draw[dashed] ($(0.2,3.2)$) -- ($(0.2,4.8)$) -- ($(1.8,4.8)$) -- ($(1.8,3.2)$) -- ($(0.2,3.2)$) ; % Upper
        \end{scope}
    \end{tikzpicture}
    \caption{Two types of diagrams contribute to $\braket{\min(b_1,b_2,b_3)|b_0}_0$. Dashed lines are min-cut boundaries. All ways of assigning min-cut lengths to these dashed lines should be taken into account. Specifically, the left graph can appear in two ``chiralities".}
    \label{fig:ribbon_3min_1resol}
\end{figure}
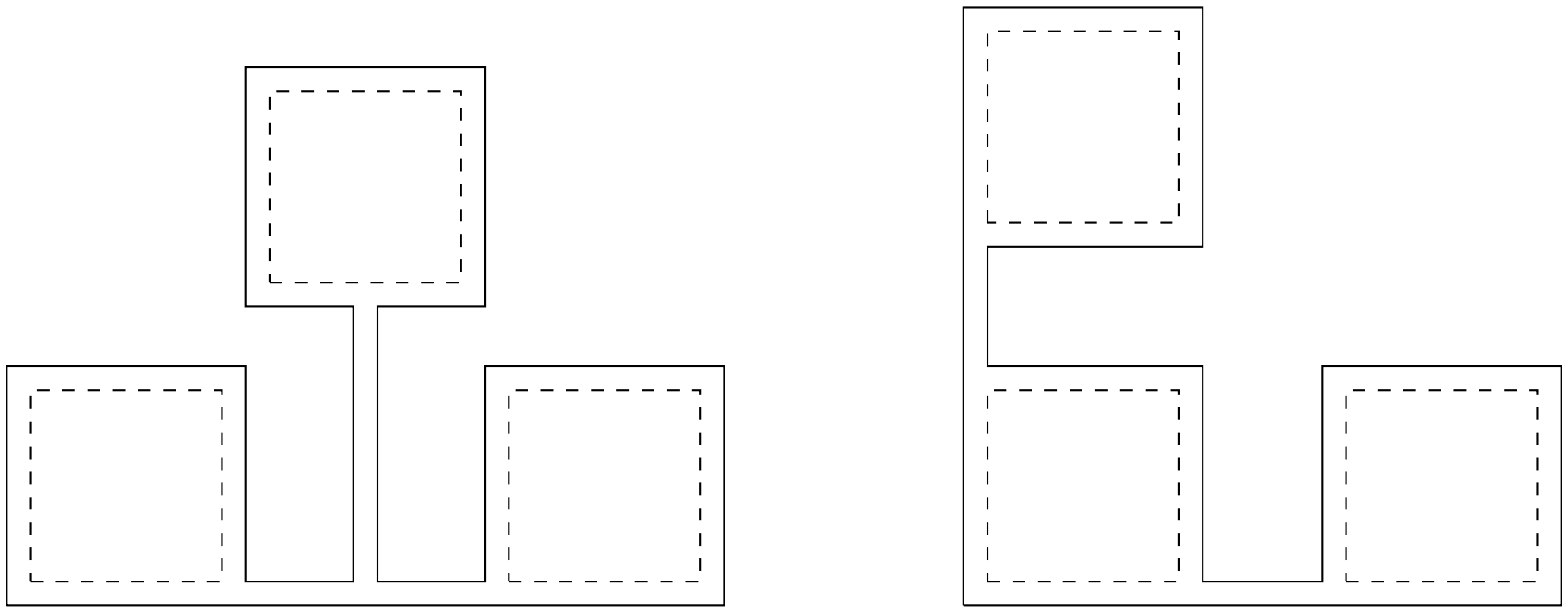
\item $\braket{b_1|\min(b_2)}_1$. Ribbon graphs contributing are (5,0), (4,0), (3,0), and (2,0) graphs in \cite{plateau} (see also Fig. \ref{fig:1min_1resol_genus-1}). The graphs sum up to:
\begin{equation}
    \mathrm{e}^{-2S_{\text{JT}}} \frac{ 3w^3 + 12 w^2 z + 19 w z^2 + 16 z^3 }{24 \, z^5 (w+z)^4}
\end{equation}
    This result is also confirmed by super Kontsevich model calculations in Sec. \ref{sec:super_Kont}. Its inverse Laplace transform $(z,w)$ to $(b_1,b_2)$ is:
\begin{equation}
    \mathrm{e}^{-2S_{\text{JT}}} \, \frac{b_1^4 + 2 \, b_1^2 \, b_2^2 -3 b_2^4}{192} \, \theta(b_1 - b_2)
\end{equation}
    This matches the long-time limit of the recursion result (Sec \ref{sec:recursion}),
\begin{equation}
     e^{-2S_{\text{JT}}} \theta(b_1 - b_2) \Big( V_{1,2}(b_1,b_2) - \frac{1}{48}b_2^4 \Big)
\end{equation}
\end{itemize}

\textbf{Comments:}
\begin{itemize}
    \item Multi-trace operators are natural insertions for any matrix model. The proposal in this paper assigns physical meanings to multi-trace operators in Kontsevich matrix integrals. A bulk state corresponds to a multi-trace expression \footnote{It can be inserted into Kontsevich matrix model of all $Q$.}.
    \item When calculating partition functions of Kontsevich models, ribbon graphs involve factors like $ \frac{1}{z_a +z_b}$ from the propagators. Apparently there are poles at $z_a = -z_b$. Summing over all graphs for asymptotic boundaries, many of these apparent poles cancel (they are spurious poles) and in the final expression of $\tilde{V}_{g,n}^{\text{Airy}}(z_1,...,z_n)$, the remaining poles are $z_a = 0$, as reviewed in \cite{Counting_Surfaces}. This is related to the polynomial dependence of the volumes. In the min-cut prescription, one does not sum over all diagrams and thus the poles are not perfectly cancelled. Pole structures are modified, which are expected to give rise to Heaviside $\theta$ functions after inverse Laplace transformation. 
\end{itemize}

\subsection{The Map is Isometric}
\label{subsec:isometry_by_Kont}
Sec. \ref{subsec:min-cut_operator} defines non-perturbatively min-cut operators, and inner products of canonically quantised states and Marolf-Maxfield states. This subsection shows that \textit{the} non-perturbative min-cut is non-perturbatively an isometry.

The logic is as follows. There are two methods to calculate a correlator of $Q_1 + Q_2$ determinants:
\begin{enumerate}
    \item By a $(Q_1 + Q_2)$ Kontsevich matrix integral.
    \item View it as the inner product of a $Q_1$-determinant state and a $Q_2$-determinant state. Both states can be expanded in the bulk basis, as in (\ref{eq:bdry_expanded_by_bulk}). The coefficients of the expansion will be calculated by the Kontsevich model with min-cut operator insertions.
\end{enumerate}

The energies will be denoted $(E_1,...,E_{Q_1},E'_1,...,E'_{Q_2})$. For simplicity (to avoid unnecessary discussions of complex conjugates), they will be taken as real. 

\subsubsection{Method 1}
The indicated observable is calculated by:
\begin{equation}
    \braket{\det(E_1 - H)...\det(E'_{Q_2} - H)} = \int dM \, \mathrm{e}^{\mathrm{i} \mathrm{e}^{S_0}\, \text{Tr}(\frac{1}{3}M^3 - \mathcal{E} M )}
\end{equation}
where
\begin{equation}
    M = \begin{pmatrix}
        M_1 & M_{12} \\
        M_{21} & M_2
    \end{pmatrix} \;, \quad 
    \mathcal{E} = \begin{pmatrix}
        \mathcal{E}_1 &    \\
              & \mathcal{E}_2
    \end{pmatrix} = \text{diag}(E_1,...,E_{Q_1},E_1',...,E'_{Q_2})
\end{equation}
Here $M_1$ and $\mathcal{E}_1$ are $Q_1 \times Q_1$ matrices while $M_2$ and $\mathcal{E}_2$ are $Q_2 \times Q_2$ matrices.

$M_{12}$ and $M_{21}$ can be integrated out:
\begin{equation}
    \sim \int dM_1\,dM_2 \, \det \Big(\frac{\mathrm{i}}{M_1 \otimes \mathbb{I} + \mathbb{I} \otimes M_2} \Big) \, \mathrm{e}^{\mathrm{i} \mathrm{e}^{S_0}\, \text{Tr}\Big(\frac{1}{3}\big( M_1^3 + M_2^3 \big) - \mathcal{E}_1 M_1  - \mathcal{E}_2 M_2 \Big)}
\end{equation}
The two $\mathbb{I}$'s are respectively $Q_1 \times Q_1$ and $Q_2 \times Q_2$.

\subsubsection{Method 2}
More precisely,  (\ref{eq:identity_min-cuts}) is \footnote{The $\frac{1}{n!}$ follows from the normalisation for symmetric product states. It compensates for over-counting: for two ribbon graphs calculating $\braket{Z_1|\min}$ and $\braket{\min|Z_2}$ respectively, if the min-cut has $n$ connected components $\min(b_1,...,b_n)$, there are $n!$ different ways of glueing the two graphs. On the other hand, in the graph for $\braket{Z_1|\min(b_1,...,b_n)}$, there are $n$ (future) min-cut boundaries, and there are $n!$ ways of assigning $b_i$'s to these min-cut boundaries on the graph. Likewise, $n!$ for the graph for $\braket{\min(b_1,...,b_n)|Z_2}$. When $b_i$'s on the first are glued to $b_2$'s on the other, there are apparently $(n!)^2$ cases. This is an over-counting. The over-counting comes from permutation: when one applies the same permutation assignations of $b_i$'s to the two graphs, after glueing it gives the same resulting graph for $\braket{Z_1 | Z_2}$. This ``global" permutation group should be divided out. }:
\begin{equation}
    \mathbb{I} = \sum_{n=0}^{+\infty} \frac{1}{n!} \int_{\mathbb{R}^n_{>0}} db_1 ...db_n \;b_1...b_n \ket{\min(b_1,...,b_n)} \bra{\min(b_1,...,b_n)}
\end{equation}
Insert this identity into $\braket{det(E_1 - H)...\det(E_{Q_1} - H) | \det(E'_1 - H) ... \det(E'_{Q_2} - H) }$.

$\braket{\min(b_1,...,b_n) | \det(E'_1 - H) ... \det(E'_{Q_2} - H) }$ equals:
\begin{equation}
     (-1)^n \int dM_2 \prod_{i=1}^{n} \frac{\text{Tr}(\mathrm{e}^{\mathrm{i} b_i M_2})}{b_i} \; \mathrm{e}^{\mathrm{i} \mathrm{e}^{S_0}\, \text{Tr}(\frac{1}{3}M_2^3 - \mathcal{E} M_2 )}
\end{equation}
Similarly, $\braket{\det(E_1 - H) ... \det(E_{Q_1} - H) | \min(b_1,...,b_n) }$ equals \footnote{In principle, one should conjugate the expression. Yet, that can be offset by replacing $M_1$ by $(-M_1)$.}:
\begin{equation}
    (-1)^n \int dM_1 \prod_{i=1}^{n} \frac{\text{Tr}(\mathrm{e}^{\mathrm{i} b_i M_1})}{b_i}\; \mathrm{e}^{\mathrm{i} \mathrm{e}^{S_0}\, \text{Tr}(\frac{1}{3}M_1^3 - \mathcal{E}_1 M_1 )}
\end{equation}
The focus below is on the operator insertion. The Airy weight $\mathrm{e}^{\mathrm{i} \mathrm{e}^{S_0}\, \text{Tr}(\frac{1}{3}M^3 - \mathcal{E}_1 M )}$ will not play a role here. 

Consider integration over $b_i$ first. 
\begin{equation}
    \text{Tr}(\mathrm{e}^{\mathrm{i}b_i M_1}) \text{Tr}(\mathrm{e}^{\mathrm{i}b_i M_2}) = \text{Tr}(\mathrm{e}^{\mathrm{i}b_i M_1} \otimes \mathrm{e}^{\mathrm{i}b_i M_2} ) = \text{Tr}\Big( \mathrm{e}^{\mathrm{i}b_i(M_1 \otimes \mathbb{I} + \mathbb{I} \otimes M_2 )} \Big)
\end{equation}
\begin{align}
    \int_{0^+}^{+\infty} db_i \, \frac{1}{b_i} \text{Tr}\Big( \mathrm{e}^{\mathrm{i}b_i(M_1 \otimes \mathbb{I} + \mathbb{I} \otimes M_2 )} \Big) \sim & \text{Tr} \Big( \ln \frac{\mathrm{i}}{M_1 \otimes \mathbb{I} + \mathbb{I} \otimes M_2} \Big) \\
    = & \ln \det\Big( \frac{\mathrm{i}}{M_1 \otimes \mathbb{I} + \mathbb{I} \otimes M_2} \Big)
\end{align}
``$\sim$" is used because regulators are used \footnote{On the $b\to 0^+$ side, one needs a regulator, the same as the one introduced for the cylinder diagram before. As for $b \to +\infty$, one understanding is: the saddle point for $M$ is $\mathrm{i}Z$, around which the $b$ integral can be done. }. This calculation applies to all $b$ integrals. 

Then sum over $n$:
\begin{align}
    & \sum_{n=0}^{+\infty} (-1)^n \frac{1}{n!} (-1)^n \bigg[ \ln \det\Big( \frac{\mathrm{i}}{M_1 \otimes \mathbb{I} + \mathbb{I} \otimes M_2} \Big) \bigg]^n \\
    = & \det \Big(\frac{\mathrm{i}}{M_1 \otimes \mathbb{I} + \mathbb{I} \otimes M_2} \Big)
\end{align}
This operator insertion is the same as that in method 1. Isometry is thus proved. 

Later in Sec. (\ref{subsec:isomorphism_no_null}), arguments that the map is indeed an isomorphism are given. Before that,  properties of the proposal here are discussed.

\subsection{Observables}
This subsection studies min-cut observables in the Marolf-Maxfield basis, and also Marolf-Maxfield observables in the canonical basis. The latter class of observables provides evidence that the transition matrix from the $\alpha$-basis to the canonically quantised basis is not diagonal \footnote{Sec. \ref{subsec:isomorphism_no_null}  argues that the min-cut map is an isomorphism, and thus the two bases span the same Hilbert space.}. Whether these observables are accessible to a bulk observer depends on the specific definition of an ``observer".

\subsubsection{Some \textit{Bulk} Observables}
In Sec. \ref{subsec:isomorphism_no_null}, the min-cut map will be further shown to be an isomorphism. In other words, the bulk Hilbert space is rightly the boundary Hilbert space, and all bulk observables can be expressed as boundary observables. The former are still interesting since some operators are naturally defined in the bulk.

For example, $\hat{n}$ is an operator counting the number of connected components of the bulk state. $\bra{\det(E_1 - H)} \hat{n} \ket{\det(E_2 - H)}$ equals
\begin{equation}
     \int dx \, dy \, \mathcal{O}(x,y)  \exp\Big\{ \mathrm{e}^{S_0}\big[ \frac{\mathrm{i}}{3} x^3 - \mathrm{i}E_1 x + \frac{\mathrm{i}}{3} y^3 - \mathrm{i} E_2 y \big] \Big\}
\end{equation}
where
\begin{equation}
    \mathcal{O}(x,y) = \frac{ \ln\big( \frac{\mathrm{i}}{x+y} \big)}{- \mathrm{i}x -\mathrm{i}y}
\end{equation}

$\hat{l}$ is an operator that measures the total length of the bulk state. In the sector of $n$ connected components, 
\begin{equation}
    \hat{l} = \hat{b}_1 + ... + \hat{b}_n
\end{equation}
$\bra{\det(E_1 - H)} \hat{l} \ket{\det(E_2 - H)}$ equals,
\begin{equation}
    \int dx\,dy\, \frac{\mathrm{i}}{x+y} \, \mathrm{e}^{ \mathrm{e}^{S_0}\big[ \frac{\mathrm{i}}{3} x^3 - z_1 x^2 + \frac{\mathrm{i}}{3} y^3 - z_2 y^2 \big]}
\end{equation}

\subsubsection{Matrix Elements of a Determinant Operator}
\label{subsec:mat_ele_det}

A closed-form expression for $\braket{\min|\det}$ has been proposed. This subsection is devoted to an expression for $\braket{\min|\det|\min}$. It is merely a combinatorial problem. 

In the analysis of $\braket{\min|\det}$, there are two groups of boundaries:
\begin{itemize}
    \item The first group stands for the ``min" part. They are introduced by multi-trace operator insertions. They cannot be adjacent to each other.
    \item The second group stands for the ``det" part. They come from Feynman rules of the Kontsevich model. They can be adjacent to each other. The two groups of boundaries can be adjacent to each other.
\end{itemize}

As for $\braket{\min|\det|\min}$, boundaries are divided into three groups. Group one and group three correspond to the bra ``min" and the ket ``min" respectively, while group two still corresponds to ``$\det$". A boundary in group one (three) cannot be adjacent to any other boundary in group one (three). However, boundaries in group one can be adjacent to boundaries in group three. 

The imposition of these conditions is illustrated through the example of both bra and ket ``min" consist of one connected component only. In other words, 
\begin{equation}
    \int_{c-i\infty}^{c+i\infty} db_1 \int_{c' - i\infty}^{c'+i\infty} db_2 \, \mathrm{e}^{b_1 w_1 + b_2 w_2} \braket{\min(b_1)| \det(-z^2_1 - H)... \det(-z^2_Q - H)|\min(b_2)}
\end{equation}

It is calculated by a \textit{modified} $Q$-dimensional Kontsevich model (of the $Q\times Q$ matrix $M$). The original min-cut operator is $\text{Tr}\ln(w + \Lambda - \mathrm{i}M)$. Now,
\begin{align}
    \text{ket min-cut: } & \text{Tr} \ln\Big( w_2 + Z -\mathrm{i}(M+B) \Big) \\
    \text{bra min-cut: } & \text{Tr} \ln\Big( w_1 + Z -\mathrm{i}(M+B^{\dagger}) \Big)
\end{align}
\textbf{Reminder: }
The factor of $\mathrm{i}$  is not ``conjugated" from the ket to the bra. When linear combinations of min-cut states are nonetheless studied, the combination coefficients ought to be ``conjugated" to make a bra state.

$B$ and $B^{\dagger}$ are also $Q\times Q$ matrices with a Gaussian weight. The two-point function of the Gaussian weight is:
\begin{equation}
    \wick{\c B_{ij} \c B^{\dagger}_{kl}} = e^{-S_0} \frac{\delta_{il} \delta_{jk}}{w_1 + w_2} 
    \label{eq:B_B^dagger_2pt}
\end{equation}

This Gaussian two-point function allows the ket boundary to be adjacent to the bra boundary. 

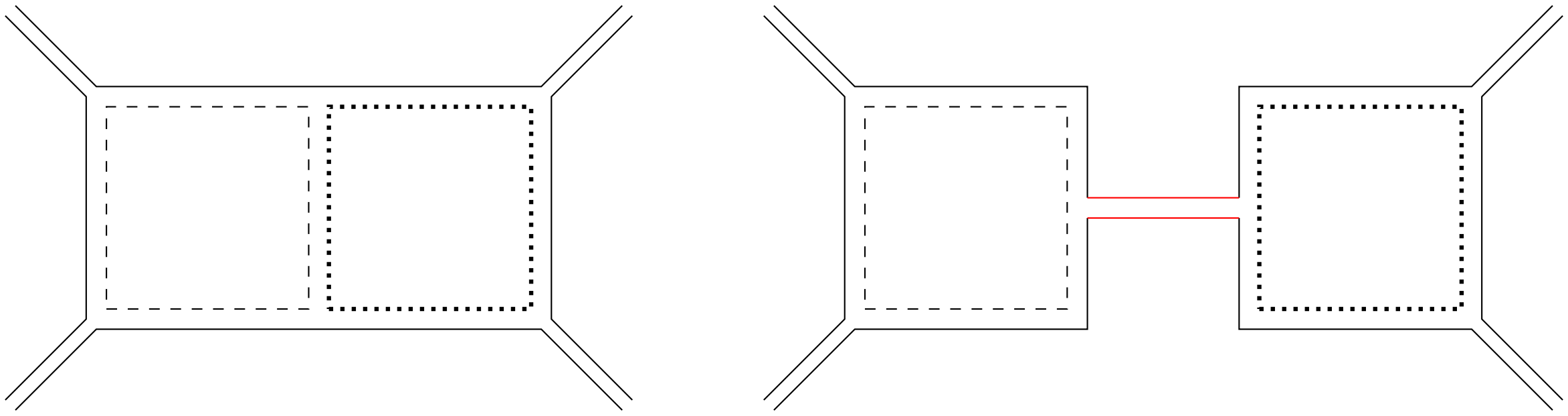
\begin{figure}[!ht]
    \centering
    \begin{tikzpicture}[every node/.style={inner sep=0pt, outer sep=0pt},
    diagram/.style={shift={(#1, 0)}}]
    % The first diagram. Two min-cut boundaries are adjacent.
    \begin{scope}[diagram = {1}]
    % Firstly, draw the determinant boundaries. 
        \draw ($(0.1,0)$) -- ($(0.9,0.8)$) -- ($(5.3,0.8)$) -- ($(6.1,0)$) ;
        \draw ($(0,0.1)$) -- ($(0.8,0.9)$) -- ($(0.8,3.1)$) -- ($(0,3.9)$) ;
        \draw ($(0.1,4)$) -- ($(0.9,3.2)$) -- ($(5.3,3.2)$) -- ($(6.1,4)$) ;
        \draw ($(6.2,3.9)$) -- ($(5.4,3.1)$) -- ($(5.4,0.9)$) -- ($(6.2,0.1)$) ;
    % Then, draw the two min-cut boundaries (as dashed and dotted lines).     
        \draw[dashed] ($(1,1)$) -- ($(3,1)$) -- ($(3,3)$) -- ($(1,3)$) -- ($(1,1)$) ;
        \draw[dotted, very thick] ($(3.2,1)$) -- ($(5.2,1)$) -- ($(5.2,3)$) -- ($(3.2,3)$) -- ($(3.2,1)$) ;
    \end{scope}
    
    % The second diagram. Two min-cut 
    \begin{scope}[diagram = {8.5}]
        %Draw the determinant boundaries.
        \draw ($(0.1,0)$) -- ($(0.9,0.8)$) -- ($(3.2,0.8)$) -- ($(3.2,1.9)$) ;  % Lower left
        \draw ($(4.7,1.9)$) -- ($(4.7,0.8)$) -- ($(7,0.8)$) -- ($(7.8,0)$) ;    % Lower right
        \draw ($(7.9,0.1)$) -- ($(7.1,0.9)$) -- ($(7.1,3.1)$) -- ($(7.9,3.9)$) ;    % Right
        \draw ($(7.8,4)$) -- ($(7,3.2)$) -- ($(4.7,3.2)$) -- ($(4.7,2.1)$) ;    % 
        \draw ($(3.2,2.1)$) -- ($(3.2,3.2)$) -- ($(0.9,3.2)$) -- ($(0.1,4)$) ;
        \draw ($(0,3.9)$) -- ($(0.8,3.1)$) -- ($(0.8,0.9)$) -- ($(0,0.1)$) ;
        %Draw the dual channel (the red one).
        \draw[red] ($(3.2,1.9)$) -- ($(4.7,1.9)$) ;
        \draw[red] ($(3.2,2.1)$) -- ($(4.7,2.1)$) ;
        %Draw the two min-cut boundaries.
        \draw[dashed] ($(1,1)$) -- ($(3,1)$) -- ($(3,3)$) -- ($(1,3)$) -- ($(1,1)$) ;
        \draw[dotted, very thick] ($(4.9,1)$) -- ($(6.9,1)$) -- ($(6.9,3)$) -- ($(4.9,3)$) -- ($(4.9,1)$) ;
    \end{scope}
    \end{tikzpicture}
    \caption{Solid lines stand for determinant boundaries, while the dashed line for the bra min-cut and the dotted line for the ket min-cut. In the left panel, the bra and ket boundaries meet in the middle. Applying graph dual to \textit{the} channel where bra and ket meets results in the right figure. The new channel obtained after graph dual is marked by red. }
    \label{fig:Adjacent_bra_ket_min}
\end{figure}
The left figure in Fig. \ref{fig:Adjacent_bra_ket_min}  is an example where the bra (dashed) boundary is partly adjacent to the ket (dotted) boundary. The right figure is related to the left by applying graph dual to the channel (edge) where bra and ket boundaries meet (whose dual is the red channel in the right figure). In the matrix model language, the red channel is the two-point propagator of $B B^{\dagger}$ (as before, a double solid line is the two-point propagator of $MM$, a solid-dashed line is the $\frac{1}{w_1 + \Lambda}$ propagator, and a solid-dotted line is the $\frac{1}{w_2 + \Lambda}$ propagator ). By choosing the $BB^{\dagger}$ two-point function to be (\ref{eq:B_B^dagger_2pt}), the right figure in Fig. \ref{fig:Adjacent_bra_ket_min} calculates the amplitude of the left figure in Fig. \ref{fig:Adjacent_bra_ket_min}. Such a two-point function can be realised by the Gaussian weight,
\begin{equation}
    \int dB \, dB^{\dagger} \, \exp\Big\{ -\mathrm{e}^{S_0} (w_1 + w_2)\text{Tr}\big(BB^{\dagger} \big) \Big\}
\end{equation}
The $B,B^{\dagger}$ integrals also depend on min-cut energies $w$. 

\textbf{Example: } As a simple check, consider the leading order of $\braket{\min(b_1)|\mathcal{O}(b)|\min(b_2)}$, which receives contributions from graphs with three boundaries. Take insertions:
\begin{equation}
    \text{Tr} \ln\Big( w_1 + Z -\mathrm{i}(M+B^{\dagger}) \Big) \, \text{Tr} \ln\Big( w_2 + Z -\mathrm{i}(M+B) \Big)
\end{equation}
For the purpose here, $Q=1$ is enough, and the leading contribution involving three boundaries is the Gaussian expectation value of:
\begin{equation}
    \bigg[ (-1) \frac{\mathrm{i} (M + B^{\dagger})}{w_1 +z} \bigg] \bigg[ (-1) \frac{\mathrm{i}(M + B)}{w_2 +z} \bigg] 
\end{equation}
It is two one-point insertions. Leading order of its expectation value is:
\begin{equation}
    -\mathrm{e}^{-S_0} \, \frac{1}{w_1 + z} \, \frac{1}{w_2 + z} \bigg[ \frac{1}{w_1 + w_2} + \frac{1}{z + z} \bigg]
\end{equation}
Inverse Laplace transform $\mathcal{L}^{-1} : (w_1,w_2,z) \mapsto (b_1,b_2,b)$:
\begin{equation}
   -\mathrm{e}^{-S_0} \bigg[ \frac{1}{2}\theta(b-|b_1-b_2|) \, \theta(b_1 + b_2 - b)+ \frac{1}{2} \theta(b-b_1-b_2) \bigg] = -\frac{\mathrm{e}^{-S_0}}{2} \theta(b-|b_1 - b_2|)
\end{equation}
\textbf{Comments: }
\begin{itemize}
    \item $\theta(b-|b_1 - b_2|) = \theta(b+b_1-b_2) \, \theta(b+b_2 -b_1)$.
    \item The minus sign arises because the \textbf{one} $b$ boundary from the Kontsevich model is related to a geodesic Marolf-Maxfield boundary by a sign. 
    \item $\frac{1}{2}$ is the factor between Airy volumes and long-time Weil-Petersson volumes. 
\end{itemize}

What will these auxiliary matrices $B,B^{\dagger}$ become when there are multiple boundaries in both the bra and the ket? Denote the bra boundaries $(\tilde{w}_1,...)$ and the ket boundaries $(w_1,...)$.

The scheme is not unique. In one natural generalisation, introduce one $B^{(\tilde{a}b)}$ auxiliary matrix for each pair $\tilde{a}b$, where $\tilde{a}$ is a bra boundary and $b$ is a ket boundary. As a result, the auxiliary Gaussian weight is:
\begin{equation}
    \int \prod_{a,\tilde{b}} \Big( dB^{(\tilde{a}b)} \, dB^{(\tilde{a}b) \dagger} \Big) \,\exp\Big\{ -\mathrm{e}^{S_0} \sum_{a,\tilde{b}}\Big[ (w_a + \tilde{w}_{\tilde{b}}) \text{Tr}\big( B^{(\tilde{a}b)} B^{(\tilde{a}b) \dagger} \big) \Big] \Big\}
\end{equation}
The ket insertion for a $w_b$ boundary is:
\begin{equation}
    \text{Tr} \ln\Big( w_b + Z - \mathrm{i}\big( M + \sum_{\tilde{a}} B^{(\tilde{a}b)} \big) \Big)
\end{equation}
Likewise, the bra insertion for a $\tilde{w}_{\tilde{a}}$ boundary is,
\begin{equation}
    \text{Tr} \ln \Big( \tilde{w}_{\tilde{a}} + Z - \mathrm{i} \big( M + \sum_b B^{(\tilde{a}b)\dagger} \big) \Big)
\end{equation}
\textbf{Comment: } When the ket state is $\ket{\text{HH}}$, the auxiliary $B$'s do not exist, and the expression for $\braket{\min|\det|\text{HH}} = \braket{\min|\det}$ is retrieved.

\subsubsection{Scattering Amplitudes of Canonical States}
\label{subsub:amplitude_canonical}
A further generalisation divides the (geodesic) boundaries into $n$ groups, and integrates over hyperbolic surfaces where each group of boundaries are min-cut in their own homology class. Such a quantity is called the $n$-point scattering amplitude of canonical states. Its details are not needed in this work.

\subsection{Evidence for Isomorphism}
\label{subsec:isomorphism_no_null}
This subsection takes an indirect approach using the Kontsevich matrix model to argue that the min-cut map is non-perturbatively an isomorphism.

Canonically quantised states (bulk states) orthogonal to all boundary (Marolf-Maxfield) states are known as orthogonal states. The zero vector ``$0$" is always a trivial orthogonal state. If there are no non-trivial orthogonal states, the isometric map is an isomorphism \footnote{Call the image of boundary states under the min-cut map $\mathcal{H}_{\text{b}}$ and the canonically quantised Hilbert space $\mathcal{H}_B$. Absence of orthogonal states means $(\mathcal{H}_b)^{\perp} = \{0\} = (\mathcal{H}_B)^{\perp} \Rightarrow \bar{\mathcal{H}_b} = \mathcal{H}_B$. The image of an isometric map is always closed, and thus $\mathcal{H}_b = \mathcal{H}_B$.}. This subsection argues for the non-existence of non-trivial orthogonal states. The subtleties will be mentioned along the way.

An orthogonal state must be trivial. The logic is:
\begin{enumerate}
    \item  $\bra{\text{det's}} \text{min}\rangle$ is studied. A canonically quantised (min-cut) state is represented by a multi-trace operator as in Eq. (\ref{eq:mat_op_generic_state}). For a non-trivial min-cut state, the coefficients $\{c_n\}$ cannot be zero for all $\vec{b}$ and all $n$. The number of traces equals the number of min-cut components, while the number of determinants sets the dimension of the Kontsevich matrix (say, $Q$). \footnote{Subtlety 1: If the number of min-cuts is infinite, this may break down. Subtlety 2: The set of multi-trace operators is larger than the set of normalisable min-cut states. This is justified because if non-trivial orthogonal states do not exist even in this larger family, they should not exist in the normalisable sub-family either. } 
\begin{equation}
    \int dM (\text{multi-trace}) \,\mathrm{e}^{\text{Tr}(\frac{\mathrm{i}}{3} M^3 - \mathrm{i} \mathcal{E} M )}
\end{equation}
    \item An orthogonal state is a multi-trace operator whose insertion into the Kontsevich matrix integral renders the integral zero for all energies $(E_1,...,E_Q)$ and all $Q$. There are two possibilities for the vanishing:
    \begin{itemize}
    \item the integrand vanishes identically,
    \item  although the integrand does not vanish, the integrated results are always zero (for all $Q$ and energies).
    \end{itemize}
    \item For a given $Q$, if the operator inserted is non-zero and yet the integrand is zero, the latter \textit{is} zero due to trace relations \footnote{A lightning review of trace relations. For finite-dimensional matrices, different multi-trace operators are not independent. For example, $2\text{Tr}(M^3) - 3 \text{Tr}(M) \text{Tr}(M^2) + (\text{Tr}(M))^3$ is identically zero for $Q=1,2$. There are no trace relations in the $Q\to +\infty$ limit. }. For the same operator (expression) for a large enough $Q$ , the integrand will no longer vanish. As a result, no non-trivial insertions can make the integrand vanish for all $Q$. 
    \item If the integrand does not vanish, the integral cannot be identically zero for all energies. Reason: it is an integral over the $Q \times Q$ matrix. The matrix integral can be split into integrations over eigenvalues, and over the angular orientation. The latter can be integrated out by Harish-Chandra-Itzykson-Zuber (HCIZ) formula. The integrals over the eigenvalues are essentially Fourier transforms. Fourier transform is an isomorphism, and does not transform a non-zero function to zero. Details will be revealed in App. \ref{app:contours}.
\end{enumerate}
% It is fair to mention that Harish-Chandra is \textit{one} mathematician. Itzykson and Zuber are \textit{two} physicists.

Point 3 invalidates possibility one, while point 4 invalidates possibility two. As a whole, they establish the non-existence of non-trivial orthogonal states, and provide evidence that the min-cut map is an isomorphism. 

There are technical subtleties regarding the infinite sum over $n$ and the infinite integration range over $b$'s in Eq. (\ref{eq:mat_op_generic_state}), and they are discussed heuristically in App. \ref{app:contours}. Even if one restricts attention to finite-trace operators, the discussions above are still informative. Penington and Witten conjectured isomorphism based on perturbative analyses \cite{Penington-Witten} : at the leading order of topological expansion, they are isomorphic, and perturbative corrections do not change this conclusion qualitatively. There remains room for significant non-perturbative corrections when number of connected components $Q$ is as large as $\mathrm{e}^{S_0}$, just like plateau of the spectral form factor starts at $t\sim \mathrm{e}^{S_0}$. In the discussions above, $S_0$ can be arbitrarily small, and thus study of finite-trace insertion suffices and topological expansions are re-summed as the matrix model. Were there any non-perturbative corrections changing this qualitative statement, they would be more non-perturbative than non-perturbative effects accounting for the plateau in spectral form factor. A superficial analogy is Poincar\'e time (recurrence) versus Heisenberg time (plateau). 

\section{The Super Kontsevich Model and Resolvents}
\label{sec:super_Kont}
% Some calculations are commented. 

The Kontsevich model calculates inner products between Marolf-Maxfield states and canonically quantised states. Marolf-Maxfield states are expressed in terms of determinants $\ket{\det(E_1 - H)...}$. This is inconvenient because a determinant necessarily involves an infinite number of boundaries, and it is better to study states like $\ket{\text{Tr}\frac{1}{E_1 - H}...}$ or $\ket{\text{Tr}\ln(E_1 - H)...}$ . The inner products of these states with canonically quantised states are calculated by ribbon graphs with fixed number of boundaries. This section explores a more systematic approach, the super Kontsevich model \cite{Chaos_book,JT_matrix_int,Quantum_Chaos_in_2d}.

The idea comes from the following identity relating a resolvent to determinants,
\begin{equation}
    R(E) = \text{Tr}\Big( \frac{1}{E-H} \Big) = \frac{\partial}{\partial E}\Big( \frac{\det(E-H)}{\det(E'-H)} \Big) \bigg\vert_{E' \to E}
\end{equation}
An $n$-point function of resolvents involves $n$ such ratios of determinants and $n$ first-order derivatives. $E'$ usually carries an infinitesimal imaginary part to render the denominator well-defined. This imaginary deviation will not matter in this section. The Kontsevich model calculates correlators of determinants, while the super Kontsevich model, whose essentials will be reviewed, calculates correlators of ratios of determinants. 

This section will explain using the Feynman rules of the supersymmetric model why
\begin{equation}
    \bigg\langle \frac{\det(E_1 - H)}{\det(E_1' - H)} \cdot \cdot \cdot  \frac{\det(E_Q- H)}{\det(E_Q' - H)}\bigg\rangle \to \text{const.} \;,\;\text{when } E_i' \to E_i
\end{equation}
Then, it explains why number of derivatives acting on the ratios equals number of boundaries in ribbon graphs. In the end, min-cut operators are introduced to the supersymmetric model. Some useful formulae can be found in App. \ref{app:subtleties} \footnote{Thanks to ChatGPT for suggestions and explanations.}.

\subsection{A Lightning Review of the Super Kontsevich Model}
This subsection reviews the super Kontsevich model. Derivation follows the integrate-in-and-out procedure as for the Kontsevich matrix model \cite{JT_matrix_int},
\begin{align}
    \det(E-H) & \propto \int \mathrm{d}\chi_i \mathrm{d}\bar{\chi}_i \; \mathrm{e}^{\sum_{ij} \bar{\chi}_i (E-H)_{ij} \chi_j } \;,\\
    \frac{1}{\det(E' - H)} & \propto \int \mathrm{d}\phi_i \mathrm{d}\bar{\phi}_i \; \mathrm{e}^{-\sum_{ij} \bar{\phi}_i (E'-H)_{ij} \phi_j } \\
    \bigg\langle\frac{\det(E-H)}{\det(E' - H)} \bigg\rangle & \propto \int \mathrm{d}H \, \mathrm{d}\chi_i \mathrm{d}\bar{\chi}_i \mathrm{d}\phi_i \mathrm{d}\bar{\phi}_i \, \mathrm{e}^{-\frac{2L}{a^2} \text{Tr}(H^2) + \sum_{ij} \bar{\chi}_i (E-H)_{ij} \chi_j -\sum_{ij} \bar{\phi}_i (E'-H)_{ij} \phi_j }
\end{align}
Summation over repeated indices will be implicit from now on. Integrate out $H$,
\begin{align}
    & \int \mathrm{d}\chi\, \mathrm{d}\bar{\chi}\, \mathrm{d}\phi \, \mathrm{d}\bar{\phi} \; \mathrm{e}^{E\bar{\chi}_i \chi_i - E'\bar{\phi}_i \phi_i + \frac{a^2}{8L} \text{Tr}(B^2)} \;,\\
    B_{ij} & = \chi_j \bar{\chi}_i + \phi_j \bar{\chi}_i  \\
    \text{Tr}(B^2) & = B_{ij} B_{ji} 
    % & = -\bar{\chi}_j \chi_j \bar{\chi}_i \chi_i + \bar{\phi}_j \chi_j \bar{\chi}_i \phi_i + \bar{\phi}_i \chi_i \bar{\chi}_j \phi_j + \bar{\phi}_j \phi_j \bar{\phi}_i \phi_i  \\
    = \text{Str}(\hat{S}) \;, \\
    \hat{S} & = \begin{pmatrix}
        \bar{\phi}_i \phi_i & \bar{\phi}_i \chi_i \\
        \bar{\chi}_i \chi_i & \bar{\chi}_i \chi_i
    \end{pmatrix}
\end{align}
$B$ is a $L\times L$ matrix while $\hat{S}$ is $2 \times 2$. The (super-)traces are implicitly adjusted to their dimensions. 

Then integrate in a super-matrix $S$,
\begin{align}
    S & = \begin{pmatrix}
        S^{(bb)} & S^{(bf)} \\
        S^{(fb)} & S^{(ff)}
    \end{pmatrix} \\
    \mathrm{e}^{\frac{a^2}{8L} \text{Str}(\hat{S}^2)} & \propto \int \mathrm{d}S \; \mathrm{e}^{-\frac{2L}{a^2} \text{Str}(S^2) + \text{Str}(S \hat{S}) }
\end{align}
$S^{(ff)}$, a c-number, is integrated along the imaginary axis. The $\phi$ and $\chi$ dependent part (different $i$ indices can be integrated independently) is:
\begin{align}
    & \int \mathrm{d}\chi \, \mathrm{d}\bar{\chi} \,\mathrm{d}\phi \, \mathrm{d}\bar{\phi} \,  \mathrm{e}^{(E-S^{(ff)})\bar{\chi} \chi - (E' - S^{(bb)})\bar{\phi} \phi + S^{(bf)} \bar{\chi} \phi - S^{(fb)} \bar{\phi} \chi } \\
    % = & \int \mathrm{d}\phi \, \mathrm{d}\bar{\phi} \, \mathrm{d}\chi \, \mathrm{d}\bar{\chi} \, \big( (E-S^{(ff)})\bar{\chi} \chi + \frac{1}{2}(S^{(bf)} \bar{\chi} \phi - S^{(fb)} \bar{\phi} \chi)^2 \big) \, \mathrm{e}^{-(E' - S^{(bb)})\bar{\phi}\phi} \\
    % = & \int d\phi \, d\bar{\phi} \, d\chi \, d\bar{\chi} \, \bar{\chi}\chi\, (E-S^{(ff)} + S^{(bf)} S^{(fb)} \phi \bar{\phi} ) \, \mathrm{e}^{-(E' - S^{(bb)})\bar{\phi}\phi} \\
    = & \int \mathrm{d}\phi \, \mathrm{d}\bar{\phi} \,(E - S^{(ff)} + S^{(bf)} S^{(fb)} \phi \bar{\phi} )\, \mathrm{e}^{-(E' - S^{(bb)})\bar{\phi}\phi} \\
    % \propto & \frac{E - S^{(ff)} - S^{(fb)} (E' - S^{(bb)})^{-1} S^{(bf)} }{E' - S^{(bb)}} \\
    \propto & \frac{1}{\text{Sdet}(\mathcal{E} - S)} = \exp\{ - \text{Str} \ln(\mathcal{E} - S) \}
\end{align}
$\mathcal{E}$ is defined as $\text{diag}(E',E)$. As a result, 
\begin{equation}
    \bigg\langle\frac{\det(E-H)}{\det(E' - H)} \bigg\rangle \propto \int \mathrm{d}S \exp\Big\{ -L \text{Str}\ln(\mathcal{E} - S) - \frac{2L}{a^2} \text{Str}(S^2) \Big\}
\end{equation}
Then take the double scaling limit as before. The derivation is parallel to that for bosonic matrices since the super-trace has the tracial property as a normal trace. After double scaling,
\begin{equation}
    \bigg\langle\frac{\det(E-H)}{\det(E' - H)} \bigg\rangle \propto \int \mathrm{d}S \, \exp\Big\{ \mathrm{e}^{S_0} \text{Str}\big( \frac{1}{3}S^3 + \mathcal{E}S \big)  \Big\}
\end{equation}
This result can be readily generalised to multiple determinants:
\begin{align}
    & \bigg\langle\frac{\det(E_1 -H) \det(E_2 -H)...\det(E_Q -H)}{\det(E'_1 - H)\det(E'_2 -H)... \det(E_P' -H)} \bigg\rangle \propto \int \mathrm{d}S \, \exp\Big\{ \mathrm{e}^{S_0} \text{Str}\big( \frac{1}{3}S^3 + \mathcal{E}S \big)  \Big\} \label{eq:super_Kont} \\
    & \mathcal{E} = \text{diag}(E'_1,...,E'_P,E_1,...,E_Q)
\end{align}
$S$ is $(P+Q)$-dimensional. The first $P$ dimensions are bosonic and the last $Q$ dimensions are fermionic. This is the super Kontsevich matrix model. The indices of the matrix $S$ are called flavours. Bosonic indices have $+1$ parity and fermionic indices have $(-1)$ parity. Parity of index $A$ is denoted $(-1)^{|A|}$. Parity of $M_{AB}$ is $(-1)^{|A| + |B|}$, and parity for product is just product of parities. When $P=0$, it reduces to the ordinary Kontsevich model. 

This section focusses on $Q=P$. While it is obvious from the left hand side that when $E'_i = E_i$, the result should be independent of $E_i$, it is an inspiring warm-up exercise to appreciate this fact perturbatively from the right-hand side using ribbon graphs.

\subsection{One Equals One}
This subsection will show that the super Kontsevich matrix model in Eq. (\ref{eq:super_Kont}) does not depend on the $E_i$'s when all $E'_i = E_i$ and $Q=P$ using ribbon graphs. Define $Z = \text{diag}(z_1,...,z_Q,z_1,...,z_Q)$ with $E_i = -z_i^2$ and $z_i > 0$. Expand $S$ around $-Z$,
\begin{align}
     & S = -Z + X \\
     & \int \mathrm{d}S \, \exp\Big\{\mathrm{e}^{S_0} \text{Str}\big( \frac{1}{3}S^3 + \mathcal{E}S \big)  \Big\}  = \int \mathrm{d}X \, \exp\Big\{ \text{Str}\big( \frac{1}{3}X^3 - ZX^2  + \frac{2}{3}Z^3 \big) \Big\}
     \label{eq:super_Kont_near_saddle}
\end{align}
When $E'_i = E_i$, the last term $\frac{2}{3}\text{Str}\big( Z^3 \big)$ vanishes. As in Kontsevich model, only propagators and three-point vertices show up in ribbon graphs, albeit with signs dependent on the bosonic or fermionic flavours of the ribbons. The alternating signs manage the cancellation leading to independence of $E_i$'s. 
\begin{align}
    \text{Propagator: } & \langle X_{AB} X_{CD} \rangle = e^{-S_0} (-1)^{|B|}\frac{\delta_{AD} \delta_{BC}}{z_A + z_B} \\
    \text{Vertex: } & \frac{1}{3} (-1)^{|A|} X_{AB} X_{BC} X_{CA} 
\end{align}

Now consider a pair of graphs:
\begin{itemize}
    \item Flavours of their boundaries have already been specified.
    \item They have the same graph structures except for the flavours.
    \item Except for one boundary, other boundaries have the same flavours in the two graphs.
    \item The flavour of the boundary that differs is bosonic $z_i'$ in the first graph and fermionic $z_i$ in the second, and thus $z_i' = z_i$. 
\end{itemize}
\begin{quotation}
    \textbf{Claim: } The two graphs cancel.

    \textbf{Comment: }The sum over all ribbon graphs with all possible flavours calculates perturbatively the super Kontsevich matrix integral. Since graphs cancel in pairs (the two graphs in each pair differ in the parity of one boundary), the final answer is a $Z$-independent constant. This constant corresponds to ``no ribbons" in the ribbon graph expansion. Incidentally, the claim above only applies to cancellation of graphs that are not cylinders, cancellation of cylinder graphs can be easily proved on its own.
\end{quotation}
Now it is about time to justify the claim. Suppose the boundary that differs is an $n$-gon, which in perturbation theory comes from:
\begin{equation}
    (-1)^{|A_1| + |A_2| + ... |A_n|}\big( X_{A_1 B_1} X_{B_1 C_1} X_{C_1 A_1} \big) \big( X_{A_2 B_2} X_{B_2 C_2} X_{C_2 A_2} \big)... \big( X_{A_n B_n} X_{B_n C_n} X_{C_n A_n} \big)
\end{equation}
In order to get an $n$-gon, one should glue:
\begin{itemize}
    \item $A_1$ to $A_2$, $A_2$ to $A_3$, ..., and $A_n$ to $A_1$.
    \item $C_1$ to $B_2$, $C_2$ to $B_3$,..., and $C_n$ to $B_1$.
\end{itemize}
The string of matrices is then simplified to:
\begin{equation}
    (-1)^{n|A|} \, \big( X_{A B_1} X_{B_1 B_2} X_{B_2 A} \big) \big( X_{A B_2} X_{B_2 B_3} X_{B_3 A} \big) ... \big( X_{A B_n} X_{B_n B_1} X_{B_1 A} \big)
\end{equation}
In graph 1, all the $A$'s equal $i$, while in graph 2, all the $A$'s equal $a$. Now compare the following two expressions:
\begin{align}
    \text{Graph 1: } & \big( X_{i B_1} X_{B_1 B_2} X_{B_2 i} \big) \big( X_{i B_2} X_{B_2 B_3} X_{B_3 i} \big) ... \big( X_{i B_n} X_{B_n B_1} X_{B_1 i} \big) \\
    \text{Graph 2: } & (-1)^n \big( X_{a B_1} X_{B_1 B_2} X_{B_2 a} \big) \big( X_{a B_2} X_{B_2 B_3} X_{B_3 a} \big) ... \big( X_{a B_n} X_{B_n B_1} X_{B_1 a} \big)
\end{align}
The propagators for $X_{B_{\alpha} A} X_{A B_{\alpha}}$ ($\alpha =1,2,...,n$) contribute $1$ for graph 1 and $(-1)^{n}$ for graph 2. This $(-1)^n$ factor cancel the $(-1)^n$ factor from vertex contributions above. In order to do this propagator contraction, one should move $X_{B_n A}$ from the end of the expression to the beginning, and these swaps of orders may lead to extra signs. It is the swap of  $X_AB_1 X_{B_1 B_2}... X_{AB_n}X_{B_n B_1}$ and  $X_{B_1 A}$. Both terms have parity $(-1)^{|B_1| + |A|}$ and thus the swap results in a sign factor $(-1)^{|B_1| + |A|}$. For graph 1, it is $(-1)^{|B_1|}$, while for graph 2, it is $(-1)^{|B_1| + 1}$. As a result, the two graphs differ by a sign, and thus cancel each other. 

One can check the cancellation in \textit{ladder} and \textit{dumbbell} graphs.
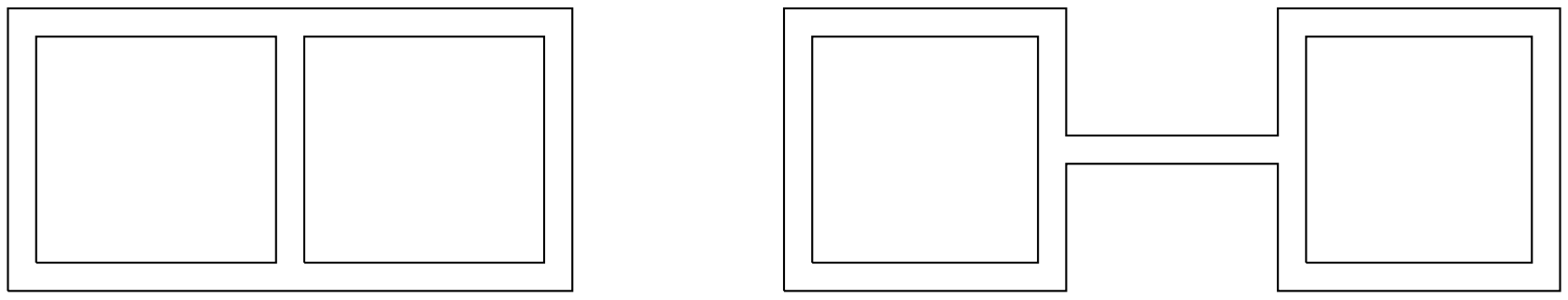
\begin{figure}[!ht]
    \centering
    \begin{tikzpicture}[every node/.style={inner sep=0pt, outer sep=0pt},
    diagram/.style={shift={(#1, 0)}}]
        % First Diagram
        \begin{scope}[diagram={1}]
            \draw ($(0,0)$) -- ($(4,0)$) -- ($(4,2)$) -- ($(0,2)$) -- ($(0,0)$) ;
            \draw ($(0.2,0.2)$) -- ($(1.9,0.2)$) -- ($(1.9,1.8)$) -- ($(0.2,1.8)$) -- ($(0.2,0.2)$) ;
            \draw ($(2.1,0.2)$) -- ($(3.8,0.2)$) -- ($(3.8,1.8)$) -- ($(2.1,1.8)$) -- ($(2.1,0.2)$);
        \end{scope}

        \begin{scope}[diagram={6.5}]
            \draw ($(0,0)$) -- ($(2,0)$) -- ($(2,0.9)$) -- ($(3.5,0.9)$) -- ($(3.5,0)$) -- ($(5.5,0)$) -- ($(5.5,2)$) -- ($(3.5,2)$) -- ($(3.5,1.1)$) -- ($(2,1.1)$) -- ($(2,2)$) -- ($(0,2)$) -- ($(0,0)$) ;
            \draw ($(0.2,0.2)$) -- ($(1.8,0.2)$) -- ($(1.8,1.8)$) -- ($(0.2,1.8)$) -- ($(0.2,0.2)$) ;
            \draw ($(3.7,0.2)$) -- ($((5.3,0.2)$) -- ($(5.3,1.8)$) -- ($(3.7,1.8)$) -- ($(3.7,0.2)$) ;
        \end{scope}
    \end{tikzpicture}
    \caption{Two ribbon graphs for a three-hole sphere are presented here. They will be called \textit{ladder} and \textit{dumbbell} respectively. The three boundaries of either graph will be referred to as \textit{left}, \textit{right} and \textit{outer}.}
    \label{fig:ribbon_three-hole}
\end{figure}

\subsection{Number of Derivatives Equals Number of Boundaries}
Last subsection explains constancy of $\frac{\det(E_1 - H) ... \det(E_Q - H)}{\det(E_1 - H)... \det(E_Q - H)}$ using ribbon graphs. This subsection explains another identity ($n\leq Q$) perturbatively using ribbon graphs.
\begin{align}
    \Bigg[ \partial_{E_1}...\partial_{E_n} \frac{\det(E_1 - H) ... \det(E_Q - H)}{\det(E'_1 - H) ... \det(E'_Q - H)}\Bigg]_{E'_i = E_i} = \text{Tr}\bigg( \frac{1}{E_1 - H} \bigg) \cdot\cdot\cdot \text{Tr}\bigg( \frac{1}{E_n - H} \bigg)
\end{align}
The energies $\{E_i\}$ are different to each other. Correlators with equal energies are obtained straightforwardly through continuation. As before, define:
\begin{equation}
    E_i = -z_i^2 \;,\quad E_i' = -z_i'^2 \;,\quad z_i>0 \;,\quad z_i' > 0
\end{equation}

Last subsection establishes the cancellation between bosonic and fermionic flavours when their energies are equal. Here, the derivatives are taken before energies are set equal. Derivatives act on fermionic flavours. This subsection expounds why such a quantity is calculated by ribbon graphs with $n$ boundaries (with $z_1,...,z_n$ respectively and thus just using Feynman rules of the ordinary Kontsevich model). As before, consider a pair of graphs differing only by the flavour of one boundary:  it is a bosonic boundary $z_i'$ in graph 1, and a fermionic boundary $z_i$ in graph 2.:
\begin{enumerate}
    \item When $z_i' = z_i$, the two graphs cancel.
    \item  Apply the derivative $\partial_{E_i} = -\frac{1}{2z_i} \partial_{z_i}$. Its action on graph 2 is non-zero, while its action on graph 1 vanishes.
    \item The derivative spoils the cancellation. 
    \item Graphs without $z_i$ boundaries vanish under the action of $\partial_{z_i}$. % They do not contribute when $\partial_{z_i}$ is present. 
\end{enumerate}
As a result, a $z_i$ boundary has to appear in the calculation when there is one $\partial_{z_i}$ operator. The full statement is stronger. 

Before diving in, note that the cancellation argument does not apply to disk or cylinder geometries because they are not given by ribbon graphs. Disk geometries are taken into account by $\frac{2}{3}\text{Str}(Z^3)$ in (\ref{eq:super_Kont_near_saddle}), while cylinder ones (to be precise, exponential of cylinders) are encoded in the unnormalised Gaussian integral \cite{JT_matrix_int}:
\begin{equation}
    \frac{\prod_{i,j} (z_i + z_j')}{\prod_{i,j} \sqrt{z_i+z_j} \; \prod_{i,j}\sqrt{z_i' + z_j'}}
\end{equation}
The perturbative expansion of the super Kontsevich model is:
\begin{equation}
    (\text{Disks})(\text{Cyl}) \big( 1 + \text{``ribbon graphs"} \big)
    \label{eq:disk_cyl_graph_schematic}
\end{equation}
The following statements can be easily verified. 
\begin{quotation}
    \textbf{Claim 1: } If there is one $\partial_{z_i}$ and it acts on disks or cylinders, there is no $\partial_{z_i}$ acting on the graphs to spoil the cancelling of ribbon graphs. Ribbon graphs with $z_i$ boundaries are cancelled by their fermionic partners.  

    \textbf{Claim 2: } $\frac{\partial}{\partial E_i} = \frac{-1}{2z_i} \frac{\partial}{\partial z_i}$ acting on ``Disks" outputs $(-\mathrm{e}^{S_0} \, z)$, the resolvent at disk level. 

    \textbf{Claim 3: } If there is only one $\partial_{z_i}$ acting on ``Cylinders", the expression vanishes because
    \begin{align}
        i \neq j : & \quad  \Bigg[\partial_{z_i} \bigg(\frac{(z_i + z_j')(z_j + z_i')}{\sqrt{z_i+z_j} \sqrt{z_j + z_i} \sqrt{z_i'+z_j'} \sqrt{z_j' + z_i'}} \bigg)\Bigg]_{z_i' = z_i,z_j '= z_j} = 0 \\
        i = j : & \quad \Bigg[ \partial_{z_i} \bigg( \frac{z_i + z_i'}{\sqrt{2 z_i} \sqrt{2 z_i'}} \bigg) \Bigg]_{z_i' = z_i,z_j '= z_j} = 0
    \end{align}

    \textbf{Claim 4: } When two derivatives act on ``Cylinders",
    \begin{equation}
        i \neq j: \quad \Bigg[ \frac{(-1)^2}{4z_i z_j} \partial_{z_i} \partial_{z_j} \bigg( \frac{(z_i + z_j')(z_j + z_i')}{(z_i + z_j)(z_i' + z_j')} \bigg) \Bigg]_{z_i' = z_i,z_j '= z_j} = \frac{1}{4 z_i z_j (z_i + z_j)^2}
    \end{equation}
    It is the cylinder contribution to two-point connected correlators of resolvents. 

    \textbf{Claim 5: } A natural generalisation of the previous, an expression with an even number $2n$ of derivatives acting on ``Cylinder" equals $n$ cylinders. 
\end{quotation}
\bigskip

These claims show that after derivatives on the ``Disk" and ``Cyl" part of the super Kontsevich model in Eq. (\ref{eq:disk_cyl_graph_schematic}), one recovers disk and cylinder contributions to multi-resolvent correlators in JT gravity (in the long-time limit). Now, return to the study of derivatives acting on the ``ribbon graphs" part of Eq. (\ref{eq:disk_cyl_graph_schematic}) and check the matching for other topologies. 

\bigskip

\begin{quotation}
    \textbf{Claim 6: }If $\partial_{z_j}$ does not act on graphs, then graphs that contribute should not include any $z_j$ boundary. 

    \textbf{Claim 7: }The $z_i$  boundary appears once and only once.

    \textbf{Claim 8:} Graphs ``failed to be cancelled" contribute to the final answer. Their boundaries are all fermionic. They are also present in the ordinary Kontsevich model.
\end{quotation}
   Claim 6 follows the logic of last subsection immediately since if $\partial_{z_j}$  is not involved, the cancellation of $z_j$ and $z_{j+Q}$ will not be spoiled, and thus any graph involving $z_j$ boundaries is cancelled by its partner.

   As for Claim 7, suppose that there are (at least) two $z_i$ boundaries, and use $z_i^{(1)}$ and $z_i^{(2)}$ in the Feynman rules to trace whether the dependence on $z_i$ comes from the first $z_i$ boundary or the second.
   \begin{align}
       & z_i^{(1)}(z) = z \;,\; z_i^{(2)}(z) = z \\
       \frac{\partial \mathcal{F}}{\partial z_i} & = \frac{\partial z_i^{(1)}}{\partial z_i} \frac{\partial \mathcal{F}}{\partial z_i^{(1)}} + \frac{\partial z_i^{(2)}}{\partial z_i} \frac{\partial \mathcal{F}}{\partial z_i^{(2)}} = \bigg[ \Big(\frac{\partial}{\partial z_i^{(1)}} +  \frac{\partial}{\partial z_i^{(2)}}\Big) \mathcal{F} \bigg]_{z_i^{(1)} = z_i^{(2)} = z_i}
   \end{align}
Temporarily, one can treat the two $z_i$ boundaries as two different boundaries and the $\partial_{z_i}$ operator as the sum of two operators. Then when $\frac{\partial}{\partial z_i^{(1)}}$ is imposed, cancellation of $z_i^{(2)}$ is not spoiled, which according to Claim 5 does not contribute, and vice versa for $\frac{\partial}{\partial z_i^{(2)}}$ being imposed. 

As a result, only boundaries whose cancellations are spoiled by the derivatives can show up the final answer. Only fermionic boundaries survive the derivative, and thus graphs of $n$ fermionic boundaries contribute.

So far, it has been proved that only $n$-boundary fermionic graphs contribute. Furthermore, these graphs \textit{do} correspond to an $n$-point correlator of resolvents because:
\begin{itemize}
    \item Without derivatives, the sum over ribbon graphs with boundaries $E_1= -z_1^2,...,E_n = -z_n^2$  calculates $\langle \text{Tr}\ln(E_1 -H)...\text{Tr}\ln(E_n -H) \rangle$, except for contributions disks and cylinders. Disks and cylinders are not taken into account by ribbon graphs, but are considered when derivatives act on the super Kontsevich model, as discussed before. 
    \item $\frac{-1}{2z_i} \frac{\partial}{\partial z_i} \ln(E_i - H) = \frac{1}{E_i -H}$, once derivatives $\frac{-1}{2z_i} \frac{\partial}{\partial_{z_i}}$ act on the ribbon graphs, the sum calculates correlators of resolvents. 
\end{itemize}

The first point follows from the ordinary Kontsevich model. The super Kontsevich model serves as a natural device to specify the number of boundaries. 

\textbf{Comments: }
\begin{itemize}
    \item In order to calculate correlators of resolvents in which multiple resolvents share the same energy, say $\langle \text{Tr}(\frac{1}{E_1 - H}) \text{Tr}(\frac{1}{E_1 - H}) ... \rangle$, calculate $\langle \text{Tr}(\frac{1}{E_1 - H}) \text{Tr}(\frac{1}{E_2 - H}) ... \rangle$ first and then take $E_2 = E_1$.
    \item  Different ordinary Kontsevich models should be used to calculate correlators involving different numbers of determinants. The super Kontsevich model, though apparently more complicated, offers a unified framework to study formal problems: one can start with a formally infinite-dimensional super integral, and the number of resolvents is specified by the number of derivative operators acting on the integral.
    \item \cite{Counting_Surfaces} interprets the derivatives as tadpole (valence one) operators. 
\end{itemize}

\subsection{Min-Cut Operator in the Super Kontsevich Model}
In the ordinary Kontsevich matrix model, insertions of multi-trace operators calculate inner products of canonically quantised states and \textit{determinant} states. This subsection generalises the min-cut operator to the super Kontsevich model. 

It is the direct generalisation of the ordinary Kontsevich matrix model:
\begin{equation}
    -\text{Str}\ln(w + Z - X) = -\text{Str}\ln(w-S)
\end{equation}
$w$ is the ``energy" of the min-cut. To compute inner products of min-cuts with resolvents, insert of these multi-(super)trace operators in the integrand of the super Kontsevich model, and then take derivatives of the \textit{whole} matrix integral. In the length $b$ basis, the operator becomes:
\begin{equation}
    \text{Str}\Big( \frac{\mathrm{e}^{bS}}{b} \Big)
\end{equation}
The following examples show that graphs that contribute to inner products of min-cuts and resolvents are ribbon graphs in the Kontsevich model, with number of boundaries specified by number of derivatives. In particular, some graphs in the super Kontsevich model which does not vanish, but vanishes after derivatives are taken and $\{ z'_i = z_i \}$ are imposed. These ``spurious" graphs have the wrong number of boundaries. The examples verify cancellation in these spurious graphs. 

\textbf{Comment: }
The differential operator acts not just on the matrix potential, but also on the operator insertion. This hints that the min-cut operator does not commute with resolvents (represented by the differential). A more concrete discussion is in Sec. \ref{sec:non-comm-alg}.

\subsubsection{Example 1: One Component, One Resolvent} 
Calculate perturbatively the inner product between a canonically quantised state with ``energy" $w$ and a resolvent with $E = -z^2$. $Q=1$ super matrix is enough. $Z= \text{diag}(z',z)$
\begin{equation}
    -\int \mathrm{d}X \, \exp\bigg\{ \mathrm{e}^{S_0} \, \text{Str}\Big( \frac{1}{3}X^3 - ZX^2 + \frac{2}{3} Z^3 \Big) \bigg\} \, \text{Str} \ln(w+Z-X)
\end{equation}
Leading order $\mathcal{O}(1)$, 
\begin{align}
    \mathcal{F}  & = - \int \mathrm{d}X \, \exp\bigg\{ - \mathrm{e}^{S_0} \text{Str}\Big( ZX^2 - \frac{2}{3} Z^3 \Big) \bigg\} \, \text{Str}\ln(w+Z) \\
    & = \Big[ - \ln(w + z') + \ln(w+z) \Big] \frac{z + z'}{\sqrt{2z} \sqrt{2z'}} \,\exp\Big\{ \frac{2}{3} \mathrm{e}^{S_0} \,\big( z'^3 - z^3 \big) \Big\} \\
    \frac{-1}{2z} \frac{\partial \mathcal{F}}{\partial z_i} \Bigg|_{z'=z} & = - \frac{1}{2z(w+z)}
\end{align}
It is the cylinder contribution. 

At the next order $\mathcal{O}(\mathrm{e}^{-S_0})$, one evaluates the Gaussian expectation value of:
\begin{equation}
    \text{Str}\Big( \frac{1}{w+Z} X \Big) \, \mathrm{e}^{S_0} \, \text{Str}\Big( \frac{1}{3} X^3 \Big) + \frac{1}{2} \text{Str}\Big(\frac{1}{w+Z} X \frac{1}{w+Z} X\Big)
\end{equation}
The outcome is:
\begin{equation}
    (z-z')^2 \, \frac{(w+z+z')(w^2 + wz + wz' +2zz')}{4z^2 z'^2 (w+z)^2 (w+z')^2}
\end{equation}
There is an order-$2$ zero. The answer following a derivative and $z'=z$ being set still vanishes. Diagrammatically, ribbon graphs at this order involve two, not one, Marolf-Maxfield boundaries. 

The $\mathcal{O}(\mathrm{e}^{-2S_0})$ calculation provides a more stringent check. It involves the sum of the expectation values of the following four operators:
\begin{itemize}
    \item $\text{Str}\big(\frac{1}{w+Z} X \big) \frac{1}{3!} \mathrm{e}^{3S_0} \Big[ \text{Str}\big( \frac{X^3}{3} \big) \Big]^3 $
    \item $\frac{1}{2} \text{Str}\big( \frac{1}{w+Z} X \frac{1}{w+Z} X \big) \frac{1}{2!} \mathrm{e}^{2S_0} \Big[ \text{Str}\big( \frac{X^3}{3} \big) \Big]^2 $
    \item $\frac{1}{3} \text{Str}\big( \frac{1}{w+Z} X \frac{1}{w+Z} X \frac{1}{w+Z} X \big) \, \mathrm{e}^{S_0} \, \text{Str}\big( \frac{X^3}{3} \big)$ 
    \item $ \frac{1}{4} \text{Str}\big( \frac{1}{w+Z} X \frac{1}{w+Z} X \frac{1}{w+Z} X \frac{1}{w+Z} X \big)$ 
\end{itemize}
The expectation value is:
\begin{equation}
    \mathcal{F} = \frac{(z-z') \, P(w,z,z')}{192 z^5 z'^5 (w+z)^4 (w+z')^4} \mathrm{e}^{-2S_0}
\end{equation}
$P(w,z,z')$, though very complicated, simplifies in the limit $z' \to z$,
\begin{equation}
    \lim_{z' \to z} P(w,z,z') = 6 \, z^4 \, (w+z)^3 \, (5w^4 + 25 w^3 z + 51 w^2 z^2 + 55 w z^3 + 32 z^4)
\end{equation}
Take the derivative,
\begin{equation}
    -\frac{1}{2z} \frac{\partial \mathcal{F}}{\partial z} \Bigg|_{z' = z} = - \mathrm{e}^{-2S_0} \, \frac{5w^4 + 25 w^3 z + 51 w^2 z^2 + 55 w z^3 + 32 z^4}{64 \, z^7 (w+z)^5}
\end{equation}

Ribbon graphs contributing are (5,0), (4,0), (3,0), and (2,0) graphs in \cite{plateau}. The four operators correspond to the four graphs respectively. The graphs in \cite{plateau} sums up to:
\begin{equation}
    \mathrm{e}^{-2S_{\text{JT}}} \frac{ 3w^3 + 12 w^2 z + 19 w z^2 + 16 z^3 }{24 \, z^5 (w+z)^4} = \mathrm{e}^{-2S_0} \frac{ 3w^3 + 12 w^2 z + 19 w z^2 + 16 z^3 }{96 \, z^5 (w+z)^4}
\end{equation}
Acting $\frac{-1}{2z} \partial_z$ on it, one gets,
\begin{equation}
    \mathrm{e}^{-2S_0} \, \frac{5w^4 + 25 w^3 z + 51 w^2 z^2 + 55 w z^3 + 32 z^4}{64 \, z^7 (w+z)^5}
\end{equation}
The minus sign, as before, shows up because a $\text{Tr}\ln$ boundary differs from a geodesic boundary by a sign.

\subsubsection{Example 2: Two Components, One Resolvent}
Consider the inner product of a resolvent state with a min-cut with two components. Still, $Q=1$ is fine. The operator insertion is:
\begin{equation}
    \text{Str} \ln(w_1 + Z - X) \, \text{Str} \ln(w_2 + Z - X)
\end{equation}
$\mathcal{O}(1)$ contribution comes from $\text{Str} \ln(w_1 + Z) \, \text{Str} \ln(w_2 + Z)$. The outcome is zero. 

At $\mathcal{O}(\mathrm{e}^{-S_0})$, the insertion is the sum of three operators:
\begin{enumerate}
    \item $\text{Str} \big( \frac{1}{w_1 +Z} X \big) \, \text{Str} \big( \frac{1}{w_2 +Z} X \big) $ . After differentiation, the outcome is
\begin{equation}
    \mathrm{e}^{S_0} \, \frac{-1}{2z}\frac{\partial}{\partial z} \Big[ \frac{-1}{(w_1 + z) (w_2 + z) (2z)} \Big]
\end{equation}
The term in the square brackets comes from the three-hole sphere diagram. Its inverse Laplace transform from $(w_1,w_2,z)$ to $(b_1,b_2,b)$ is $-\frac{1}{2} \theta(b- b_1 - b_2) \, \theta(b_1) \, \theta(b_2)$. 
\item $-\text{Str}\ln(w_1 + Z)  \, \text{Str} \big( \frac{1}{w_2+Z} X \big) \, \mathrm{e}^{S_0} \, \text{Str}\big( \frac{X^3}{3} \big) $. The outcome is
\begin{equation}
    \mathrm{e}^{-S_0} \big[ \ln(w_1 + z) - \ln(w_2 - z') \big] \, \frac{(z-z')^2 (w z + w z' + z^2 + z'^2 + z z')}{4 z^2 z'^2 (w+z')(w+z)(z+z') }
\end{equation}
The zero is of order three. This term does not contribute. Diagrammatically, ribbon graphs for this term involve three boundaries. 
\item $\text{Str} \big( \frac{1}{w_1+Z} X \big) \, \mathrm{e}^{S_0} \, \text{Str}\big( \frac{X^3}{3} \big) \, -\text{Str}\ln(w_2 + Z) $ does not contribute either. 
\end{enumerate}

Spurious graphs (the second and the third) drop out. One retrieves predictions of a three-hole sphere. 

\subsubsection{Example 3: One Component, Two Resolvents}
The $Q=2$ super Kontsevich model is needed this time. $Z = \text{diag}(z_1',z_2',z_1,z_2)$. The operator insertion is simply:
\begin{equation}
    -\text{Str} \ln(w+Z - X)
\end{equation}
Order $\mathcal{O}(\mathrm{e}^{S_0})$:
\begin{equation}
    -\text{Str}\ln(w+Z) \, \frac{\prod_{i,j} (z_i + z_j')}{\prod_{i,j} \sqrt{z_i+z_j} \; \prod_{i,j}\sqrt{z_i' + z_j'}} \, \exp\Big\{ \frac{2}{3} \mathrm{e}^{S_0} \text{Str}\big( Z^3 \big) \Big\}
\end{equation}
Apply $\frac{1}{4z_1 z_2} \partial_{z_1} \partial_{z_2}$,
\begin{equation}
    -\mathrm{e}^{S_0} \bigg[ \frac{1}{2z_1 (w+z_1)} z_2 + \frac{1}{2z_2 (w+z_2)} z_1 \bigg]
\end{equation}
Geometrically, one resolvent boundary is capped by a disk, while the other is connected to the min-cut through a cylinder. 

Order $\mathcal{O}(\mathrm{e}^{-S_0})$, consider operator:
\begin{equation}
    \mathrm{e}^{S_0} \, \text{Str}\Big( \frac{1}{w+Z} X \Big) \, \text{Str}\Big( \frac{X^3}{3} \Big) + \frac{1}{2} \text{Str} \Big( \frac{1}{w+Z} X \frac{1}{w+Z} X \Big) 
\end{equation}
The outcome is:
\begin{align}
    & \frac{1}{4} \bigg[ \frac{1}{z_1 (w+z_1)} + \frac{1}{z_2 (w+z_2)} - \frac{1}{z_1' (w+z_1')} - \frac{1}{z_2' (w+z_2')}  \bigg] \\
    & \times \bigg[ \frac{w+2z_1}{z_1(w+z_1)} + \frac{w+2 z_2}{z_2(w+z_2)} -\frac{w+2 z_1'}{z_1'(w+ z_1')} - \frac{w+2 z_2'}{z_2'(w+z_2')} \bigg]
\end{align}
Primed terms cannot survive the derivatives. Terms surviving should have both $z_1$ and $z_2$. As a result, the answer after $\frac{1}{4z_1 z_2} \partial_{z_1} \partial_{z_2}$ is:
\begin{equation}
    \frac{1}{4 z_1 z_2} \partial_{z_1} \partial_{z_2} \bigg[ \frac{w+ z_1 + z_2}{2 z_1 z_2 (w+z_1) (w+z_2)} \bigg]
\end{equation}
The inverse Laplace transform of the term in the square bracket from $(z_1,z_2,w)$ to $(b_1,b_2,b)$ is:
\begin{equation}
    \frac{1}{2} \theta(b_1) \theta(b_2) \theta(b_1 + b_2 - b)
\end{equation}
It matches expectation from a three-hole sphere calculation.

\subsection{Aftermaths}
Many calculations done in the Kontsevich matrix model can be repeated here. 

\subsubsection{Isometry}
The logic is similar to that for the Kontsevich matrix model because differentials are always imposed at the very end. One only needs to replace trace, transpose, \textit{etc} by their supersymmetric analogues.

A $(Q_1 + Q_2)$-point correlator of resolvents can be calculated in two ways: 
\begin{itemize}
    \item By a $2(Q_1 + Q_2)$-dimensional super Kontsevich model.
    \item By glueing $\braket{R(E_1 )...R(E_{Q_1})|\min}$ with $\braket{\min|R(E_{Q_1 + 1}) ... R(E_{Q_1 + Q_2})}$. Both terms can be calculated by the super Kontsevich model. 
\end{itemize}
Resolvents are obtained by acting derivatives on the matrix integral. Both methods apply the same derivatives at the end, and thus it suffices to show that they agree before differentiation and setting $E_i = E_i'$. 

Start from a $2(Q_1 + Q_2)$-dimensional super matrix $S_{\text{tot}}$ which calculates the $(Q_1 + Q_2)$-point correlator:
\begin{align}
    S_{\text{tot}} = \begin{pmatrix}
        S & T \\
        \tilde{T} & \tilde{S}
    \end{pmatrix} \;,\; \int \mathrm{d}S_{\text{tot}} \, (...) \propto \int \mathrm{d}S \, \mathrm{d}\tilde{S} \, \mathrm{d}T \, \mathrm{d}\tilde{T} \,(...) 
\end{align}
$S$ is a $2Q_1$-dimensional super matrix, and a super Kontsevich model of $S$ calculates a $Q_1$-point correlator of ratios of determinants, and similarly $\tilde{S}$ calculates a $Q_2$-point correlator. Note that this is not the ``canonical" block decomposition of a super matrix where the diagonal blocks consist of c-numbers, and off-diagonal blocks consist of Grassmann numbers. Here both $S$ and $\tilde{S}$ are super matrices. Likewise,
\begin{align}
    \mathcal{E} & = \text{diag}(E_1,...,E_{Q_1};E_1,...,E_{Q_1}) \;, \\
    \tilde{\mathcal{E}} & = \text{diag}(E_{Q_1 + 1},...,E_{Q_1 + Q_2};E_{Q_1 + 1},...,E_{Q_1 + Q_2}) \;, \\
    \mathcal{E}_{tot} & = \begin{pmatrix}
        \mathcal{E} & \\
        & \tilde{\mathcal{E}}
    \end{pmatrix}
\end{align}
 Apply the decomposition to the Kontsevich matrix model:
 \begin{align}
     \frac{1}{3} \text{Str}(S_{\text{tot}}^3) & = \frac{1}{3} \text{Str}(S^3) + \frac{1}{3} \text{Str}(\tilde{S}^3) + \text{Str}(\tilde{T} S T ) + \text{Str}(T \tilde{S} \tilde{T}) \\
     \text{Str}(\mathcal{E}_{\text{tot}} S_{\text{tot}} ) & = \text{Str}(\mathcal{E} S) + \text{Str}(\tilde{\mathcal{E}} \tilde{S})
 \end{align}
$T$ and $\tilde{T}$ being integrated out, the Kontsevich model is shown to be proportional to:
\begin{equation}
    \int \mathrm{d}S\, \mathrm{d}\tilde{S}\, \frac{1}{\text{Sdet}(S\, \widehat{\otimes} \, \mathbb{1} + \mathbb{1} \, \widehat{\otimes} \, \tilde{S} )} \, \exp\bigg\{ \mathrm{e}^{S_0} \bigg[ \frac{1}{3} \text{Str}(S^3) + \frac{1}{3} \text{Str}(\tilde{S}^3) + \text{Str}(\mathcal{E} S) + \text{Str}(\tilde{\mathcal{E}} \tilde{S}) \bigg]\bigg\}
\end{equation}

$\widehat{\otimes}$ is NOT the familiar Kronecker tensor product, but a modified tensor product defined with the Koszul sign rule \footnote{Thanks to ChatGPT for suggestions.}. 

Method 2 is procedurally identical to that in the ordinary Kontsevich matrix model,
\begin{align}
    \text{Str}\Big(\frac{\mathrm{e}^{bS}}{b}\Big) \text{Str}\Big( \frac{\mathrm{e}^{b\tilde{S}}}{b} \Big) & = \frac{1}{b^2} \text{Str}\Big( \mathrm{e}^{bS} \widehat{\otimes} \mathrm{e}^{b\tilde{S}} \Big) = \frac{1}{b^2} \text{Str}\Big(\mathrm{e}^{bS \widehat{\otimes} \mathbb{1} + b \mathbb{1} \widehat{\otimes} \tilde{S}} \Big) \\
\end{align}

For a c-numbered matrix $M$, the $b$ integral is divergent:
\begin{equation}
    \int_0^{+\infty} \mathrm{d}b \frac{\text{Tr}\big(\mathrm{e}^{-bM} \big)}{b} = -\text{Tr}\ln(M) + (\text{regulator})
\end{equation}
For the super matrices $\mathcal{S}$ considered here, the divergence for the bosonic part cancels that for the fermionic part \footnote{Cancellation of bosonic and fermionic parts removes the divergence at the $b=0$ end. The cancellation does not rely on details of $\mathcal{S}$. But when $b \to +\infty$, it may still diverge. It is fair to say the treatment here is not rigorous. However, when one expands around the saddle $S=-Z + X$ (same for $\tilde{S}$), the integral will be convergent. }:
\begin{equation}
    \int_0^{+\infty} \mathrm{d}b \frac{\text{Str}(\mathrm{e}^{b\mathcal{S}})}{b} = - \text{Str}\ln(-\mathcal{S})
\end{equation}
Applying this to $S \,\widehat{\otimes}\, \mathbb{1} + \mathbb{1} \, \widehat{\otimes} \, \tilde{S}$ and summing over number of min-cuts give the same answer as method 1. The minus sign inside the logarithm above will not make a difference since $\text{Sdet}(-\mathcal{S}) = \text{Sdet}(\mathcal{S})$. The min-cut map is thus non-perturbatively an isometry. Arguments for isomorphism are expected to follow Sec. \ref{subsec:isomorphism_no_null}.

\textbf{Comment: } The recursion relations of restricted volumes in Sec. \ref{sec:recursion} are derived without using the matrix model. Restricted volumes in the long-time limit computed by recursion relations are consistent with the matrix model because the recursion relations only rely on the isometry identity, lower triangularity, and Airy volumes. These properties are satisfied by the matrix model. As a result, the recursion relations in Sec. \ref{sec:recursion} are just recursion relations for multi-trace operators of a matrix model.

\section{Non-Commutative Algebra}
\label{sec:non-comm-alg}

One perspective on quantum gravity is that a Hilbert space is a representation of some algebra of observables. The puzzle of closed universe physics that its Hilbert space dimension equals one can be rephrased as: its algebra, the algebra of Marolf-Maxfield operators $\{\hat{Z}\}$, is commutative. Although the Marolf-Maxfield Hilbert space is multi-dimensional, observers with access to $\{\hat{Z}\}$ operators only can formulate their observations by 1d statistics (with the assumption of strong commutativity \cite{Hilbert_>0_neq_stat}). This poses an apparent contradiction to real-life expectations, where observations reveal a non-trivial Hilbert space (with the premise that real-life observations are done in a closed universe). One possible remedy is that the algebra accessible to a physical observer is larger than the Marolf-Maxfield one. 

To conjure up a non-commuting algebra, modifications to the rules of gravitational path integral are contrived \cite{Observer_Berkeley,Observer_Harlow-Usatyuk-Zhao}. Which approach accounts for a physical observer is still an open question. This section briefs over three aspects where non-commutativity shows up: inclusion of operators defined in the canonically quantised basis, observer rule, and string theory analogues. Ahead of the details, there is an overview of the non-commutative algebra in quantum mechanics and quantum field theory.

\textbf{Comments: }
\begin{itemize}
    \item Previous sections study pure JT without matter. This section couples JT gravity to matter.
    \item Nature and physics of \textit{the observers} vary in the literature, say \cite{dS_algebra,Observer_Harlow-Usatyuk-Zhao,Observer_Berkeley,Maldacena_dS_phase,Inflaton_clock,Ext_curvature_clock}.
    \item How to study JT with matter? Firstly, matter is treated as QFT on fixed backgrounds. JT sums over hyperbolic surfaces, which are the backgrounds when matter is introduced. Yet still, QFT on closed universes suffers from tachyon divergence \cite{JT_matrix_int,Penington-Witten}. Qualitative features can be studied using quantum mechanics. For its generalisation to QFT, some regulators are implicitly assumed.
    \item Sources $\{J_i\}$ in the Marolf-Maxfield state $\ket{Z[J_1]...}$ include matter boundary conditions. As for canonically quantised states, a matter Hilbert space (dependent on the size $b$) is assigned to each connected component.
    \item The physical meaning of the canonically quantised Hilbert space is unclear. This paper merely takes it as a scaffold to study observables. Sec. \ref{subsec:isomorphism_no_null} argues isomorphism of the canonically quantised Hilbert space and the Marolf-Maxfield space. Observables defined in the former can be directly interpreted in the latter. Operators defined in the canonically quantised Hilbert space do not map states out of the Marolf-Maxfield space.
\end{itemize}

\subsection{Overview of Quantum Theories}
Canonical quantisation of quantum mechanics takes the non-vanishing commutator ( $[X,P] = \mathrm{i}$ ) as an input and constructs a Hilbert space to represent it. By contrast, non-commutativity is nevertheless more involved in the path integral formalism. 

In a (bosonic) Euclidean path integral, insertions $O_i$'s always commute since they are merely c-numbers. 
\begin{equation}
    \braket{O_1 O_2} := \int \mathcal{D}[...] \mathrm{e}^{-S} O_1 O_2
 \equiv \int \mathcal{D}[...] \mathrm{e}^{-S} O_2 O_1
 \end{equation}
The integral is essentially statistical, and $\mathcal{D}[...]$ is the probability measure. App. \ref{app:quantum_mech} reviews two necessary ingredients for non-commutativity (See App. \ref{app:quantum_mech}  for the example of a free particle. ): 
\begin{itemize}
    \item A prescription for ordering operators. Were there no ways to distinguish orders of operators, it would not make sense to talk about commutators. In order to calculate $[O_1,O_2]$ (focussing on bosonic operators), one needs to distinguish acting $O_2$ first versus $O_1$ first. In quantum mechanics, operators are ordered by their Euclidean time arguments \footnote{In a Euclidean field theory on, say, $\mathbb{R}^d$, there is no a priori time. Any direction can be analytically continued to give the Lorentzian physics. Different ways of analytic continuations result in different Hilbert spaces.}, and $\braket{O_1(\tau_1) O_2(\tau_2)} = \braket{O_2(\tau_2) O_1(\tau_1)}$, while $\braket{O_1(\tau_1) O_2(\tau_2)} \neq \braket{O_1(\tau_2) O_2(\tau_1)}$. Path integral realises the time order, and $[O_1,O_2]$ is calculated by
\begin{equation}
    \int \mathcal{D}(...)\, \mathrm{e}^{-S} \, \Big[O_1( 0^+) \, O_2 (0^-) - O_1(0^-) \, O_2(0^+) \Big]
\end{equation}
    \item Even with an ordering scheme, there should be further structures to render $\braket{\mathcal{O}_1(0^+) \mathcal{O}_2(0^-)} \neq \braket{\mathcal{O}_1(0^-) \mathcal{O}_2(0^+)}$. This non-analytic behaviour highlights contributions from non-analytic field configurations. In quantum mechanics, fractal paths, non-smooth configurations, dominate the path integral. 
\end{itemize} 

In quantum gravity, spacetime is dynamical. The time order becomes obscure. Some proposals introduce a physical observer who carries a clock, and defines ordering with respect to the clock (dynamical) degrees of freedom \cite{dS_algebra}.

\subsection{Approach One: Min-Cut Rule}
Canonical quantisation constructs a Hilbert space, for quantum mechanics and also for JT gravity. For JT, while the canonical basis isomorphic to the $\alpha$ basis, the two bases are not diagonal to each other. Operators diagonal in the canonical basis are non-diagonal in the $\alpha$ basis, and thus, do not commute with Marolf-Maxfield operators. In JT with matter, operators acting on the matter Hilbert space without changing the canonical state $\ket{b}$ are such examples. The next subsection attempts to assign geometric meanings to these operators. This subsection reviews why the two bases are not diagonal to each other. 

Matrix elements of a Marolf-Maxfield operator in the canonical basis reveals non-diagonality. For example, $O(b)$\ is a Marolf-Maxfield operator introducing a geodesic boundary of length $b$. $\bra{\min(b_1)} O(b) \ket{\min(b_2)}$ is calculated by geometries in which the $b_2$ boundary is the shortest cycle in \textit{its} homology class, and in which the $b_1$ boundary is the shortest in \textit{its} homology class. They are the shortest in two different homology classes and thus the amplitude does not have to vanish when $b_1 \neq b_2$. The leading order geometry is given by a three-hole sphere (when $b_1 \neq b_2$),
\begin{align}
    \bra{\min(b_1)} O(b) \ket{\min(b_2)} & = \theta(b_1 < b + b_2) \theta(b_2<b_1 + b) \Big[ \mathrm{e}^{-S_0} + (\text{order } e^{-3S_0} )\Big] \\
     & = \theta(b>|b_1 - b_2|) \Big[ \mathrm{e}^{-S_0} + (\text{order } e^{-3S_0} )\Big]
\end{align}
The full non-perturbative matrix element can be calculated by the Kontsevich model in the Airy limit. The same leading order result was derived in Sec. \ref{subsec:mat_ele_det}. The full expression is complicated and is expected to remain non-zero.

\begin{figure}[ht!]
    \centering
    \begin{tikzpicture}
        \draw (0,1) ellipse (0.6 and 0.3) ;
        \node at (0,1) {$b_1$} ;
        \draw (0,-1) ellipse (0.6 and 0.4) ;
        \node at (0,-1) {$b_2$} ;
        \draw (1.8,0) ellipse (0.8 and 1.1) ;
        \node at (1.8,0) {$b$} ;

        \node[font = \LARGE] at (0.3,0) {?} ;
    \end{tikzpicture}
    \caption{$\braket{\min(b_1)|O | \min(b_2)}$. $b_1$ is the future min-cut while $b_2$ is the past min-cut.}
    \label{fig:min_O_min}
\end{figure}
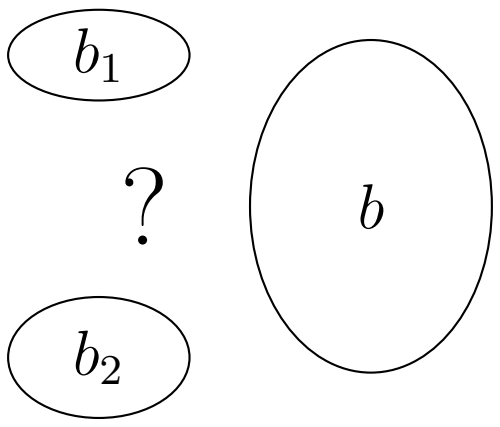

As a result, Marolf-Maxfield operators are not diagonal in the canonical basis. In pure JT, ``observers" with access to both Marolf-Maxfield operators and operators diagonal in the canonical basis have a non-commutative algebra. Or, observers with access to the algebra of the matter theory in the canonical basis also naturally has a non-commutative algebra. 

However, why should operators defined in the canonical basis be included in the algebra? Whether an operator is included depends on the problem being studied. Min-cut is a gauge fixing condition (fixing mapping class group) and may be pertinent for an observer in the bulk. 

Another popular strategy to study gauge invariant algebras in closed universes is to introduce a clock degree of freedom. Many versions of clocks have been proposed throughout the literature \cite{Observer_Harlow-Usatyuk-Zhao,Observer_Berkeley,Inflaton_clock,Ext_curvature_clock,Zhao:It_from_Bit_2026}. The canonical basis is interpreted as a type of clock in the next subsection.

\subsection{Approach Two: Rules Involving an Observer}
The review subsection emphasises an ordering scheme and the fractal behaviour of typical paths as two necessary conditions for non-commutativity. Fractal structures are less concerning in an abstract study. By contrast in a closed universe \footnote{ In an open universe, an operator algebra can be defined through boundary operators, which are accessible to boundary observers and are naturally ordered by boundary time. }, ordering operators or even telling which operators are accessible to a bulk observer \footnote{In an analogy with string theory, spacetime here corresponds to the world-sheet in string theory. An observer in the bulk corresponds to little agents living on the world-sheet, rather than the target space.} is elusive. Two approaches will be reviewed here. 

\subsubsection{An Explicit Clock}
\cite{Observer_Berkeley,Observer_Harlow-Usatyuk-Zhao} proposed modifying the rules of gravitational path integral to explicitly include the observer degrees of freedom, with respect to which operators and their orderings alike are defined. Their rules define a non-trivial Hilbert space as well. In their rules, an observer does not follow the rules of QFT. 

Considerable progress has since been made. Observers do not have to be some special degrees of freedom \footnote{How potent and realistic an observer should be is still contested. Here, an observer is just a clock. Possible solutions to some other puzzles may expect extra properties of the observer  \cite{Maldacena_dS_phase}.}. They can be some \textit{features} of the degrees of freedom already present in the theory. For example, the classical expectation value of the inflaton in a slow-roll solution serves as a clock \cite{Inflaton_clock}.

More recently, Blommaert and Chen suggested taking extrinsic curvature of a time slice as a clock in Lorentzian AdS closed universes \cite{Ext_curvature_clock}. Their approach, though proposed for the Lorentzian leading topology, can actually be generalised. 
\begin{enumerate}
    \item Go to Euclidean signature first. The Lorentzian (leading) geometry becomes a double trumpet, whose extrinsic curvature also defines a Euclidean time. As in QFT, Lorentzian correlators can be obtained by analytic continuation. 
    \item When topological changes are allowed, on a generic given hyperbolic manifold, the min-cut is unique. Geometry locally near the $n$-component min-cut are $n$ double trumpets. Euclidean time is defined near the min-cut by the extrinsic curvature according to \cite{Ext_curvature_clock}. The operator algebra, defined using min-cut, is just \textit{the} one introduced in the previous subsection. 
\end{enumerate}

These operators can be used to define probabilities (though \cite{measurement_problem}  argues that there is only one state in a closed universe, and that all transition probabilities are one). For example, restrict the path integral to include only geometries whose min-cut\footnote{When a canonically quantised state involves more than one connected component, whether to define it as the total size of all components or the size of one component only may depend on the question one has in mind. For a ``local" observer, although the gauge fixing is determined by the total length, it is more natural to consider operators defined in one connected component only. Which component is picked does not matter since the canonical states are defined with the symmetric product.} has length $b$ . It is equivalent to inserting a projection operator in the canonically quantised space. A probability distribution for any given $\alpha$ state (a single state) is defined by this restricted path integral, $P = \braket{\alpha|\mathbb{P}|\alpha} = |\braket{\alpha | \min}|^2$. The probability depends on $\alpha$ (what the Hartle-Hawking proposal is supposed to evade though). 

Algebras defined using min-cut fit into a broader framework: observables can be defined by weighted gravitational path integral (\textbf{caveat}). A generic weighted gravitational path integral is:
\begin{itemize}
    \item It sums over geometries satisfying past ($J_1$) and future ($J_2^{\star}$)  boundary conditions.
    \item  The geometries summed over are weighted in a gauge-invariant fashion. The weighted scheme is collectively denoted $\mathcal{O}$. Two simple examples for JT gravity are immediate. In the first example, a surface with min-cut $(b_1,...,b_n)$ is weighted by the product of a permutation-invariant function $f(b_1,...,b_n)$ and a QFT operator acting on the matter state on the min-cut. These observables generate the algebra in the previous subsection. In the second example, hyperbolic surfaces with $n$ connected component is weighted by $1$. Otherwise, they are weighted by $0$. 
\end{itemize}

Such a weighted gravitational path integral is denoted $(J_2|\mathcal{O}|J_1)$ . In the Marolf-Maxfield construction, $\{J_1\}$ spans the ket states and $J_2$ spans the bra states. However, $\mathcal{O}$  is not guaranteed to be a linear operator, or even a sesquilinear form, in the Marolf-Maxfield Hilbert space. There will be further comments in Sec. \ref{sec:discussions}. 

These operators are defined on min-cut, and do not commute with Marolf-Maxfield operators. They are NOT diagonal in the $\alpha$ basis. 
\begin{align}
    \bra{Z(\tilde{\beta}_1) Z(\tilde{\beta}_2)} O_1 O_2 \ket{Z(\beta_1) Z(\beta_2)} & \neq \bra{Z(\tilde{\beta}_1) Z(\tilde{\beta}_2)} O_2 O_1 \ket{Z(\beta_1) Z(\beta_2)} \\
    \bra{Z(\tilde{\beta}_1) Z(\tilde{\beta}_2)} O_1 O_2 \ket{Z(\beta_1) Z(\beta_2)} & \neq \bra{Z(\tilde{\beta}_1)} O_1 O_2 \ket{ Z(\tilde{\beta}_2)Z(\beta_1) Z(\beta_2)}
\end{align}
\textit{The ``one-dimension" Hilbert space} consists only of one fixed-$\alpha$-state. The approach here \textbf{fails} to deliver a non-trivial algebra for a fixed-$\alpha$-state. \cite{Saad_Wormhole} claims a no-go theorem ruling out operator algebras which (strongly) commute with $\hat{Z}$ operators (are diagonal in the $\alpha$-basis), are semi-positive,and are defined on geometric cuts. The heuristic idea of the tension is:
\begin{itemize}
    \item If the algebra commutes with $\hat{Z}$, the cut should be ignorant of whether the $\hat{Z}$ boundaries are in its past or future. For example, one way to stay ignorant is to sum over all ways of dividing all the $\hat{Z}$ boundaries into ``past of the cut" and ``future of the cut". 
    \item Positivity is usually established through reflection positivity. ``Reflection" takes boundaries in pairs, a boundary and its image under reflection. If a boundary is in the past of the cut, its image ought to be in the future. A definite scheme to divide the boundaries into two groups should be in place \textit{a priori}. 
\end{itemize}

\subsection{Approach Three: Comparison with String Theory}
Closed universe quantum gravity resembles closed string theory by identifying the gravitating spacetime with the bosonic string world-sheet, bar the technical differences. The Hilbert space and the operator algebra of string theory are nonetheless non-trivial, primarily due to a target space description \cite{Zhao:It_from_Bit_2026}. 

Operators in string theory can be ordered by target space coordinates: suppose that a closed string is observed. Scattering a wave packet against it can be viewed as acting an operator on it. As for two operators acting on the closed string, the closed string scatters with two well-separated wave packets. The positions of the two wave packets in target space determine the order of the operators. Although wave packets in different orders have the same ``shapes", they have different world-sheet expressions. For example, $\mathcal{V}_i(p)$ are vertex operators of string states with momentum $p$, and $f(p,x)$ is the momentum space wave function of a wave packet around spacetime position $x_1$. 
\begin{equation}
    \int dp_1 dp_2 \, f(p_1,x_+)  f(p_2,x_-) \, \Big[\mathcal{V}_1(p_1) \, \mathcal{V}_2(p_2) - V_1(p_2) \, V_2(p_1) \Big]
\end{equation}
gives the difference of two different orders when $x_+$ and $x_-$ are separated in time. 

\begin{figure}
    \centering
    \begin{tikzpicture}
        % Boundary condition.
        \begin{scope}[shift = {(-3,0)}]
             % The asymptotic boundary.
            \draw (0.25,{sqrt(3)/2}) arc (60:300: 0.5 and 1) ;
            \draw[dashed] (0.25,{-sqrt(3)/2}) arc (-60:60: 0.5 and 1) ;
            \node at (0,0) {$J_i$} ;
            % The geodesic boundary. 
            \draw (2.5,0) ellipse (0.2 and 0.3) ;
            \node at (3,0) {$\mathcal{J}_i$} ;
            % Curves linking them.
            \draw (0.25,{sqrt(3)/2}) to[out = -30, in = 180] (2.5,0.3) ;
            \draw (0.25,{-sqrt(3)/2}) to[out = 30, in = 180] (2.5,-0.3) ;
        \end{scope}
        % Source-changing operation.
        \begin{scope}[shift = {(3,0)}]
            % The asymptotic boundary.
            \draw (0.25,{sqrt(3)/2}) arc (60:300: 0.5 and 1) ;
            \draw[dashed] (0.25,{-sqrt(3)/2}) arc (-60:60: 0.5 and 1) ;
            \node at (0,0) {$J_i$} ;
            % The geodesic boundary. 
            \draw[red, very thick] (2.5,0) ellipse (0.2 and 0.3) ;
            \node at (3.5,0) {$\ket{\mathcal{J}_i} \bra{\mathcal{J}_j}$} ;
            % Curves linking them.
            \draw (0.25,{sqrt(3)/2}) to[out = -30, in = 180] (2.5,0.3) ;
            \draw (0.25,{-sqrt(3)/2}) to[out = 30, in = 180] (2.5,-0.3) ;
        \end{scope}
    \end{tikzpicture}
    \caption{An example of JT gravity coupled to matter is shown here. On the gravity side, the extrinsic curvature ($0<K<1$) and renormalised length of the boundary are fixed, and thus the geometry close to the boundary is essentially a trumpet (\textbf{left}). \textbf{Left:} $J_i$ is the matter boundary condition. It will ``source"  $\mathcal{J}_i$ on the homotopic geodesic. \textbf{Right: }Insert $\ket{\mathcal{J}_i} \bra{\mathcal{J}_j}$ on the geodesic. When the trumpet is glued to other Riemann surfaces, this boundary behaves as if the boundary condition were $J_j$. This insertion, marked in red, defines a weighted gravitational path integral. }
    \label{fig:src_changing_op}
\end{figure}
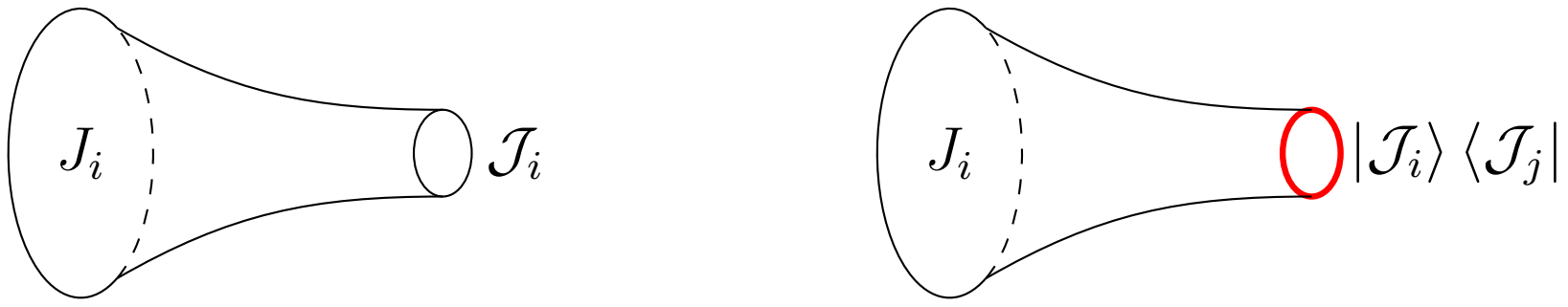

More abstractly, Marolf-Maxfield operators $\hat{Z}[J]$ do not span the string algebra. There are also linear operations changing the sources, or mapping $\ket{Z[J_1]...}$ to a state $\ket{Z[J'_1]...}$ with a different source. For example, primed sources can be related to unprimed ones through target space translations and rotations. These source-changing operations do not commute with Marolf-Maxfield operators in general. However, they can be incorporated into weighted path integrals. See an example in Fig. \ref{fig:src_changing_op}.

One possible concrete example of the role of a target space description is found in complex Liouville string, where some amplitudes are not analytic functions of the boundary lengths \cite{c_1_as_a_matrix_int}. There are branch cuts instead. And when one has the interpretation of target space scattering in mind, one sheet corresponds to momenta of in-states, while the other corresponds to out-states. The branch cut is reminiscent of branch cuts of correlation functions in quantum field theory \cite{Hartman_Causality_Constraints}, where taking different sheets in an analytic continuation corresponds to different operator orderings. 
\section{Discussion}
\label{sec:discussions}

This paper studies the canonical Hilbert space of JT gravity using perturbative recursion (Sec. \ref{sec:recursion}) and a non-perturbative matrix model (Sec. \ref{sec:min-cut_Kont}  and Sec. \ref{sec:super_Kont}). Immediate properties and applications are then discussed. This section comments on other related topics: 
\begin{enumerate}
    \item the factorization puzzle analysed using min-cut, 
    \item the pre-GNS space, 
    \item  the obscure Lorentzian interpretation. 
\end{enumerate}
Detailed studies will be reserved for future work.

\subsection{Factorization Puzzle}
\label{subsec:Factorization}
In \cite{Marolf-Maxfield}, the Marolf-Maxfield Hilbert space is constructed to facilitate discussion of $\alpha$ states and the interpretation of the gravitational path integral as an ensemble average (rather than to compare with the canonical space). The ensemble interpretation tries to explain the factorization puzzle. In quantum chaos, coarse-graining is the culprit of non-factorization \cite{Chaos_book}, where coarse-graining schemes include averaging over time or over an energy band in thermodynamics. In quantum gravity, non-factorization comes from wormholes in gravitational path integral. For theories with boundary dual quantum theories, two puzzles are immediate: what coarse-graining in the boundary theory is ($1^{st}$), and how non-factorization resulting from coarse-graining is related to wormholes in the bulk ($2^{nd}$). Schemes like averaging over $N$, over operators, and \textit{etc} attempt to answer the first puzzle \cite{No-Go_Closed,JKF_Witten:Emergent_Mixed_States,Liu:Filter}. Some concrete examples are explored in \cite{JKF-Witten_Mellin,Bintanja-Gesteau_alpha}. This subsection comments on the factorization puzzle using canonical states. 

Some physical quantities calculated in the boundary dual, like $\text{Tr}(\mathrm{e}^{-\mathrm{i} H t})$ for large $t$, are ``erratic": they fluctuate violently when $t$, the Hamiltonian, or any other parameter changes slightly. These erratic behaviours are also called quantum noise \cite{Quantum_Noise}. Products of these quantities can also be calculated in the bulk through gravitational path integrals, where
\begin{itemize}
    \item  the gravitational path integrals are not erratic.
    \item  the gravitational path integral of the products does not factorize into products of gravitational path integral calculating each factor individually. This is the factorization puzzle. 
\end{itemize}

From the bulk perspective, non-factorization comes from wormhole configurations, while from the boundary one, it is proposed that (semi-classical) gravitational path integrals calculate coarse-grained quantities. Coarse-graining smooths out the erratic behaviours. A coarse-grained product does not necessarily match the product of the coarse-grained factors. The differences, manifested by wormholes in the bulk, capture (statistical) correlations of the quantum noises \cite{Quantum_Noise}. Among all correlations, the ramp of the spectral form factor, \textit{ie} two-point correlation $\text{Tr}(\mathrm{e}^{\mathrm{i}Ht}) \text{Tr}(\mathrm{e}^{-\mathrm{i}Ht})$, is most studied \cite{Semiclassical_Ramp}. In quantum chaos, the ramp follows from diagonal approximation, a coarse-graining scheme, of the periodic orbit (Gutzwiller) sum for the spectral form factor \cite{Chaos_book}. 

If both coarse-graining (boundary quantum chaos) and $\alpha$-states (bulk gravitational path integral) account for the factorization puzzle, they should be compatible. \cite{Wormhole_Factorization}  explores their connection in the CGS limit (keeping only disk and cylinder geometries). \cite{Wormhole_Factorization}  discusses three bases:
\begin{itemize}
    \item $Z$ basis, \textit{i.e.} the Marolf-Maxfield basis in this paper.
    \item $\alpha$ basis, \textit{i.e.} the eigenbasis of operators $\hat{Z}$.
    \item $N$ basis, $N$ for number of closed universes. In the CGS limit, each $Z$ boundary has two possible fates, capped by a disk or connected to some other boundary through a cylinder diagram. The two fates correspond to zero and one closed universe respectively, and thus a $\ket{Z}$ state is the linear combination of states with $N=0$ and $N=1$. When there are $n$ $Z$ boundaries, it is the combination of $m$, from $0$ to $n$, closed universes. 
\end{itemize}

\cite{Wormhole_Factorization} proposes connections between the Gutzwiller representation and $\alpha$ states to account for the ramp of the spectral form factor, in the CGS limit. Marolf-Maxfield states and $\alpha$ states can be generalised beyond the CGS limit. As for the $N$ basis, the canonically quantised states are the most natural candidates. The main idea is introduced below. Note that it differs from \cite{Wormhole_Factorization} in some aspects.

Canonical states are denoted $\ket{i}$ for brevity. $\alpha$ states can be expanded as:
\begin{equation}
    \ket{\alpha} = \sum_i C_{i \alpha} \ket{i}
\end{equation}
Then,
\begin{align}
    Z_1^{(\alpha)} \braket{\text{HH}|\alpha} & = \braket{\text{HH} | \hat{Z}_1 | \alpha } = \sum_i \braket{\text{HH} | \hat{Z}_1 | i } C_{i\alpha} \\
    Z_2^{(\alpha)} \braket{\text{HH}|\alpha} & = \braket{\text{HH} | \hat{Z}_2 | \alpha } = \sum_i \braket{\text{HH} | \hat{Z}_2 | i } C_{i\alpha} \\
    Z_2^{(\alpha)} \braket{\alpha|\text{HH}} & = \braket{\alpha | \hat{Z}_2 | \text{HH}} = \sum_i \braket{i | \hat{Z}_2 | \text{HH}} C^*_{i\alpha}
\end{align}
When $\hat{Z}_1 = \text{Tr}(\mathrm{e}^{-\mathrm{i} H t })$, an asymptotic Marolf-Maxfield boundary with $\beta = \mathrm{i} T$ and $\hat{Z}_2 = \text{Tr}(\mathrm{e}^{\mathrm{i} H t})$, the product $\hat{Z}_1 \hat{Z}_2$ is the spectral form factor. For $\ket{\alpha}$ with a non-zero $\braket{\text{HH} | \alpha}$, redefine the variables for later convenience,
\begin{equation}
    A_{i\alpha} := \frac{1}{\braket{\text{HH} | \alpha}} \braket{\text{HH} | \hat{Z}_1 | i } C_{i\alpha} \;,\;\; B_{i\alpha} :=\frac{1}{\braket{ \alpha |\text{HH}}} \braket{ i| \hat{Z}_2 | \text{HH}} C^*_{i\alpha}
\end{equation}
As a result, 
\begin{align}
    Z_1^{(\alpha)} = \sum_i A_{i\alpha} \; & ,\; Z_2^{(\alpha)} = \sum_i B_{i\alpha} \\
    \braket{ \text{HH} | Z_1 Z_2 | \text{HH} } & = \int d\alpha \, \braket{ \text{HH} | Z_1 | \alpha} \braket{\alpha | Z_2 | \text{HH} } \\
    \braket{ \text{HH} | Z_1 | \alpha} \braket{\alpha | Z_2 | \text{HH} } & = \braket{\text{HH} | \alpha} \braket{\alpha | \text{HH}} Z_1^{(\alpha)} Z_2^{(\alpha)} \\
    & = \braket{\text{HH} | \alpha} \braket{\alpha | \text{HH}} \sum_{ij} A_{i \alpha} B_{j\alpha} 
\end{align}
The $(i,j)$ sum is reminiscent of the Gutzwiller sum. On the other hand, isometry of the min-cut map means,
\begin{equation}
    \braket{ \text{HH} | Z_1 Z_2 | \text{HH} } = \sum_i \braket{\text{HH} | Z_1 | i} \braket{i | Z_2 | \text{HH}}
\end{equation}
which is a single sum, reminiscent of the diagonal approximation. This diagonal approximation here contains more information than a cylinder. Higher-genus diagrams are also taken into account. The $\alpha$ integral functions as a statistical average with respect to the measure $\mathrm{d} \alpha \braket{\text{HH} | \alpha} \braket{\alpha|\text{HH}} $:
\begin{equation}
    \mathbb{E}_{\alpha} (A_{i\alpha} B_{j\alpha}) = \delta_{ij} \braket{\text{HH} | \hat{Z}_1 | i } \braket{ i| \hat{Z}_2 | \text{HH}}
\end{equation}
The idea of coarse-graining is to find an operation $\mathbb{F}$ which:
\begin{enumerate}
    \item does not involve averaging over $\alpha$,    
    \item agrees with $\mathbb{E}_{\alpha}$ on the right hand side,
    \item and is consistent with the intuition that it smooths out the quantum noise. Such an $\mathbb{F}$ is also called a filter, named after \cite{Liu:Filter}.
\end{enumerate}

A sloppy definition of such a filter ``taking the diagonal sum in terms of canonical states" is not satisfactory enough. Here is a hand-wavy check of condition 3 for the special case $\hat{Z}_1 = \hat{Z}_G(b_1)$ and $\hat{Z}_2 = \hat{Z}_G(b_2)$ at $\mathcal{O}(1)$, where the $(i,j)$ double sum localises to:
\begin{align}
    & i \sim \min(b_1)\; ,\;\; j \sim \min(b_2) \\
    & A_{i\alpha} \sim \frac{\braket{\min(b_1)|\alpha}}{\braket{\text{HH}|\alpha}} \; , \;\; B_{\alpha i} \sim \frac{\braket{\alpha|\min(b_2)}}{\braket{\alpha|\text{HH}}}
\end{align}
The divisions by $\braket{\text{HH}|\alpha}$ and $\braket{\alpha|\text{HH}}$ drop ``vacuum diagrams" of the $\alpha$ background (see Sec. \ref{app:pert_isomorphism}). As a result, at $\mathcal{O}(1)$,
\begin{equation}
    A_{i\alpha} \approx f_H(b_1) \;,\; B_{\alpha i } \approx f_H^*(b_2) \;,\; Z^{(\alpha)}_1 \, Z^{(\alpha)}_2 \approx f_H(b_1) \, f_H^*(b_2)
\end{equation}
After the average over $\alpha$, $\braket{Z_1 Z_2} \approx \frac{\delta(b_1 - b_2)}{b_1}$. The goal is to see this qualitative behaviour by coarse-graining $f_H(b_1) \, f_H^*(b_2)$. According to \cite{alpha_Demystified},
\begin{equation}
    f_H(b) = \frac{2}{b} \text{Tr}\cos( b \sqrt{H}) - \frac{2}{b}\int_0^{+\infty} dE \, \rho_0(E) \cos(b\sqrt{E})
\end{equation}
$\rho_0(E)$ is the disk density of states of JT gravity. It is also the coarse-grained spectrum of a typical $H$. There is a heuristic yet non-rigorous way to see the erratic behaviours of $f_H(b)$. Take an energy window centred around $\lambda$ of $H$, and study $f_H(b)$ in this energy window \footnote{An energy window guarantees convergence, and also simplifies the study. Restriction to the window does not change qualitative conclusions because quantum chaos features local correlation of the spectrum \cite{Semiclassical_Ramp,Saad_correlator}.}. If $\lambda_1$ and $\lambda_2$ belong to the window,
\begin{equation}
    \sqrt{\lambda_1} - \sqrt{\lambda_2} = \frac{\lambda_1 - \lambda_2}{\sqrt{\lambda_1} + \sqrt{\lambda_2}} \approx \frac{1}{2\sqrt{\lambda}} (\lambda_1 - \lambda_2)
\end{equation}
As a result, if the spectrum $\{\lambda_i\}$ within an energy window is chaotic, so is $\{\nu_i:=\sqrt{\lambda_i}\}$. Define
\begin{equation}
    W(t) := \sum_i \mathrm{e}^{-\mathrm{i} \nu_i t}
\end{equation}
Its coarse-graining is $\braket{W(t)}$. As for
\begin{equation}
    \Big[ W(t_1) - \braket{W(t_1)} \Big] \Big[ W(-t_2) - \braket{W(-t_2)} \Big]
\end{equation}
When $t_1 = t_2$, some phases cancel against each other, and its coarse-graining is non-zero. When $t_1 \neq t_2$, phases fail to cancel generically and the coarse-graining tends to zero. This is essentially the story of coarse-graining $f_H(b_1) \, f_H^*(b_2)$, where
\begin{equation}
    f_H(b) = \frac{1}{b} \big( W(b) + W(-b) \big) - \frac{1}{b} \braket{ W(b) + W(-b) }
\end{equation}
$f_H(b_1) \, f_H^*(b_2)$ vanishes when $b_1 \neq b_2$ because phases do not cancel, and thus do not survive coarse-graining.

\textbf{Comments: }
\begin{itemize}
    \item The interpretation here is highly speculative. Interpretations as speculative are available for any complete orthogonal basis other than the canonical basis. Condition 3 should be checked against each proposal. It is fine to have different co-existing interpretations as coarse-graining schemes are not unique. 
    \item Still, the interpretation here visualises the half-wormholes in \cite{Wormhole_without_Averaging,Grav_Factorized,alpha_Demystified} as the $A$'s and $B$'s. On each half-wormhole geometry, there is a $Z$ boundary and a sum over min-cut boundaries. 
    \item The analysis becomes more involved for higher-point functions, where the diagonal sum is replaced by the scattering amplitudes of canonical states introduced in Sec. \ref{subsub:amplitude_canonical}. 
\end{itemize}

\subsection{Pre-GNS Space}
Sec. \ref{sec:non-comm-alg} proposed that observables can be defined by restricted gravitational path integrals, and are denoted $(J_2|\mathcal{O}|J_1)$. Observables defined so may not be linear in the Marolf-Maxfield Hilbert space, see also \cite{Saad_Wormhole}. There are three perspectives:
\begin{enumerate}
    \item These observables cannot be observed (the \textbf{caveat} in Sec. \ref{sec:non-comm-alg}),
    \item The Marolf-Maxfield Hilbert space should be enlarged to render it linear,
    \item It is fine to study non-linear observables.
\end{enumerate}

This subsection comments on the second possibility. Recall that to construct the Marolf-Maxfield Hilbert space through the GNS construction, null states should be quotiented out. The vector space before taking the quotient is called the pre-GNS vector space. The observables defined above may fail to be linear in the Marolf-Maxfield space because they may map null states to non-null states: when the past boundary condition is null, the whole quantity can be non-zero \footnote{A state is a null state when its inner products with all states vanish. The vanishing rests on perfect cancellation among configurations in the path integral. An observable by definition weighs the configurations differently, which can spoil the cancellation. }. Meanwhile, the observables are linear operators, or at least sesquilinear forms, on the pre-GNS space. \textit{One approach} for the second possibility above is to promote the pre-GNS space to be a Hilbert space, with an inner product different from the Marolf-Maxfield one. For example, for JT gravity, it is (emphasised by the subscript p):
\begin{align}
    \braket{\Omega|\Omega}_{\text{p}} & = 1 \;,  \\
    \braket{Z(\beta)|Z(\beta')}_{\text{p}} & = \delta(\beta - \beta')  \;, \\
    \braket{Z(\beta_1)...Z(\beta_n) | Z(\beta_1') ... Z(\beta_m')}_{\text{p}} & = \delta_{nm} \sum_{\sigma \in \mathfrak{S}_n} \delta(\beta_1 - \beta_{\sigma(1)}') \,... \,  \delta(\beta_n - \beta_{\sigma(n)}')
\end{align}
Marolf-Maxfield inner products can be understood as matrix elements of the ``Marolf-Maxfield operator" $\hat{M}$ in this enlarged Hilbert space:
\begin{equation}
    \braket{Z(\beta_1)...Z(\beta_n)|\hat{M}|Z(\beta_1') ... Z(\beta_m')}_{\text{p}} = \braket{Z(\beta_1) ... Z(\beta_n) | Z(\beta_1') ... Z(\beta_m') }_{\text{MM}}
\end{equation}
These identities can also be viewed as the definition of $\hat{M}$. If $\hat{M}$ is a positive semi-definite operator in the pre-GNS space, the induced sesquilinear form on the right-hand side is also positive semi-definite. The eigenstates of $\hat{M}$ with eigenvalue $0$ are called null states of $\hat{M}$. The Marolf-Maxfield Hilbert space is obtained by quotienting out the null states and then taking the completion. Restricted gravitational path integrals define sesquilinear forms on the pre-GNS space, which need not descend to well-defined sesquilinear forms on the Marolf-Maxfield Hilbert space.

Some ``observables", such as R\'enyi entropy and von Neumann entropy of Marolf-Maxfield states, are still genuinely non-linear in this pre-GNS space. It is not a contradiction. Such non-linear ``observables" are not calculated directly on a restricted path integral with \textit{one} past boundary and \textit{one} future boundary. They are calculated by \textit{replicated} restricted gravitational path integrals, of whom Ryu-Takayanagi formula is an approximation. An even ``larger" Hilbert space\footnote{The replica Hilbert space is a natural candidate for continuous (non-linear) observables. Entanglement entropy is continuous with respect to the state. As for complexity, disparate definitions are studied. In some definitions, complexity is discontinuous, and the replica Hilbert space may not be enough. } is needed to render these observables linear. This thread is not carried on because it goes even beyond quantum mechanics.

A quip summary of this subsection is:
\begin{quotation}
    In this paper, the canonically quantised Hilbert space is called the bulk Hilbert space. However, it may fail to linearly represent all bulk ``observables" defined by weighted gravitational path integrals. The pre-GNS space, defined by boundary conditions, is more bulky.
\end{quotation}

\subsection{Lorentzian Physics}
The min-cut rule is defined in Euclidean signature, on real hyperbolic surfaces. Many physical dynamical quantities explicitly involve Lorentzian evolution. Practically, these Lorentzian quantities can be calculated in the canonically quantised (min-cut) states by analytic continuation from analogous Euclidean quantities (see \cite{Saad_Wormhole} for discussion of Lorentzian evolution of the min-cut). A systematic and geometric way to study the map from boundary states to bulk  canonically quantised states on complex geometries is still an open question. Given the connection of dS${}_2$ to negative AdS${}_2$, a prescription to deal with generic complex geometries may open up a window to quantum gravity beyond AdS. 
\vspace{2em}
\section*{Acknowledgements}
I thank Ahmed Abdalla, Simon Caron-Huot, Frank Ferrari, Zhenbin Yang, and Ying Zhao for helpful discussions. This work is supported by NSFC Grant No.12447108, 12342501, and by Tsinghua University Dushi Program (No.20251080043 and No.20261080110).

\appendix
\section{Useful Formulae for Matrix Calculation}
\label{app:subtleties}
This section packages some miscellaneous yet useful formulae of matrix calculation. Some formulae do not apply to generic super-matrices, but suffice this paper. 

\subsection{Propagators}
For an Hermitian matrix integral with Gaussian weight,
\begin{equation}
    \exp\{-\text{Tr}(\Lambda M^2)\} \;\;,\;\; \Lambda = \text{diag}(\Lambda_1,...,\Lambda_Q)
\end{equation}
Its propagator is given by:
\begin{equation}
    \wick{\c M_{ij} \c M_{kl} } = \frac{\delta_{il} \delta_{jk}}{\Lambda_i + \Lambda_j}
\end{equation}

As for the supersymmetric analogue, bosonic indices are denoted  $i,j,k$,  while fermionic ones are denoted $a,b,c$. $A,B,C$ are used for both. For a super matrix $S$, $S_{ij}$ and $S_{ab}$ are c-numbers while $S_{ia}$ and $S_{ai}$ are Grassmann numbers. Super-trace is defined as $\text{Str}(S) = \sum_i S_{ii} - \sum_a S_{aa} $. The super-matrix can be organised into $2\times 2$ blocks:
\begin{equation}
    S = \begin{pmatrix}
        S^{(bb)}  &  S^{(bf)} \\
        S^{(fb)}  &  S^{(ff)} 
    \end{pmatrix} \; , \;  S^{(bb)}_{ij} = S_{ij} \,,\; S^{(ff)}_{ab} = S_{ab} \,,\; S^{(bf)}_{ia} = S_{ia} \,,\; S^{(fb)}_{ai} = S_{ia}
\end{equation}
The super-trace and super-determinant are:
\begin{align}
    \text{Str}(S) & = \text{Tr}(S^{(bb)}) - \text{Tr}(S^{ff}) \;,\\
    \text{Sdet}(S) & = \frac{\det\bigg(S^{(bb)} - S^{(bf)} \big(S^{(ff)}\big)^{-1} S^{(fb)} \bigg)}{\det(S^{(ff)})} \;,\; \text{if } \det(S^{(ff)}) \neq 0 \;, \\
    \frac{1}{\text{Sdet}(S)} & = \frac{\det\bigg(S^{(ff)} - S^{(fb)} \big(S^{(bb)}\big)^{-1} S^{(bf)} \bigg)}{\det(S^{(bb)})} \;,\; \text{if } \det(S^{(b)}) \neq 0
\end{align}

These definitions satisfy:
\begin{equation}
    \text{Str}(S_1 S_2) = \text{Str}(S_2 S_1) \;,\; \text{Sdet}(S) = \mathrm{e}^{\text{Str}\big(\ln(S) \big)} \;,\; \text{Sdet}(S_1 S_2) = \text{Sdet}(S_1) \, \text{Sdet}(S_2)
\end{equation}

$v$ is a vector and $v^{\dagger}$ is its Hermitian conjugate. The Gaussian integral (suppose that $A$ is positive definite, otherwise, some contour deformation is needed to define the integral)
\begin{equation}
    \int \mathrm{d}v \, \mathrm{d}v^{\dagger} \; \mathrm{e}^{-v^{\dagger} A v}
\end{equation}
is proportional to $\frac{1}{\det(A)}$ when entries of $v$ are c-numbers and is proportional to $\det(A)$ when entries of $v$ are Grassmannian. For a super-vector $v$, $A$ is also super-symmetric and the answer is proportional to $\frac{1}{\text{Sdet}(A)}$ . The propagator is, up to a proportional factor:
\begin{equation}
    \wick{\c v_i \, \c v^*_j} \propto (A^{-1})_{ij}
\end{equation}
This can be easier proved by diagonalising $A$. $A = UDU^{\dagger}$. $D_{ij} = d_i \delta_{ij}$. $v = Uw$. $\braket{w_i w^*_j} \propto \frac{\delta_{ij}}{d_i}$.
\begin{equation}
    \braket{v_i v^*_j} = \braket{\sum_{kl} U_{ik} w_k U^*_{jl} w^*_l} \propto (A^{-1})_{ij}
\end{equation}

This provides another perspective on super-determinants. A super-matrix $S$ atcs on a super-vector space: which is graded and consists of bosonic and fermionic subspaces. Denote the eigenvalues in the bosonic and fermionic subspaces as $\lambda_i$ and $\lambda'_a$ respectively. They are the spectrum of $S$. The super-determinant is:
\begin{equation}
    \text{Sdet}(S) = \frac{\prod_i \lambda_i}{\prod_a \lambda'_a}
\end{equation}

Now consider a Gaussian distribution for a super-matrix and study its propagators. The Gaussian weight is:
\begin{equation}
    \exp\{ -\text{Str}(\Lambda M^2) \} 
\end{equation}
$\Lambda$ is still a c-numbered diagonal matrix . $\text{Str}$ is the super-trace and
\begin{equation}
    \text{Str}(\Lambda M^2) = \sum_A (-1)^{|A|} \Lambda_A M_{AB} M_{BA}
\end{equation}
$|A|$ is the parity of index $A$, which is zero for bosonic indices and one for fermionic indices. $M_{AB} M_{BA} = (-1)^{|A|+|B|}M_{BA} M_{AB}$.

In this Gaussian weight, $M_{ia}$ always appears with $M_{ai}$ :
\begin{equation}
    \exp\{- \Lambda_{i} M_{ia} M_{ai} + \Lambda_{a} M_{ai} M_{ia} \} = \exp\{ -(\Lambda_i + \Lambda_a) M_{ia} M_{ai} \}
\end{equation}
Wick contractions are, 
\begin{equation}
    \wick{\c M_{ia} \c M_{AB}} = -\frac{\delta_{Aa} \delta_{iB}}{\Lambda_i + \Lambda_a} \;,\;\; \wick{\c M_{AB} \c M_{ia}} = \frac{\delta_{Aa} \delta_{iB}}{\Lambda_i + \Lambda_a}
\end{equation}

Specifically, $M_{ij}$ is bosonic, and as in a normal bosonic matrix, 
\begin{equation}
    \wick{\c M_{ij} \c M_{AB} } = \frac{\delta_{iB} \delta_{jA}}{\Lambda_i + \Lambda_j}
\end{equation}
$M_{ab}$ is also bosonic, but it has with the ``wrong" sign in the weight:
\begin{equation}
    \exp\{ \sum_{ab}\Lambda_a M_{ab} M_{ba} \}
\end{equation}
They are integrated along the imaginary axis, and as a result,
\begin{equation}
    \wick{\c M_{ab} \c M_{AB}} = -\frac{\delta_{aB} \delta_{Ab}}{\Lambda_a + \Lambda_b}
\end{equation}
In summary,
\begin{equation}
    \wick{\c M_{AB} \c M_{CD}} = (-1)^{|B|} \frac{\delta_{AD} \delta_{BC}}{\Lambda_A + \Lambda_{B}}
\end{equation}
The following identities are also useful:
\begin{align}
    & \text{Str}(M^3) = \sum_{ABC} (-1)^{|A|} M_{AB} M_{BC} M_{CA} \\
    & (-1)^{|A|} M_{AB} M_{BC} M_{CA} = (-1)^{|B|} M_{BC} M_{CA} M_{AB} 
\end{align}

\subsection{Tensor Products}

Tensor product of super-matrices $S_{AB}$ and $\tilde{S}_{\tilde{A} \tilde{B}}$ has two popular definitions:
\begin{align}
    \text{Kronecker product: } & (S \otimes \tilde{S})_{A\tilde{A},B\tilde{B}} = S_{AB} \tilde{S}_{\tilde{A} \tilde{B}} \\
    % \text{Koszul sign rule: } & (S \,\widehat{\otimes} \, \tilde{S})_{A\tilde{A},B\tilde{B}} = (-1)^{|\tilde{S}|\tilde{B} +(|S| + |A| + |B|) |\tilde{A}|} S_{AB} \tilde{S}_{\tilde{A} \tilde{B}} \\
    \text{Koszul sign rule: } & (S \,\widehat{\otimes} \, \tilde{S})_{A\tilde{A},B\tilde{B}} = (-1)^{(|A| + |B|) |\tilde{A}|} S_{AB} \tilde{S}_{\tilde{A} \tilde{B}}
\end{align}

The Koszul sign rule implies:
\begin{align}
    (S \,\widehat{\otimes}\, \tilde{S}) (S' \,\widehat{\otimes}\, \tilde{S}') & = (SS' \, \widehat{\otimes} \, \tilde{S} \tilde{S}') \\
    (S \, \widehat{\otimes} \, \mathbb
    1) (\mathbb{1} \widehat{\otimes} \tilde{S}) & = (\mathbb{1} \widehat{\otimes} \tilde{S}) (S \, \widehat{\otimes} \, \mathbb
    1) = S \, \widehat{\otimes} \, \tilde{S} \\
    \text{Str}(S \, \widehat{\otimes} \, \tilde{S}) & = \sum_{i\alpha} (-1)^{|i| + |\alpha|} (S \, \widehat{\otimes} \, \tilde{S})_{i\alpha,i\alpha} \\
    & = \sum_i (-1)^{|i|} S_{ii} \sum_{\alpha} (-1)^{|\alpha|} S_{\alpha\alpha} \\
    & = \text{Str}(S) \, \text{Str}(\tilde{S}) \\ % Applies to Parity-even super-matrices only 
    \text{Str}(e^{S}) \, \text{Str}(e^{\tilde{S}}) & = \text{Str}( e^{S} \, \widehat{\otimes} \, e^{\tilde{S}} ) = \text{Str}\big( (e^S \, \widehat{\otimes} \, \mathbb{1}) (\mathbb{1} \, \widehat{\otimes} \, e^{\tilde{S}})\big) \\
    & = \text{Str}\big( e^{S \, \widehat{\otimes} \, \mathbb{1}} \, e^{\mathbb{1} \, \widehat{\otimes} \, \tilde{S}} \big) = \text{Str}\big( e^{S \, \widehat{\otimes} \, \mathbb{1} + \mathbb{1} \, \widehat{\otimes} \, \tilde{S}} \big)
\end{align}

\subsection{Transpose}
The familiar transpose is replaced by a super-transpose: 
\begin{align}
    S = \begin{pmatrix}
        S^{(bb)} & S^{(bf)} \\
        S^{(fb)} & S^{(ff)}
        \end{pmatrix} \; & , \; S^{ST} = \begin{pmatrix}
            (S^{(bb)})^{T } & (S^{(fb)})^T \\
            -(S^{(bf)})^T & (S^{(ff)})^T 
        \end{pmatrix} \\
        (S^{ST})_{AB} & = (-1)^{|A|(|A| + |B|)} S_{BA}
\end{align}
Super-transpose preserves the super-determinant:
\begin{equation}
    \text{Sdet}(S^{ST}) = \text{Sdet}(S)
\end{equation}

Similarly, $\text{Str}(S^n) = \text{Str}\big( (S^{ST})^n \big)$. As a result, $S$ and $S^{ST}$ share the same spectrum.

If the spectra of  $S$ and $\tilde{S}$  are respectively $\{\lambda_i.\lambda_a'\}$ and $\{ \tilde{\lambda}_{\tilde{i}} , \tilde{\lambda}_{\tilde{a}}' \}$,
\begin{equation}
    \text{Sdet}(S\, \widehat{\otimes} \, \mathbb{1} + \mathbb{1} \, \widehat{\otimes} \, \tilde{S} ) = \frac{\prod_{i_1 \tilde{a}_1} (\lambda_{i_1} + \tilde{\lambda}_{\tilde{a}_1}) \prod_{a_2 \tilde{a}_2} (\lambda_{a_2}' + \tilde{\lambda}_{\tilde{a}_2}') }{\prod_{a_3 \tilde{i}_3} (\lambda'_{a_3} + \tilde{\lambda}_{\tilde{i}_3}) \prod_{i_4 \tilde{a}_4} (\lambda_{i_4} + \tilde{\lambda}'_{\tilde{a}_4}) }
\end{equation}
It depends on the spectra of $S$ and $\tilde{S}$ only, and thus,
\begin{equation}
    \text{Sdet}(S\, \widehat{\otimes} \, \mathbb{1} + \mathbb{1} \, \widehat{\otimes} \, \tilde{S} ) = \text{Sdet}\Big(S\, \widehat{\otimes} \, \mathbb{1} + \mathbb{1} \, \widehat{\otimes} \, \big(\tilde{S}\big)^{ST} \Big)
\end{equation}

The following integral
\begin{equation}
    \int \mathrm{d}T\,\mathrm{d}\bar{T} \, \exp\big\{\text{Str}(\bar{T} S T) + \text{Str}(T \tilde{S} \bar{T})\big\} = \int \mathrm{d}T\,\mathrm{d}\bar{T} \, \exp\Big\{ \sum_{\tilde{A},A,B} \bar{T}_{\tilde{A} A} S_{AB} T_{B\tilde{A}} + \sum_{A,\tilde{A},\tilde{B}} T_{A\tilde{A}} \tilde{S}_{\tilde{A} \tilde{B}} \bar{T}_{\tilde{B} A} \Big\}
\end{equation}
is proportional to:
\begin{equation}
    \frac{1}{\text{Sdet}(S\, \widehat{\otimes} \, \mathbb{1} + \mathbb{1} \, \widehat{\otimes} \, \tilde{S} )} = \frac{1}{\text{Sdet}\Big(S\, \widehat{\otimes} \, \mathbb{1} + \mathbb{1} \, \widehat{\otimes} \, \big(\tilde{S}\big)^{ST} \Big)}
\end{equation}

\section{Examples of Perturbative Isomorphism}
\label{app:pert_isomorphism}

Sec. \ref{subsec:recursion_algorithm}  proposes abstractly with a linear-algebra reasoning that the min-cut map is perturbatively an isomorphism. This appendix studies some concrete examples in JT gravity using $\alpha$-states.

Sec. \ref{subsec:rev_min-cut} shows that the min-cut map is an isometry. In other words, inner products of Marolf-Maxfield states (MM) can be calculated by expanding the states in the canonical basis:
\begin{equation}
    \braket{\text{MM}_1 | \text{MM}_2} = \sum_{\min} \braket{\text{MM}_1 | \min} \braket{\min | \text{MM}_2}
\end{equation}
$\alpha$-states form an orthonormal complete basis of the Marolf-Maxfield Hilbert space. The min-cut map is perturbatively an isomorphism if the following identity holds at all perturbative orders:
\begin{equation}
    \braket{\min {}_1|\min{}_2} = \int d\alpha \braket{\min{}_1 | \alpha} \braket{\alpha | \min{}_2} 
    \label{eq:insert_alpha_isometry}
\end{equation}
which this appendix gives some hints.

\subsection{Review of Alpha-States and the Motivation}
\begin{figure}
    \centering
    \begin{tikzpicture}
        % Draw the blue pair of boundaries. 
        \draw[blue] (0,-1) arc(-90:90: 0.5 and 1) ; % The left boundary.
        \draw[blue,dashed] (0,1) arc(90: 270: 0.5 and 1) ;
        \draw[blue] (2,0) ellipse (0.5 and 1) ; % The right boundary.
        % \draw[decorate, decoration = {coil, amplitude = 0.1cm, segment length = 0.1cm, aspect = 0.5}] (0,0) -- (2,0) ; % A spring connecting the two boundaries.
        \draw[blue] (0,0) -- (2,0) ; 
        \draw (-1,1) -- (0,1) ;
        \draw (-1,-1) -- (0,-1) ;
        \draw (2,1) -- (3,1) ;
        \draw (2,-1) -- (3,-1) ;
        % Draw the red boundary. 
        \draw[red] (6,-1) arc(-90:90: 0.5 and 1) ; 
        \draw[red,dashed] (6,1) arc(90: 270: 0.5 and 1) ;
        \draw (5,1) -- (6,1) ;
        \draw (5,-1) -- (6,-1) ;
    \end{tikzpicture}
    \caption{These are the two types of boundaries introduced in the exponential of Eq. (\ref{eq:alpha_JT}). They will be called blue (\textbf{left}) and red (\textbf{right}) boundaries. Blue boundaries always come in pairs (emphasised by the blue link), with a negative sign. The two boundaries in the pair have identical lengths. The red boundary of length $b$ always comes with an $f_H(b)$ factor. An $\alpha$-state can have any number of these boundaries.}
    \label{fig:alpha_bdries}
\end{figure}
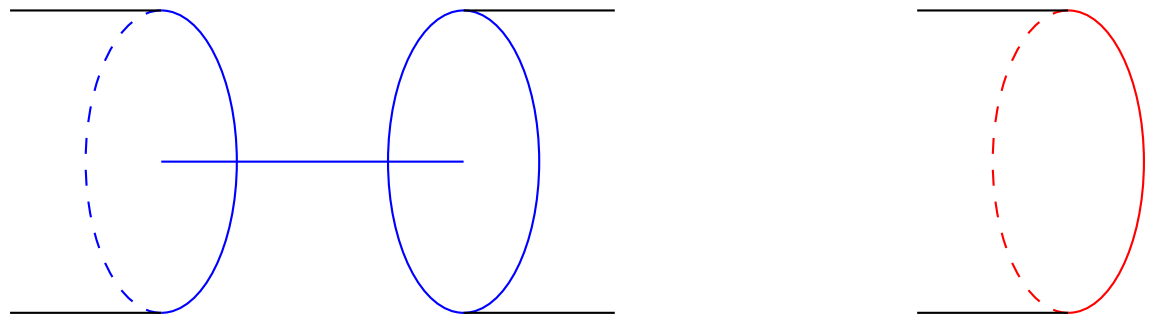

This subsection takes the proposal of $\alpha$-states in \cite{alpha_Demystified},
\begin{equation}
    \ket{\alpha} \propto \exp\Big\{ -\frac{1}{2} \int \mathrm{d}b \, b\, \hat{Z}_G(b) \hat{Z}_G(b) + \int \mathrm{d}b\, b \, f_H(b)\,\hat{Z}_G(b) \Big\} \, \ket{\text{HH}}
    \label{eq:alpha_JT}
\end{equation}
$\hat{Z}_G(b)$ is a Marolf-Maxfield operator marking a geodesic boundary of length $b$. $H$ in $f_H(b)$ plays the role of $\alpha$ parameters: JT gravity is dual to a double-scaled random matrix model of $H$. When eigenvalues of $H$ are fixed (no longer random), multi-point correlators of $\text{Tr}(\mathrm{e}^{-\beta H})$ factorise. Different sets of fixed eigenvalues correspond to different $\alpha$'s. $f_H(b)$ is a function dependent on the eigenvalues of $H$. Details of $f_H(b)$ are not important here. Sec. \ref{subsec:Factorization} will make comments on $\alpha$-states using the qualitative property that $f_H(b)$ is erratic when $b$ is large. In the Taylor expansion of the exponential of Eq. (\ref{eq:alpha_JT}), contractions of the $\hat{Z}_G$ operators \footnote{A contraction of two Marolf-Maxfield operators is a cylinder diagram whose boundaries are the two Marolf-Maxfield operators.} are excluded because they have been renormalised into coefficients of the two terms in Eq. (\ref{eq:alpha_JT}). $\ket{\alpha}$ can have an arbitrary number of boundaries shown in Fig. \ref{fig:alpha_bdries}.

\cite{alpha_Demystified}  calculates inner products of $\ket{b_1,...,b_n}:= \hat{Z}_G(b_1) ... \hat{Z}_G(b_n) \ket{\text{HH}}$ and $\ket{\alpha}$.
\begin{equation}
    \braket{b_1,...,b_n | \alpha} = f_H(b_1) ... f_H(b_n)
\end{equation}
It is encapsulated by an $n$-cylinder diagram. Each cylinder has one $b_i$ external boundary and one $\int db\,b \, f_H(b) \hat{Z}_G(b)$ from $\ket{\alpha}$. All the other would-be diagrams cancel each other. \cite{alpha_Demystified}  goes on to show that: 
\begin{align}
    & \int \mathrm{d}\alpha \, f_H(b_1) ... f(b_n) = \bra{\text{HH}} \hat{Z}_G(b_1)... \hat{Z}_G(b_n) \ket{\text{HH}}  \\
    & \int \mathrm{d} \alpha \braket{b_1,...,b_n|\alpha} \braket{\alpha|b_1',...,b_m'} = \braket{b_1,...,b_n|b_1',...,b_m'} \\
    & \text{E. g. } \int \mathrm{d}\alpha \braket{b|\alpha} \braket{\alpha|b'} = \frac{1}{b} \delta(b-b') + \mathrm{e}^{-2S_{\text{JT}}} \, V_{1,2}(b,b') +...
\end{align}
How will the story change when $\ket{\min(b_1,...,b_n)}$ replace $\ket{b_1,...,b_n}$? The $n$-cylinder diagram remains in $\braket{\min(b_1,...,b_n)|\alpha}$, and thus, it appears that there were undesirable higher-order terms like $V_{1,2}(b,b')$ in $\int d\alpha \braket{\min(b)|\alpha}\braket{\alpha|\min(b')}$. However, the cancellation of other diagrams  does not work perfectly for $\braket{\min(b_1,...,b_n)|\alpha}$, and thus there are extra diagrams. \textbf{If} these extra diagrams turn out to cancel the undesirable higher-order terms, $\braket{\min(b)|\min(b')}$ is obtained. And if a similar mechanism applies to all canonically quantised states, isomorphism of the min-cut map is established (perturbatively). Hints at \textit{the} ``\textbf{If}" are presented presently.

\subsection{Examples: Inner Products with Hartle-Hawking States}
\label{subsec:min_HH_alpha_int}
This subsection serves the hors d'oeuvre: $\braket{\min|\text{HH}}$, which are expected to vanish. The simplest non-trivial example among them is $\braket{\min(b)|\text{HH}}$. This subsection attempts to recover this inner product at $\mathcal{O}(\mathrm{e}^{-S_{\text{JT}}})$ using Eq. (\ref{eq:insert_alpha_isometry}), and suggests that the logic here applies to all $\braket{\min|\text{HH}}$.
\begin{equation}
    \braket{\psi | \text{HH}} \overset{?}{=} \int \mathrm{d} \alpha \braket{\psi|\alpha} \braket{\alpha | \text{HH}} \;\;,\; \bra{\psi} = \bra{\text{MM}} \text{ or } \bra{\min}
\end{equation}
$\braket{\alpha | \text{HH}}$ contains only vacuum diagrams, which can be absorbed by the $\mathrm{d}\alpha$ integration measure. The main focus is $\braket{\psi|\alpha}$. 

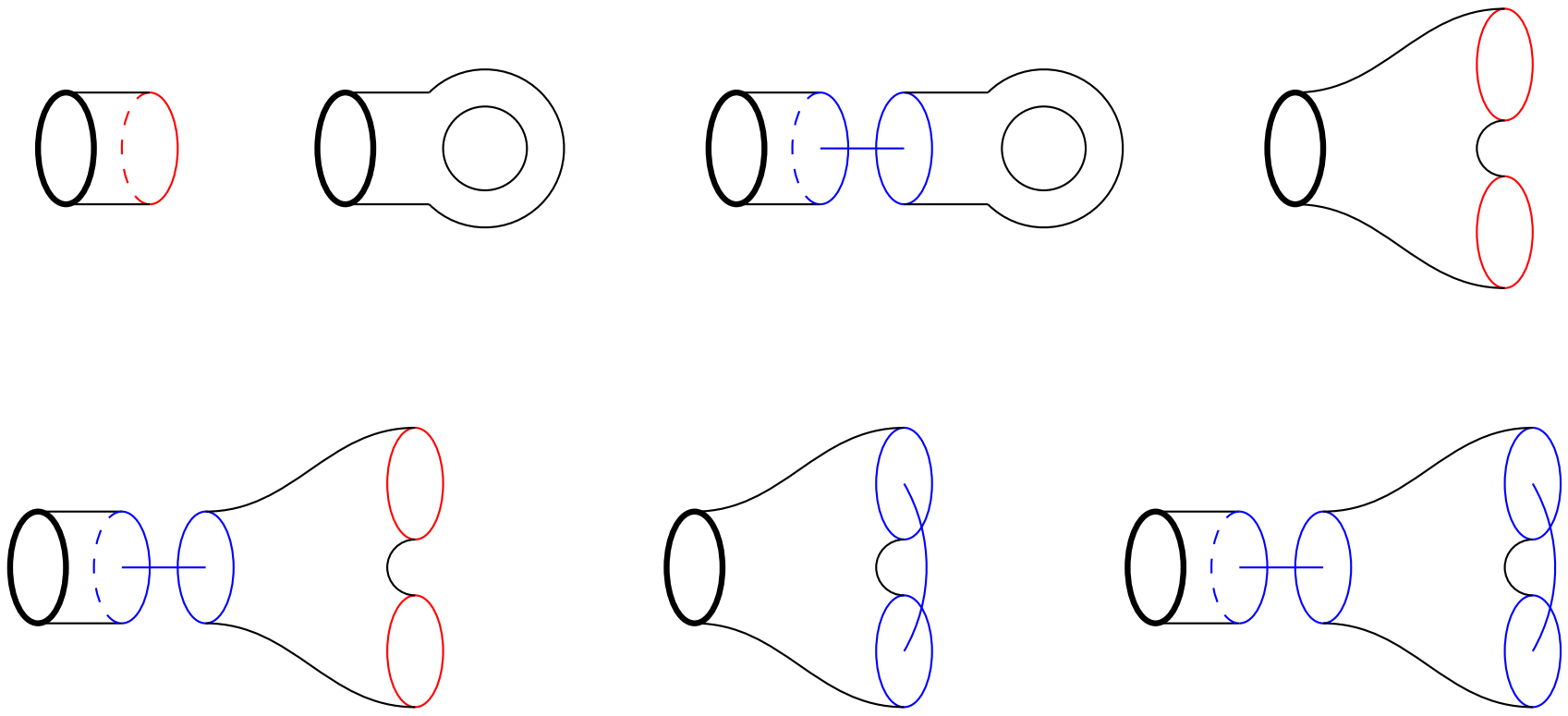
\begin{figure}
    \centering
    \begin{tikzpicture}
        % First.
        \draw[very thick] (0,0) ellipse (0.2 and 0.4) ;
        \draw[red] (0.6,-0.4) arc(-90:90:0.2 and 0.4) ;
        \draw[red,dashed] (0.6,0.4) arc(90:270:0.2 and 0.4) ;
        \draw (0,0.4) -- (0.6, 0.4) ;
        \draw (0, -0.4) -- (0.6, -0.4) ;
        % Second. 
        \begin{scope}[shift = {(2,0)}]
            \draw[very thick] (0,0) ellipse (0.2 and 0.4) ;
            \draw (0,0.4) -- (0.6, 0.4) ;
            \draw (0, -0.4) -- (0.6, -0.4) ;
            \draw (0.6, -0.4) arc(-135:135:{0.4*sqrt(2)})  ; 
            \draw (1,0) circle(0.3) ; 
        \end{scope}
        % Third.
        \begin{scope}[shift = {(6,0)}]
            \draw[very thick] (-1.2, 0) ellipse (0.2 and 0.4) ;
            \draw (-1.2, 0.4) -- (-0.6, 0.4) ;
            \draw (-1.2, -0.4) -- (-0.6, -0.4) ;
            \draw[dashed, blue] (-0.6,0.4) arc(90:270:0.2 and 0.4) ;
            \draw[blue] (-0.6, -0.4) arc(-90:90:0.2 and 0.4) ;
            \draw[blue] (-0.6, 0) -- (0, 0) ;
            \draw[blue] (0,0) ellipse (0.2 and 0.4) ;
            \draw (0,0.4) -- (0.6, 0.4) ;
            \draw (0, -0.4) -- (0.6, -0.4) ;
            \draw (0.6, -0.4) arc(-135:135:{0.4*sqrt(2)})  ; 
            \draw (1,0) circle(0.3) ; 
        \end{scope}
        % Fourth. A three-hole sphere. 
        \begin{scope}[shift = {(8.8,0)}]
            \draw[very thick] (0,0) ellipse (0.2 and 0.4) ;
            \draw[red] (1.5, 0.6) ellipse (0.2 and 0.4) ; 
            \draw[red] (1.5, -0.6) ellipse (0.2 and 0.4) ; 
            \draw (0, 0.4) to[out= 0, in = 180] (1.5, 1) ;
            \draw (0, -0.4) to[out= 0, in = 180] (1.5, -1) ;
            \draw (1.5, 0.2) arc(90:270:0.2) ;
        \end{scope}
        % Fifth. 
        \begin{scope}[shift = {(1,-3)}]
            \draw[very thick] (-1.2, 0) ellipse (0.2 and 0.4) ;
            \draw (-1.2, 0.4) -- (-0.6, 0.4) ;
            \draw (-1.2, -0.4) -- (-0.6, -0.4) ;
            \draw[dashed, blue] (-0.6,0.4) arc(90:270:0.2 and 0.4) ;
            \draw[blue] (-0.6, -0.4) arc(-90:90:0.2 and 0.4) ;
            \draw[blue] (-0.6, 0) -- (0, 0) ;
            \draw[blue] (0,0) ellipse (0.2 and 0.4) ;
            \draw[red] (1.5, 0.6) ellipse (0.2 and 0.4) ; 
            \draw[red] (1.5, -0.6) ellipse (0.2 and 0.4) ; 
            \draw (0, 0.4) to[out= 0, in = 180] (1.5, 1) ;
            \draw (0, -0.4) to[out= 0, in = 180] (1.5, -1) ;
            \draw (1.5, 0.2) arc(90:270:0.2) ;
        \end{scope}
        % Sixth. 
        \begin{scope}[shift = {(4.5, -3)}]
            \draw[very thick] (0,0) ellipse (0.2 and 0.4) ;
            \draw[blue] (1.5, 0.6) ellipse (0.2 and 0.4) ; 
            \draw[blue] (1.5, -0.6) ellipse (0.2 and 0.4) ; 
            \draw[blue] (1.5, -0.6) arc(-30:30: 1.2) ; 
            \draw (0, 0.4) to[out= 0, in = 180] (1.5, 1) ;
            \draw (0, -0.4) to[out= 0, in = 180] (1.5, -1) ;
            \draw (1.5, 0.2) arc(90:270:0.2) ;
        \end{scope}
        % Seventh.
        \begin{scope}[shift = {(9, -3)}]
            \draw[very thick] (-1.2, 0) ellipse (0.2 and 0.4) ;
            \draw (-1.2, 0.4) -- (-0.6, 0.4) ;
            \draw (-1.2, -0.4) -- (-0.6, -0.4) ;
            \draw[dashed, blue] (-0.6,0.4) arc(90:270:0.2 and 0.4) ;
            \draw[blue] (-0.6, -0.4) arc(-90:90:0.2 and 0.4) ;
            \draw[blue] (-0.6, 0) -- (0, 0) ;
            \draw[blue] (0,0) ellipse (0.2 and 0.4) ;
            \draw[blue] (1.5, 0.6) ellipse (0.2 and 0.4) ; 
            \draw[blue] (1.5, -0.6) ellipse (0.2 and 0.4) ; 
            \draw[blue] (1.5, -0.6) arc(-30:30: 1.2) ; 
            \draw (0, 0.4) to[out= 0, in = 180] (1.5, 1) ;
            \draw (0, -0.4) to[out= 0, in = 180] (1.5, -1) ;
            \draw (1.5, 0.2) arc(90:270:0.2) ;
        \end{scope}
    \end{tikzpicture}
    \caption{These are the sketches of the seven diagrams that \textit{may} show up at $\mathcal{O}(\mathrm{e}^{-S_{\text{JT}}})$ of $\braket{b|\text{HH}}$ and $\braket{\min(b)|\text{HH}}$. They are ordered from left to right, and from the first line to the second. The thick black ellipses mark the $\bra{b}$ or $\bra{\min(b)}$ boundary. The \textbf{first} diagram contributes at $\mathcal{O}(\mathrm{e}^{-S_{\text{JT}}})$ because after averaging over $\alpha$, the $f_H(b)$ of the red boundary contributes as a handle-disk. The \textbf{second} diagram is a cartoon of a handle-disk. In the \textbf{fourth} and the \textbf{fifth} diagrams, the two red boundaries in each of them have different lengths before the average over $\alpha$. But after the average, at $\mathcal{O}(\mathrm{e}^{-S_{\text{JT}}})$, the two red boundaries are linked by a cylinder. The blue curves linking pairs of blue boundaries (\textbf{third, fifth, sixth, seventh}) carry a negative sign. }
    \label{fig:b_alpha_genus_1}
\end{figure}
Seven diagrams may contribute to $\braket{b|\alpha}$ or $\braket{\min(b)|\alpha}$ at $\mathcal{O}(\mathrm{e}^{-S_{\text{JT}}})$, and they are shown in Fig. \ref{fig:b_alpha_genus_1}. See the caption there for illustration of the diagrams. Now compare $\braket{b|\alpha}$ and $\braket{\min(b)|\alpha}$:
\begin{itemize}
    \item For $\braket{b|\alpha}$, \cite{alpha_Demystified} argues that at a \textbf{fixed} $\alpha$, the \textbf{second} diagram cancels the \textbf{third}, the \textbf{fourth} cancels the \textbf{fifth}, and the \textbf{sixth} cancels the \textbf{seventh}. Only the \textbf{first} survives. Averaging the \textbf{first} diagram over $\alpha$ contributes the handle-disk of $\braket{b|\text{HH}} \equiv \braket{\hat{Z}_G(b)}$. 
    \item The cancellations are spoiled when the thick boundary is a min-cut. In the \textbf{second} diagram, it is by no means a min-cut, and thus the \textbf{second} diagram should not contribute. By contrast, in the \textbf{third} diagram, the thick boundary is a min-cut if it is not longer than the left blue boundary, which is always satisfied by the cylinder. In the absence of the \textbf{second} diagram, the \textbf{third} is not cancelled. In the \textbf{fourth} diagram, the thick boundary is a min-cut if it is not longer than the sum of the two red boundaries, and in the \textbf{fifth} diagram, the thick boundary is a min-cut if it is not longer than the left blue boundary (always satisfied). There are no constraints regarding the right blue boundary and the red boundaries in the \textbf{fifth} diagram. As a result, the \textbf{fourth} and the \textbf{fifth} do not cancel each other. Similar arguments apply to the \textbf{sixth} and the \textbf{seventh}. The upshot is that the min-cut condition spoils the \textbf{fixed} $\alpha$ cancellation in \cite{alpha_Demystified}. 
\end{itemize}

There are different types of cancellations after the average over $\alpha$. After the average, the two red boundaries of the \textbf{fourth} diagram have the same length. As a result, the min-cut condition for the \textbf{fourth} (the thick black boundary is not longer than the sum of the two same-length red boundaries) is the same as the \textbf{sixth} (the thick black boundary is not longer than sum of the two same-length blue boundaries). As a result, the \textbf{fourth} diagram cancels the \textbf{sixth}. Likewise, the \textbf{fifth} cancels the \textbf{seventh}. The \textbf{second} diagram vanishes as asserted above. The \textbf{first} and \textbf{third} remain. The \textbf{third} diagram contributes a \textit{negative} handle-disk. After the average over $\alpha$, the \textbf{first} contributes a handle-disk, which cancels the \textbf{third} diagram. And then, there were none. It matches $\braket{\min(b)|\text{HH}} = 0$ at $\mathcal{O}(\mathrm{e}^{-S_{\text{JT}}})$. 

\begin{figure}
    \centering
    \begin{tikzpicture}
        % 1
        \begin{scope}[shift = {(0,0)}]
            \draw[very thick] (0,0) ellipse (0.1 and 0.2) ; % The left-most boundary.
            \draw[blue] (1,-0.2) arc(-90:90:0.1 and 0.2) ; % Three left boundaries. 
            \draw[blue,dashed] (1,0.2) arc(90:270:0.1 and 0.2) ;
            \draw[blue] (1,0.4) arc(-90:90:0.1 and 0.2) ; 
            \draw[blue,dashed] (1,0.8) arc(90:270:0.1 and 0.2) ;
            \draw[blue] (1,-0.8) arc(-90:90:0.1 and 0.2) ; 
            \draw[blue,dashed] (1,-0.4) arc(90:270:0.1 and 0.2) ;
            \draw[blue] (1.3,0) ellipse (0.1 and 0.2) ; % Three right boundaries. 
            \draw[blue] (1.3,0.6) ellipse (0.1 and 0.2) ;
            \draw[blue] (1.3, -0.6) ellipse (0.1 and 0.2) ;
             % Other lines on the left.
            \draw (0, 0.2) to[out = 0, in= 180] (1, 0.8) ;
            \draw (0, -0.2) to[out = 0, in= 180] (1, -0.8) ;
            \draw (1, 0.4) arc(90:270:0.1) ;
            \draw (1, -0.2) arc(90:270:0.1) ; 
            % Other lines on the right. 
            \draw (1.3, -0.4) arc(-90:90:0.1) ;
            \draw (1.3,0.2) arc(-90:90:0.1) ;
            \draw (1.3,-0.8) to[out = 0, in = 0] (1.3, 0.8) ;
            % Linking left and right.
            \draw[blue] (1,0) -- (1.3,0) ;
            \draw[blue] (1,0.6) -- (1.3,0.6) ;
            \draw[blue] (1,-0.6) -- (1.3,-0.6) ;
        \end{scope}
        % 2
        \begin{scope}[shift = {(3,0)}]
            \draw[very thick] (0,0) ellipse (0.1 and 0.2) ; % The left-most boundary.
            \draw[red] (1,-0.2) arc(-90:90:0.1 and 0.2) ; % Three left boundaries. 
            \draw[red,dashed] (1,0.2) arc(90:270:0.1 and 0.2) ;
            \draw[blue] (1,0.4) arc(-90:90:0.1 and 0.2) ; 
            \draw[blue,dashed] (1,0.8) arc(90:270:0.1 and 0.2) ;
            \draw[blue] (1,-0.8) arc(-90:90:0.1 and 0.2) ; 
            \draw[blue,dashed] (1,-0.4) arc(90:270:0.1 and 0.2) ;
            \draw[red] (1.3,0) ellipse (0.1 and 0.2) ; % Three right boundaries. 
            \draw[blue] (1.3,0.6) ellipse (0.1 and 0.2) ;
            \draw[blue] (1.3, -0.6) ellipse (0.1 and 0.2) ;
             % Other lines on the left.
            \draw (0, 0.2) to[out = 0, in= 180] (1, 0.8) ;
            \draw (0, -0.2) to[out = 0, in= 180] (1, -0.8) ;
            \draw (1, 0.4) arc(90:270:0.1) ;
            \draw (1, -0.2) arc(90:270:0.1) ; 
            % Other lines on the right. 
            \draw (1.3, -0.4) arc(-90:90:0.1) ;
            \draw (1.3,0.2) arc(-90:90:0.1) ;
            \draw (1.3,-0.8) to[out = 0, in = 0] (1.3, 0.8) ;
            % Linking left and right.
            \draw[red] (1,0) -- (1.3,0) ;
            \draw[blue] (1,0.6) -- (1.3,0.6) ;
            \draw[blue] (1,-0.6) -- (1.3,-0.6) ;
        \end{scope}
        % 3
        \begin{scope}[shift = {(6,0)}]
            \draw[very thick] (0,0) ellipse (0.1 and 0.2) ; % The left-most boundary.
            \draw[blue] (1,-0.2) arc(-90:90:0.1 and 0.2) ; % Three left boundaries. 
            \draw[blue,dashed] (1,0.2) arc(90:270:0.1 and 0.2) ;
            \draw[red] (1,0.4) arc(-90:90:0.1 and 0.2) ; 
            \draw[red,dashed] (1,0.8) arc(90:270:0.1 and 0.2) ;
            \draw[blue] (1,-0.8) arc(-90:90:0.1 and 0.2) ; 
            \draw[blue,dashed] (1,-0.4) arc(90:270:0.1 and 0.2) ;
            \draw[blue] (1.3,0) ellipse (0.1 and 0.2) ; % Three right boundaries. 
            \draw[red] (1.3,0.6) ellipse (0.1 and 0.2) ;
            \draw[blue] (1.3, -0.6) ellipse (0.1 and 0.2) ;
             % Other lines on the left.
            \draw (0, 0.2) to[out = 0, in= 180] (1, 0.8) ;
            \draw (0, -0.2) to[out = 0, in= 180] (1, -0.8) ;
            \draw (1, 0.4) arc(90:270:0.1) ;
            \draw (1, -0.2) arc(90:270:0.1) ; 
            % Other lines on the right. 
            \draw (1.3, -0.4) arc(-90:90:0.1) ;
            \draw (1.3,0.2) arc(-90:90:0.1) ;
            \draw (1.3,-0.8) to[out = 0, in = 0] (1.3, 0.8) ;
            % Linking left and right.
            \draw[blue] (1,0) -- (1.3,0) ;
            \draw[red] (1,0.6) -- (1.3,0.6) ;
            \draw[blue] (1,-0.6) -- (1.3,-0.6) ;
        \end{scope}
        % 4
        \begin{scope}[shift = {(9,0)}]
            \draw[very thick] (0,0) ellipse (0.1 and 0.2) ; % The left-most boundary.
            \draw[blue] (1,-0.2) arc(-90:90:0.1 and 0.2) ; % Three left boundaries. 
            \draw[blue,dashed] (1,0.2) arc(90:270:0.1 and 0.2) ;
            \draw[blue] (1,0.4) arc(-90:90:0.1 and 0.2) ; 
            \draw[blue,dashed] (1,0.8) arc(90:270:0.1 and 0.2) ;
            \draw[red] (1,-0.8) arc(-90:90:0.1 and 0.2) ; 
            \draw[red,dashed] (1,-0.4) arc(90:270:0.1 and 0.2) ;
            \draw[blue] (1.3,0) ellipse (0.1 and 0.2) ; % Three right boundaries. 
            \draw[blue] (1.3,0.6) ellipse (0.1 and 0.2) ;
            \draw[red] (1.3, -0.6) ellipse (0.1 and 0.2) ;
             % Other lines on the left.
            \draw (0, 0.2) to[out = 0, in= 180] (1, 0.8) ;
            \draw (0, -0.2) to[out = 0, in= 180] (1, -0.8) ;
            \draw (1, 0.4) arc(90:270:0.1) ;
            \draw (1, -0.2) arc(90:270:0.1) ; 
            % Other lines on the right. 
            \draw (1.3, -0.4) arc(-90:90:0.1) ;
            \draw (1.3,0.2) arc(-90:90:0.1) ;
            \draw (1.3,-0.8) to[out = 0, in = 0] (1.3, 0.8) ;
            % Linking left and right.
            \draw[blue] (1,0) -- (1.3,0) ;
            \draw[blue] (1,0.6) -- (1.3,0.6) ;
            \draw[red] (1,-0.6) -- (1.3,-0.6) ;
        \end{scope}
        % 5
        \begin{scope}[shift = {(0,-2)}]
            \draw[very thick] (0,0) ellipse (0.1 and 0.2) ; % The left-most boundary.
            \draw[red] (1,-0.2) arc(-90:90:0.1 and 0.2) ; % Three left boundaries. 
            \draw[red,dashed] (1,0.2) arc(90:270:0.1 and 0.2) ;
            \draw[red] (1,0.4) arc(-90:90:0.1 and 0.2) ; 
            \draw[red,dashed] (1,0.8) arc(90:270:0.1 and 0.2) ;
            \draw[blue] (1,-0.8) arc(-90:90:0.1 and 0.2) ; 
            \draw[blue,dashed] (1,-0.4) arc(90:270:0.1 and 0.2) ;
            \draw[red] (1.3,0) ellipse (0.1 and 0.2) ; % Three right boundaries. 
            \draw[red] (1.3,0.6) ellipse (0.1 and 0.2) ;
            \draw[blue] (1.3, -0.6) ellipse (0.1 and 0.2) ;
             % Other lines on the left.
            \draw (0, 0.2) to[out = 0, in= 180] (1, 0.8) ;
            \draw (0, -0.2) to[out = 0, in= 180] (1, -0.8) ;
            \draw (1, 0.4) arc(90:270:0.1) ;
            \draw (1, -0.2) arc(90:270:0.1) ; 
            % Other lines on the right. 
            \draw (1.3, -0.4) arc(-90:90:0.1) ;
            \draw (1.3,0.2) arc(-90:90:0.1) ;
            \draw (1.3,-0.8) to[out = 0, in = 0] (1.3, 0.8) ;
            % Linking left and right.
            \draw[red] (1,0) -- (1.3,0) ;
            \draw[red] (1,0.6) -- (1.3,0.6) ;
            \draw[blue] (1,-0.6) -- (1.3,-0.6) ;
        \end{scope}
        % 6
        \begin{scope}[shift = {(3,-2)}]
            \draw[very thick] (0,0) ellipse (0.1 and 0.2) ; % The left-most boundary.
            \draw[blue] (1,-0.2) arc(-90:90:0.1 and 0.2) ; % Three left boundaries. 
            \draw[blue,dashed] (1,0.2) arc(90:270:0.1 and 0.2) ;
            \draw[red] (1,0.4) arc(-90:90:0.1 and 0.2) ; 
            \draw[red,dashed] (1,0.8) arc(90:270:0.1 and 0.2) ;
            \draw[red] (1,-0.8) arc(-90:90:0.1 and 0.2) ; 
            \draw[red,dashed] (1,-0.4) arc(90:270:0.1 and 0.2) ;
            \draw[blue] (1.3,0) ellipse (0.1 and 0.2) ; % Three right boundaries. 
            \draw[red] (1.3,0.6) ellipse (0.1 and 0.2) ;
            \draw[red] (1.3, -0.6) ellipse (0.1 and 0.2) ;
             % Other lines on the left.
            \draw (0, 0.2) to[out = 0, in= 180] (1, 0.8) ;
            \draw (0, -0.2) to[out = 0, in= 180] (1, -0.8) ;
            \draw (1, 0.4) arc(90:270:0.1) ;
            \draw (1, -0.2) arc(90:270:0.1) ; 
            % Other lines on the right. 
            \draw (1.3, -0.4) arc(-90:90:0.1) ;
            \draw (1.3,0.2) arc(-90:90:0.1) ;
            \draw (1.3,-0.8) to[out = 0, in = 0] (1.3, 0.8) ;
            % Linking left and right.
            \draw[blue] (1,0) -- (1.3,0) ;
            \draw[red] (1,0.6) -- (1.3,0.6) ;
            \draw[red] (1,-0.6) -- (1.3,-0.6) ;
        \end{scope}
        % 7
        \begin{scope}[shift = {(6,-2)}]
            \draw[very thick] (0,0) ellipse (0.1 and 0.2) ; % The left-most boundary.
            \draw[red] (1,-0.2) arc(-90:90:0.1 and 0.2) ; % Three left boundaries. 
            \draw[red,dashed] (1,0.2) arc(90:270:0.1 and 0.2) ;
            \draw[blue] (1,0.4) arc(-90:90:0.1 and 0.2) ; 
            \draw[blue,dashed] (1,0.8) arc(90:270:0.1 and 0.2) ;
            \draw[red] (1,-0.8) arc(-90:90:0.1 and 0.2) ; 
            \draw[red,dashed] (1,-0.4) arc(90:270:0.1 and 0.2) ;
            \draw[red] (1.3,0) ellipse (0.1 and 0.2) ; % Three right boundaries. 
            \draw[blue] (1.3,0.6) ellipse (0.1 and 0.2) ;
            \draw[red] (1.3,-0.6) ellipse (0.1 and 0.2) ;
             % Other lines on the left.
            \draw (0, 0.2) to[out = 0, in= 180] (1, 0.8) ;
            \draw (0, -0.2) to[out = 0, in= 180] (1, -0.8) ;
            \draw (1, 0.4) arc(90:270:0.1) ;
            \draw (1, -0.2) arc(90:270:0.1) ; 
            % Other lines on the right. 
            \draw (1.3, -0.4) arc(-90:90:0.1) ;
            \draw (1.3,0.2) arc(-90:90:0.1) ;
            \draw (1.3,-0.8) to[out = 0, in = 0] (1.3, 0.8) ;
            % Linking left and right.
            \draw[red] (1,0) -- (1.3,0) ;
            \draw[blue] (1,0.6) -- (1.3,0.6) ;
            \draw[red] (1,-0.6) -- (1.3,-0.6) ;
        \end{scope}
        % 8
        \begin{scope}[shift = {(9,-2)}]
            \draw[very thick] (0,0) ellipse (0.1 and 0.2) ; % The left-most boundary.
            \draw[red] (1,-0.2) arc(-90:90:0.1 and 0.2) ; % Three left boundaries. 
            \draw[red,dashed] (1,0.2) arc(90:270:0.1 and 0.2) ;
            \draw[red] (1,0.4) arc(-90:90:0.1 and 0.2) ; 
            \draw[red,dashed] (1,0.8) arc(90:270:0.1 and 0.2) ;
            \draw[red] (1,-0.8) arc(-90:90:0.1 and 0.2) ; 
            \draw[red,dashed] (1,-0.4) arc(90:270:0.1 and 0.2) ;
            \draw[red] (1.3,0) ellipse (0.1 and 0.2) ; % Three right boundaries. 
            \draw[red] (1.3,0.6) ellipse (0.1 and 0.2) ;
            \draw[red] (1.3, -0.6) ellipse (0.1 and 0.2) ;
             % Other lines on the left.
            \draw (0, 0.2) to[out = 0, in= 180] (1, 0.8) ;
            \draw (0, -0.2) to[out = 0, in= 180] (1, -0.8) ;
            \draw (1, 0.4) arc(90:270:0.1) ;
            \draw (1, -0.2) arc(90:270:0.1) ; 
            % Other lines on the right. 
            \draw[red] (1.3, -0.4) arc(-90:90:0.1) ;
            \draw[red] (1.3,0.2) arc(-90:90:0.1) ;
            \draw[red] (1.3,-0.8) to[out = 0, in = 0] (1.3, 0.8) ;
            % Linking left and right.
            \draw[red] (1,0) -- (1.3,0) ;
            \draw[red] (1,0.6) -- (1.3,0.6) ;
            \draw[red] (1,-0.6) -- (1.3,-0.6) ;
        \end{scope}
    \end{tikzpicture}
    \caption{These are some of the diagrams at $\mathcal{O}(\mathrm{e}^{-3S_{\text{JT}}})$. Their sum vanishes. Diagrams 2 to 4 (5 to 7) are identical, and are just repeated to visualise ratios of the symmetry factors. }
    \label{fig:b_alpha_genus_2}
\end{figure}
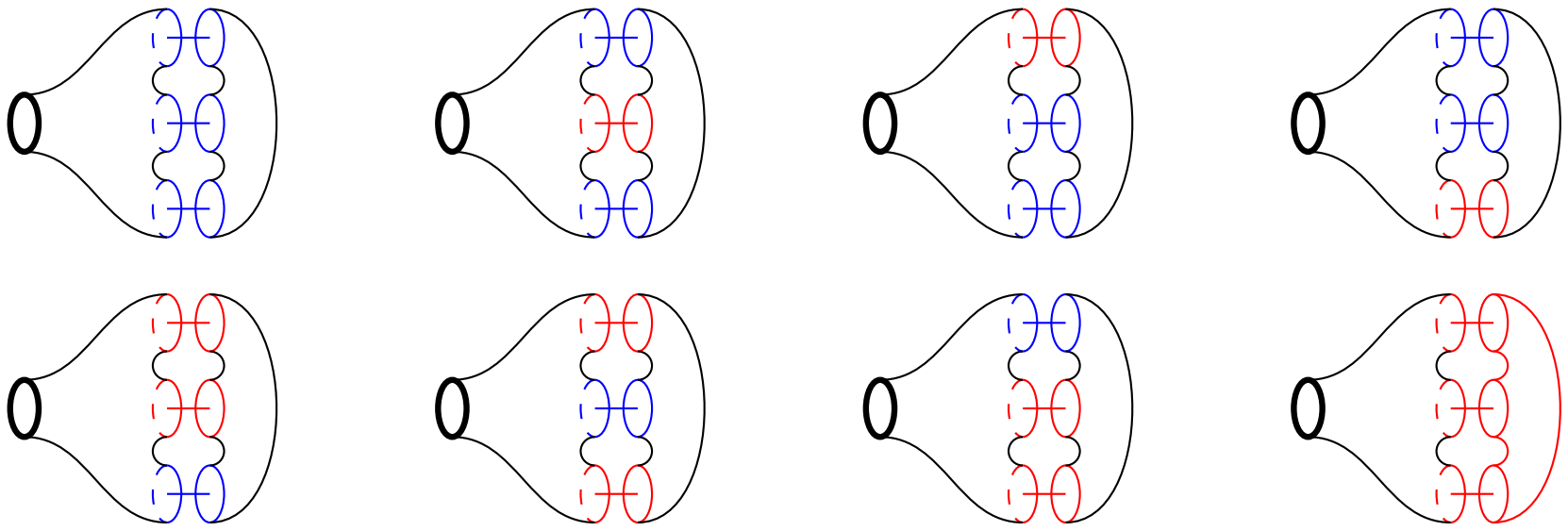

The \textbf{first} diagram in Fig. \ref{fig:b_alpha_genus_1} can be heuristically understood as in Fig. \ref{fig:b_2red_genus_1}:
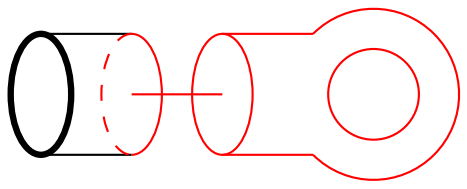
\begin{figure}[ht!]
    \centering
    \begin{tikzpicture}
        \draw[very thick] (-1.2, 0) ellipse (0.2 and 0.4) ;
        \draw (-1.2, 0.4) -- (-0.6, 0.4) ;
        \draw (-1.2, -0.4) -- (-0.6, -0.4) ;
        \draw[dashed, red] (-0.6,0.4) arc(90:270:0.2 and 0.4) ;
        \draw[red] (-0.6, -0.4) arc(-90:90:0.2 and 0.4) ;
        \draw[red] (-0.6, 0) -- (0, 0) ;
        \draw[red] (0,0) ellipse (0.2 and 0.4) ;
        \draw[red] (0,0.4) -- (0.6, 0.4) ;
        \draw[red] (0, -0.4) -- (0.6, -0.4) ;
        \draw[red] (0.6, -0.4) arc(-135:135:{0.4*sqrt(2)})  ; 
        \draw[red] (1,0) circle(0.3) ; 
    \end{tikzpicture}
    \caption{The red handle-disk on the right is not a vacuum diagram. The red link means that the handle-disk arises from average over $\alpha$  of the left red boundary. }
    \label{fig:b_2red_genus_1}
\end{figure}
The cancellation for $\braket{\min(b)|\alpha}$ can be understood as the cancellation between a pair of blue boundaries and a pair of red boundaries. Diagrams like the second diagram have neither blue nor red boundaries, and do not satisfy the min-cut condition. The logic is expected to apply to all $\braket{\min|\alpha}$ at all orders (with an example in Fig. \ref{fig:b_alpha_genus_2}), and thus,
\begin{equation}
    \int \mathrm{d}\alpha \, \braket{\min|\alpha} \braket{\alpha|\text{HH}} = 0 = \braket{\min|\text{HH}}
\end{equation}

\textbf{Caveat:} The \textbf{fourth} diagram in Fig. \ref{fig:b_alpha_genus_1} is NOT cancelled by replacing the left pair of blue boundaries with a pair of red boundaries because the handle-disk in it has two red boundaries. Geometries arising from average of $\alpha$ do not have new boundaries. The \textbf{fourth} diagram is cancelled by replacing the right pair of red boundaries with a pair of blue boundaries (the \textbf{seventh} diagram). 

For $\braket{\min{}_1|\min{}_2}$, both $\braket{\min{}_1|\alpha}$ and $\braket{\alpha|\min{}_2}$ should be analysed. Red boundaries in $\braket{\min{}_1|\alpha}$ may connect to red ones in $\braket{\alpha|\min{}_2}$ after the average over $\alpha$, while blue boundaries on both sides are not connected directly. The simple argument of cancellation between red pairs and blue pairs does not apply to all diagrams of $\braket{\min{}_1|\min{}_2}$. The rest of this appendix studies some examples and reveals how the min-cut map being isometric manages perturbative isomorphism.

\subsection{Genus One, Two Boundaries}
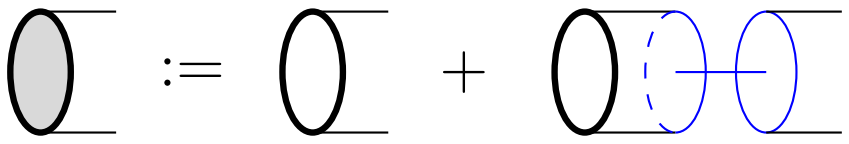
\begin{figure}[ht!]
    \centering
    \begin{tikzpicture}
        \draw[very thick, fill = gray!30] (0,0) ellipse (0.2 and 0.4) ;
        \draw (0,0.4) -- (0.5,0.4) ;
        \draw (0, -0.4) -- (0.5, -0.4) ;
        \node at (1, 0) {$:=$} ;
        \draw[very thick] (1.8,0) ellipse (0.2 and 0.4) ;
        \draw (1.8, 0.4) -- (2.3, 0.4) ;
        \draw (1.8, -0.4) -- (2.3, -0.4) ;
        \node at (2.8,0) {$+$} ;
        \draw[very thick] (3.6,0) ellipse (0.2 and 0.4) ;
        \draw (3.6, 0.4) -- (4.2, 0.4) ;
        \draw (3.6, -0.4) -- (4.2, -0.4) ;
        \draw[blue] (4.2, -0.4) arc(-90:90:0.2 and 0.4) ;
        \draw[blue, dashed] (4.2, 0.4) arc(90:270:0.2 and 0.4) ;
        \draw[blue] (4.2, 0) -- (4.8, 0) ;
        \draw[blue] (4.8, 0) ellipse (0.2 and 0.4) ;
        \draw (4.8, 0.4) -- (5.3, 0.4) ;
        \draw (4.8, -0.4) -- (5.3, -0.4) ;
    \end{tikzpicture}
    \caption{A short-hand notation defined by the sum of two boundary conditions (the second diagram on the right has a blue link). The boundaries should not end on neither a blue nor a red boundary on the right through a cylinder because such diagrams have been renormalised into the definition of $\alpha$-states.}
    \label{fig:short-hand_1min}
\end{figure}

This subsection discusses a genus-$1$ example, where the isometry identity of the min-cut map plays a key role. Here are some short-hand notations for convenience. Fig. \ref{fig:short-hand_1min} defines a short-hand notation when the external boundary has one component (see the explanation there). 
When the thick boundary is a Marolf-Maxfield boundary, the sum vanishes \cite{alpha_Demystified}. When the thick boundary is a min-cut boundary, the cancellation is spoiled, and this short-hand notation is the remnant:
\begin{itemize}
    \item The first diagram on the right requires that the thick boundary is a min-cut.
    \item The second diagram on the right imposes that the two blue boundaries have the same length as the thick boundary. Effectively, it sets the thick boundary as a Marolf-Maxfield boundary, with a negative sign from the blue link.
    \item Their sum requires that with a negative sign, the thick boundary is not the min-cut.
\end{itemize}

\begin{figure}
    \centering
    \begin{tikzpicture}
        % shaded
        \begin{scope}
            \draw[very thick, fill = gray!30] (0,0.3) ellipse (0.1 and 0.2) ;
            \draw[very thick, fill = gray!30] (0, -0.3) ellipse (0.1 and 0.2) ;
            \draw (0,-0.1) arc(-90:90: 0.1) ;
            \draw (0,0.5) -- (0.3, 0.5) ;
            \draw (0, -0.5) -- (0.3,  -0.5) ;
        \end{scope}
        % First on the right.
        \node at (0.8,0) {$=$} ;
        \begin{scope}[shift = {(1.4,0)}]
            \draw[very thick] (0,0.3) ellipse (0.1 and 0.2) ;
            \draw[very thick] (0, -0.3) ellipse (0.1 and 0.2) ;
            \draw (0,-0.1) arc(-90:90: 0.1) ;
            \draw (0,0.5) -- (0.3, 0.5) ;
            \draw (0, -0.5) -- (0.3,  -0.5) ;
        \end{scope}
        \node at (2.2, 0) {$+$} ; 
        % Second on the right. Blue blue. 
        \begin{scope}[shift = {(3.4, 0)}]
            % Two cylinders on the left. 
            \draw[very thick] (-0.6, 0.3) ellipse (0.1 and 0.2) ;
            \draw[very thick] (-0.6, -0.3) ellipse (0.1 and 0.2) ;
            \draw (-0.6, 0.5) -- (-0.3, 0.5) ;
            \draw (-0.6, 0.1) -- (-0.3, 0.1) ;
            \draw (-0.6, -0.1) -- (-0.3, -0.1) ;
            \draw (-0.6, -0.5) -- (-0.3, -0.5) ;
            \draw[blue] (-0.3, 0.1) arc(-90:90:0.1 and 0.2) ;
            \draw[blue,dashed] (-0.3, 0.5) arc(90:270: 0.1 and 0.2) ;
            \draw[blue] (-0.3, -0.5) arc(-90:90:0.1 and 0.2) ;
            \draw[blue,dashed] (-0.3, -0.1) arc(90:270: 0.1 and 0.2) ;
            % link
            \draw[blue] (-0.3, 0.3) -- (0, 0.3) ;
            \draw[blue] (-0.3, -0.3) -- (0, -0.3) ;
            % The right part. 
            \draw[blue] (0,0.3) ellipse (0.1 and 0.2) ;
            \draw[blue] (0, -0.3) ellipse (0.1 and 0.2) ;
            \draw (0,-0.1) arc(-90:90: 0.1) ;
            \draw (0,0.5) -- (0.3, 0.5) ;
            \draw (0, -0.5) -- (0.3,  -0.5) ;
        \end{scope}
        \node at (4.2, 0) {$+$} ;
        % Third on the right. Red, blue. 
        \begin{scope}[shift = {(5.4, 0)}]
            % Two cylinders on the left. 
            \draw[very thick] (-0.6, 0.3) ellipse (0.1 and 0.2) ;
            \draw[very thick] (-0.6, -0.3) ellipse (0.1 and 0.2) ;
            \draw (-0.6, 0.5) -- (-0.3, 0.5) ;
            \draw (-0.6, 0.1) -- (-0.3, 0.1) ;
            \draw (-0.6, -0.1) -- (-0.3, -0.1) ;
            \draw (-0.6, -0.5) -- (-0.3, -0.5) ;
            \draw[red] (-0.3, 0.1) arc(-90:90:0.1 and 0.2) ;
            \draw[red,dashed] (-0.3, 0.5) arc(90:270: 0.1 and 0.2) ;
            \draw[blue] (-0.3, -0.5) arc(-90:90:0.1 and 0.2) ;
            \draw[blue,dashed] (-0.3, -0.1) arc(90:270: 0.1 and 0.2) ;
            % link
            \draw[red] (-0.3, 0.3) -- (0, 0.3) ;
            \draw[blue] (-0.3, -0.3) -- (0, -0.3) ;
            % The right part. 
            \draw[red] (0,0.3) ellipse (0.1 and 0.2) ;
            \draw[blue] (0, -0.3) ellipse (0.1 and 0.2) ;
            \draw (0,-0.1) arc(-90:90: 0.1) ;
            \draw (0,0.5) -- (0.3, 0.5) ;
            \draw (0, -0.5) -- (0.3,  -0.5) ;
        \end{scope}
        \node at (6.2, 0) {$+$} ;
        % Fourth on the right. Blue, red
        \begin{scope}[shift = {(7.4, 0)}]
            % Two cylinders on the left. 
            \draw[very thick] (-0.6, 0.3) ellipse (0.1 and 0.2) ;
            \draw[very thick] (-0.6, -0.3) ellipse (0.1 and 0.2) ;
            \draw (-0.6, 0.5) -- (-0.3, 0.5) ;
            \draw (-0.6, 0.1) -- (-0.3, 0.1) ;
            \draw (-0.6, -0.1) -- (-0.3, -0.1) ;
            \draw (-0.6, -0.5) -- (-0.3, -0.5) ;
            \draw[blue] (-0.3, 0.1) arc(-90:90:0.1 and 0.2) ;
            \draw[blue,dashed] (-0.3, 0.5) arc(90:270: 0.1 and 0.2) ;
            \draw[red] (-0.3, -0.5) arc(-90:90:0.1 and 0.2) ;
            \draw[red,dashed] (-0.3, -0.1) arc(90:270: 0.1 and 0.2) ;
            % link
            \draw[blue] (-0.3, 0.3) -- (0, 0.3) ;
            \draw[red] (-0.3, -0.3) -- (0, -0.3) ;
            % The right part. 
            \draw[blue] (0,0.3) ellipse (0.1 and 0.2) ;
            \draw[red] (0, -0.3) ellipse (0.1 and 0.2) ;
            \draw (0,-0.1) arc(-90:90: 0.1) ;
            \draw (0,0.5) -- (0.3, 0.5) ;
            \draw (0, -0.5) -- (0.3,  -0.5) ;
        \end{scope}
    \end{tikzpicture}
    \caption{The short-hand notation when a min-cut (the thick boundaries) has two components. }
    \label{fig:short-hand_2min}
\end{figure}
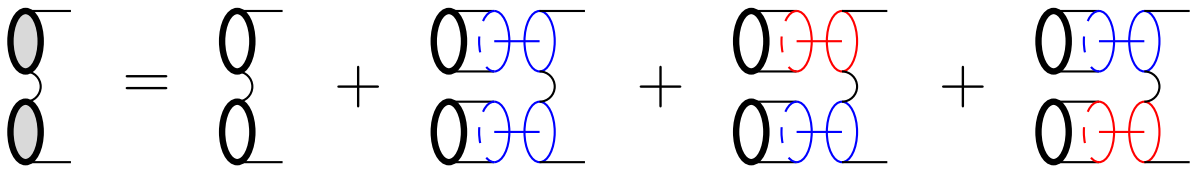

Similar short-hand notations can be introduced when a min-cut has multiple components. Fig. \ref{fig:short-hand_2min} is the example for two components. 

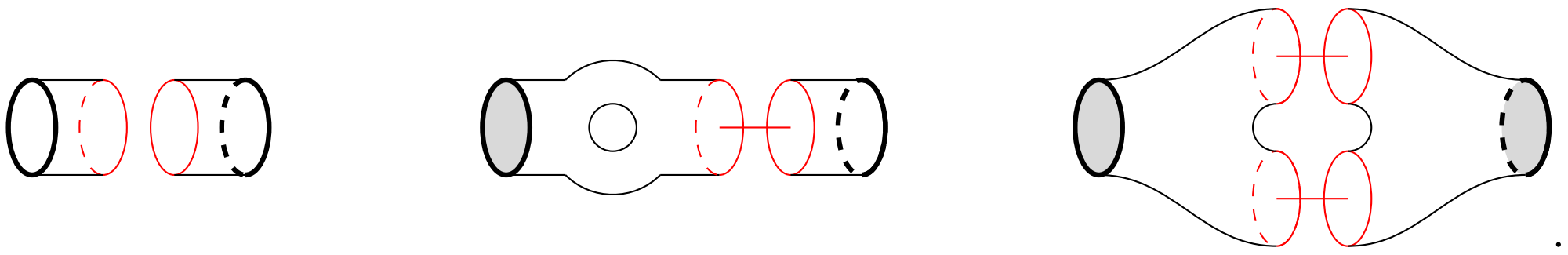
\begin{figure}
    \centering
    \begin{tikzpicture}
        \begin{scope}
            \draw[very thick] (0,0) ellipse (0.2 and 0.4) ;
        \    \draw[red] (0.6,-0.4) arc(-90:90:0.2 and 0.4) ;
            \draw[red,dashed] (0.6,0.4) arc(90:270:0.2 and 0.4) ;
            \draw (0,0.4) -- (0.6, 0.4) ;
            \draw (0, -0.4) -- (0.6, -0.4) ;
            \draw[red] (1.2,0) ellipse (0.2 and 0.4) ;
        \    \draw[very thick] (1.8,-0.4) arc(-90:90:0.2 and 0.4) ;
            \draw[very thick, dashed] (1.8,0.4) arc(90:270:0.2 and 0.4) ;
            \draw (1.2,0.4) -- (1.8, 0.4) ;
            \draw (1.2, -0.4) -- (1.8, -0.4) ;
        \end{scope}
        % Second
        \begin{scope}[shift = {(4, 0)}]
            % left
            \draw[very thick, fill = gray!30] (0,0) ellipse (0.2 and 0.4) ;
            \draw (0,0.4) -- (0.5, 0.4) ;
            \draw (0, -0.4) -- (0.5, -0.4) ;
            \draw (0.5, -0.4) arc(-135: -45: {0.4*sqrt(2)}) ;
            \draw (1.3, 0.4) arc(45:135: {0.4* sqrt(2)}) ;
            \draw (0.9, 0) circle(0.2) ;
            \draw (1.3, -0.4) -- (1.8, -0.4) ;
            \draw (1.3, 0.4) -- (1.8, 0.4) ;
            \draw[red] (1.8, -0.4) arc(-90:90: 0.2 and 0.4) ;
            \draw[dashed,red] (1.8, 0.4) arc(90:270: 0.2 and 0.4) ;
            % link
            \draw[red] (1.8, 0) -- (2.4, 0) ;
            % right
            \draw[red] (2.4, 0) ellipse (0.2 and 0.4) ;
            \draw (2.4, 0.4) -- (3, 0.4) ;
            \draw (2.4, -0.4) -- (3, -0.4) ;
            \draw[very thick, dashed] (3,0) ellipse (0.2 and 0.4) ;
            \draw[very thick] (3, -0.4) arc(-90:90: 0.2 and 0.4) ;
        \end{scope}
         % Third. Two three-hole spheres. 
        \begin{scope}[shift = {(9,0)}]
            % left, three-hole sphere
            \draw[very thick, fill = gray!30] (0,0) ellipse (0.2 and 0.4) ;
            \draw[red] (1.5, 0.2) arc(-90:90:0.2 and 0.4) ; 
            \draw[red,dashed] (1.5, 0.6) ellipse (0.2 and 0.4) ;
            \draw[red] (1.5, -1) arc(-90:90:0.2 and 0.4) ; 
            \draw[red,dashed] (1.5, -0.6) ellipse (0.2 and 0.4) ;
            \draw (0, 0.4) to[out= 0, in = 180] (1.5, 1) ;
            \draw (0, -0.4) to[out= 0, in = 180] (1.5, -1) ;
            \draw (1.5, 0.2) arc(90:270:0.2) ;
            % link
            \draw[red] (1.5, 0.6) -- (2.1, 0.6) ;
            \draw[red] (1.5, -0.6) -- (2.1, -0.6) ;
            % right
            \draw[red] (2.1, 0.6) ellipse (0.2 and 0.4) ;
            \draw[red] (2.1, -0.6) ellipse (0.2 and 0.4) ;
            \draw (2.1, -0.2) arc(-90:90: 0.2) ;
            \draw[very thick, dashed, fill = gray!30] (3.6, 0) ellipse (0.2 and 0.4) ;
            \draw[very thick] (3.6, -0.4) arc(-90:90: 0.2 and 0.4) ;
            \draw (3.6, 0.4) to[out= 180, in=0] (2.1, 1) ;
            \draw (3.6, -0.4) to[out= 180, in=0] (2.1, -1) ;
        \end{scope}
    \end{tikzpicture}. 
    \caption{The `` interesting" diagrams of $ \braket{\min(b)|\alpha} \braket{\alpha| \min(b')}$ at $\mathcal{O}(\mathrm{e}^{-2S_{\text{JT}]}})$. Two cases of the second diagram are summed over: in case 1, the left boundary is $b_1$ and the right is $b_2$, while in case 2, the left boundary is $b_2$ and the right is $b_1$. }
    \label{fig:2b_alpha_genus_1}
\end{figure}

This subsection calculates at $\mathcal{O}(\mathrm{e}^{-2S_{\text{JT}]}})$
\begin{equation}
    \int \mathrm{d}\alpha \, \braket{\min(b)|\alpha} \braket{\alpha| \min(b')}
\end{equation}
The main focus is Fig. \ref{fig:2b_alpha_genus_1}. Note that the second diagram is accompanied by a twin diagram (exchanging $b_1$ and $b_2$). Other diagrams at $\mathcal{O}(\mathrm{e}^{-2S_{\text{JT}]}})$ cancel each other following the mechanism of Sec. \ref{subsec:min_HH_alpha_int}. 
After the average over $\alpha$, at $\mathcal{O}(\mathrm{e}^{-2S_0})$,
\begin{itemize}
    \item The first diagram contributes $V_{1,2}(b,b')$. Isometry of the min-cut map means $V_{1,2}(b_1,b_2)$ equals ``$b$ is the min-cut" plus ``the min-cut has two components (the surface is cut into two three-hole spheres)" plus``$b'$ is the min-cut", see Sec. \ref{sec:recursion} for more details.
    \item The second diagram requires that $b$ is not the min-cut, with a negative sign, \textit{i.e.} it equals ``$(-1)\times$ the min-cut has two components" minus ``$b'$ is the min-cut" . Its twin requires that $b'$ is not the min-cut, \textit{i.e.} equals ``$(-1)\times$ the min-cut has two components" minus ``$b$ is the min-cut".
    \item The sum of the first diagram, the second diagram, and the twin of the second equals ``$(-1)\times$ the min-cut has two components". Geometries where the min-cuts are not \textit{external} boundaries are \textbf{over-subtracted}. 
    \item The third diagram in Fig. \ref{fig:2b_alpha_genus_1} \textbf{compensates} for the over-subtraction. In the third diagram, the two red boundaries have lengths $b_1$ and $b_2$. The left part requires $b_1 + b_2 < b$, with a negative sign. The right part requires $b_1 + b_2 < b'$, with a negative sign as well. The two negative signs offset each other. When viewed as a genus 1 surface with two boundaries, the third diagram are those where $(b_1,b_2)$ is the min-cut. With the third diagram added to the previous sum, the outcome is zero.
\end{itemize}

This wraps the proof that the integral is isometric at $\mathcal{O}(\mathrm{e}^{-2S_0})$:
\begin{align}
    \int \mathrm{d}\alpha \, \braket{\min(b)|\alpha} \braket{\alpha| \min(b')} & = \frac{\delta(b-b')}{b} + 0 \times \mathrm{e}^{-2S_{\text{JT}}} + \mathcal{O}(\mathrm{e}^{-4S_{\text{JT}}}) \\
    & = \braket{\min(b)|\min(b')} + \mathcal{O}(\mathrm{e}^{-4S_{\text{JT}}})
\end{align}
It is interesting to note that to prove isometry of $\alpha$, isometry of min-cut is used.

\subsection{Genus One, Three Boundaries}
The example above in the previous subsection is too special: the two red boundaries are the min-cut in the third diagram in Fig. \ref{fig:2b_alpha_genus_1}. On a more general hyperbolic surface, that the external boundaries are not the min-cuts do not infer that some internal boundaries are the min-cuts. This subsection verifies the compensation in a less special example:
\begin{equation}
   \int \mathrm{d} \alpha \, \braket{\min(b)|\alpha} \braket{\alpha|\min(b'_1,b'_2)} 
\end{equation}
It is simple to check that it is zero at $\mathcal{O}(\mathrm{e}^{-S_{\text{JT}}})$, and this subsection checks at $\mathcal{O}(\mathrm{e}^{-3S_{\text{JT}}})$. One can bear in mind a genus-1 hyperbolic surface with three boundaries. 

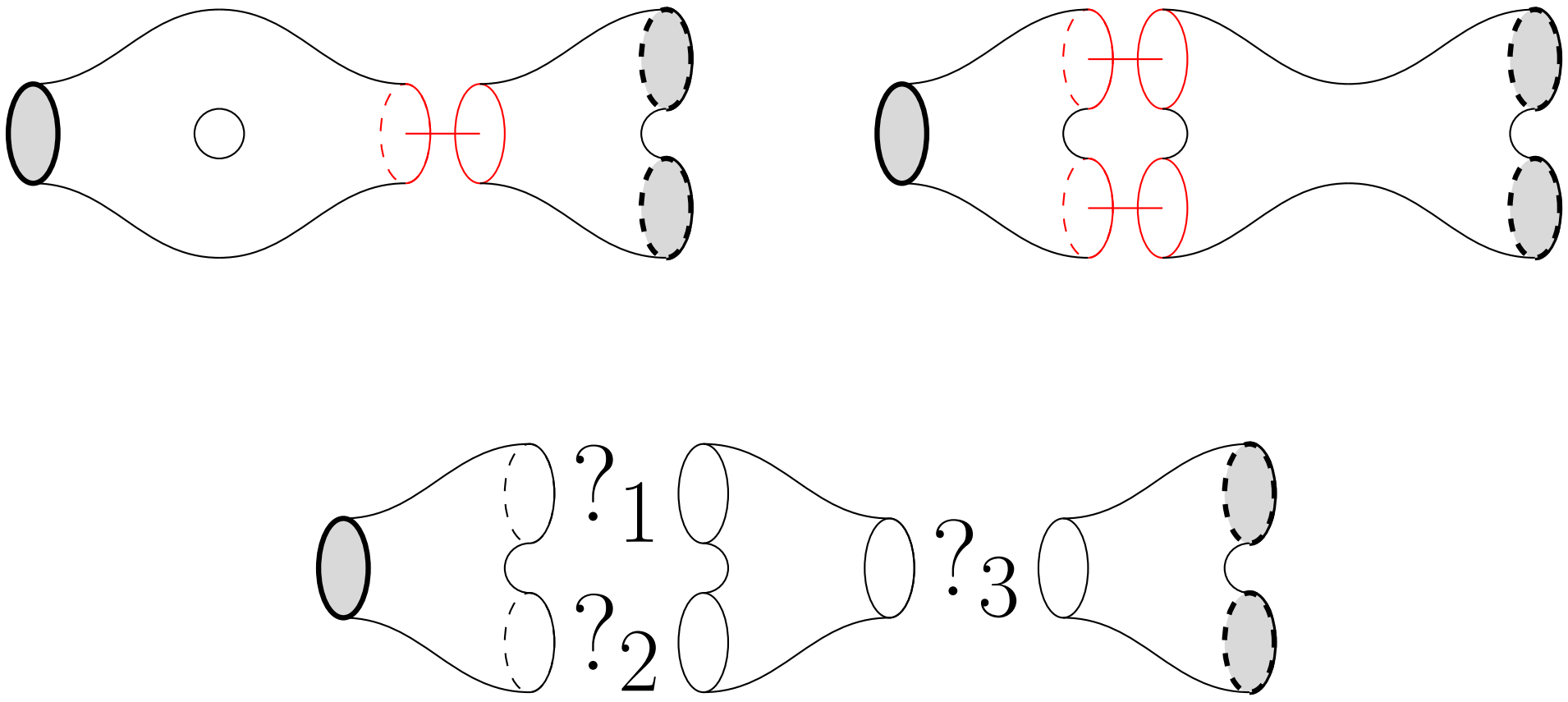
\begin{figure}
    \centering
    \begin{tikzpicture}
        % First. (g=1,n=2) and a three-hole sphere.
        \begin{scope}
            % left, genus 1 surface. Obtained by glueing two-three-hole spheres. 
            \draw[very thick, fill = gray!30] (0,0) ellipse (0.2 and 0.4) ;
            \draw (0, 0.4) to[out= 0, in = 180] (1.5, 1) ;
            \draw (0, -0.4) to[out= 0, in = 180] (1.5, -1) ;
            \draw (1.5, 0.2) arc(90:270:0.2) ;
            \begin{scope}[shift = {(-0.6, 0)}]
                \draw (2.1, -0.2) arc(-90:90: 0.2) ;
            \draw[red, dashed] (3.6, 0) ellipse (0.2 and 0.4) ;
            \draw[red] (3.6, -0.4) arc(-90:90: 0.2 and 0.4) ;
            \draw (3.6, 0.4) to[out= 180, in=0] (2.1, 1) ;
            \draw (3.6, -0.4) to[out= 180, in=0] (2.1, -1) ;
            \end{scope}
            % link
            \draw[red] (3,0) -- (3.6,0) ;
            % right, three-hole sphere. The code within the following scope is a three-hole sphere.
            \begin{scope}[shift = {(3.6,0)}]
                \draw[red] (0,0) ellipse (0.2 and 0.4) ;
                \draw[very thick] (1.5, 0.2) arc(-90:90:0.2 and 0.4) ; 
                \draw[very thick,dashed,fill = gray!30] (1.5, 0.6) ellipse (0.2 and 0.4) ;
                \draw[very thick] (1.5, -1) arc(-90:90:0.2 and 0.4) ; 
                \draw[very thick,dashed, fill = gray!30] (1.5, -0.6) ellipse (0.2 and 0.4) ;
                \draw (0, 0.4) to[out= 0, in = 180] (1.5, 1) ;
                \draw (0, -0.4) to[out= 0, in = 180] (1.5, -1) ;
                \draw (1.5, 0.2) arc(90:270:0.2) ;
            \end{scope}
        \end{scope}
        % Second. A three-hole sphere and a four-hole sphere. 
        \begin{scope}[shift = {(7, 0)}]
            % The left three hole sphere. 
            \draw[very thick, fill = gray!30] (0,0) ellipse (0.2 and 0.4) ;
            \draw[red] (1.5, 0.2) arc(-90:90:0.2 and 0.4) ; 
            \draw[red,dashed] (1.5, 0.6) ellipse (0.2 and 0.4) ;
            \draw[red] (1.5, -1) arc(-90:90:0.2 and 0.4) ; 
            \draw[red,dashed] (1.5, -0.6) ellipse (0.2 and 0.4) ;
            \draw (0, 0.4) to[out= 0, in = 180] (1.5, 1) ;
            \draw (0, -0.4) to[out= 0, in = 180] (1.5, -1) ;
            \draw (1.5, 0.2) arc(90:270:0.2) ;
            % link
            \draw[red] (1.5, 0.6) -- (2.1, 0.6) ;
            \draw[red] (1.5, -0.6) -- (2.1, -0.6) ;
            % A four-hole sphere is obtained by glueing two three-hole spheres. 
            % The left part of the four-hole.
            \draw[red] (2.1, 0.6) ellipse (0.2 and 0.4) ;
            \draw[red] (2.1, -0.6) ellipse (0.2 and 0.4) ;
            \draw (2.1, -0.2) arc(-90:90: 0.2) ;
            \draw (3.6, 0.4) to[out= 180, in=0] (2.1, 1) ;
            \draw (3.6, -0.4) to[out= 180, in=0] (2.1, -1) ;
            % The right part. 
            \begin{scope}[shift = {(3.6, 0)}]
                \draw[very thick] (1.5, 0.2) arc(-90:90:0.2 and 0.4) ; 
                \draw[very thick,dashed,fill = gray!30] (1.5, 0.6) ellipse (0.2 and 0.4) ;
                \draw[very thick] (1.5, -1) arc(-90:90:0.2 and 0.4) ; 
                \draw[very thick,dashed, fill = gray!30] (1.5, -0.6) ellipse (0.2 and 0.4) ;
                \draw (0, 0.4) to[out= 0, in = 180] (1.5, 1) ;
                \draw (0, -0.4) to[out= 0, in = 180] (1.5, -1) ;
                \draw (1.5, 0.2) arc(90:270:0.2) ;
            \end{scope}
        \end{scope}
        % Third. Three three-hole spheres. 
        \begin{scope}[shift = {(2.5, -3.5)}]
            % The left three hole sphere. 
            \draw[very thick, fill = gray!30] (0,0) ellipse (0.2 and 0.4) ;
            \draw (1.5, 0.2) arc(-90:90:0.2 and 0.4) ; 
            \draw[dashed] (1.5, 0.6) ellipse (0.2 and 0.4) ;
            \draw (1.5, -1) arc(-90:90:0.2 and 0.4) ; 
            \draw[dashed] (1.5, -0.6) ellipse (0.2 and 0.4) ;
            \draw (0, 0.4) to[out= 0, in = 180] (1.5, 1) ;
            \draw (0, -0.4) to[out= 0, in = 180] (1.5, -1) ;
            \draw (1.5, 0.2) arc(90:270:0.2) ;
            % left nodes.
            \node[font = \huge] at (2.2, 0.6) {$?_1$} ;
            \node[font = \huge] at (2.2, -0.6) {$?_2$} ;
           % The middle three-hole sphere. 
            \begin{scope}[shift = {(0.8,0)}] 
                \draw (2.1, 0.6) ellipse (0.2 and 0.4) ; % the left upper ellipse
                \draw (2.1, -0.6) ellipse (0.2 and 0.4) ; % the left lower ellipse
                \draw (2.1, -0.2) arc(-90:90: 0.2) ;
                \draw (3.6, 0.4) to[out= 180, in=0] (2.1, 1) ;
                \draw (3.6, -0.4) to[out= 180, in=0] (2.1, -1) ;
                \draw (3.6, 0) ellipse (0.2 and 0.4) ;
                \draw (3.6, -0.4) arc(-90:90: 0.2 and 0.4) ;
            \end{scope}
            \node[font = \huge] at (5.1, 0) {$?_3$} ;
            % The right part. 
            \begin{scope}[shift = {(5.8, 0)}]
                \draw (0,0) ellipse (0.2 and 0.4) ;
                \draw[very thick] (1.5, 0.2) arc(-90:90:0.2 and 0.4) ; 
                \draw[very thick,dashed,fill = gray!30] (1.5, 0.6) ellipse (0.2 and 0.4) ;
                \draw[very thick] (1.5, -1) arc(-90:90:0.2 and 0.4) ; 
                \draw[very thick,dashed, fill = gray!30] (1.5, -0.6) ellipse (0.2 and 0.4) ;
                \draw (0, 0.4) to[out= 0, in = 180] (1.5, 1) ;
                \draw (0, -0.4) to[out= 0, in = 180] (1.5, -1) ;
                \draw (1.5, 0.2) arc(90:270:0.2) ;
            \end{scope}
        \end{scope}
    \end{tikzpicture}
    \caption{Some of the ``interesting" diagrams $\braket{\min(b)|\alpha} \braket{\alpha| \min(b'_1,b'_2)}$ at $\mathcal{O}(\mathrm{e}^{-3S_{\text{JT}]}})$. The three question marks, with lengths $(b_1,b_2,b_3)$, can have the following red (r) or blue (b) configurations: (b,b,r), (b,r,r), (r,b,r), (r,r,r), and (r,r,b). Any other configurations do not factorise into $\braket{\min(b)|\alpha} \braket{\alpha| \min(b'_1,b'_2)}$ for fixed $\alpha$. The sum of these five configurations is equivalent to negative (r,r,r). \textbf{Caveat:}  In (r,r,r), the middle (red) three-hole sphere comes from averaging over $\alpha$ of $f_H(b_1) f_H(b_2) f_H(b_3)$. }
    \label{fig:3b_alpha_genus_1}
\end{figure}

Analogues of diagram 1 and 2 in Fig. \ref{fig:2b_alpha_genus_1}  also exist for this example. Their sum over-subtracts surfaces whose min-cuts are not the external boundaries. Min-cuts of the over-subtracted surfaces may have one, two, or three components. For simplicity, the case with three components will be neglected. The logic here applies to a full study. For this \textit{narrow} interest, analogues of diagram 3 in Fig. \ref{fig:2b_alpha_genus_1} are shown in Fig. \ref{fig:3b_alpha_genus_1}. 

Qualitatively, on the top left diagram in Fig. \ref{fig:3b_alpha_genus_1}, say the length of the red boundary is $b_3$, the left genus 1 surface says that $b$ is not the min-cut. This does not mean $b_3$ is the min-cut on the left. On the right of the same diagram, $b_3<b'_1 + b'_2$ and is the min-cut on the right part. On the top right diagram, say the lengths of the red boundaries are $b_1$ and $b_2$, the red boundaries are min-cut on the left, while not necessarily a min-cut on the right. 

More quantitatively, the left part of the top left diagram is:
\begin{equation}
    \text{(} b_3 \text{ is the min-cut) } + \text{(the min-cut has two components)}
    \label{eq:app_3b_top-left}
\end{equation}
Subtracting the second term from the whole diagram returns the first part. This subtraction can be realised through the bottom diagram in Fig. \ref{fig:3b_alpha_genus_1}. The bottom diagram carries a minus sign, and the three question marks have lengths $b_1$, $b_2$, and $b_3$ respectively. Boundary conditions require $b_1+b_2<b$ and $b_3<b'_1 + b'_2$. The second term in Eq. (\ref{eq:app_3b_top-left}) can be subtracted by part of the bottom diagram, the part where $b_1 + b_2 < b_3$.

Similarly, the right part of the top right diagram is \textit{roughly} \footnote{\textbf{Caveat: }The min-cut of it can have three components. Such contributions are neglected here. A full study includes more diagrams, but the idea is similar. }:
\begin{equation}
    \text{(} b_1 \, \& \, b_2 \text{ is the min-cut) } + \text{(the min-cut has one component)}
\end{equation}
Its second term can be subtracted by part of the bottom diagram, the part where $b_1 + b_2 > b_3$.

The three diagrams combined equal
\begin{equation} 
    \text{(} b_3 \text{ is the min-cut) } + \text{(} b_1 \, \& \, b_2 \text{ is the min-cut) }
\end{equation}
It compensates the over-subtracted surfaces where min-cuts have one or two components. Three-component min-cuts are treated with the same logic. With all these diagrams compensating for the over-subtraction, 
\begin{align}
    \int \mathrm{d} \alpha \, \braket{\min(b)|\alpha} \braket{\alpha | \min(b'_1,b'_2)} & = 0 \times \mathrm{e}^{-3 S_{\text{JT}}} + \mathcal{O}(\mathrm{e}^{-5 S_{\text{JT}}}) \\
    & = \braket{\min(b)|\min(b'_1,b'_2)} + \mathcal{O}(\mathrm{e}^{-5 S_{\text{JT}}})
\end{align}

\textbf{Comment: }Fig. \ref{fig:3b_alpha_genus_1} compensates for over-subtraction. The two diagrams on the top line over-compensate, and the bottom diagram compensates for the over-compensation. In higher-order calculations, compensation chains are expected. And thus, isometry of the $\alpha$ integral is expected to hold at all orders. 

\section{Orthogonal States are Trivial}
\label{app:contours}
This appendix works out the details (and subtleties) of Sec. \ref{subsec:isomorphism_no_null}, showing that canonically quantised states orthogonal to the Marolf-Maxfield space are necessarily $0$, and thus trivial. Non-zero numerical factors will not be kept track of. 

\subsection{Integrating Out Angular Variables}
The Kontsevich matrix model calculates $\braket{\min|\det(E_1 - H)...\det(E_Q - H)}$ by:
\begin{equation}
    \int dM \, (\text{multi-trace}) \exp\bigg\{\mathrm{i} \, \mathrm{e}^{S_0} \, \text{Tr}\Big(\frac{M^3}{3} - \mathcal{E} M \Big) \bigg\}
\end{equation}
The multi-trace operator depends on eigenvalues of $M$ only. The dependence is permutation-invariant. Degrees of freedom of an Hermitian matrix $M$ can be split into its eigenvalues and the angular variables,
\begin{align}
    & M  = U \Lambda U^{-1}\;,  \;\; \Lambda = \text{diag}(\lambda_1,...,\lambda_Q) \\
    & \prod_{i=1}^{Q} dM_{ii} \prod_{i<j} \Big( d \text{Re} (M_{ij}) \, d\text{Im} (M_{ij}) \Big)  = \frac{\pi^{N(N-1)/2}}{\prod_{p=1}^N p! } d\lambda_1 ... d\lambda_Q \, dU \, \Delta^2(\Lambda) 
\end{align}
$\Delta(\Lambda)$ is the Vandermonde determinant. Multiply the expression by a string of non-zero coefficients such that the remaining integration measure is simply $d\lambda_1 ... d\lambda_Q \, dU \, \Delta^2(\Lambda)$.

The $U$ integral is:
\begin{equation}
    \int dU \, \exp\bigg\{ -\mathrm{i} \mathrm{e}^{S_0} \text{Tr}\Big( \mathcal{E} U \Lambda U^{-1} \Big) \bigg\}
\end{equation}
(Analytically continued) HCIZ formula calculates it. The answer is:
\begin{equation}
    \bigg( \prod_{p=1}^{Q-1} p! \bigg) \Big( -\mathrm{i} \mathrm{e}^{S_0} \Big)^{-Q(Q-1)/2} \; \frac{\det\big( \mathrm{e}^{-\mathrm{i} \mathrm{e}^{S_0} \, z_i \lambda_j } \big)}{\Delta(\mathcal{E}) \, \Delta(\Lambda)}
\end{equation}
$\det\big( \mathrm{e}^{-\mathrm{i} \mathrm{e}^{S_0} \, z_i \lambda_j} \big)$ is the determinant of a matrix whose $(i,j)$ entry is $\mathrm{e}^{-\mathrm{i} \mathrm{e}^{S_0} \, z_i \lambda_j}$.

The focus here is, whether the expression can be zero for all $z$'s. Setting $S_0 = 0$ will not change the conclusion. Now, the integrals over eigenvalues are, up to coefficients:
\begin{equation}
    \int d\lambda_1...d\lambda_Q \; \frac{\det\big( \mathrm{e}^{-\mathrm{i}  z_i \lambda_j } \big)}{\Delta(\mathcal{E})} \,\Delta(\Lambda) \,\mathrm{e}^{\frac{\mathrm{i}}{3}\sum_i \lambda_i^3} \,(\text{multi-trace})
    \label{eq:after_HCIZ}
\end{equation}

\textbf{Comment: } The eigenvalues are integrated along the real axes here. Usually in an Airy integral, the contour is slightly bent upwards to guarantee convergence (from $\mathrm{e}^{\mathrm{i}(\pi-0^+)}\infty$ to $\mathrm{e}^{\mathrm{i}0^+} \infty$). Integrations along real axes output a distribution (a generalised function). This appendix works with distributions and studies their Fourier transforms. 

Denote:
\begin{equation}
    g(\Lambda) :=  \mathrm{e}^{\frac{\mathrm{i}}{3}\sum_i \lambda_i^3} \,(\text{multi-trace}) \Delta(\Lambda)
\end{equation}
Under permutation, it picks up a possible sign dependent on the permutation. This appendix does not explicitly assume that the ``multi-trace" is a finite-trace expression. The arguments and conclusions below are expected to hold for the infinite-trace operators as well.

\subsection{Essentially a Fourier Transform}
The Fourier transform of $g(\Lambda)$ is denoted $\hat{g}(Z)$. (\ref{eq:after_HCIZ}) is not a Fourier transform, yet very close. It is best illustrated with the $Q=2$ example:
\begin{align}
    I(z_1,z_2) & = \int d\lambda_1 d\lambda_2 \, \det\big( \mathrm{e}^{-\mathrm{i} z_i \lambda_j } \big)\, g(\Lambda) \\
    & = \int d\lambda_1 d\lambda_2 \, \Big[ \mathrm{e}^{-\mathrm{i} z_1 \lambda_1 - \mathrm{i} z_2 \lambda_2} - \mathrm{e}^{-\mathrm{i} z_1 \lambda_2 - \mathrm{i} z_2 \lambda_1} \Big] \, g(\lambda_1,\lambda_2) \\
    & = 2\int d\lambda_1 \, d\lambda_2 \; \mathrm{e}^{-\mathrm{i} z_1 \lambda_1 - \mathrm{i} z_2 \lambda_2} \, g(\lambda_1,\lambda_2) \\
    & = 2 \hat{g}(z_1,z_2)
\end{align}

If $I(z_1,z_2)$ is always zero, so is $ 2\, \hat{g}(Z)$. A zero distribution $\hat{g}(Z)$ means $g(\Lambda)$ is also zero.  Then the multi-trace part in $g(\Lambda)$ can at most be $\delta$ peaks localised at coinciding points, \textit{i.e.} $\delta(\lambda_1 - \lambda_2)$. For a generic $Q$,
\begin{equation}
    I(z_1,...,z_Q) = (Q!) \, \hat{g}(z_1,...,z_Q)
\end{equation}
If $\hat{g}$ vanishes, then the multi-trace operator can at most be $\delta$ functions supported at coinciding eigenvalues. However, these (singular) multi-trace operators cannot be obtained from expressions of normalisable bulk states. A non-example is
\begin{equation}
    \frac{1}{4\pi} \int_{-\infty}^{+\infty} db \Big( \text{Tr} \big(\mathrm{e}^{\mathrm{i}b M} \big) \, \text{Tr}\big( \mathrm{e}^{-ibM} \big) - \text{Tr}\big( \mathbb{1} \big) \Big) = \sum_{i<j} \delta(\lambda_i - \lambda_j)
\end{equation}
It does not correspond to any state. A bulk state is:
\begin{equation}
    \sum_{n=0}^{+\infty} \int_{\mathbb{R}_+^n} \mathrm{d}b_1 ... \mathrm{d}b_n \, c_n(b_1,...,b_n) \prod_{i=1}^n \text{Tr}\Big( \frac{\mathrm{e}^{\mathrm{i} b_i M}}{b_i} \Big)
    \label{eq:app_multi-tr_bulk-state}
\end{equation}
The non-example above mistakenly involves both positive and negative $b$'s. Physical bulk states have positive lengths. Other expressions supported at coinciding eigenvalues are also unphysical because the bulk state expression Eq. (\ref{eq:app_multi-tr_bulk-state}) can be viewed as a Fourier transform from $(b_1,...,b_n)$ to $(\lambda_1,...,\lambda_n)$, and $(b_1,...,b_n)$ can be viewed as the frequencies. If the Fourier transform has factors like $\delta(\lambda_i - \lambda_j)$, the original function (the inverse transform) should have positive and negative frequencies.

\textbf{Conclusion: }
There are no non-trivial orthogonal states.

\section{Quantum Mechanics}
\label{app:quantum_mech}

This appendix reviews some basics in quantum mechanics and quantum field theory, with an emphasis on concepts relevant to this work and leaving details to the references. 
% Analogies to the main text are stressed. It is not supposed to cover a generic field theory. One can take the $\phi^4$ scalar field theory as a working example, if needed. 
The main topics are:
\begin{enumerate}
    \item Path integral of a non-relativistic particle and its operator algebra.
    \item Path integral of a relativistic particle and the conceptual leap to quantum field theory.
    \item From a Euclidean quantum field theory to a Lorentzian one. Comments on positivity of the inner products. 
\end{enumerate}
The subsections are more or less independent. Main references include the classic books by Polyakov \cite{Polyakov_book}, Padmanabhan \cite{Padmanabhan_QFT_textbook}, and Glimm \& Jaffe \cite{Quantum_Physics_axioms_book}. 

\subsection{Path Integral of a Non-relativistic Particle}
The Hamiltonian for a free non-relativistic particle in $(D+1)$-dimensional spacetime is $H = \frac{\vec{p}^2}{2m}$. $\vec{p}$ is a $D$-dimensional vector. The path integral for a two-point function from $(\vec{x}_i,0)$ to $(\vec{x}_f,T)$ is ( $T>0$):
\begin{equation}
    \int_{\text{bdy}} \mathcal{D}\vec{x} \, \mathcal{D}\vec{p} \, \exp \Big\{\mathrm{i} \int_0^T \mathrm{d}t \Big[ \vec{p} \cdot \dot{\vec{x}} - \frac{\vec{p}^2}{2m} \Big]  \Big\} = \int_{\text{bdy}} \mathcal{D}\vec{x} \, \exp \Big\{ \mathrm{i} \int_0^T \mathrm{d}t \frac{m\dot{\vec{x}}^2}{2} \Big\}
\end{equation}
The paths summed over should be:
\begin{enumerate}
    \item Satisfying boundary conditions $\vec{x}(0) = \vec{x}_i$ and $\vec{x}(T) = \vec{x}_f$.
    \item The parametrisation here has implicitly required that paths should go forward in time. 
    \item Sum over all continuous (even non-differentiable) paths.
\end{enumerate}
\begin{figure}[!ht]
    \centering
    \begin{tikzpicture}[every node/.style={inner sep=0pt, outer sep=0pt},
    diagram/.style={shift={(#1, 0)}}]
    % A forward diagram. 
    \begin{scope}[diagram = {1}]
        \draw ($(0,0)$) -- ($(3,1)$) -- ($(1,3)$) -- ($(4,4)$) ;
    \end{scope}

    % A back-and-forth diagram.
    \begin{scope}[diagram = {6.5}]
        \draw ($(0,0)$) -- ($(1,3)$) -- ($(3,1)$) --($(4,4)$) ;
    \end{scope}
    \end{tikzpicture}
    \caption{Two paths. The left one, non-differentiable yet going forward in time, should be considered, while the right one (backwards and forwards) should be excluded for a non-relativistic particle.}
    \label{fig:two_zig-zag_paths}
\end{figure}
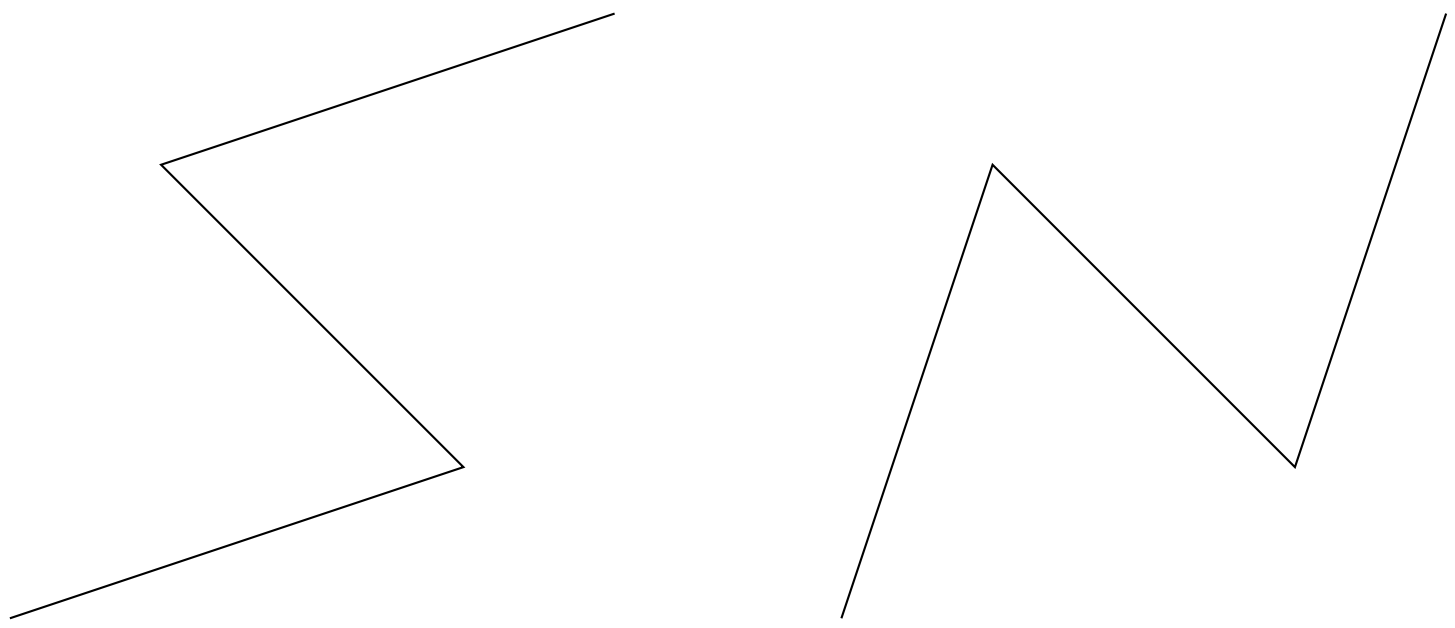
In Fig. \ref{fig:two_zig-zag_paths}, paths like the left one should be considered, although they are not differentiable. Actually, even paths that are non-differentiable everywhere (fractals) should be considered (more comments later). By contrast, paths like the right one should NOT be considered. Back-and-forth trajectories cannot be parametrised by $\vec{x}(t)$ .  

The two-point function is:
\begin{equation}
    G(\vec{x}_f,T;\vec{x}_i,0) = \Big( \frac{m}{2\pi \mathrm{i}\, T} \Big)^{D/2} \, \exp \Big\{\mathrm{i} \frac{m(\vec{x}_f - \vec{x}_i)^2}{2T} \Big\} 
\end{equation}
It is, of course, the same as the one from the Hamiltonian approach. In the Euclidean time $T_E=\mathrm{i}\,T$, the corresponding Euclidean amplitude is,
\begin{equation}
    \Big( \frac{m}{2\pi \, T_E} \Big)^{D/2} \, \exp\Big\{ - \frac{m (\Delta\vec{x})^2}{2 T_E} \Big\}
\end{equation}
It has the same behaviour as a Brownian motion \footnote{The propagator is used to define a probability measure of a Brownian motion \cite{Quantum_Physics_axioms_book}. In quantum mechanics, probabilities are the absolute squares of amplitudes.}. A Brownian motion involves trajectories that are continuous but not differentiable (everywhere non-differentiable with probability one). Furthermore, $\big(\Delta\vec{x}(\tau)\big)^2 \sim |\tau|$. The trajectories are H\"older continuous. The Hausdorff dimension is $2$. In the axiomatic approach, the path integral measure for quantum mechanics is defined by the Wiener measure for a Brownian motion \cite{Quantum_Physics_axioms_book}. 

The fractal structure is essential for a non-commutative operator algebra. In a bosonic path integral, any possible operator insertion (no matter $p$ or $x$) is a c-number, and the path integral is essentially a statistical integral. How to define an order? The order of operators in a Hamiltonian formalism is not the order of c-number insertions in a path integral, but order of the time arguments. Here is the illustration for $D=1$. 

Recall that when one is ``deriving" the path integral formalism from the Hamiltonian formalism, the time interval is cut into many tiny intervals, and many intermediate moments are introduced. At these intermediate moments, $\ket{x}$ bases are inserted. On each tiny time interval, $\ket{p}$ basis is used. And thus at a tiny time interval, the momentum is $p_{n}$, The position on both ends of the tiny intervals are $x_n$ and $x_{n+1}$. Now, insert $p_n (x_{n+1} - x_n)$ in the path integral,
\begin{equation}
    \int \mathcal{D}(\text{others}) \int \frac{\mathrm{d}p_n}{2\pi} \, p_n(x_{n+1} - x_n) \,e^{\mathrm{i} p_{n}(x_{n+1} - x_n) + \text{others} }
\end{equation}
``others" means $p_n$-independent parts ( there will be a $\frac{p_n^2}{2m}\Delta t$ in the weight. It will only change a delta function peak into a sharp Gaussian peak. The difference is negligible in the $\Delta t \to 0^+$ limit. It will not make a qualitative difference here).  Insertions in path integral naturally correspond to time-ordered operators in the Hamiltonian approach, and thus this insertion corresponds to $\braket{XP-PX}_{\text{qu}}$ in the Hamiltonian approach (emphasised by the subscript). This also matches the intuition that $XP$ means acting $P$ first (earlier) and then $X$ (later). This order of action is reflected by the time of their insertions in a path integral. 

Now evaluate the path integral above. Integrating out $p_n$ gives,
\begin{equation}
    \int \mathcal{D}(\text{others}) (x_{n+1} - x_n) \frac{1}{\mathrm{i}} \frac{\mathrm{d}\delta(x_{n+1} - x_n)}{\mathrm{d}x_{n+1}} \, \mathrm{e}^{\text{others}}
\end{equation}
After integration by parts, the expectation value is:
\begin{equation}
    \mathrm{i} \times (\text{results without insertions})
\end{equation}
This is the path integral derivation of $[X,P] = \mathrm{i}$.

While $x_n$ and $x_{n+1}$ are positions of the particle at two very close moments, expectation value of $p_{n}(x_{n+1} - x_n)$ does not vanish in the $\Delta t \to 0^+$ limit. This is due to the fractal structure of paths.

Two properties satisfied by the two-point function:
\begin{enumerate}
    \item Locality: $G(\vec{x}_f,0;\vec{x}_i,0) = \delta^{(D)}(\vec{x}_f - \vec{x}_i)$.
    \item Transitivity: $G(\vec{x}_f,T;\vec{x}_i,0) = \int \mathrm{d}\vec{x} \, G(\vec{x}_f,T;\vec{x},t)\,G(\vec{x},t;\vec{x}_i,0)$. This transitive property is also straight-forward from the path integral formalism.
\end{enumerate}
This two property can be easily proved in the Hamiltonian formalism by identifying:
\begin{equation}
    G(\vec{x}_f,T;\vec{x}_i,0) = \bra{\vec{x}_f} e^{-\mathrm{i}HT} \ket{\vec{x}_i} = \braket{\vec{x}_f,t|\vec{x}_i,0}
\end{equation}
On the other hand, because of the properties, starting with this Green function without knowledge of canonical quantisation, one can abstractly define a quantum mechanical model whose complete orthogonal basis is $\{\ket{x}\}$, and whose Hamiltonian evolution is defined by identifying $G(\vec{x}_f,T;\vec{x}_i,0) = \bra{\vec{x}_f} \mathrm{e}^{-\mathrm{i}HT} \ket{\vec{x}_i}$. This abstractly defined model is just the quantum mechanics of a non-relativistic free particle. 

In this subsection, the particle is non-relativistic because its dynamics is governed by non-relativistic quantum mechanics and there is an absolute notion of time.

\subsection{Path Integral of a Relativistic Particle}
\label{subsec:path_int_rel}
For a relativistic particle in $D$-dimensional spacetime, notion of  ``back-and-forth trajectories" is not Lorentz-invariant. For example, in Fig. \ref{fig:two_zig-zag_paths}, if light cones make an angle of 45 degrees with the vertical axis, the left trajectory is not ``back-and-forth" in this frame, while there are frames in which it is ``back-and-forth". 

So what kind of paths should be included? One Lorentz-invariant definition is to include all continuous paths connecting the two points. Paths are weighted by their proper lengths. It is more convenient to study this problem in the Euclidean signature, where the path integral is:
\begin{equation}
    \int \mathcal{D}x_E \, \exp\{ -m L \}
\end{equation}
$x_E(s)$ is a path from the initial point to the final point. $s$ is a parameter of the path and $x_E$ is a vector on the Euclidean space. $L$ is its Euclidean length. This is like the Nambu-Goto action. It can also be expressed in terms of the Polyakov action \cite{Polyakov_book}.

\begin{equation}
    \frac{1}{2}\int_0^T \mathrm{d}s \bigg[ \frac{\dot{x}_E^2 (s)}{e(s)} + e(s) m^2 \bigg]
\end{equation}

The Polyakov action looks as if a non-relativistic particle, with $s$ playing the role of time and $x_E$ is a spatial vector. . The two-point function is:
\begin{align}
    G_E(x_{E2};x_{E1}) & = \int_0^{+\infty} \mathrm{d}\ell \int\frac{\mathrm{d}^Dp_E}{(2\pi)^D} \, \mathrm{e}^{-\ell (p_E^2 + m^2) + \mathrm{i} p_E \cdot (x_{E2} - x_{E1})} \\
    & = \int \frac{\mathrm{d}^D p_E}{(2\pi)^D} \frac{\mathrm{e}^{\mathrm{i} p_E \cdot (x_{E2} - x_{E1})}}{p^2_E + m^2} \\
    G_L(x_2;x_1) & = \int \frac{\mathrm{d}^D p}{(2\pi)^D} \frac{-\mathrm{i}}{p^2 + m^2 -\mathrm{i}\varepsilon} \,\mathrm{e}^{\mathrm{i}p\cdot (x_2 - x_1)}
    \label{eq:relativistic_2pt}
\end{align}
$D$ here is the spacetime dimension. The Lorentzian signature is $(-,+,...,+)$. \textit{D\'ej\`a vu}, and it is no coincidence.

This two-point function does not share the two properties, locality and transitivity, as the non-relativistic one. As a result, the abstract construction of quantum mechanics of a relativistic free particle as in last subsection is more obscure. Then, can this Green function be understood as time evolution of any quantum mechanical model? What would the model be?

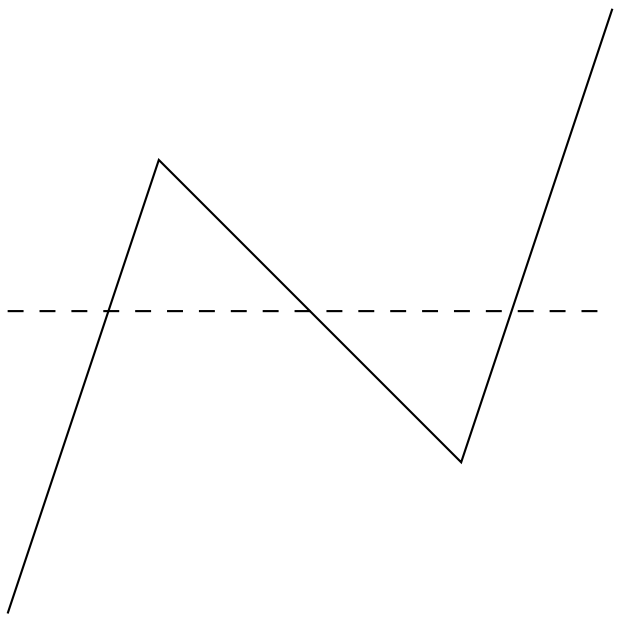
\begin{figure}[!ht]
    \centering
    \begin{tikzpicture}[every node/.style={inner sep=0pt, outer sep=0pt},
    diagram/.style={shift={(#1, 0)}}]
        \draw ($(0,0)$) -- ($(1,3)$) -- ($(3,1)$) --($(4,4)$) ;
        \draw[dashed] ($(0,2)$) -- ($(4,2)$) ;
    \end{tikzpicture}
    \caption{This trajectory (solid) should be included in the calculation. Cut along the dashed line. There are three ``particles" along the cut.}
    \label{fig:cut_along_back-and-forth}
\end{figure}

A closer look at transitivity gives some hints. Transitivity cuts a path integral into two. For a non-relativistic particle, any cut intersects any trajectory once, and thus a single particle states span the Hilbert space. By contrast, for a relativistic particle, when the trajectory is back-and-forth in a certain time frame, a cut along some time slice in this frame may have more than one particle on the slice. For instance, in Fig. \ref{fig:cut_along_back-and-forth}, the cut has three particles. This phenomenon spoils transitivity of single-particle quantum mechanics. In order to restore transitivity, one needs to insert a complete basis of multi-particle states. 

Quantum field theory is the full machinery following this line. Cheat with knowledge of quantum field theory,
\begin{align}
    \phi(x) & = \int \frac{\mathrm{d}^{D-1}\vec{p}}{(2\pi)^{D-1}} \frac{1}{\sqrt{2\omega_{\vec{p}}}} \big( a_{\vec{p}} \mathrm{e}^{-i\omega_{\vec{p}} t+i\vec{p}\cdot \vec{x}} + a_{\vec{p}}^{\dagger} \mathrm{e}^{+i\omega_{\vec{p}}t - i\vec{p}\cdot \vec{x}} \big)  \\
    \phi_E(\tau,\vec{x}) &:= \phi(-\mathrm{i} \tau,\vec{x}) \\ 
    \omega_{\vec{p}} & = \sqrt{\vec{p}^2 + m^2} \\
    [a_{\vec{p}},a_{\vec{p}'}^{\dagger}] & = (2\pi)^{D-1} \delta^{(D-1)}(\vec{p} - \vec{p}') \\
    G(x_2;x_1) & = \bra{\Omega} \mathcal{T} \phi(x_2) \phi(x_1) \ket{\Omega} \\
    G_E(x_{E2};x_{E1}) & = \bra{\Omega} \mathcal{T}_E  \, \phi_E(x_{E2}) \,\phi_E(x_{E1}) \ket{\Omega}
    \label{eq:scalar_field_mode_expansion}
\end{align}
$\ket{\Omega}$ is the ground state. Multi-particle states are prepared by acting creation operators $\sqrt{2\omega_{\vec{p}}} \, a_{\vec{p}}^{\dagger}$ on the ground state.
\begin{align}
    & \text{Canonically quantised Hilbert space: } [a_{\vec{p}},a_{\vec{p}'}^{\dagger}] = (2\pi)^{D-1} \delta^{(D-1)}(\vec{p} - \vec{p}') \\
    & \ket{\vec{p}_1,...,\vec{p}_n} := \Big( \prod_{i=1}^n \sqrt{2\omega_{\vec{p}_i}} \, a^{\dagger}_{\vec{p}_i} \Big) \ket{\Omega} \\
    & \bra{\vec{p}_1,...,\vec{p}_n} := \bra{\Omega} \Big( \prod_{i=1}^n \sqrt{2\omega_{\vec{p}_i}} \, a_{\vec{p}_i} \Big)
\end{align}

%%%%%%%%%
% Need changes.

This simple example is an analogy of the main story encountered in JT gravity (or more generally, gravity). The analogue of Marolf-Maxfield Hilbert space is constructed by acting products of Euclidean field operators $\phi_E(\tau,\vec{x})$ with negative Euclidean time $\tau$ on the ground state $\ket{\Omega}$. 
\begin{align}
    &\text{GNS Hilbert space: for } 0 > \tau_1 > ... > \tau_n \,, \\
    & \ket{\phi_E(\tau_1,\vec{x}_1) ... \phi_E(\tau_n,\vec{x}_n)} := \phi_E(\tau_1,\vec{x}_1)...\phi_E(\tau_n,\vec{x}_n) \ket{\Omega} \;, \\
    & \big( \ket{\phi_E(\tau_1,\vec{x}_1) ... \phi_E(\tau_n,\vec{x}_n)} \big)^{\dagger} := \bra{\Omega} \phi_E(-\tau_n,\vec{x}_n) ... \phi_E(-\tau_1,\vec{x}_1)
\end{align}
The GNS Hilbert space can be proved to span the canonically quantised Hilbert space using the mode expansion of the scalar field in Eq. (\ref{eq:scalar_field_mode_expansion}). Specifically, for the two-point function in Eq. (\ref{eq:relativistic_2pt}) with $\tau_2>0$ and $\tau_1<0$,
\begin{align}
    G_E(\tau_2,\vec{x}_2;\tau_1,\vec{x}_1) & = \bra{\Omega} \phi_E(\tau_2,\vec{x}_2) \, \phi_E(\tau_1,\vec{x}_1) \ket{\Omega} = \braket{\phi_E(-\tau_2,\vec{x}_2) | \phi_E(\tau_1,\vec{x}_1)} \\
    \ket{\phi_E(\tau_1,\vec{x}_1)} & = \int \frac{\mathrm{d}^{D-1}\vec{p}}{(2\pi)^{D-1}} \frac{1}{2\omega_{\vec{p}}} \, \mathrm{e}^{\omega_{\vec{p}} \tau_1 - \mathrm{i} \vec{p} \cdot \vec{x}_1 } \ket{\vec{p}} \\
    \bra{\phi_E(-\tau_2,\vec{x}_2)} & = \int \frac{\mathrm{d}^{D-1} \vec{p}}{(2\pi)^{D-1}} \frac{1}{2\omega_{\vec{p}}} \, \mathrm{e}^{-\omega_{\vec{p}} \tau_2 + \mathrm{i} \vec{p} \cdot \vec{x}_2} \bra{\vec{p}}
\end{align}

\subsection{Euclidean Quantum Field Theory and Euclidean Gravity}
The free scalar example in Sec. \ref{subsec:path_int_rel} fits into a more general story: Euclidean path integral of a field theory in the lower half of the Euclidean space $\mathbb{R}^D$ prepares the ground state $\ket{\Omega}$. Inserting operators in the lower half prepares excited states. A Euclidean path integral in the whole space of $\mathbb{R}^D$, with a composite operator $\mathcal{O}_1$ inserted in the lower half and a $\mathcal{O}_2$ in the upper half, computes the inner product $\braket{\mathcal{O}_2|\mathcal{O}_1}$. Positive semi-definiteness of the inner product is guaranteed by reflection positivity. The set of all states prepared by operator insertions in the lower half generates a Hilbert space. While some operator insertions in the lower half prepare a state; moving all operators downwards along the Euclidean time by the same amount $\tau$ prepares another state. This shift, which maps one state to the other, defines the Euclidean time evolution $\mathrm{e}^{-H\tau}$ on the Hilbert space. The operator $H$ is the generator. After continuation to Lorentzian time, it will generate a unitary time evolution $e^{-\mathrm{i} H t}$. These are basically the axioms defining a quantum field theory.

Positive semi-definiteness, while straight-forward in Euclidean path integral of quantum fields, is obscure in Euclidean gravitational path integral since there is no natural reflection positivity. In a well-defined theory like JT gravity \footnote{In JT gravity, positive semi-definiteness can also be proved by using its duality to a matrix model.}, if one can find a gauge fixing condition like min-cut and an isometry map to the canonical space on that cut, positive semi-definiteness follows from that of the canonical space. In general, Einstein gravity or other dilaton gravity is just an effective theory which may break down beyond a certain range. Recently, positive semi-definiteness has been proposed to be a test of the validity of effective theories \cite{Positivity_GPI_imag_distance,Maldacena_imag_distance}: If inner products calculated by some effective theory fail to be positive semi-definite in a certain r\'egime of parameters, the effective theory must have broken down in that r\'egime (since one believes that a full theory should be positive semi-definite). 

In the framework of holography (or AdS/CFT), there are two reciprocal perspectives on positive semi-definiteness:
\begin{itemize}
    \item Holography being assumed, positive semi-definiteness of the gravitational path integral of the full theory in the bulk is guaranteed by positive semi-definiteness of the boundary theory, whose positive semi-definiteness follows from reflection positivity. 
    \item In the more \textit{bottom up} approach, the folklore is that (full) gravitational path integral defines a field theory on the boundary. A necessary condition for it to be a field theory is factorization of partition function and positive semi-definiteness. The first condition is the factorization puzzle \cite{Marolf-Maxfield,Grav_Factorized,alpha_Demystified,Wormhole_Factorization}, see also discussions in Sec. \ref{subsec:Factorization}.  The second condition is claimed to be true by resorting to the positive semi-definiteness of the full gravitational path integral. Recently, McNamara and Wang proved that if for every closed manifold with sources, one can assign a function of the sources (and also of the manifold) which satisfies some axioms, including factorization and reflection positivity of the function, then a unique local and unitary quantum field theory is defined \cite{McNamara-Wang_factorisation}. The function assigned is just the partition function of the unique quantum field theory. Gravitational path integral is one scheme to ``assign" such a function to closed manifolds. 
\end{itemize}

\section{Ribbon Graphs of Open Universes}
\label{app:ribbon_Open_Univ}

This appendix discusses open universe JT using the Kontsevich model. Open JT and closed JT are both studies of hyperbolic surfaces. They cut the surfaces differently. For simplicity, consider hyperbolic surfaces with geodesic boundaries. % The ``asymptotic" boundary of open JT is also taken to be a geodesic here. 

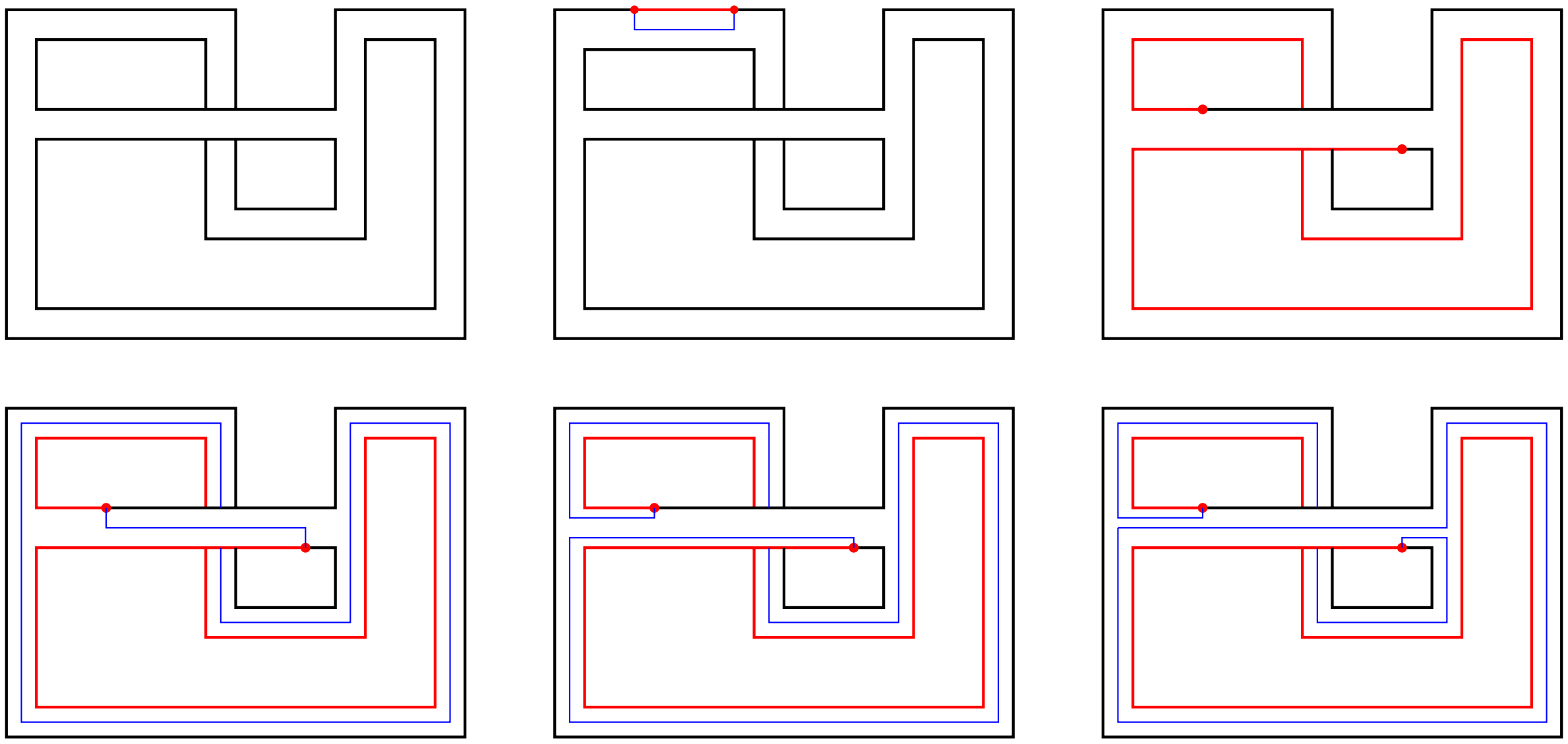
\begin{figure}
    \centering
    \begin{tikzpicture}[every node/.style={inner sep=0pt, outer sep=0pt},
    diagram/.style={shift={(#1, 0)}}]
    % The handle-disk. 
        \begin{scope}[shift = {(-8,0)}]
            \draw[thick] ($(2,2.3)$) -- ($(2,3)$) -- ($(0.3,3)$) -- ($(0.3,2.3)$) -- ($(3.3,2.3)$) -- ($(3.3,3.3)$) -- ($(4.6,3.3)$) -- ($(4.6,0)$) -- ($(0,0)$) -- ($(0,3.3)$) -- ($(2.3,3.3)$) -- ($(2.3,2.3)$) ; % The outer strand.
            \draw[thick] ($(2,2)$) -- ($(2,1)$) -- ($(3.6,1)$) -- ($(3.6,3)$) -- ($(4.3,3)$) -- ($(4.3,0.3)$) -- ($(0.3,0.3)$) -- ($(0.3,2)$) -- ($(3.3,2)$) -- ($(3.3,1.3)$) -- ($(2.3,1.3)$) -- ($(2.3,2)$) ; % The inner strand.
        \end{scope}

    % Min-cut for two very closed point. 
        \begin{scope} [shift = {(-2.5,0)}]
            \draw[thick] ($(2,2.3)$) -- ($(2,2.9)$) -- ($(0.3,2.9)$) -- ($(0.3,2.3)$) -- ($(3.3,2.3)$) -- ($(3.3,3.3)$) -- ($(4.6,3.3)$) -- ($(4.6,0)$) -- ($(0,0)$) -- ($(0,3.3)$) -- ($(0.8,3.3)$) ;
            \draw[red,thick] ($(0.8,3.3)$) -- ($(1.8,3.3)$) ; % A short segment.
            \draw[thick] ($(1.8,3.3)$) -- ($(2.3,3.3)$) -- ($(2.3,2.3)$) ;
            \draw[thick] ($(2,2)$) -- ($(2,1)$) -- ($(3.6,1)$) -- ($(3.6,3)$) -- ($(4.3,3)$) -- ($(4.3,0.3)$) -- ($(0.3,0.3)$) -- ($(0.3,2)$) -- ($(3.3,2)$) -- ($(3.3,1.3)$) -- ($(2.3,1.3)$) -- ($(2.3,2)$); 
            \draw[blue] ($(0.8,3.3)$) -- ($(0.8,3.1)$) -- ($(1.8,3.1)$) -- ($(1.8,3.3)$) ; % The min-cut
            \filldraw[red] (0.8,3.3) circle (1pt) ;
            \filldraw[red] (1.8,3.3) circle (1pt) ;
        \end{scope}
    % Min-cut for far-away points.
        \begin{scope}[shift = {(3,0)}]
            \draw[red,thick] ($(2,2.3)$) -- ($(2,3)$) -- ($(0.3,3)$) -- ($(0.3,2.3)$) -- ($(1,2.3)$) ;
            \draw[thick] ($(1,2.3)$) -- ($(3.3,2.3)$) -- ($(3.3,3.3)$) -- ($(4.6,3.3)$) -- ($(4.6,0)$) -- ($(0,0)$) -- ($(0,3.3)$) -- ($(2.3,3.3)$) -- ($(2.3,2.3)$) ; % The outer strand.
            \draw[red,thick] ($(2,1.9)$) -- ($(2,1)$) -- ($(3.6,1)$) -- ($(3.6,3)$) -- ($(4.3,3)$) -- ($(4.3,0.3)$) -- ($(0.3,0.3)$) -- ($(0.3,1.9)$) -- ($(3,1.9)$) ;
            \draw[thick] ($(3,1.9)$) -- ($(3.3,1.9)$) -- ($(3.3,1.3)$) -- ($(2.3,1.3)$) -- ($(2.3,1.9)$) ; 
            % Anchor points. 
            \filldraw[red,thick] (1,2.3) circle (1pt) ;
            \filldraw[red,thick] (3,1.9) circle (1pt) ;
        \end{scope}

    % The min-cut.
        \begin{scope}[shift = {(-8,-4)}]
            \draw[red,thick] ($(2,2.3)$) -- ($(2,3)$) -- ($(0.3,3)$) -- ($(0.3,2.3)$) -- ($(1,2.3)$) ;
            \draw[thick] ($(1,2.3)$) -- ($(3.3,2.3)$) -- ($(3.3,3.3)$) -- ($(4.6,3.3)$) -- ($(4.6,0)$) -- ($(0,0)$) -- ($(0,3.3)$) -- ($(2.3,3.3)$) -- ($(2.3,2.3)$) ; % The outer strand.
            \draw[red,thick] ($(2,1.9)$) -- ($(2,1)$) -- ($(3.6,1)$) -- ($(3.6,3)$) -- ($(4.3,3)$) -- ($(4.3,0.3)$) -- ($(0.3,0.3)$) -- ($(0.3,1.9)$) -- ($(3,1.9)$) ;
            \draw[thick] ($(3,1.9)$) -- ($(3.3,1.9)$) -- ($(3.3,1.3)$) -- ($(2.3,1.3)$) -- ($(2.3,1.9)$) ; 
            % Anchor points. 
            \filldraw[red,thick] (1,2.3) circle (1pt) ;
            \filldraw[red,thick] (3,1.9) circle (1pt) ;
            % Min-cut 
            \draw[blue] ($(1,2.3)$) -- ($(1,2.1)$) -- ($(3,2.1)$) -- ($(3,1.9)$) ; % Linking the two anchor points
            \draw[blue] ($(2.15,1.9)$) -- ($(2.15,1.15)$) -- ($(3.45,1.15)$) -- ($(3.45,3.15)$) -- ($(4.45,3.15)$) -- ($(4.45,0.15)$) -- ($(0.15,0.15)$) -- ($(0.15,3.15)$) -- ($(2.15,3.15)$) -- ($(2.15,2.3)$) ; % A circle. Baby universe. 
        \end{scope}

        % A long cut. One component.
        \begin{scope}[shift = {(-2.5,-4)}]
            \draw[red,thick] ($(2,2.3)$) -- ($(2,3)$) -- ($(0.3,3)$) -- ($(0.3,2.3)$) -- ($(1,2.3)$) ;
            \draw[thick] ($(1,2.3)$) -- ($(3.3,2.3)$) -- ($(3.3,3.3)$) -- ($(4.6,3.3)$) -- ($(4.6,0)$) -- ($(0,0)$) -- ($(0,3.3)$) -- ($(2.3,3.3)$) -- ($(2.3,2.3)$) ; % The outer strand.
            \draw[red,thick] ($(2,1.9)$) -- ($(2,1)$) -- ($(3.6,1)$) -- ($(3.6,3)$) -- ($(4.3,3)$) -- ($(4.3,0.3)$) -- ($(0.3,0.3)$) -- ($(0.3,1.9)$) -- ($(3,1.9)$) ;
            \draw[thick] ($(3,1.9)$) -- ($(3.3,1.9)$) -- ($(3.3,1.3)$) -- ($(2.3,1.3)$) -- ($(2.3,1.9)$) ; 
            % Anchor points. 
            \filldraw[red,thick] (1,2.3) circle (1pt) ;
            \filldraw[red,thick] (3,1.9) circle (1pt) ;
            % One long cut. 
            \draw[blue] ($(2.15,1.9)$) -- ($(2.15,1.15)$) -- ($(3.45,1.15)$) -- ($(3.45,3.15)$) -- ($(4.45,3.15)$) -- ($(4.45,0.15)$) -- ($(0.15,0.15)$) -- ($(0.15,2)$) -- ($(3,2)$) -- ($(3,1.9)$) ;
            \draw[blue] ($(1,2.3)$) -- ($(1,2.2)$) -- ($(0.15,2.2)$) -- ($(0.15,3.15)$) -- ($(2.15,3.15)$) -- ($(2.15,2.3)$) ;
        \end{scope}

        % A long cur. Two components. 
        \begin{scope}[shift = {(3,-4)}]
            \draw[red,thick] ($(2,2.3)$) -- ($(2,3)$) -- ($(0.3,3)$) -- ($(0.3,2.3)$) -- ($(1,2.3)$) ;
            \draw[thick] ($(1,2.3)$) -- ($(3.3,2.3)$) -- ($(3.3,3.3)$) -- ($(4.6,3.3)$) -- ($(4.6,0)$) -- ($(0,0)$) -- ($(0,3.3)$) -- ($(2.3,3.3)$) -- ($(2.3,2.3)$) ; % The outer strand.
            \draw[red,thick] ($(2,1.9)$) -- ($(2,1)$) -- ($(3.6,1)$) -- ($(3.6,3)$) -- ($(4.3,3)$) -- ($(4.3,0.3)$) -- ($(0.3,0.3)$) -- ($(0.3,1.9)$) -- ($(3,1.9)$) ;
            \draw[thick] ($(3,1.9)$) -- ($(3.3,1.9)$) -- ($(3.3,1.3)$) -- ($(2.3,1.3)$) -- ($(2.3,1.9)$) ; 
            % Anchor points. 
            \filldraw[red,thick] (1,2.3) circle (1pt) ;
            \filldraw[red,thick] (3,1.9) circle (1pt) ;
            % Two long cuts.
            % The segment.
            \draw[blue] ($(1,2.3)$) -- ($(1,2.2)$) -- ($(0.15,2.2)$) -- ($(0.15,3.15)$) -- ($(2.15,3.15)$) -- ($(2.15,2.3)$) ;
            \draw[blue] ($(2.15,1.9)$) -- ($(2.15,1.15)$) -- ($(3.45,1.15)$) -- ($(3.45,2)$) -- ($(3,2)$) -- ($(3,1.9)$) ;
            % The circle.
            \draw[blue] ($(0.15,2.1)$) -- ($(3.45,2.1)$) -- ($(3.45,3.15)$) -- ($(4.45,3.15)$) -- ($(4.45,0.15)$) -- ($(0.15,0.15)$) -- ($(0.15,2.1)$) ;
        \end{scope}
        
    \end{tikzpicture}
    \caption{\textbf{Top left}: a handle-disk ribbon graph. Two anchor points break the boundary into two segments, the red one and the black one. When the two anchor points are close to each other, the min-cut separating the two segments, plotted in blue, are shown in \textbf{top centre}, where red-blue geometry has the disk topology while blue-black one has the handle-disk topology.  The second row shows three ways of cutting \textbf{top right}. \textbf{Bottom left: }the minimal cut. The handle-disk is cut into two cylinders. \textbf{Bottom centre}: this is NOT a min-cut. The red-blue geometry has the disk topology, while the blue-black one has the handle-disk topology. \textbf{Bottom right}: it cuts the handle-disk into two cylinders as well, yet it is NOT the min-cut. The cuts in \textbf{bottom centre} and \textbf{bottom right} have self overlaps.}
    \label{fig:handle-disk_open_univ}
\end{figure}

The handle-disk geometry in Fig. \ref{fig:handle-disk_open_univ} gives some intuition. 

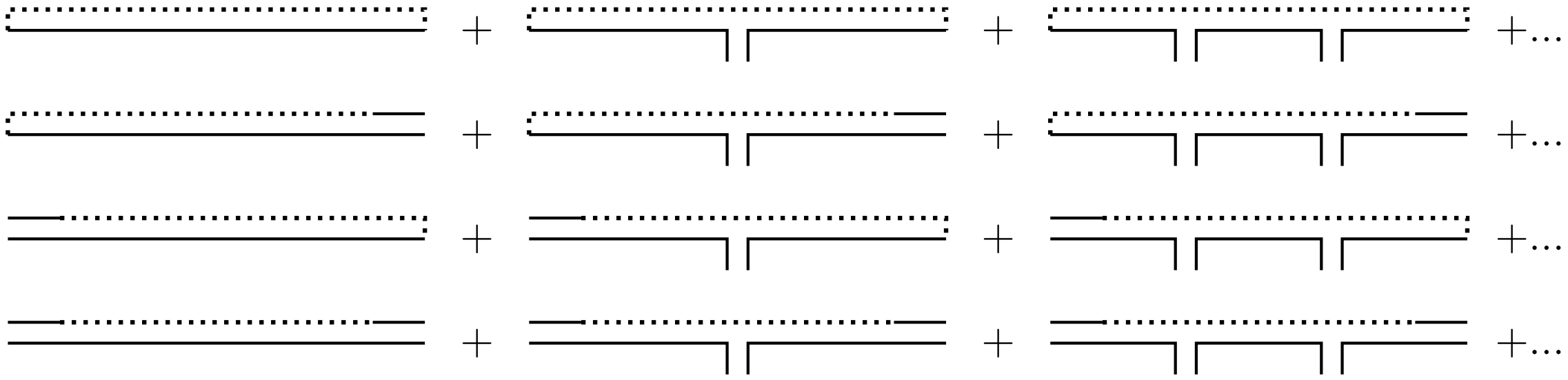
\begin{figure}[ht!]
    \centering
    \begin{tikzpicture}
        % The first class.
        \begin{scope}[shift={(0,0)}]
            \draw[dotted,very thick] ($(0,0)$) -- ($(0,0.2)$) -- ($(4,0.2)$) -- ($(4,0)$) ;
            \draw[thick] ($(0,0)$) -- ($(4,0)$) ;
            \node at (4.5,0) {$+$} ;

            \draw[dotted,very thick] ($(5,0)$) -- ($(5,0.2)$) -- ($(9,0.2)$) -- ($(9,0)$) ;
            \draw[thick] ($(5,0)$) -- ($(6.9,0)$) -- ($(6.9,-0.3)$) ;
            \draw[thick] ($(7.1,-0.3)$) -- ($(7.1,0)$) -- ($(9,0)$) ;
            \node at (9.5,0) {$+$} ;

            \draw[dotted,very thick] ($(10,0)$) -- ($(10,0.2)$) -- ($(14,0.2)$) -- ($(14,0)$) ;
            \draw[thick] ($(10,0)$) -- ($(11.2,0)$) -- ($(11.2,-0.3)$) ;
            \draw[thick] ($(11.4,-0.3)$) -- ($(11.4,0)$) -- ($(12.6,0)$) -- ($(12.6,-0.3)$) ;
            \draw[thick] ($(12.8,-0.3)$) -- ($(12.8,0)$) -- ($(14,0)$) ;
            \node at (14.6,0) {$+...$} ;
        \end{scope}

        \begin{scope}[shift = {(0,-1)}]
            \draw[dotted,very thick] ($(0,0)$) -- ($(0,0.2)$) -- ($(3.5,0.2)$) ;
            \draw[thick] ($(3.5,0.2)$) -- ($(4,0.2)$) ;
            \draw[thick] ($(0,0)$) -- ($(4,0)$) ;
            \node at (4.5,0) {$+$} ;

            \draw[dotted,very thick] ($(5,0)$) -- ($(5,0.2)$) -- ($(8.5,0.2)$) ;
            \draw[thick] ($(8.5,0.2)$) -- ($(9,0.2)$) ;
            \draw[thick] ($(5,0)$) -- ($(6.9,0)$) -- ($(6.9,-0.3)$) ;
            \draw[thick] ($(7.1,-0.3)$) -- ($(7.1,0)$) -- ($(9,0)$) ;
            \node at (9.5,0) {$+$} ;

            \draw[dotted,very thick] ($(10,0)$) -- ($(10,0.2)$) -- ($(13.5,0.2)$) ;
            \draw[thick] ($(13.5,0.2)$) -- ($(14,0.2)$) ;
            \draw[thick] ($(10,0)$) -- ($(11.2,0)$) -- ($(11.2,-0.3)$) ;
            \draw[thick] ($(11.4,-0.3)$) -- ($(11.4,0)$) -- ($(12.6,0)$) -- ($(12.6,-0.3)$) ;
            \draw[thick] ($(12.8,-0.3)$) -- ($(12.8,0)$) -- ($(14,0)$) ;
            \node at (14.6,0) {$+...$} ;
        \end{scope}

        \begin{scope}[shift = {(0,-2)}]
            \draw[dotted,very thick] ($(0.5,0.2)$)-- ($(4,0.2)$) -- ($(4,0)$) ;
            \draw[thick] ($(0,0.2)$) -- ($(0.5,0.2)$) ;
            \draw[thick] ($(0,0)$) -- ($(4,0)$) ;
            \node at (4.5,0) {$+$} ;

            \draw[dotted,very thick] ($(5.5,0.2)$) -- ($(9,0.2)$) -- ($(9,0)$) ;
            \draw[thick] ($(5,0.2)$) -- ($(5.5,0.2)$) ;
            \draw[thick] ($(5,0)$) -- ($(6.9,0)$) -- ($(6.9,-0.3)$) ;
            \draw[thick] ($(7.1,-0.3)$) -- ($(7.1,0)$) -- ($(9,0)$) ;
            \node at (9.5,0) {$+$} ;

            \draw[dotted,very thick] ($(10.5,0.2)$) -- ($(14,0.2)$) -- ($(14,0)$) ;
            \draw[thick] ($(10,0.2)$) -- ($(10.5,0.2)$) ;
            \draw[thick] ($(10,0)$) -- ($(11.2,0)$) -- ($(11.2,-0.3)$) ;
            \draw[thick] ($(11.4,-0.3)$) -- ($(11.4,0)$) -- ($(12.6,0)$) -- ($(12.6,-0.3)$) ;
            \draw[thick] ($(12.8,-0.3)$) -- ($(12.8,0)$) -- ($(14,0)$) ;
            \node at (14.6,0) {$+...$} ;
        \end{scope}

        \begin{scope}[shift = {(0,-3)}]
            \draw[dotted,very thick] ($(0.5,0.2)$) -- ($(3.5,0.2)$) ;
            \draw[thick] ($(3.5,0.2)$) -- ($(4,0.2)$) ;
            \draw[thick] ($(0,0.2)$) -- ($(0.5,0.2)$) ;
            \draw[thick] ($(0,0)$) -- ($(4,0)$) ;
            \node at (4.5,0) {$+$} ;

            \draw[dotted,very thick] ($(5.5,0.2)$) -- ($(8.5,0.2)$)  ;
            \draw[thick] ($(8.5,0.2)$) -- ($(9,0.2)$) ;
            \draw[thick] ($(5,0.2)$) -- ($(5.5,0.2)$) ;
            \draw[thick] ($(5,0)$) -- ($(6.9,0)$) -- ($(6.9,-0.3)$) ;
            \draw[thick] ($(7.1,-0.3)$) -- ($(7.1,0)$) -- ($(9,0)$) ;
            \node at (9.5,0) {$+$} ;

            \draw[dotted,very thick] ($(10.5,0.2)$) -- ($(13.5,0.2)$) ;
            \draw[thick] ($(13.5,0.2)$) -- ($(14,0.2)$) ;
            \draw[thick] ($(10,0.2)$) -- ($(10.5,0.2)$) ;
            \draw[thick] ($(10,0)$) -- ($(11.2,0)$) -- ($(11.2,-0.3)$) ;
            \draw[thick] ($(11.4,-0.3)$) -- ($(11.4,0)$) -- ($(12.6,0)$) -- ($(12.6,-0.3)$) ;
            \draw[thick] ($(12.8,-0.3)$) -- ($(12.8,0)$) -- ($(14,0)$) ;
            \node at (14.6,0) {$+...$} ;
        \end{scope}
    \end{tikzpicture}
    \caption{Four classes of open universe min-cuts (dotted lines). Each row represents one class.}
    \label{fig:4_classes_open_min-cut}
\end{figure}

The second row of Fig. \ref{fig:handle-disk_open_univ} suggests that just like closed JT, a min-cut does not have self overlap. In closed JT, this condition is imposed by expressing each boundary in the min-cut as a polygon insertion in the ribbon graphs in the calculation of $\braket{\min|\text{MM}}$. As for open JT, when the min-cut has several connected components, one connected component is a segment (open universe), while the others are circles (closed universe). The circular cuts, resembling those in closed JT, are polygon insertions. Insertions for the open universe segment falls in four classes (Fig. \ref{fig:4_classes_open_min-cut}). They \textit{can all be} realised as single-trace operators as well. There are nevertheless no cyclic permutation symmetries here. \textit{The} matrix model formulation defines a non-perturbative min-cut map for open JT and suggests that the reasoning for isomorphism in Sec. \ref{subsec:isomorphism_no_null} holds here. For the Feynman rules, Sec. \ref{subsec:min-cut_operator} argues that $\frac{1}{w+z}$ is not associated with a cylinder graph. In fact, it is associated with \begin{tikzpicture}
    \draw[dotted,very thick] ($(0,0)$) -- ($(0,0.2)$) -- ($(2,0.2)$) -- ($(2,0)$) ;
    \draw[thick] ($(0,0)$) -- ($(2,0)$) ;
\end{tikzpicture} .

Detailed analyses are reserved for future work. A conceivable further generalisation allows multiple open universes.

\textbf{Comment: } The generalisation to multiple open segments is not straight-forward. While insertion of one open segment \textit{can be} written as a single-trace operator, insertion for $n$ open segments is \textit{not} the na\"ive product of each segment (the $n$-trace operator). The insertion generically involves lower-trace ($<n$) operators as well. Geometrically, an open segment of the min-cut can bridge different Marolf-Maxfield open boundaries \cite{Penington-Witten}. 

\begin{figure}[ht!]
    \centering
    %\draw (-1.5,0) arc [start angle=180, end angle=360, radius=1cm];
    \begin{tikzpicture}
        \draw (-2.5,0) arc (180:360:1cm) ; % \draw (start_point) arc (start_angle: end_angle: radius)
        \draw (0.5,0) arc (180:360:1cm) ;
        \draw[dashed] ($(-0.5,0)$) -- ($(0.5,0)$) ;
        \draw[dashed] ($(-2.5,0)$) -- ($(-2.5,0.2)$) -- ($(2.5,0.2)$) -- ($(2.5,0)$) ;
        \filldraw (-2.5,0) circle (1pt)  ;
        \filldraw (-0.5,0) circle (1pt) ;
        \filldraw (0.5,0) circle (1pt) ;
        \filldraw (2.5,0) circle (1pt) ;
        %\draw ($(-2.5,0)$) -- ($(2.5,0)$) ;
    \end{tikzpicture}
    \caption{A cartoon showing that when there are two open universe (prepared by the two solid semi-circles), the min-cut (dashed) can stretch between them.}
    \label{fig:min-cuts_bridge_2open}
\end{figure}
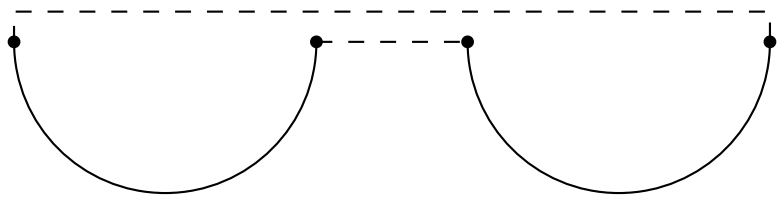
\section{Ribbon Graphs of Full JT Gravity}
\label{app:ribbon_Full_JT}

The Kontsevich model approach in Sec. \ref{sec:min-cut_Kont}  works in the long-time (Airy) limit of JT gravity. This appendix discusses a \textbf{speculative} generalisation to full JT gravity, yet falls short of a closed-form non-perturbative expression. The generalisation is not expected to change the qualitative conclusions. Physical discussions on full JT gravity can also be found in \cite{Quantum_Chaos_in_2d}.

Non-perturbative definitions of JT gravity do not have to be unique. Whatever matrix model satisfying the following conditions is deemed a non-perturbative definition of JT gravity:
\begin{enumerate}
    \item The matrix model itself can be defined non-perturbatively. Subtleties arise when the matrices are infinite-dimensional. 
    \item It recovers the perturbative data of JT gravity.
    \item Its long-time limit reduces to the Airy case. This condition is an aesthetic one and it is based on the assumption that the Kontsevich model non-perturbatively defines JT gravity in the Airy limit. 
\end{enumerate}

The Kontsevich model itself is such a non-perturbative definition of full JT gravity \cite{Kontsevich_matrix,Eynard:recursion_Mumford_vol,Counting_Surfaces,Paradigm_Open_Closed,Okuyama:FZZT_brane}. $V^{\text{JT}}_{g,n}(b_1,...,n_n)$ equals the sum over graphs satisfying:
\begin{enumerate}
    \item Each is connected, of genus $g$, and has $n+m$ boundaries. $m$ is a non-negative integer. Each graph is weighted by its symmetry factor. 
    \item Assign flavours to the boundaries. $n$ of them carry labels $z_1,...,z_n$. They are called marked (physical) boundaries. The rest carry $(\lambda_{a_1},...,\lambda_{a_m})$. They are called unmarked (auxiliary) boundaries. The Feynman rules do not distinguish the two classes of boundaries, and are the same as in Sec. \ref{subsec:rev_Kont}. 
    \item Each $\lambda_a$ is summed over the set $\{\lambda_1,...,\lambda_Q\}$. This set is known and is alternatively described by the Miwa times, $t_k := \sum_a \lambda_a^{-k}$ . For a finite $Q$, there are $Q$ independent Miwa times. 
    \item Graphs with all $m$ should be summed over. The result is $A_{g,n}(z_1,...,z_n)$. Dependence on Miwa times is implicit. 
    \item The inverse Laplace transform $(z_1,...,z_n) \mapsto (b_1,...,b_n)$ of $2^{2g+n-2} A(z_1,...,z_n)$ defines a volume $V_{g,n}(b_1,...,b_n)$. It is the Weil-Petersson volume for JT gravity when the Miwa times are chosen as \footnote{An infinite number of Miwa times are fixed and some of them are negative. They cannot be recovered by a finite set of positive $\lambda_a$'s. A heuristic interpretation is to consider an infinite-dimensional super-Kontsevich matrix model (Sec. \ref{sec:super_Kont}) and then to apply analytic continuation. The formal formulation treats the Kontsevich matrix model as the tau function. This paper does not take full mathematical rigour, and will proceed with the finite-dimensional Kontsevich model. Extensions to infinite-dimensional super-Kontsevich model are not expected to spoil the analyses.}: $t_1 =  t_3 = 0,  t_{2k+3} = -2 \frac{(-1)^k (2\pi)^{2k}}{(2k + 1)!}$ for $k\geq 1$. 
\end{enumerate}

The ribbon graphs without unmarked boundaries are just those in the long-time limit. \cite{Counting_Surfaces} explains that it is indeed the long-time limit.

\textbf{Comment: }Many ribbon graphs which do not show up in $V_{0,3}^{\text{Airy}}$ , contribute to $V^{\text{JT}}_{0,3}$. On the other hand, $V^{\text{Airy}}_{0,3} = V^{\text{JT}}_{0,3} $. This identity is not obvious. For Miwa times with $t_1 = 0, t_3 \neq 0$, 
\begin{equation}
    V^{\text{Airy}}_{0,3} (b_1,b_2,b_3) = 1 \;,\;\; V_{0,3} (b_1,b_2,b_3) = \frac{2}{2- t_3}
\end{equation}
They are not equal generically. In full JT, $t_3 = 0$. 

The next step is to calculate the inner products of Marolf-Maxfield states and canonically quantised states by ribbon graphs. The ribbon graphs satisfy:
\begin{enumerate}
    \item There are three types of boundaries: marked boundaries standing for the Marolf-Maxfield state, unmarked (auxiliary) boundaries, and the min-cut boundaries for the canonically quantised state. 
    \item There are no propagators for which both lines belong to min-cut boundaries. 
    \item The Feynman rules for propagators are different from those for the Kontsevich model, and are easier to describe using the length representation, which is reviewed in Sec. \ref{subsec:rev_Kont}, than the $z$ representation. Calculations of Weil-Petersson volumes integrate over lengths of the propagators satisfying the boundary conditions, see Eq. (\ref{eq:length_rep}). Extra constraints on the integration ranges should be imposed to calculate the intended inner products of Marolf-Maxfield states and canonically quantised states. On a ribbon graph with marked and possibly also unmarked boundaries, after the marked boundaries are separated into past and future boundaries, a cut is a multi-curve which is homologous to the union of past boundaries and some unspecified unmarked boundaries. This homology condition is called \textit{homologous to the marked boundaries up to unmarked boundaries}. The hyperbolic surface bounding these boundaries is sloppily called the past surface. A min-cut is the cut with the minimal length \footnote{Here, the length of a cut is just the sum over lengths of propagators of the ribbon graph. The claim is that such a length is the physical length of the min-cut on the hyperbolic geometry. The claim will be justified later in this appendix.}. In Fig. \ref{fig:3MM_2aux_1min}, which contributes to $\braket{\min(b)|b_1,b_2,b_3}$, the red (outer) boundary is the min-cut if and only if:
\begin{align}
    & l_2 + l_4 \leq l_1 + l_3 \;\; \&\& \;\; l_6 + l_8 \leq l_5 + l_7 \\
    \text{where: } & b = l_9 + l_2 + l_{10} + l_6 + l_{12} + l_8 + l_{11} + l_4 \;, \\
        & b_1 = l_9 + l_1 \;,\; b_2 = l_3 + l_{10} + l_5 + l_{11} \;,\; b_3 = l_7 + l_{12}
\end{align}
    Otherwise, say if the first inequality were violated, a shorter cut could have been obtained by excluding the left unmarked (dashed) boundary from the past surface. 
\end{enumerate}
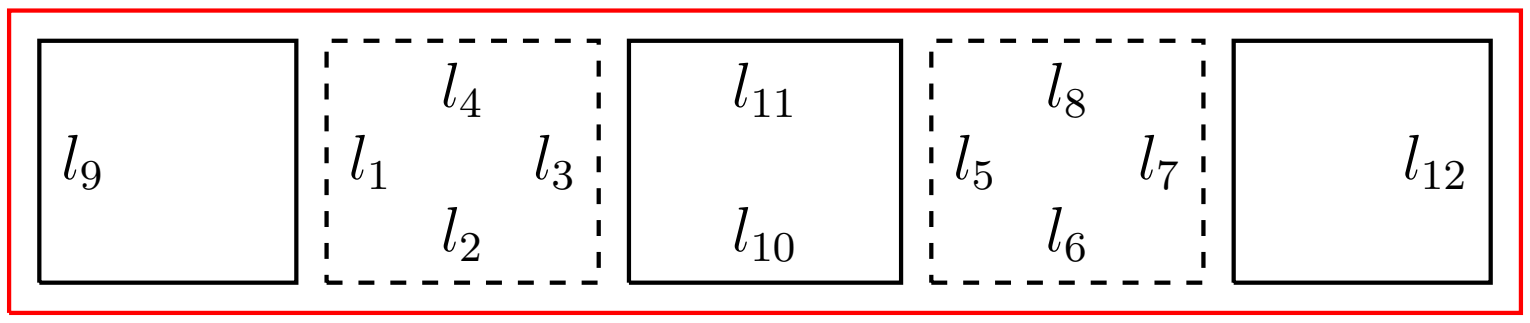
\begin{figure}[ht!]
    \centering
    \begin{tikzpicture}
        \draw[red,thick] (0,0) -- (10,0) -- (10,2) -- (0,2) -- (0,0) ;
        \draw[thick] (0.2,0.2) -- (1.9,0.2) -- (1.9, 1.8) -- (0.2, 1.8) -- (0.2,0.2) ;
        \node[right] at (2.1 ,1) {$l_1$} ;
        
        \draw[dashed, thick] (2.1, 0.2) -- (3.9, 0.2) -- (3.9, 1.8) -- (2.1, 1.8) -- (2.1, 0.2) ;
        \node[above] at (3, 0.2) {$l_2$} ;
        \node[left] at (3.9,1) {$l_3$} ;
        \node[below] at (3, 1.8) {$l_4$} ;

        \draw[thick] (4.1, 0.2) -- (5.9, 0.2) -- (5.9, 1.8) -- (4.1, 1.8) -- (4.1, 0.2) ; 
        \draw[dashed, thick] (6.1, 0.2) -- (7.9, 0.2) -- (7.9, 1.8) -- (6.1, 1.8) -- (6.1, 0.2) ; 
        \node[right] at (6.1 ,1) {$l_5$} ;
        \node[above] at (7, 0.2) {$l_6$} ;
        \node[left] at (7.9,1) {$l_7$} ;
        \node[below] at (7, 1.8) {$l_8$} ;

        \draw[thick] (8.1, 0.2) -- (9.8, 0.2) -- (9.8, 1.8) -- (8.1, 1.8) -- (8.1, 0.2) ;

        \node[right] at (0.2,1) {$l_9$} ;
        \node[above] at (5, 0.2) {$l_{10}$} ;
        \node[below] at (5, 1.8) {$l_{11}$} ;
        \node[left] at (9.8, 1) {$l_{12}$} ;
    \end{tikzpicture}
    \caption{This is an example of a genus-0 ribbon graph with three Marolf-Maxfield boundaries (black solid), two auxiliary boundaries (black dashed), and one min-cut boundary (red solid; the outer boundary). It shows up in $\braket{\min(b)|b_1,b_2,b_3}$. The lengths of the twelve edges are indicated.}
    \label{fig:3MM_2aux_1min}
\end{figure}

Why does this algorithm calculate the intended inner products? The three conditions laid out from the outset of this subsection should be checked. 
\begin{enumerate}
    \item That such a sum of ribbon graphs is well-defined non-perturbatively is an assumption.
    \item Recall that Sec. \ref{sec:recursion} shows that perturbative series are determined by the isometry identity and the lower-triangular property of the inner products. Lower-triangularity is manifest: Marolf-Maxfield boundaries themselves are a cut, and the min-cut is no longer than them by construction. The proof of isometry follows the same logic as the proof of isometry of the min-cut map on hyperbolic surfaces: on a ribbon graph, if a cut is simultaneous past and future min-cut, it is the global min-cut.
    \item  Excluding unmarked boundaries from ribbon graphs recovers the Airy limit.
\end{enumerate}

As a result, the algorithm based on ribbon graphs reproduces the perturbative inner products of Marolf-Maxfield states and min-cut states in full JT gravity. 

Attempts to define an operator insertion in the Kontsevich matrix model for the ribbon graphs above have not been fruitful yet, and thus a non-perturbative definition of the min-cut map in full JT is not available yet.

\bibliography{Reference}
\bibliographystyle{utphys} % Remember to include the utphys.bst file . 

\end{document}